\documentclass[a4paper,11pt]{article}
\pdfoutput=1

\usepackage{jheppub}
\usepackage[T1]{fontenc}
\usepackage[utf8]{inputenc}
\usepackage{lmodern}
\usepackage{amsmath,amssymb,amsthm,mathtools,mathrsfs,bm}
\usepackage{booktabs,array}
\usepackage{enumitem}
\usepackage{microtype}
\usepackage[section]{placeins}
\usepackage{orcidlink}
\usepackage{xcolor}
\usepackage{tikz}
\usetikzlibrary{arrows.meta,calc}
\usepackage{pgfplots}
\pgfplotsset{compat=1.18}
\usepgfplotslibrary{groupplots}

\setlist{itemsep=2pt,topsep=4pt,parsep=0pt,partopsep=0pt}
\allowdisplaybreaks
\hypersetup{pdftitle={Driven Krylov complexity: bounded-drive Lanczos growth and Ising Kibble\textendash Zurek ramps},pdfauthor={Abhishek Chowdhury and Ajit Prasad Mahapatra}}

\newtheorem{proposition}{Proposition}[section]

\newcommand{\ket}[1]{|#1\rangle}
\newcommand{\bra}[1]{\langle #1|}
\newcommand{\ip}[2]{\langle #1|#2\rangle}
\newcommand{\dd}{\mathrm d}
\newcommand{\ii}{\mathrm i}
\newcommand{\ee}{\mathrm e}
\newcommand{\CC}{\mathbb C}
\newcommand{\RR}{\mathbb R}
\newcommand{\NN}{\mathbb N}
\newcommand{\HH}{\mathcal H}
\newcommand{\cD}{\mathcal D}
\newcommand{\cK}{\mathcal K}
\newcommand{\cC}{\mathcal C}
\newcommand{\cA}{\mathcal A}
\newcommand{\cR}{\mathcal R}
\newcommand{\cN}{\mathscr N}
\newcommand{\Jac}{\mathsf J}
\newcommand{\Jlin}{\mathsf J_{\rm lin}}
\newcommand{\spanop}{\operatorname{span}}
\newcommand{\Var}{\operatorname{Var}}
\newcommand{\Ree}{\operatorname{Re}}
\newcommand{\Imm}{\operatorname{Im}}
\newcommand{\sech}{\operatorname{sech}}
\newcommand{\dist}{\operatorname{dist}}

\title{Driven Krylov complexity: bounded-drive Lanczos growth and Ising Kibble--Zurek ramps}

\author[a\orcidlink{0000-0003-0948-4817}]{Abhishek Chowdhury}
\emailAdd{achowdhury@iitbbs.ac.in}
\author[a\orcidlink{0009-0002-0199-9066}]{and Ajit Prasad Mahapatra}
\affiliation[a]{School of Basic Sciences, Indian Institute of Technology Bhubaneswar, Argul, Odisha 752050, India}
\emailAdd{a25ph09001@iitbbs.ac.in}

\abstract{How far does a quantum state evolving under a time-dependent Hamiltonian spread when the basis that measures its depth can itself move? A Krylov basis orders states along a chain, and the spread complexity is the mean site index. Four constructions build the chain from derivatives of the trajectory, the instantaneous Hamiltonian, an effective generator or, in the covariant chain, a reference state, and each minimizes the short-time spread along its own family of states. The hoppings of the covariant chain, its links, are the rates at which successive derivative subspaces turn. Seen from a suitably rotating frame, a static Hamiltonian becomes a bounded drive of rank at most two, so every stationary Krylov chain, up to a diagonal shift, arises from a constant reference under a bounded drive whose norm equals the first link, and link growth alone cannot diagnose chaos for bounded drives. Frequency content does limit growth. For a constant reference and a bounded drive with finitely many frequencies up to $\omega_{\max}>0$, the geometric mean of the first $n$ links has the sharp asymptotic upper bound $\pi\omega_{\max}n/(4\mathrm{e}\ln n)$. In a linear ramp of an $N$-spin Ising ring to zero field, two gradings give depth physical meaning. In the Kibble--Zurek regime the spread of a mode-wise diabatic generator with dynamical phases scales as the number of kinks. The covariant spread is at least the mean number of minority spins, which approaches $N/2$ at every ramp rate on rings much longer than the correlation length, so in that regime the two spreads differ by at least a factor of order the Kibble--Zurek length. Unlike this bound, the depth also depends on how the ramp arrives at zero field, and coherence between spin configurations raises it above the bound at fixed ramp time, by an extensive amount after every paramagnetic preparation, and to order $N\ln N$ after a critical one.}

\keywords{Krylov complexity, spread complexity, time-dependent Hamiltonians, Lanczos coefficients, Kibble--Zurek mechanism, transverse-field Ising chain, Lieb--Robinson bounds}

\begin{document}
\hypersetup{pageanchor=false}
\maketitle
\clearpage
\hypersetup{pageanchor=true}

\section{Introduction}\label{sec:intro}
For a time-independent Hamiltonian $H$ and an initial state $\ket{\chi}$, the Krylov construction orthogonalizes $\ket{\chi},H\ket{\chi},H^2\ket{\chi},\dots$ into a basis in which the evolution becomes a walk on a chain, with site energies $a_n$ and nearest-neighbour hoppings $b_n$, the diagonal and off-diagonal Lanczos coefficients \cite{ViswanathMuller1994}. We call the hoppings links and the site index $n$ the depth. The mean depth of the evolving state, its spread complexity $\cC$, measures how far the state has moved from its preparation, and three facts give it meaning. Among time-independent bases the Krylov basis minimizes it at short times \cite{Balasubramanian2022}. For Heisenberg operators evolving under the commutator $[H,\cdot\,]$, the growth of the links reflects the analytic structure of the autocorrelation function, and linear growth, the rate the operator growth hypothesis associates with chaos, is the maximal rate for local probes in lattices of dimension greater than one with bounded finite-range interactions and smoothly growing coefficients \cite{Parker2019}. The chain is also the recursion of the orthogonal polynomials of the spectral measure at $\ket{\chi}$ \cite{MuckYang2022,ChowdhuryMahapatra2026}. These connections between basis, dynamics and spectrum form the programme for time-independent Hamiltonians reviewed in Refs.~\cite{RabinoviciReview2025,Nandy2025}.

A time-dependent Hamiltonian $H(t)$ still produces one physical state $\ket{\psi(t)}=U(t,0)\ket{\chi}$, prepared at $t=0$, but no single operator plays the role of $H$ in the sequence $\ket{\chi},H\ket{\chi},\dots$, and several constructions, rules that assign an orthonormal chain basis at each time, are available. One route prescribes a reference $\ket{\eta(t)}$ with $\ket{\eta(0)}=\ket{\chi}$, for example the instantaneous ground state. Reference~\cite{TakahashiDelCampo2025} orthogonalizes repeated applications of $H(t)-\ii\partial_t$ to the reference, obtains a chain in physical time whose links, singly and through their time-ordered products, limit how fast the state can reach each depth, and introduces the overlap of the reference prepared at two times. We call this chain the covariant chain, since $H(t)-\ii\partial_t$ acts as a covariant time derivative under time-dependent unitary changes of frame (Sec.~\ref{subsec:covariantchain}). For scale- and rotation-invariant many-body Hamiltonians its Krylov dynamics follows in closed form from the lowest-weight representations of the dynamical algebra \cite{GrabaritsDelCampoManyBody}. Another construction takes the Krylov basis of an effective generator. A truncated Magnus expansion approximates a logarithm of the propagator \cite{FarajiAstaneh2026}. For some Lie-algebraic Hamiltonians the logarithm is known exactly and ladder operators generate the Krylov dynamics \cite{Grabarits2026}. For ramps one can instead take a logarithm relative to adiabatic evolution. With parallel transport of the eigenbasis, which omits dynamical phases, the resulting diabatic spread exhibits Kibble--Zurek scaling \cite{GrabaritsDelCampoQPT}. Together with the Krylov basis of the instantaneous Hamiltonian $H(t)$ and the fixed basis built from the time derivatives of $\ket{\psi}$ at $t=0$, these give the four constructions we compare, the covariant chain and the effective-generator, instantaneous and derivative bases (Table~\ref{tab:constructions}). Related work treats discrete-time evolutions with the Arnoldi construction, the Krylov basis of a step unitary operator \cite{YatesMitra2021,NizamiShrestha2023,Suchsland2025}, adapts time-dependent bases to the initial state of driven optical Hamiltonians \cite{ChowdhuryMahapatraOptical}, and tridiagonalizes the evolution equation itself with the $\ast$-Lanczos algorithms, which assign no basis to a state \cite{GiscardPozza2021,GiscardPozza2023}.

\par

For time-independent Hamiltonians the minimization property and the analytic meaning of the links underlie the use of the spread and the links as diagnostics of operator growth and chaos. Driven protocols, the ramps, quenches and periodic drives by which states are prepared and phase transitions are crossed, call for the same diagnostics. A diagnostic is useful when it is clear what it measures, and a complexity defined for a time-dependent Hamiltonian can carry information about the physical state, about the moving basis and about the time dependence itself. For a generic time-dependent Hamiltonian the four constructions assign different spreads to the same state, so the first task is to determine what each of them measures. The spread complexity of the covariant chain, the covariant spread, also depends on the reference~\cite{RabinoviciReview2025}, and the reference is therefore part of what it measures. Minimizing the spread over all moving bases cannot fix this choice, since a basis that follows the solution assigns zero spread. A comparison must fix the preparation, the reference and the class of bases over which any minimization runs. With these choices explicit, we ask how fast the links can grow and what each complexity counts.

The answers differ between classes of Hamiltonians, and we keep three levels of generality apart throughout. The first level consists of all smooth time-dependent Hamiltonians $H(t)$ in finite dimension, with real analyticity added where a statement needs it, and a statement about a time-dependent Hamiltonian holds at this level. We reserve the word drive for the second level, strongly continuous families of bounded self-adjoint operators on a Hilbert space of any dimension, with controlled norm or frequency content, which need not be spatially local. We call a drive bounded when its norm is bounded uniformly in time and add a further qualifier, such as rank-two or periodic, whenever a result depends on it. The third level is one local many-body protocol, the linear ramp of the transverse-field Ising ring, called the ramp below. A slow ramp across a quantum critical point is a natural test of what a complexity counts, because the Kibble--Zurek mechanism \cite{Kibble1976,Zurek1985,ZurekDornerZoller2005,Polkovnikov2005} and the exact solution of the ramp in the transverse-field Ising ring \cite{Dziarmaga2005} fix its excitations independently of any Krylov construction. Near the critical point the gap closes and the evolution ceases to be adiabatic, so in $d$ spatial dimensions a ramp at a finite rate leaves a density of excitations that falls as the ramp time to the power $-d\nu/(1+z\nu)$, set by the correlation-length and dynamical exponents of the critical point. For the Ising ring, $d=\nu=z=1$, the power is $-1/2$, and the typical length of the ferromagnetic domains, the Kibble--Zurek length, grows as the square root of the ramp time.

 \par

For any smooth $H(t)$, a family of hypothetical experiments read out at one time explains the covariant chain. Fix the readout time $t$, prepare the reference at the earlier time $t-\delta$, and evolve it to $t$. As the elapsed time $\delta$ varies, the states $\ket{F_t(\delta)}=U(t,t-\delta)\ket{\eta(t-\delta)}$ trace a curve in Hilbert space, the endpoint family. Its derivatives at $\delta=0$, the jets $\ket{F_t^{(n)}(0)}=(-\ii)^n\ket{v_n(t)}$ with $\ket{v_n(t)}=(H(t)-\ii\partial_t)^n\ket{\eta(t)}$, are orthonormalized in order by the covariant chain (Sec.~\ref{subsec:selection}). The experiment actually performed is the member $\delta=t$, the physical state $\ket{\psi(t)}=U(t,0)\ket{\chi}$ prepared at time zero. For analytic data the jet span contains this state, and its spread is the sum over $n\ge1$ of its weight outside the first $n$ independent jet directions. As for a time-independent Hamiltonian, the basis built from the derivatives of a curve at a point minimizes the spread near that point among bases held fixed along the curve, at the first order in time at which two spreads differ (Proposition~\ref{prop:characterization}). Each construction therefore answers its own short-time question, set by the curve that it differentiates. The derivative basis differentiates the physical trajectory at the preparation time and is optimal just after preparation. The covariant chain differentiates the endpoint family at $\delta=0$, a preparation made just before the readout, and is optimal for such preparations. The instantaneous and effective-generator bases are each the Krylov basis of one fixed generator and are optimal for the evolution that this generator produces in an auxiliary time. Generically the four spreads first differ at order $t^4$, and their ordering depends on $H(t)$ and on the order in time (Sec.~\ref{subsec:fourconstructions} and Appendix~\ref{app:relations}).

The geometry behind the covariant chain is clearest in the interaction picture of the full Hamiltonian, which carries every state back to the preparation time with $U(0,t)$. There the physical state does not move and stays at $\ket{\chi}$, while the reference moves along the interaction curve $\ket{\xi(s)}=U(0,s)\ket{\eta(s)}$, and the endpoint families at all readout times become pieces of this one curve. The covariant chain is the moving frame of the curve adapted to its successive derivatives, and the Lanczos recurrence becomes the analogue of the Frenet--Serret equations of a space curve (Fig.~\ref{fig:frenet} and Appendix~\ref{app:geometry}). The links are then speeds. The first is the speed of the curve in the Fubini--Study metric of quantum states, and the higher ones are the rates at which the derivative subspaces, the nested spans of the curve and its successive derivatives, turn, so each link $b_{n+1}$ limits how fast probability can move past site $n$ (Sec.~\ref{subsec:covariantchain}). The return kernel $\bra{\eta(t)}U(t,s)\ket{\eta(s)}$, the overlap of the reference prepared at two times, is the matrix of inner products between points of this curve. It determines the chain and decides when the chain is stationary, that is, when its Lanczos coefficients do not change with the readout time. This happens when the interaction curve is the orbit of one time-independent generator, and the chain is then the Krylov chain of that generator (Sec.~\ref{subsec:kernel}). The Hamiltonian $H(t)$ stays time dependent throughout, and stationarity is a property of the curve that the reference traces in the interaction picture. The geometric language is used because it makes four results direct, the depth bounds, the kernel criterion for stationarity, the drive of least norm and the complex-time bounds on link growth.

 \par

For drives, this geometry identifies what the links measure. For a constant reference a time-independent Hamiltonian bounds every link by its norm, but a time-dependent Hamiltonian also turns the higher derivative subspaces, at rates that a bound on its norm leaves free. Every stationary chain, up to a common shift of its diagonal coefficients, is the covariant chain of a constant reference under a bounded drive of rank at most two whose norm is the first link $b_1$ (Proposition~\ref{prop:emulation}), or $(a_0^2+b_1^2)^{1/2}$ if the energy $a_0$ of the reference is kept, Eq.~\eqref{eq:exactphasegenerator}. The drive is the time-independent Hamiltonian seen from a frame rotating with the part of that Hamiltonian that annihilates the reference, and what remains is a rotation in a moving plane containing the reference. This change of frame preserves the Lanczos coefficients and the site probabilities (Sec.~\ref{subsec:emulationtheorem}), and the drive of least norm is the counterdiabatic term that carries the interaction curve along itself. In particular the links $b_n=n/R$ and the spread $\cC=\sinh^2(t/R)$, the largest spread such links permit, Eq.~\eqref{eq:sharpgrowth}, occur under a bounded rank-two drive of norm $1/R$ for any time scale $R$, whereas a time-independent Hamiltonian of that norm has $b_n\le1/R$ and spread at most $t/R$ (Sec.~\ref{subsec:linearchain}). A second bounded drive makes the constructions part ways, with exponential spread for the derivative basis and the covariant chain and at most three sites for the instantaneous and effective-generator bases (Fig.~\ref{fig:linearchain}). These drives need not be local or, for operator dynamics, of the commutator form $[h(t),\cdot\,]$, so the growth bounds of local operator dynamics do not apply to them, and link growth alone cannot diagnose chaos for bounded drives.

Two properties limit the growth of the links, the frequency content of a drive and the analyticity of the interaction curve in complex time. In frequency space each application of $H(t)-\ii\partial_t$ moves along the ladder of drive harmonics by at most the largest frequency, so a drive with finitely many frequencies is local in frequency space (Sec.~\ref{subsec:drivebandwidth}). For a constant reference and a bounded drive with finitely many frequencies, at most $\omega_{\max}>0$, and bounded coefficients, the geometric mean $(b_1\cdots b_n)^{1/n}$ of the first $n$ links grows at most as $\pi\omega_{\max}n/(4\ee\ln n)$, and the constant $\pi/(4\ee)$ cannot be lowered. A particle hopping on a square lattice, with a longitudinal hopping phase that rotates at the frequency $\omega_{\max}$, attains it, Eq.~\eqref{eq:starksharp}, and so does the local density in the corresponding free-fermion lattice, Eq.~\eqref{eq:starkdensity}. In complex time, link growth is tied to analyticity, as it is for a time-independent Hamiltonian, where smoothly growing links $b_n\simeq\alpha n$ with vanishing diagonal coefficients, as for operator growth, place the nearest singularities of the autocorrelation function at imaginary times $\pm\pi/(2\alpha)$.\footnote{With nonzero diagonal coefficients the singularities move. The Laguerre chain, with $b_n=\alpha n$ and $a_n=\alpha(2n+1)$, has the return amplitude $(1+\ii\alpha t)^{-1}$, with a single pole at $t=\ii/\alpha$. In general the slope bounds the conformal radius of the domain of analyticity introduced below, $R\le1/\alpha$, with equality in these examples, and the diagonal coefficients decide where the real axis lies in that domain (Sec.~\ref{subsec:analyticcontrol}).} When the interaction curve continues holomorphically to a simply connected domain $\mathcal G$ of complex time around the readout, the growth rate $\limsup_n(b_1\cdots b_n/n!)^{1/n}$ of the link products is at most $1/R_{\mathcal G}$, Eq.~\eqref{eq:conformalrate}. Here $R_{\mathcal G}$ is the conformal radius of $\mathcal G$ at the readout, the radius of $\mathcal G$ when it is a disk centred there and in general the modulus of the derivative at the origin of the conformal map of the unit disk onto $\mathcal G$ that sends the origin to the readout. Under a bounded drive, links growing as $\alpha n$ therefore place a complex-time singularity of $H(t)$ or of a moving reference within a time $1/\alpha$ of the readout, although a nearby singularity does not by itself force growth. Analyticity of the endpoint family also bounds the probability of finding the state beyond a given depth, Eq.~\eqref{eq:analytictail}. The finite-frequency bound is the case of a strip, and so is the asymptotic bound $\pi n/(\ee\beta)$ on the geometric mean of the first $n$ links of a bounded operator in the Wightman (symmetrized) inner product of the thermal state of a time-independent Hamiltonian at inverse temperature $\beta$, Eq.~\eqref{eq:thermalbound}.

\par

Depth on a covariant chain counts the jets needed to reach the state, so on the linear chain of a bounded rank-two drive it corresponds to neither an energy nor a distance (Sec.~\ref{subsec:linearchain}). Depth acquires a physical meaning when the Hilbert space carries a grading, a label that vanishes on the reference and that each step along the chain raises by at most one, for the spread is then at least the mean grade (Sec.~\ref{subsec:general}). The linear Ising ramp has two such gradings, which let two complexities diagnose two properties of the final state, the number of its kinks (the walls between ferromagnetic domains) and its loss of long-range order. Start the transverse-field Ising ring of $N$ spins, with $N\ge4$ even, in the paramagnet at a field $g_i>1$ in units of the Ising coupling $J$, and ramp the field linearly to zero, at the rate of one unit in the time $\tau_Q$, so that $\Lambda=J\tau_Q$ is the dimensionless ramp time. The reference is the instantaneous ground state of the even-parity sector, the cat state $(\ket{{\Uparrow}}+\ket{{\Downarrow}})/\sqrt2$ at zero field, and the complexity is read out at the end of the ramp (Secs.~\ref{subsec:ramp} and~\ref{subsec:isingcov}). The instantaneous chain of this eigenvector reference stops at its first site and the derivative basis starts at the initial paramagnet, so the comparison concerns the covariant chain and the effective-generator construction in the form of a mode-wise diabatic generator.

In the free-fermion description the reference is a product over momentum pairs. For every chain generated from it by a sum of single-mode terms the number of excited pairs is a grading, so its mean $n_{\rm ex}$ bounds the spread from below (Proposition~\ref{prop:graded}(a)). The mode-wise diabatic generator, mode by mode the logarithm of the evolution relative to adiabatic evolution with its dynamical phases, is such a sum. With the dynamical phases included, a nearly adiabatic mode rotates by a small angle, and these angles bound the diabatic spread $\cC^{\rm dia}$ above by $A_1N/\sqrt\Lambda+A_0$ for $\Lambda\ge1$, with constants $A_0$ and $A_1$. The exact solution gives $n_{\rm ex}\simeq N/(4\pi\sqrt{2\Lambda})$ in the Kibble--Zurek window $N\gg\sqrt\Lambda\gg1$ (Sec.~\ref{subsec:ramp} and Appendix~\ref{app:finitetransport}). Across this window the diabatic spread therefore scales as the number of excited pairs, each carrying two kinks, the scaling reported for the mean and every higher cumulant of the depth distribution of the generator built with parallel transport~\cite{GrabaritsDelCampoQPT}. The two bounds have the same scaling and differ only in their constants. At $g_i=5$ the proved upper constant exceeds the lower one by a factor of about $300$, but the computed ratio $\cC^{\rm dia}/n_{\rm ex}$ stays between $1.09$ and $1.15$ on rings of $200$ to $800$ spins with $2\le\Lambda\le32$, so the lower bound is nearly attained (Sec.~\ref{subsec:ramp}).

At zero field the covariant chain respects a second grading, the minority volume $\cN=(N-|\hat M_z|)/2$, the number of spins opposite to the majority orientation, with $\hat M_z=\sum_j\sigma^z_j$ the total $z$-magnetization (Sec.~\ref{subsec:isingcov}). The zero-field Hamiltonian preserves $\cN$, the transverse field reverses one spin at a time and vanishes at the readout, and the cat reference has grade zero, so each step along the chain raises $\cN$ by at most one. The covariant spread is therefore at least the mean minority volume, the total length of the minority domains between the kinks, for every ramp time, the sudden ramp $\Lambda=0$ included. The same grading forces factorial growth of the covariant link products up to depths $n<N/2$, Eq.~\eqref{eq:Catalanbound}. The factorial bound contains no $J$. It comes from the time derivatives of the reference, so the geometric mean of the first $n<N/2$ links grows at least linearly in $n$ on the time scale $\tau_Q$, in a ring that is not chaotic, and $\tau_Q$ is also the time between the readout and the complex degeneracies of the reference, level crossings at complex field values. A Lieb--Robinson correlation bound, the finite speed at which correlations spread in a local lattice, limits the magnetization fluctuations to $O(\sqrt{N(1+\Lambda)})$, so the mean minority volume, and with it $\cC^{\rm cov}$, is at least $N/2-O(\sqrt{N(1+\Lambda)})$ (Proposition~\ref{prop:separation}). This bound approaches half the ring at every ramp rate because a ring much longer than the correlation length of the final state, set by the Kibble--Zurek length after a slow ramp, holds many domains of both orientations. The locality estimate establishes this on rings much longer than $1+\Lambda$, the distance over which correlations can spread during the ramp. Neither the grading nor this locality estimate uses integrability, and Sec.~\ref{sec:discussion} outlines how both carry over to a ferromagnetic next-nearest-neighbour interaction that breaks it. For $N\gg\Lambda\gg1$ the minority-volume bound per spin approaches $1/2$ while $\cC^{\rm dia}/N=O(\Lambda^{-1/2})$, so the two spreads differ asymptotically by a factor of at least order $\sqrt\Lambda$, the Kibble--Zurek length. This factor comes from the diabatic side, since the minority-volume bound does not depend on the rate, and with the proved constants at $g_i=5$ it exceeds one once $\Lambda$ is of order $10^3$. This bound refers to the instant at which the ramp reaches zero field. Holding the field at zero afterwards leaves every spin snapshot unchanged but reduces the covariant chain to its first site, whose span no longer contains the state, so the covariant depth, unlike the minority volume, belongs to the state together with the way the ramp arrives at the readout (Sec.~\ref{subsec:isingcov}).

Spin correlations extend the separation to the entire Kibble--Zurek window $N\gg\sqrt\Lambda\gg1$ (Sec.~\ref{subsec:separation}). The two-spin correlation is the parity of the kinks between the two spins, a Pfaffian of the correlations of the kinks, which are free fermions \cite{DziarmagaRams2022}. Its modulus is at most $\ee^{-\mathcal J}$, where the segment impurity $\mathcal J$ of Ref.~\cite{Cincio2007} measures the entanglement of the intervening bonds with the rest of the ring, Eq.~\eqref{eq:kinkparity}. On rings longer than $\sqrt{\Lambda\ln\Lambda}$ the relative phases of the excited pairs disperse and $\mathcal J$ grows. On shorter rings in the window, where these phases can refocus, either $\mathcal J$ still grows or the kink occupations, inverted across the excited band, give the paired state of the kinks the Majorana index of a weak-pairing $p$-wave superconductor, and the resulting boundary zero mode of the correlation matrix of the segment makes even and odd kink parity equally likely (Proposition~\ref{prop:windowparity}). The mean minority volume per spin therefore approaches $1/2$ throughout $N\gg\sqrt\Lambda\gg1$, Eq.~\eqref{eq:windowhalf}, and the covariant depth exceeds $(1/2-u)N$ with probability tending to one, for each fixed $u>0$. At fixed size the covariant spread instead vanishes in the adiabatic limit, Eq.~\eqref{eq:finiteNadiabatic}, so $\cC^{\rm cov}/N$ depends on the order of the large-size and adiabatic limits while $\cC^{\rm dia}/N$ vanishes in either order. Per spin, only the covariant complexity distinguishes the ordered cat state from Kibble--Zurek domains, although the pair density vanishes in both (Sec.~\ref{subsec:limitorders}). Even with finitely many excited pairs on a growing ring, a single delocalized pair keeps the mean covariant depth extensive, Eq.~\eqref{eq:rarefixedratio}.

\par

The minority volume is only a lower bound, and the depth exceeds it through coherence between spin configurations. Starting at criticality and reading out at zero field, at every fixed ramp time including the sudden ramp $\Lambda=0$, the number of excited pairs stays extensive while the mean covariant depth lies asymptotically in $[1/(4\pi^2),1/(2\pi^2)]N\ln N$, and a single depth measurement falls within any fixed enlargement of this range with probability tending to one (Proposition~\ref{prop:criticalpreparation}). The harmonic degree accounts for this. When the amplitude of each momentum pair is expanded in the harmonics $\sin(rk)$, the harmonic of order $r$ creates two kinks a distance $r$ apart, reversing an arc of $r$ spins, and the harmonic degree of a product of such pair harmonics is the sum of their orders. Arcs of different pairs can overlap, and the degree counts each overlap once for every pair that covers it, so it can exceed $N/2$ although no configuration has more than $N/2$ minority spins. At criticality the long-wavelength (soft) pairs approach half occupation with a common phase, and each octave of momenta contributes the same amount per spin to a lower bound on depth. The resulting logarithm is a collective effect, since one chain differentiates all momentum scales with respect to the same field, the field at which the reference is prepared, and separate covariant chains for the soft and the hard modes lose it (Sec.~\ref{subsec:criticalpreparation} and Appendix~\ref{app:criticalexchange}).

After a gapped paramagnetic preparation the mean harmonic degree is only extensive (Proposition~\ref{prop:gappedexcess}(a)), and depth beyond $N/2$ requires distinguishing spin configurations of equal minority volume. Two reversed spins already do so. Their second-order amplitudes are fixed by the energies of their kinks, which differ when the two spins are adjacent and when they are apart. Five consecutive spins form the smallest segment that holds both arrangements between two unflipped spins, and in one combination of these arrangements the amplitudes cancel, so the chain reaches that combination only with at least one derivative more than its two reversed spins require. Counting that combination on disjoint five-spin segments puts the mean depth above $N/2$ by an extensive amount at large $N$, and a single depth measurement with probability tending to one, for every $g_i>1$ and $\Lambda\ge0$ (Proposition~\ref{prop:gappedexcess}(b)). The excess per spin is set by the probability of that five-spin combination and is about $5.5\times10^{-5}$ at $g_i=5$ and $\Lambda=2$, while a computer-assisted bound in interval arithmetic on groups of twelve modes puts the depth after this ramp above $3N/5$ at large $N$, for the mean and with probability tending to one (Appendix~\ref{app:checks}). The computed depths grow faster still, close to quadratically in the ring size for this ramp, as if each excited pair added about half the ring to the depth (Sec.~\ref{subsec:depthsummary}). A ramp that stays inside the gapped paramagnet has a depth of order $N$, and at any fixed readout inside the ordered phase, resolving the narrow excited momentum band forces extensive covariant depth in the Kibble--Zurek window (Proposition~\ref{prop:ordereddepth}).

Taken together, the results show what each Krylov construction diagnoses, and under which hypotheses, at each level of generality. For every real-analytic $H(t)$ each basis minimizes the spread along its own curve, so the construction and the reference fix the short-time question that a spread answers. For drives and a constant reference, the norm bounds only the first link, linear links can come from a rotation in a moving two-dimensional plane, and frequency content and complex-time analyticity are what limit growth. In the local Ising ramp two gradings turn depth into a statement about the final state. The diabatic spread scales as the number of excited pairs. The covariant depth is bounded below in distribution, without integrability, by the minority volume, which spin snapshots along $z$ measure at the end of the ramp, and it exceeds that bound through coherence between spin configurations, by an extensive amount after a gapped preparation and by a factor of order $\ln N$ after a critical one, at fixed ramp time. Krylov complexity thus becomes a diagnostic of driven quantum states once the construction, the reference and the arrival of the protocol at the readout are specified, and a grading then tells which property of the state it measures.

Section~\ref{sec:framework} develops the framework for generic smooth time-dependent Hamiltonians, setting out the admissible choices and short-time optimality. Section~\ref{sec:emulation} turns to bounded drives, proving the rank-two realizations and the bandwidth bounds, and adds three results for general time dependence, the conformal-radius bounds on link growth, the graded lower bound on depth and the effective-generator bounds. Section~\ref{sec:kz} applies both to the linear ramp of the transverse-field Ising ring, treating in turn its two gradings, the separation, the orders of limits, other readouts and preparations, and the growth with size at fixed rate. Section~\ref{sec:discussion} summarizes what the complexities measure and how the graded bound extends beyond free fermions, and closes with the problems and connections that the results open. Appendix~\ref{app:geometry} develops the projective geometry behind the main argument. Appendix~\ref{app:relations} treats finite observation windows, higher-order comparisons, moving references and periodic or discrete evolution, and Appendix~\ref{app:hardy} the Hardy-space linear chain, the sharpness proof for the square-lattice drive and the superadditivity of covariant depth for independent subsystems. Appendix~\ref{app:transport} collects the Ising ramp estimates, the long-segment parity proof, the mode sums and domains of analyticity, the momentum resolution, coherent pair exchange and momentum-scale collectivity behind Propositions~\ref{prop:ordereddepth} and~\ref{prop:criticalpreparation}, the extensive harmonic degree and the five-spin bound of Proposition~\ref{prop:gappedexcess}, and the zero-field refinements. Appendix~\ref{app:correlations} proves the real-space correlation bound, and Appendix~\ref{app:checks} lists the computations. The main text contains the proofs of Secs.~\ref{sec:framework} and~\ref{sec:emulation} and the physics behind the Ising results.

\section{Driven Krylov chains and what selects them}\label{sec:framework}
A time-independent Hamiltonian $H$ and a normalized initial vector determine one Krylov basis, obtained by orthogonalizing the orbit of the initial vector under powers of $H$. A generic time-dependent Hamiltonian $H(t)$ determines a trajectory but has no distinguished power orbit of a single generator. We begin with the covariant construction, introduced in Ref.~\cite{TakahashiDelCampo2025}, with its recurrence, its return kernel and its speed limits at every depth, Eqs.~\eqref{eq:depthspeed} and~\eqref{eq:orderedproduct}, and with the discrete-time and periodic forms that Appendix~\ref{subsec:discreterelations} relates to the other constructions. Fixing the preparation and the reference lets us ask which evolution each basis optimizes. The full kernel of overlaps between preparations at a common readout then determines the covariant spread, and a short-time comparison shows how the four spreads can differ. The realization of stationary chains by bounded drives in Sec.~\ref{sec:emulation} rests on the endpoint family of Sec.~\ref{subsec:selection}. Throughout, $H(t)$ is a Hermitian operator depending smoothly on time, on a finite-dimensional Hilbert space $\HH$ unless stated otherwise, and $\hbar=1$. The propagator obeys $\ii\partial_tU(t,s)=H(t)U(t,s)$, $U(s,s)=I$ and $U(t,s)U(s,u)=U(t,u)$, so that also $\partial_sU(t,s)=\ii U(t,s)H(s)$.

\subsection{The covariant chain of a prescribed reference}\label{subsec:covariantchain} An experiment prepares one normalized vector $\ket{\chi}$ at time $0$ and evolves it to $\ket{\psi(t)}=U(t,0)\ket{\chi}$. A Krylov description of this motion needs a second input, a normalized time-dependent reference state $\ket{\eta(t)}$, a vector chosen at each time with $\ket{\eta(0)}=\ket{\chi}$, which serves as the first vector of the basis. The reference can be constant, follow the instantaneous eigenvector of a control Hamiltonian, a prescribed Hamiltonian whose eigenvector the experiment aims to follow, as in the driven spin one-half system of Eq.~\eqref{eq:spinhalfcontrol}, or follow a laboratory frame, a rotation of a fixed vector by a unitary operator prescribed in advance. It is a choice of description, made before the dynamics is solved. The initial-value problem fixes only $\ket{\eta(0)}=\ket{\chi}$, and the probability on the first site $|\ip{\eta(t)}{\psi(t)}|^2$ is the survival probability of the preparation for a constant reference and, for an eigenvector reference, the fidelity with the instantaneous eigenvector, the two readings that Ref.~\cite{ChowdhuryMahapatraOptical} uses for optical Hamiltonians.

The covariant construction applies the operator
\begin{equation}
 \cD=H(t)-\ii\partial_t,
 \qquad \ket{v_0}=\ket{\eta},\quad \ket{v_{n+1}}=\cD\ket{v_n},
 \label{eq:jets}
\end{equation}
to the reference and orthogonalizes the resulting vectors, the jets $\ket{v_n(t)}$, in order. The derivative acts on vector-valued functions of time, and every inner product below is taken at a fixed time. Two identities organize the construction,
\begin{gather}
 \cD(f\ket{v})=f\,\cD\ket{v}-\ii\dot f\,\ket{v},
 \label{eq:Leibniz}\\*
 \ip{\cD u}{v}-\ip{u}{\cD v}=\ii\frac{\dd}{\dd t}\ip uv.
 \label{eq:metricidentity}
\end{gather}
The first, a Leibniz rule, shows that a scalar factor multiplying a time-dependent state changes its jets by lower jets only, and the second shows that the matrix $\ip{K_m}{\cD K_n}$ in an orthonormal moving frame $(\ket{K_0},\ket{K_1},\dots)$, a time-dependent orthonormal basis, is Hermitian. Under a smooth time-dependent unitary change of frame $W(t)$ that maps any laboratory-frame vector $\ket{v(t)}$ to $\ket{v'(t)}=W(t)^\dagger\ket{v(t)}$ in the rotated frame (equivalently $\ket{v}=W\ket{v'}$), the operator $\cD$ satisfies $\cD(W\ket{v'})=W(H'-\ii\partial_t)\ket{v'}$ with the transformed Hamiltonian $H'(t)=W(t)^\dagger H(t)W(t)-\ii W(t)^\dagger\dot W(t)$. Thus $W^\dagger\cD W=H'-\ii\partial_t$, so $\cD$ transforms like a covariant derivative, which gives the construction its name. This is a change of coordinates when the state, reference, basis and Hamiltonian are transformed together, with $\ket{\psi'}=W^\dagger\ket{\psi}$, $\ket{\eta'}=W^\dagger\ket{\eta}$, $\ket{K'_n}=W^\dagger\ket{K_n}$ and $H'$ leaving every amplitude $\ip{K_n}{\psi}$ unchanged. In the solution frame $W(t)=U(t,0)$, where $\ii\dot W=HW$, the transformed Hamiltonian $H'(t)$ vanishes, but a constant laboratory reference becomes $\ket{\eta'(t)}=U(t,0)^\dagger\ket{\chi}$ and retains the original spread. Replacing this transformed reference by a constant vector gives zero spread, a different diagnostic.

For a constant reference the first jets are $\ket{v_1}=H\ket{\eta}$, $\ket{v_2}=(H^2-\ii\dot H)\ket{\eta}$, $\ket{v_3}=(H^3-2\ii H\dot H-\ii\dot HH-\ddot H)\ket{\eta}$ and so on. They differ from powers of the instantaneous Hamiltonian, and the order of $H$ and its derivatives matters. Ordered Gram--Schmidt orthonormalization of the jets, with positive leading coefficients, gives vectors $\ket{K_0}=\ket{\eta},\ket{K_1},\ket{K_2},\dots$. On an interval where $\ket{v_0},\dots,\ket{v_{n+1}}$ are linearly independent, they obey the three-term recurrence
\begin{equation}
 \cD\ket{K_n}=b_{n+1}\ket{K_{n+1}}+a_n\ket{K_n}+b_n\ket{K_{n-1}},
 \qquad a_n\in\RR,\quad b_{n+1}>0,\quad b_0\ket{K_{-1}}=0,
 \label{eq:drivenrec}
\end{equation}
the recurrence of the covariant chain, whose off-diagonal coefficients $b_n$ we call its links. Indeed, $\cD$ maps the span of $\ket{v_0},\dots,\ket{v_n}$ into the span of $\ket{v_0},\dots,\ket{v_{n+1}}$, so $\ip{K_m}{\cD K_n}=0$ for $m>n+1$. Equation~\eqref{eq:metricidentity} makes this matrix Hermitian on orthonormal moving vectors, which removes the entries with $m<n-1$ and makes the diagonal real. By Eq.~\eqref{eq:Leibniz}, differentiating a scalar coefficient creates no higher jet, so the coefficient of $\ket{K_{n+1}}$ in $\cD\ket{K_n}$ is the positive ratio of successive orthogonalization norms.
For a frame $K=(\ket{K_0},\ket{K_1},\dots)$ that spans a subspace closed under $\cD$, the recurrence reads
\begin{equation}
 \ii\dot K=HK-K\Jac,
 \qquad \Jac=K^\dagger HK-\ii K^\dagger\dot K,
 \label{eq:frameJ}
\end{equation}
with $\Jac(t)$ the tridiagonal Jacobi matrix of the coefficients $a_n,b_n$, whose second term, the connection $-\ii K^\dagger\dot K$, measures the motion of the frame. If the frame is moved by a unitary operator $W(t)$, $K(t)=W(t)K(0)$, with Hermitian generator $A=\ii\dot WW^\dagger$, then $\Jac=K^\dagger(H-A)K$ and Eq.~\eqref{eq:frameJ} gives $(H-A)K=\cD K=K\Jac$, so the span of $K$ is invariant under $H-A$ and the chain at each time is the Krylov chain of $H-A$.\par If $\ket{\psi(t)}$ lies in the span of the frame, its amplitudes $\phi_n=\ip{K_n}{\psi}$ obey $\ii\dot\phi=\Jac\phi$, and the spread complexity is $\cC=\sum_nn|\phi_n|^2$, the mean of the depth distribution $|\phi_n|^2$, which is the outcome distribution of an idealized projective measurement of the site index $\widehat n=\sum_nn\,\ket{K_n}\bra{K_n}$. Unadorned $\cC$, $\phi_n$, $a_n$ and $b_n$ refer to the chain under discussion, and a superscript (\emph{der}, \emph{cov}, \emph{inst}, \emph{eff} or \emph{dia}) names the construction wherever two of them meet. The state stays in the span of the frame at all times once it lies there at one time, because Eq.~\eqref{eq:frameJ} gives $\ii\dot P=[H,P]$ for the projector $P=KK^\dagger$ onto the span of the frame. The state prepared in the reference lies there at time zero. With $P_m$ the projector onto the first $m+1$ vectors, exchanging two sums gives the tail-sum form
\begin{equation}
 \cC=\sum_{m\ge0}\|(1-P_m)\ket{\psi}\|^2,
 \label{eq:tailsum}
\end{equation}
which depends on the nested subspaces alone \cite{ChowdhuryMahapatra2026}. Multiplying the reference by a time-dependent phase changes the jets by the triangular rule~\eqref{eq:Leibniz} and leaves every subspace and probability unchanged. A change of the reference ray changes them. The nested spans of the chain are also the smallest nested spaces that contain the reference and that $\cD$ raises by one step. If nested spaces $\mathcal F_0\subseteq\mathcal F_1\subseteq\cdots$ of time-dependent state vectors, with $\ket{\eta}\in\mathcal F_0$, closed under addition and under multiplication by the scalar functions of the class considered, smooth or analytic, obey $\cD\mathcal F_n\subseteq\mathcal F_{n+1}$, induction gives $\ket{v_n}\in\mathcal F_n$, and on an interval where $\ket{v_0},\dots,\ket{v_n}$ are independent, $\ket{K_n}\in\mathcal F_n$. This minimality uses no variational input. Nested spaces built from a grading, a labelling of orthogonal subspaces of the Hilbert space by integers called grades, with the reference at grade zero and $\cD$ raising the grade by at most one, therefore force $\ket{K_n}$ to have grade at most $n$, and Eq.~\eqref{eq:tailsum} then bounds the spread from below by the mean grade.

The first link already shows how much the reference matters. With $P_0=\ket\eta\bra\eta$,
\begin{equation}
 b_1^2=\|(1-P_0)(H\ket{\eta}-\ii\ket{\dot\eta})\|^2,
 \label{eq:firstlink}
\end{equation} which is the energy variance $\Var_\chi[H]$ for a constant reference and, for an instantaneous eigenvector, the squared transverse speed $\|(1-P_0)\ket{\dot\eta}\|^2$, which is the variance of the counterdiabatic term $\ii[\dot P_0,P_0]$, the term that, added to the Hamiltonian, makes $\ket{\eta(t)}$ an exact solution up to a phase. For an eigenvector of a family $H(\lambda)$ followed along $\lambda(t)$, $b_1^2=\dot\lambda^2g_{\lambda\lambda}$, with $g_{\lambda\lambda}=\|(1-P_0)\partial_\lambda\ket{\eta}\|^2$ the quantum metric of the eigenvector \cite{ProvostVallee1980}, also called the fidelity susceptibility of the family \cite{ZanardiPaunkovic2006,YouLiGu2007}. A driven spin one-half system makes the two readings, for a constant and for an eigenvector reference, concrete. Let
\begin{equation}
 H_{\rm c}(t)=\tfrac12\omega_0\bigl(\sin\theta(t)\,\sigma^x+\cos\theta(t)\,\sigma^z\bigr),\qquad
 \ket{\eta(t)}=\ee^{-\ii\theta(t)\sigma^y/2}\ket{{\uparrow}},
 \label{eq:spinhalfcontrol}
\end{equation}
so that $\ket{\eta(t)}$ is the eigenvector of $H_{\rm c}(t)$ with eigenvalue $\omega_0/2$. For $H_{\rm c}$ and this reference, $b_1=\tfrac12|\dot\theta|$. Adding the counterdiabatic term $\tfrac12\dot\theta\,\sigma^y$ of transitionless driving \cite{DemirplakRice2003,Berry2009} gives $\cD\ket{\eta}=\tfrac12\omega_0\,\ket{\eta}$ for the full Hamiltonian, so the state prepared in $\ket{\eta(0)}$ follows $\ket{\eta(t)}$ up to a phase, and its chain relative to this reference closes at the first site. Relative to the fixed preparation the same state has spread $\sin^2\bigl(\tfrac12[\theta(t)-\theta(0)]\bigr)$, and the first link of the full Hamiltonian is with the constant reference $\ket{\chi}$, $b_1^2=\Var_\chi[H]=\tfrac14\bigl[\omega_0^2\sin^2(\theta(t)-\theta(0))+\dot\theta^2\bigr]$. The first statement says that the state follows the reference $\ket{\eta(t)}$, the second that it has left its preparation. Following the reference exactly requires the added counterdiabatic term, of norm $|\dot\theta|/2$. Zero spread relative to the reference measures fidelity to it, while the norm of the added term is a separate physical quantity.

\begin{figure}[t]
\centering
\begin{tikzpicture}[>=Stealth, font=\small]
\draw[gray!60] (0,0) circle (2.1);
\draw[gray!30, densely dotted] plot[smooth] coordinates {(2.100,0.000) (2.088,0.053) (2.054,0.106) (1.997,0.157) (1.918,0.207) (1.819,0.254) (1.699,0.299) (1.561,0.340) (1.405,0.378) (1.234,0.411) (1.050,0.440) (0.854,0.464) (0.649,0.483) (0.437,0.497) (0.220,0.505) (0.000,0.508) (-0.220,0.505) (-0.437,0.497) (-0.649,0.483) (-0.854,0.464) (-1.050,0.440) (-1.234,0.411) (-1.405,0.378) (-1.561,0.340) (-1.699,0.299) (-1.819,0.254) (-1.918,0.207) (-1.997,0.157) (-2.054,0.106) (-2.088,0.053) (-2.100,0.000) (-2.100,0.000)};
\draw[gray!30] plot[smooth] coordinates {(-2.100,0.000) (-2.088,-0.053) (-2.054,-0.106) (-1.997,-0.157) (-1.918,-0.207) (-1.819,-0.254) (-1.699,-0.299) (-1.561,-0.340) (-1.405,-0.378) (-1.234,-0.411) (-1.050,-0.440) (-0.854,-0.464) (-0.649,-0.483) (-0.437,-0.497) (-0.220,-0.505) (-0.000,-0.508) (0.220,-0.505) (0.437,-0.497) (0.649,-0.483) (0.854,-0.464) (1.050,-0.440) (1.234,-0.411) (1.405,-0.378) (1.561,-0.340) (1.699,-0.299) (1.819,-0.254) (1.918,-0.207) (1.997,-0.157) (2.054,-0.106) (2.088,-0.053) (2.100,-0.000) (2.100,-0.000)};
\draw[black!55, dashed] plot[smooth] coordinates {(0.800,1.300) (0.944,1.141) (1.078,0.969) (1.200,0.787) (1.309,0.596) (1.404,0.399) (1.483,0.197) (1.546,-0.007) (1.592,-0.211) (1.621,-0.412) (1.632,-0.609) (1.625,-0.800) (1.600,-0.981) (1.557,-1.152) (1.498,-1.310) (1.422,-1.454) (1.331,-1.582) (1.225,-1.693) (1.105,-1.785) (1.084,-1.798)};
\draw[gray!40, densely dotted] plot[smooth] coordinates {(1.084,-1.798) (0.951,-1.867) (0.807,-1.916) (0.654,-1.944) (0.494,-1.950) (0.329,-1.935) (0.160,-1.899) (-0.010,-1.842) (-0.181,-1.765) (-0.349,-1.668) (-0.514,-1.554) (-0.673,-1.422) (-0.825,-1.274) (-0.967,-1.113) (-1.099,-0.940) (-1.219,-0.756) (-1.326,-0.564) (-1.418,-0.365) (-1.495,-0.163) (-1.555,0.041) (-1.598,0.245) (-1.624,0.446) (-1.632,0.642) (-1.622,0.831) (-1.594,1.011) (-1.549,1.180) (-1.486,1.335) (-1.408,1.477) (-1.314,1.602) (-1.206,1.709) (-1.084,1.798) (-1.084,1.798)};
\draw[black!55, dashed] plot[smooth] coordinates {(-1.084,1.798) (-0.951,1.867) (-0.807,1.916) (-0.654,1.944) (-0.494,1.950) (-0.329,1.935) (-0.160,1.899) (0.010,1.842) (0.181,1.765) (0.349,1.668) (0.514,1.554) (0.673,1.422) (0.800,1.300)};
\draw[line width=1.5pt] plot[smooth] coordinates {(-1.835,0.789) (-1.758,0.936) (-1.669,1.075) (-1.568,1.204) (-1.455,1.322) (-1.332,1.429) (-1.200,1.523) (-1.060,1.604) (-0.913,1.670) (-0.761,1.721) (-0.606,1.756) (-0.448,1.776) (-0.289,1.780) (-0.131,1.767) (0.024,1.739) (0.177,1.695) (0.324,1.636) (0.465,1.563) (0.598,1.475) (0.723,1.374) (0.800,1.300)};
\draw[thick, dash pattern=on 2.5pt off 1.5pt] plot[smooth] coordinates {(0.800,1.300) (0.865,1.229) (0.927,1.154) (0.984,1.076) (1.036,0.994) (1.084,0.908) (1.127,0.821) (1.165,0.730) (1.198,0.637) (1.226,0.543) (1.238,0.495)};
\coordinate (O) at (0,0); \coordinate (X0) at (-1.835,0.789); \coordinate (Xt) at (0.800,1.300);
\coordinate (K0) at (1.162,1.888); \coordinate (K1) at (1.579,0.504); \coordinate (K2) at (0.202,0.948);
\coordinate (GC) at (1.600,-0.981);
  \draw[gray!60, densely dotted] (O) -- (Xt);
  \draw[gray!60, densely dotted] (O) -- (X0);
  \fill[gray!70] (O) circle (1.2pt) node[below=1pt, text=gray!70!black] {$0$};
  \draw[->, thick] (Xt) -- (K0) node[above right=-1pt] {$\ket{\widetilde K_0}$};
  \draw[->, thick] (Xt) -- (K1) node[right=1pt] {$\ket{\widetilde K_1}$};
  \draw[->, thick] (Xt) -- (K2) node[left=1pt] {$\ket{\widetilde K_2}$};
  \fill (X0) circle (2pt) node[left=2pt] {$\ket{\chi}=\ket{\xi(0)}$};
  \fill (Xt) circle (2pt) node[right=5pt] {$\ket{\xi(t)}$};
  \node[text=black!60, anchor=north, font=\footnotesize, align=center] at (1.55,-2.12) {plane of $\ket{\widetilde K_0}$\\and $\ket{\widetilde K_1}$};
  \draw[black!40, thin] (1.42,-1.78) -- (1.55,-1.95);
  \node[anchor=west] at (-3.6,3.05) {\textbf{(a)} interaction curve and its moving frame};
  \node[anchor=west] at (4.40,3.05) {\textbf{(b)} the state $\ket{\chi}$ seen from the frame};
  \filldraw[fill=gray!30, draw=gray!70!black] (5.10,-0.25) rectangle (5.50,0.938);
  \filldraw[fill=gray!30, draw=gray!70!black] (6.00,-0.25) rectangle (6.40,0.707);
  \filldraw[fill=gray!30, draw=gray!70!black] (6.90,-0.25) rectangle (7.30,0.344);
  \filldraw[fill=gray!30, draw=gray!70!black] (7.80,-0.25) rectangle (8.20,0.080);
  \filldraw[fill=gray!30, draw=gray!70!black] (8.70,-0.25) rectangle (9.10,-0.085);
  \filldraw[fill=gray!30, draw=gray!70!black] (9.60,-0.25) rectangle (10.00,-0.184);
  \draw[thick] (5.40,-0.55) -- (6.10,-0.55) node[midway, below=1pt, font=\footnotesize] {$b_1$};
  \draw[thick] (6.30,-0.55) -- (7.00,-0.55) node[midway, below=1pt, font=\footnotesize] {$b_2$};
  \draw[thick] (7.20,-0.55) -- (7.90,-0.55) node[midway, below=1pt, font=\footnotesize] {$b_3$};
  \draw[thick] (8.10,-0.55) -- (8.80,-0.55) node[midway, below=1pt, font=\footnotesize] {$b_4$};
  \draw[thick] (9.00,-0.55) -- (9.70,-0.55) node[midway, below=1pt, font=\footnotesize] {$b_5$};
  \draw[thick, dotted] (9.90,-0.55) -- (10.40,-0.55);
  \draw[thick, fill=white] (5.30,-0.55) circle (0.1);
  \node[font=\footnotesize] at (5.30,-1.21) {$\ket{\widetilde K_0}$};
  \draw[thick, fill=white] (6.20,-0.55) circle (0.1);
  \node[font=\footnotesize] at (6.20,-1.21) {$\ket{\widetilde K_1}$};
  \draw[thick, fill=white] (7.10,-0.55) circle (0.1);
  \node[font=\footnotesize] at (7.10,-1.21) {$\ket{\widetilde K_2}$};
  \draw[thick, fill=white] (8.00,-0.55) circle (0.1);
  \node[font=\footnotesize] at (8.00,-1.21) {$\ket{\widetilde K_3}$};
  \draw[thick, fill=white] (8.90,-0.55) circle (0.1);
  \node[font=\footnotesize] at (8.90,-1.21) {$\ket{\widetilde K_4}$};
  \draw[thick, fill=white] (9.80,-0.55) circle (0.1);
  \node[font=\footnotesize] at (9.80,-1.21) {$\ket{\widetilde K_5}$};
  \node[font=\footnotesize, align=left, anchor=south west] at (6.75,0.757) {probability of site $n$,\\$|\phi_n|^2=|\ip{\widetilde K_n(t)}{\chi}|^2$};
  \draw[-{Stealth[length=4pt]}, black!75] (6.425,-1.87) -- (6.425,-1.50);
  \node[font=\footnotesize, anchor=north, align=center] at (7.55,-1.85) {mean site $=$ covariant spread $\cC^{\rm cov}$};
\end{tikzpicture}
\caption{The covariant chain as the moving frame of a curve. (a)~Schematic drawing, with unit vectors as points of a sphere in a real three-dimensional space. In the interaction picture of the full Hamiltonian the physical state stays at its preparation $\ket{\chi}=\ket{\xi(0)}$, while the reference traces the interaction curve $\ket{\xi(s)}=U(0,s)\ket{\eta(s)}$ (thick line, dashed after the time $t$). The covariant chain carried back to the preparation, $\ket{\widetilde K_n(t)}=U(0,t)\ket{K_n(t)}$, is the frame adapted to the osculating flag of the curve at $\ket{\xi(t)}$, the nested spans of the curve and its successive derivatives there. Its first vector is $\ket{\xi(t)}$ itself, the second points along the part of $-\ii\ket{\dot\xi(t)}$ orthogonal to $\ket{\xi(t)}$, and the third along the part of $(-\ii)^2\ket{\ddot\xi(t)}$ orthogonal to both. The first link $b_1$ is the speed of the ray of $\ket{\xi}$, and the second link $b_2$ is the rate at which the plane of $\ket{\widetilde K_0}$ and $\ket{\widetilde K_1}$ turns. This plane meets the sphere in the dashed great circle. (b)~ The state seen from the frame. The bars illustrate a curve in more dimensions than the sketch in (a), whose three dimensions allow at most three sites. The frame vectors serve as the sites of a chain joined by the links $b_n$, and the amplitudes $\phi_n=\ip{K_n(t)}{\psi(t)}=\ip{\widetilde K_n(t)}{\chi}$ are the components of the fixed preparation along them. They obey $\ii\dot\phi=\Jac(t)\phi$, a hopping equation on the chain with site energies $a_n$ and links $b_n$, and the covariant spread is the mean site index $\sum_nn|\phi_n|^2$ of the depth distribution $|\phi_n|^2$ drawn as bars. A reference that solves the Schr\"odinger equation gives a curve that stands still and zero spread, a curve that stays in one two-dimensional subspace gives a spread of at most one, and larger spreads require the curve to bend into further directions.}
\label{fig:frenet}
\end{figure}
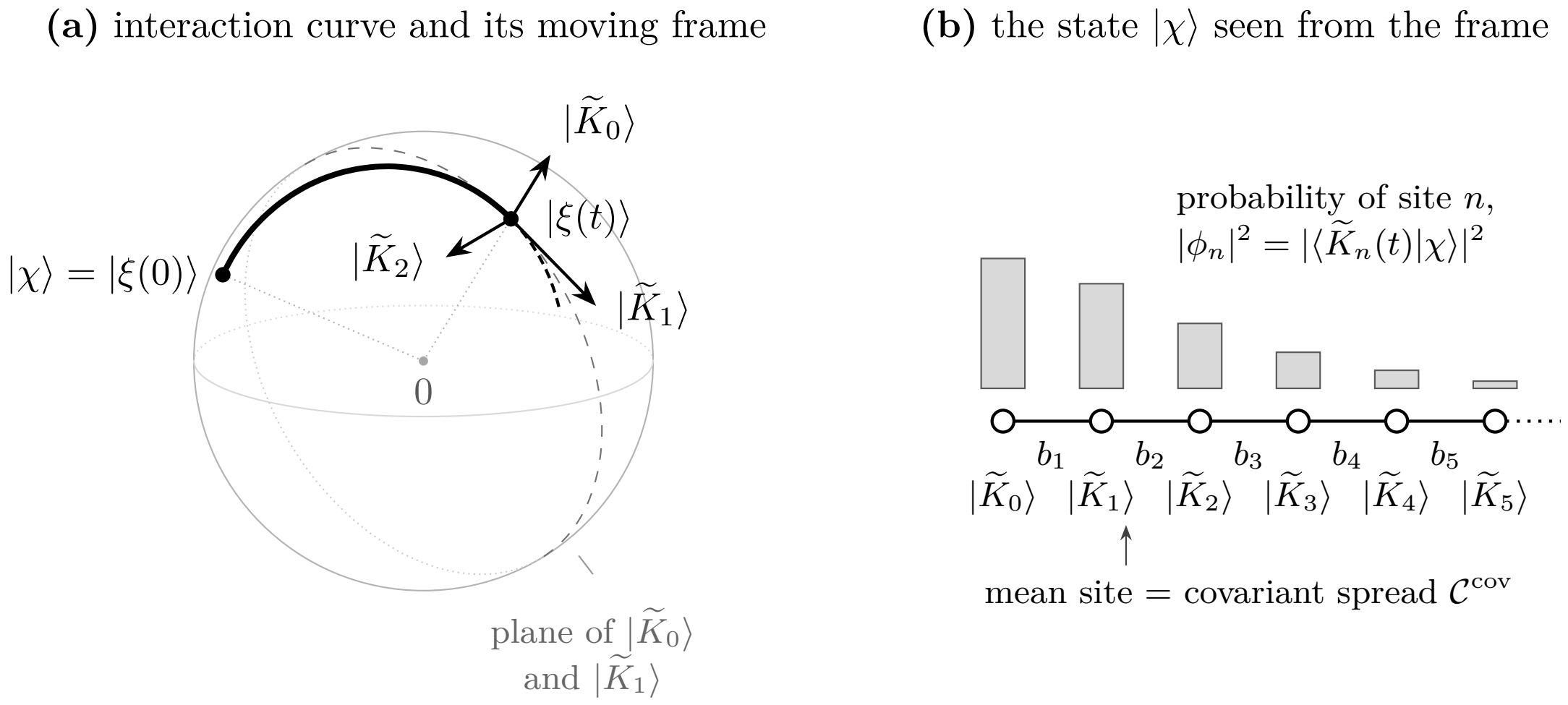

The construction has a geometric reading, developed in Appendix~\ref{app:geometry}, that organizes much of what follows. Four results follow directly in this language. The links become speeds, which gives the depth bounds of Eqs.~\eqref{eq:depthspeed} and~\eqref{eq:orderedproduct}. Stationarity becomes a property of one curve, decided by its return kernel (Proposition~\ref{prop:stationary}). The drive of least norm becomes the counterdiabatic term that carries the curve along itself (Proposition~\ref{prop:emulation}). Continuing the curve to complex time, finally, bounds link growth through a conformal radius (Sec.~\ref{subsec:analyticcontrol}). Equations~\eqref{eq:Leibniz} and~\eqref{eq:metricidentity} say that $\cD=-\ii\nabla_t$, where $\nabla_t=\partial_t+\ii H(t)$ is a covariant derivative that preserves the inner product and whose parallel transport is the propagator, since $\nabla_t\ket{\psi}=0$ is the Schr\"odinger equation. In the frame $U(t,0)$ the covariant derivative becomes $\partial_t$, and the reference becomes the interaction curve
\begin{equation}
 \ket{\xi(s)}=U(0,s)\ket{\eta(s)},\qquad U(0,t)\,\cD^n\ket{\eta(t)}=\Bigl(-\ii\frac{\dd}{\dd t}\Bigr)^{n}\ket{\xi(t)},
 \label{eq:interactioncurve}
\end{equation}
the reference seen in the interaction picture of the full Hamiltonian, in which the physical state stays at $\ket{\chi}$. We call a family of states labelled by one time variable, physical or auxiliary, a curve. The interaction curve stands still exactly when the reference solves the Schr\"odinger equation. The chain becomes $\ket{\widetilde K_n}=U(0,t)\ket{K_n}$, the ordered orthonormalization of $\ket{\xi},-\ii\ket{\dot\xi},(-\ii)^2\ket{\ddot\xi},\dots$, and Eq.~\eqref{eq:frameJ} becomes $\dot{\widetilde K}=\ii\widetilde K\Jac$, the Frenet equations of the interaction curve (Fig.~\ref{fig:frenet}), in which, as in the Frenet--Serret formulas of a space curve, the derivative of each frame vector involves only itself and its two neighbours. The nested spans of $\ket{\xi},\ket{\dot\xi},\dots,\ket{\xi^{(n)}}$, for $n=0,1,\dots$, form the osculating flag of the curve, and a frame is adapted to the flag when its first $n+1$ vectors span its $n$th space. The entries of $\Jac$ are the coefficients of $\cD\ket{K_n}$ in the adapted frame. On a closed chain with coefficient vector $c(t)$ the product rule reads $\cD(Kc)=K(\Jac c-\ii\dot c)$. The matrix $\Jac$ is tridiagonal because $\nabla_t$ raises the flag by one step and preserves the inner product.

The links are speeds. The first is the Fubini--Study speed of the ray of $\ket{\xi}$, and
\begin{equation}
 b_{n+1}=\tfrac1{\sqrt2}\,\bigl\|\dot P_n+\ii[H,P_n]\bigr\|_{\rm HS}
 \label{eq:linkspeed}
\end{equation}
is the speed, in the Hilbert--Schmidt norm, at which the span of the first $n+1$ sites turns relative to the evolution. As for a curve in space, the first link is the speed and the ratios $b_{n+1}/b_1$ and $(a_n-a_0)/b_1$ are curvatures, rates of turning per unit length, which a bound on the speed leaves free. For a time-independent Hamiltonian and a constant reference this span is fixed and $b_{n+1}=\|(1-P_n)HP_n\|_{\rm HS}\le\|H\|$. Time dependence of $H$ or of the reference adds the motion $\dot P_n$ of the span, which no bound on $\|H\|$ controls. Proposition~\ref{prop:emulation} realizes every stationary chain, up to a common shift of its diagonal coefficients, under a drive of rank at most two whose norm equals the first link. A phase $\ee^{\ii\gamma}$ of the reference shifts $\Jac$ by $\dot\gamma$ and leaves the links and the differences $a_n-a_0$ unchanged, and $-a_0=\ii\ip\xi{\dot\xi}$ is the Berry connection of $\ket{\xi}$. Since $\phi_0(t)=\ip{\xi(t)}{\xi(0)}$ and $\int_0^tb_1$ is the Fubini--Study length of the ray of $\ket{\xi}$,
\begin{equation}
 \arccos|\phi_0(t)|\le\int_0^tb_1(s)\,\dd s
 \label{eq:speedlimit}
\end{equation}
for every $H(t)$ and reference. This speed limit is the geometric form of the energy--time uncertainty relation \cite{AnandanAharonov1990} applied to the interaction curve. For a constant reference the speed is the energy uncertainty in the fixed reference $\ket{\chi}$, which needs no solution of the dynamics. The path $t\mapsto\Jac(t)$, the Jacobi path, determines the interaction curve up to a constant unitary transformation, and every smooth path of finite Jacobi matrices with positive links occurs (Appendix~\ref{app:geometry}).

The speed limit extends to every depth $n$, the index of the site $\ket{K_n}$. On an interval where the jets are independent, or across an isolated time at which the jets become dependent (Sec.~\ref{subsec:selection}), if the frame continues differentiably through it, the geometry recovers directly the depth bounds credited at the opening of this section. By the Frenet equations the projector $\widetilde P_n=U(0,t)P_nU(t,0)$ onto the first $n+1$ vectors of the frame changes at a rate that couples the sites $n$ and $n+1$ alone, an operator of rank at most two whose nonzero eigenvalues, when present, are $\pm b_{n+1}$ (Appendix~\ref{app:geometry}). If a differentiable frame uses signed links across an isolated zero, the speed bounds use their absolute values. For the state prepared in the reference at time zero, $\|(1-P_n)\ket{\psi(t)}\|=\|(1-\widetilde P_n(t))\ket{\xi(0)}\|$, so the weight beyond site $n$ changes through the link $b_{n+1}$ alone,
\begin{equation}
 \frac{\dd}{\dd t}\|(1-P_n)\ket{\psi}\|^2=2b_{n+1}\Imm\bigl(\overline{\phi_{n+1}}\phi_n\bigr),
 \label{eq:bondcurrent}
\end{equation}
with $\phi_n=\ip{K_n}{\psi}$. Only the frame up to site $n+1$ enters, and $\ket{\psi}$ need not lie in the span of the frame. Since $|\phi_{n+1}|\le\|(1-P_n)\ket{\psi}\|$ and $|\phi_n|\le\|P_n\ket{\psi}\|$, the angle between the state and the span of the first $n+1$ sites changes at a rate of at most $b_{n+1}$, the speed of that span, and
\begin{equation}
 \arccos\|P_n\ket{\psi(t)}\|\le\int_0^tb_{n+1}(s)\,\dd s,\qquad n\ge0,
 \label{eq:depthspeed}
\end{equation}
which is Eq.~\eqref{eq:speedlimit} at $n=0$. Between any two times the angle changes by at most the integral of $b_{n+1}$, so the integral of a small link limits the transfer past its site independently of the other coefficients.

The sharper estimate $|\phi_n|\le\|P_n\ket{\psi}\|\,\|(1-P_{n-1})\ket{\psi}\|$, with $P_{-1}=0$,\footnote{The squared norms $x=\|P_n\ket{\psi}\|^2$ and $y=\|(1-P_{n-1})\ket{\psi}\|^2$ sum to $1+|\phi_n|^2$, and $x+y-1\le xy$ because $(1-x)(1-y)\ge0$.} bounds the rate of the angle by $b_{n+1}\|(1-P_{n-1})\ket{\psi}\|$, the sine of the angle at depth $n-1$ (which is at most the angle itself). Iteration gives the propagation bound, an integral over ordered times $0<s_1<\cdots<s_{n+1}<t$ like a term of the time-ordered Dyson series,
\begin{equation}
 \arccos\|P_n\ket{\psi(t)}\|\le\mathcal I_{n+1}(t)=\int_{0<s_1<\cdots<s_{n+1}<t}b_1(s_1)\cdots b_{n+1}(s_{n+1})\,\dd s_1\cdots\dd s_{n+1},
 \label{eq:orderedproduct}
\end{equation}
so that $\|(1-P_n)\ket{\psi(t)}\|\le\mathcal I_{n+1}(t)$ and, when the state lies in the full chain, $\cC(t)\le\sum_{n\ge0}\min\{1,\mathcal I_{n+1}(t)^2\}$ by Eq.~\eqref{eq:tailsum}. The state reaches depth $n+1$ only by crossing the first $n+1$ links in order, each at its own time. For smooth links the coefficient of $t^{n+1}$ on both sides of Eq.~\eqref{eq:orderedproduct} is $b_1(0)\cdots b_{n+1}(0)/(n+1)!$. The ratio of the two sides therefore tends to one as $t\to0$ at every depth with $b_1(0)\cdots b_{n+1}(0)\ne0$. Both bounds increase with each link, so upper envelopes of the links may replace the links. Links bounded by $\alpha n^p$ with $0\le p<1$ give $\mathcal I_{n+1}\le(\alpha t)^{n+1}/[(n+1)!]^{1-p}$, a tail that decays faster than exponentially beyond a depth of order $(\alpha t)^{1/(1-p)}$, which is linear in time for bounded links. Links bounded by $n/R$, for a fixed time scale $R$, give $\mathcal I_{n+1}\le(t/R)^{n+1}$, which restricts nothing once $t\ge R$. The linear chain of Sec.~\ref{subsec:linearchain} has such links under a bounded drive and attains this bound at leading order in $t/R$ at every depth. The bounds are one-sided. Appreciable weight at a prescribed depth by a fixed time requires a sufficiently large ordered integral. Even when that integral is large, diagonal detuning can suppress transfer. For a time-independent Hamiltonian and a constant reference the ordered product is $b_1\cdots b_{n+1}t^{n+1}/(n+1)!$. The same product enters stationary amplitude and angle bounds and the error bound for Krylov approximations to the exponential \cite{MartinezAzcona2026,AlishahihaBanerjee2025,JaweckiAuzingerKoch2020}.

\subsection{Two short-time characterizations}\label{subsec:selection}
The stationary Krylov basis minimizes the spread at short times among time-independent bases \cite{Balasubramanian2022}. Which variational statement selects a basis for a time-dependent evolution depends on the class of competitors, and the unrestricted class selects nothing. The choice $\ket{\eta(t)}=\ket{\psi(t)}$ obeys $\cD\ket{\eta}=0$ and gives zero spread. More generally, every orthonormal basis $\ket{B_n(0)}$ with $\ket{B_0(0)}=\ket{\chi}$ can be transported as $\ket{B_n(t)}=U(t,0)\ket{B_n(0)}$. Then $\ket{B_0(t)}=\ket{\psi(t)}$, the amplitude generator $B^\dagger HB-\ii B^\dagger\dot B$ vanishes and the spread is zero for all times. Fixing the first vector at $\ket{\chi}$ still leaves the pointwise minimum $1-|\ip\chi{\psi(t)}|^2$, attained by placing the whole residual $(1-P_0)\ket{\psi(t)}$ at the second site. Each of these choices uses the solution to define the coordinates, and a minimization over moving bases has content only after its admissible class is fixed. Two classes are natural, and each selects one of the constructions.

\begin{figure}[t]
\centering
\begin{tikzpicture}[>=Stealth, font=\small]
  \draw[->] (-0.2,0) -- (6.9,0);
  \node[below] at (3,-0.08) {preparation time $s$};
  \draw (0,0.08) -- (0,-0.08) node[below] {$0$};
  \draw (6,0.08) -- (6,-0.08) node[below] {$t$};
  \fill[gray!12, rounded corners=8pt] (7.5,-0.55) rectangle (12.3,3.85);
  \node[anchor=north east, text=gray!60!black] at (12.2,3.8) {states at the readout $t$};
  \coordinate (P0) at (8.45,2.95);
  \coordinate (P1) at (9.35,2.5);
  \coordinate (P2) at (10.1,1.85);
  \coordinate (P3) at (10.65,1.1);
  \coordinate (P4) at (11.0,0.25);
  \draw[very thick] plot[smooth, tension=0.7] coordinates {(P0) (P1) (P2) (P3) (P4)};
  \foreach \s/\P in {0/P0, 1.5/P1, 3/P2, 4.5/P3, 6/P4} {
    \fill (\s,0) circle (1.7pt);
    \fill (\P) circle (1.7pt);
    \draw[->, black!52, semithick] (\s,0.12) to[out=62, in=188] (\P);
  }
  \node[text=gray!50!black, fill=white, inner sep=1pt] at (3.4,2.05) {$U(t,s)$};
  \node[anchor=south east] at ($(P0)+(-0.05,0.1)$) {$\ket{\psi(t)}=\ket{F_t(t)}$};
  \node[anchor=north] at ($(P4)+(0,-0.08)$) {$\ket{\eta(t)}=\ket{F_t(0)}$};
  \node[anchor=west, align=left, text=gray!40!black] at (10.45,2.55) {$\delta=t-s$};
\end{tikzpicture}
\caption{The endpoint family. A device that prepares the reference $\ket{\eta(s)}$ whenever it is started at a time $s$ produces at the readout time $t$ the states $\ket{F_t(\delta)}=U(t,t-\delta)\ket{\eta(t-\delta)}$, with $\delta=t-s$. The family passes through $\ket{\eta(t)}$ at $\delta=0$ and through the physical state $\ket{\psi(t)}$ at $\delta=t$. The covariant chain at $t$ is adapted to the osculating flag of this curve at $\delta=0$, Proposition~\ref{prop:characterization}(b), and for analytic data its span contains the whole curve, Proposition~\ref{prop:characterization}(c). The chain is built from the derivatives at zero duration while the state lies at the full duration, so the weight of the state beyond site $n$ is its squared distance from the first $n+1$ independent jet directions at zero duration, including the reference.}
\label{fig:endpoint}
\end{figure}
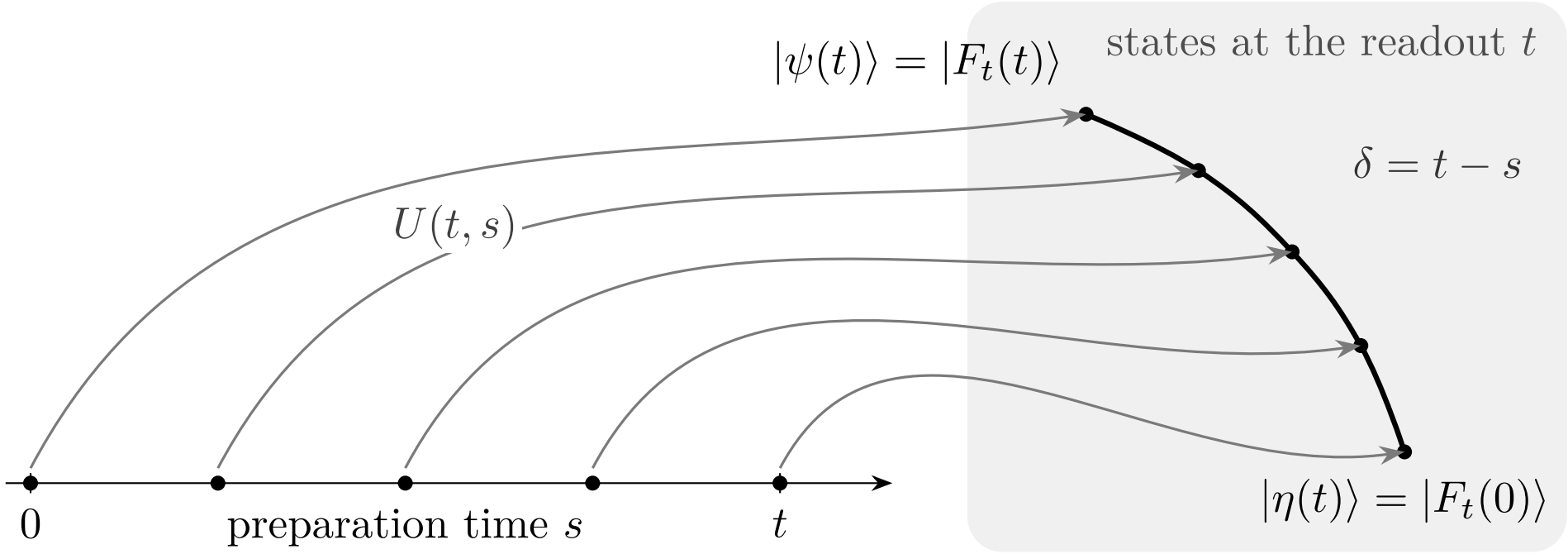

The first class consists of bases whose vectors do not depend on time. Let $\ket{\psi(t)}$ be analytic near $0$ and orthogonalize the physical derivatives $\ket{\psi^{(k)}(0)}$ in order, skipping derivatives that add no new direction. Let $\ell_r$ be the derivative order at which the $r$th new direction appears, and call the resulting basis $\ket{K^{\rm der}_0}=\ket{\chi},\ket{K^{\rm der}_1},\dots$, the derivative basis of the trajectory. The second class consists of bases held fixed at a readout time $t$ and scored on the states obtained by preparing the reference at earlier times and evolving them to $t$. A preparation device that produces $\ket{\eta(s)}$ whenever it is started at time $s$ generates, at a readout time $t$, the endpoint family of Fig.~\ref{fig:endpoint},
\begin{equation}
 \ket{F_t(\delta)}=U(t,t-\delta)\,\ket{\eta(t-\delta)},\qquad
 \ket{F_t^{(n)}(0)}=(-\ii)^n\cD^n\ket{\eta(t)},
 \label{eq:endpointfamily}
\end{equation}
where $\delta$ is the duration of the evolution. The derivative identity follows by induction from $\partial_s[U(t,s)\ket{\eta(s)}]=\ii U(t,s)\cD\ket{\eta(s)}$. The family is the auxiliary-time evolution $\ee^{-\ii\delta(H-\ii\partial_t)}\ket{\eta}$, read at the fixed readout time (an evolution of functions of time, described at the end of this subsection), and it contains the physical state, $\ket{\psi(t)}=\ket{F_t(t)}$, for every reference with $\ket{\eta(0)}=\ket{\chi}$.

\begin{proposition}[Short-time optimality and the covariant Krylov space]\label{prop:characterization}
In finite dimension let $H$ and $\ket{\eta}$ be real analytic on an open interval $I$ containing $0$, and let $\Sigma$, the covariant Krylov space, be the span of the values of the interaction curve $\ket{\xi(s)}=U(0,s)\ket{\eta(s)}$, $s\in I$.
\begin{enumerate}[label=(\alph*),leftmargin=*]
\item Among time-independent ordered orthonormal bases whose span contains the trajectory, the derivative basis minimizes the Taylor series of $\sum_nn|\ip{B_n}{\psi(t)}|^2$ at $t=0$ in lexicographic order, minimizing the first Taylor coefficient at which two costs differ. Equality holds exactly for bases whose nested subspaces of dimension at most $d$ are those of the derivative basis, $d$ being the dimension of the span of the trajectory, and every other competitor has the larger spread on a competitor-dependent punctured neighbourhood of $0$.
\item At a readout time $t\in I$, among ordered orthonormal bases held fixed as $\delta$ varies whose span contains the endpoint family, the Taylor series of $\sum_nn|\ip{B_n}{F_t(\delta)}|^2$ at $\delta=0$ is lexicographically minimal exactly for bases whose nested subspaces of dimension at most $\dim\Sigma$ are those of the covariant chain at $t$, with dependent jets skipped. Every minimizer has first vector $\ket{\eta(t)}$ up to phase.
\item For every $t\in I$ and every nonempty open subinterval $\mathcal O\subset I$,
\begin{equation}
 \spanop\{\cD^j\ket{\eta(t)}:j\ge0\}=U(t,0)\Sigma=\spanop\{U(t,s)\ket{\eta(s)}:s\in\mathcal O\}.
 \label{eq:endpointspan}
\end{equation}
In particular the full covariant chain contains $\ket{\psi(t)}=U(t,0)\ket{\eta(0)}$ and has the same dimension at every time.
\end{enumerate}
\end{proposition}
\begin{proof}
(a) A competitor whose first vector differs from the ray of $\ket{\chi}$ has positive cost at $t=0$. Otherwise let $r$ be its first differing subspace and $\ket{v}=(1-P_{r-1})\ket{\psi^{(\ell_r)}(0)}$, with $P_{r-1}$ the common projector onto the first $r$ vectors. The first component of $\ket{\psi(t)}$ outside that span is $t^{\ell_r}\ket{v}/\ell_r!$. The derivative basis places it at site $r$, while the competitor distributes it over the sites $j\ge r$, so the leading difference of the costs is $t^{2\ell_r}(\ell_r!)^{-2}\sum_{j>r}(j-r)|\ip{B_j}v|^2>0$. Contributions of the earlier sites agree, and analyticity turns the positive leading coefficient into a strict inequality near $0$. (b) The curve $\delta\mapsto F_t(\delta)$ is analytic, and by Eq.~\eqref{eq:endpointfamily} its ordered derivative subspaces at $\delta=0$ are those of the jets $\cD^n\ket{\eta(t)}$, so (a) applies to this curve. Its zeroth-order cost vanishes only for a first vector along $\ket{F_t(0)}=\ket{\eta(t)}$. (c) Since $\ket{\xi^{(j)}(t)}=\ii^jU(0,t)\cD^j\ket{\eta(t)}$, the first space is $U(t,0)E_t$ with $E_t=\spanop\{\ket{\xi^{(j)}(t)}:j\ge0\}$, and $E_t\subseteq\Sigma$ because derivatives are limits of difference quotients. If $\Pi_t$ projects onto the orthogonal complement of $E_t$, then $s\mapsto\Pi_t\ket{\xi(s)}$ is real analytic on $I$ with all derivatives zero at $s=t$, hence identically zero, and $\Sigma\subseteq E_t$. The same argument at a point of $\mathcal O$ gives the last equality, because $U(t,s)\ket{\eta(s)}=U(t,0)\ket{\xi(s)}$.
\end{proof}
The proof of part~(a) extends the short-time Taylor comparison of Ref.~\cite{Balasubramanian2022} to driven trajectories and shows that the neighbourhood of validity depends on the competitor, so the minimization holds near $t=0$ for each competitor separately, which qualifies the finite-interval statement of that reference.\footnote{Analyticity cannot be dropped here. The trajectory $\ket{\psi(t)}=\cos f(t)\ket0+\sin f(t)\ket2$ in a space that also contains $\ket1$, with $f(t)=\ee^{-1/t^2}$ for $t>0$ and $f(t)=0$ otherwise, is generated by the smooth Hamiltonian $\dot f(t)\,\ii(\ket2\bra0-\ket0\bra2)$. All its derivatives at $t=0$ lie along $\ket0$, so every completion of the first vector $\ket0$ gives the same, identically vanishing, Taylor series of the cost, while completions that put $\ket2$ at different sites give different spreads at every $t>0$.} With the first vector fixed at $\ket{\chi}$, averaging over a finite window selects the principal basis of the weighted trajectory, an eigenbasis of the window-averaged state projector compressed to $\chi^\perp$, ordered by decreasing eigenvalue. The leading eigenspaces of the analogous average over preparations at a fixed readout converge, as the duration window shrinks, to the nested spans of the covariant chain (Appendix~\ref{subsec:finitewindow}). At any chosen time $t_1$, among fixed bases with first vector $\ket{\chi}$, the one whose second vector is aligned with the component of $\ket{\psi(t_1)}$ orthogonal to $\ket{\chi}$ has the minimal cost at that time. Unless the trajectory spans at most two dimensions, where the derivative basis attains this minimum at every time, no basis with first vector $\ket{\chi}$ is therefore optimal on a common interval against all such competitors. The same holds for stationary dynamics, where competing bases undercut the Krylov basis at arbitrarily early times \cite{RabinoviciReview2025,Seetharaman2025} and Krylov bases of higher-order generators spread less at chosen times \cite{CindrakLudge2026}.

Part~(b) identifies the covariant chain as the ordered osculating flag of one curve, the endpoint family of the reference at the readout time.\footnote{The flag is unchanged when $\ket{F_t(\delta)}$ is multiplied by a nonvanishing analytic scalar function of $\delta$, and under an analytic reparametrization of $\delta$ that fixes $\delta=0$ with nonzero derivative. Both operations change the derivatives at $\delta=0$ by an invertible lower-triangular matrix.} Equivalently, the endpoint family is $\ket{F_t(\delta)}=U(t,0)\ket{\xi(t-\delta)}$, so the covariant chain at $t$ is $U(t,0)$ applied to the frame $\widetilde K(t)$ of Sec.~\ref{subsec:covariantchain}, the ordered orthonormalization of $\ket{\xi(t)},-\ii\ket{\dot\xi(t)},(-\ii)^2\ket{\ddot\xi(t)},\dots$. Appendix~\ref{app:geometry} relates the links to the curvatures assigned to stationary chains and trajectories. Curvatures and osculating frames of the physical trajectory $\ket{\psi(t)}$, a different curve from the interaction curve, appear in Ref.~\cite{AlsingCafaro2024II}, and its projective jets serve to reconstruct time-dependent Jacobi coefficients in Ref.~\cite{Tishin2026}.

Part~(b) also fixes the first vector, which for a constant reference is $\ket{\chi}$ at every readout. The selection describes repeated preparations of the same vector at progressively earlier times and involves no minimization over moving coordinates. Part~(b) orders the Taylor coefficients in the duration $\delta$ at $\delta=0$, while the physical spread is the cost at the full duration $\delta=t$, and the two comparisons are independent. For a constant reference the transported basis $U(t,0)\ket{B_n(0)}$ of the opening paragraph has the endpoint cost $\sum_nn|\ip{B_n(0)}{U(0,t)\chi}|^2$ at zero duration, which is positive once $U(0,t)\ket{\chi}$ leaves the ray of $\ket{\chi}$, so it loses the comparison of part~(b) at order zero although its physical spread vanishes.

The minimizers of parts~(a) and~(b) are the osculating flags of the trajectory $U(s,0)\ket{\chi}$ at $s=0$ and, for a constant reference, of the interaction curve $U(0,s)\ket{\chi}$ at $s=t$, carried by $U(t,0)$. At $s=0$ both curves pass through $\ket{\chi}$, with the opposite velocities $\mp\ii H(0)\ket{\chi}$ and the second derivatives $-\bigl(H(0)^2\pm\ii\dot H(0)\bigr)\ket{\chi}$. The two curves are $U(s,0)\ket{\chi}$ and $U(s,0)^{-1}\ket{\chi}$, moved by $H(s)$ and by $-U(0,s)H(s)U(s,0)$, the space-frame and body-frame forms of one generator, as for a rigid body. When the Hamiltonians at different times commute, the second is $-H(s)$. When the interaction curve spans at most two dimensions, the covariant chain has at most two sites and attains the pointwise minimum $1-|\ip\chi{\psi(t)}|^2$ at every readout, so it spreads no more than the derivative basis.

Part~(c) places the physical state in the full covariant chain, which the spread~\eqref{eq:tailsum} and its kernel form in Sec.~\ref{subsec:kernel} require. Part~(c) needs analyticity. A smooth pulse that switches off completely before the readout leaves $H$ and all its derivatives zero afterwards, so the jets of a constant reference span only $\ket{\chi}$, while the evolved state can be orthogonal to $\ket{\chi}$. The same failure needs only a time dependence that is flat at the readout, without vanishing on any interval. For example, for a constant reference, a Hamiltonian $H_1+f(t)V$ whose coefficient is real analytic and nonzero before a readout $t_*$ and vanishes with all its derivatives at $t_*$, such as $f(t)=\ee^{-1/(t_*-t)}$, gives the Krylov chain of $H_1$ at $t_*$, although part~(c) applies at every earlier readout. Both inclusions of $U(t,0)\Sigma$, in the first and in the last space of Eq.~\eqref{eq:endpointspan}, need analyticity; the reverse inclusions hold for smooth data. For constant $H$ and $\ket{\eta}=\ket{\chi}$, part~(c) reduces to $\spanop\{H^n\ket{\chi}\}=\spanop\{\ee^{-\ii H\tau}\ket{\chi}\}$, which underlies the measurement of Krylov spaces from evolved states in Ref.~\cite{CindrakPaschke2024}. In the language of linear control theory, $U(t,0)\Sigma$ is the reachable subspace at time $t>0$ of the system $\ket{\dot x}=-\ii H(t)\ket{x}+\ket{\eta(t)}u(t)$, that is, the set of states $\int_0^tU(t,s)\ket{\eta(s)}u(s)\,\dd s$ obtained by weighting the preparations with a complex amplitude $u(s)$, and the jets are, up to phase factors, the columns of its controllability matrix. Part~(c) is an infinite-jet analogue of the analytic controllability criteria of Silverman and Meadows \cite{SilvermanMeadows1967}. Their criteria use a finite-column rank test or its pointwise uniform version, whereas the proof here identifies the span of all jets with the reachable subspace at each analytic base point.

For smooth data, constant rank of the full jet space also suffices for the span conclusion. In the interaction picture let $E_s=\spanop\{\ket{\xi^{(j)}(s)}:j\ge0\}$. If its finite dimension is constant on $[0,t]$, choose a local frame of independent derivatives, allowing nonconsecutive orders. The derivative of each frame vector lies in $E_s$, so the projector onto $E_s$ has zero derivative. This span is constant and contains $\ket{\xi(0)}$, even when some derivative orders add no new directions. The smooth pulse above changes the rank of the full space when it ends. If the data are analytic only on an interval $I'$ around the readout, part~(c) applied on $I'$ gives the span of the states prepared during $I'$. In particular, holding the Hamiltonian constant for a while before the readout, with a reference along a nondegenerate eigenvector, reduces the covariant Krylov space at the readout to the ray of the reference.

Analyticity also settles readouts at which jets become dependent. At each depth below $\dim\Sigma$ such readouts are isolated, because the Gram determinant of the first $n+1$ jets is analytic and its identical vanishing would close the frame on fewer than $\dim\Sigma$ vectors, against Eq.~\eqref{eq:endpointspan}. At an isolated such time the recurrence~\eqref{eq:drivenrec} stops at a vanishing link, while the space~\eqref{eq:endpointspan} keeps its dimension. The derivative subspaces of the interaction curve converge as the readout is approached, as the vanishing orders of the Wronskians of its coordinates show (Appendix~\ref{app:geometry}), so the flag of part~(b), with dependent jets skipped, is the limit of the covariant flags at neighbouring times, and we use it at every readout. The links of the frame continued analytically through that readout may vanish or change sign at that readout, to orders fixed by the derivative orders of the new directions (Appendix~\ref{app:geometry}). The alternative convention, which keeps the links positive, changes only the signs of later sites and leaves every probability unchanged. A chain stopped at the vanishing link need not contain $\ket{\psi(t)}$, and the order of a jet is not its site. For $H(t)=tH_1$ and a constant reference, $\ket{v_1(0)}=0$ while $\ket{v_2(0)}=-\ii H_1\ket{\eta}$ gives the second site, $\ell_n=2n$, and every link has a simple zero.

Treating time as a coordinate makes the construction autonomous. On functions of time with values in $\HH$, the maps $[\mathscr U_\delta\ket{f}](t)=U(t,t-\delta)\ket{f(t-\delta)}$ form a one-parameter group generated by $\cD$. This is the extended-space description of Howland \cite{Howland1974} and of the $(t,t')$ method \cite{PeskinMoiseyev1993}, which motivates the operator $\cD$, and the endpoint family is $\ket{F_t(\delta)}=[\mathscr U_\delta\ket{\eta}](t)$. In this description the driven problem is a stationary one whose initial vector is the whole reference trajectory $\ket{\eta(\cdot)}$, that is, a preparation protocol, and the covariant chain is the orthogonalization of the jets at the readout time. The operator $\cD$ of this description is unbounded, as $-\ii\partial_t$ is, and the covariant chain is orthogonalized at each fixed readout time, so the norm bounds that constrain stationary Krylov chains do not transfer to this chain.\footnote{The self-adjoint realization of $\cD$ acts on square-integrable vector-valued functions over the whole time axis. Constant and solution trajectories are generalized, non-normalizable vectors, which suffices because every statement here is evaluated at a fixed time.}
In the interaction picture of Sec.~\ref{subsec:covariantchain}, $\mathscr U_\delta$ is translation, so all Hamiltonians $H(t)$ are equivalent in this description and $H(t)$ enters only through the interaction curve of the reference. The solution is a zero mode, $\mathscr U_\delta\ket{\psi}=\ket{\psi}$, so the choice $\ket{\eta}=\ket{\psi}$ starts the stationary description at an eigenvector, with a one-site chain, and asks the preparation device to produce, whenever it is started, the state that the original preparation reaches at that time.

\subsection{The return kernel and stationary chains}\label{subsec:kernel}
At a common readout, two preparations of the reference have an overlap that depends on both preparation times. These overlaps determine the intrinsic chain coefficients and the spread, and decide when the covariant chain is stationary, a chain that Sec.~\ref{sec:emulation} realizes with bounded drives. They form the return kernel
\begin{equation}
 \cK(t,s)=\bra{\eta(t)}U(t,s)\ket{\eta(s)}=\ip{\xi(t)}{\xi(s)},
 \label{eq:returnkernel}
\end{equation}
the two-time overlap of a moving reference, whose mixed derivatives at $s=t$ fix the radius of convergence of the Taylor series of $\ket{\xi}$ at $t$, Eq.~\eqref{eq:kernelradius} of Sec.~\ref{subsec:analyticcontrol}. As the Gram kernel of the interaction curve it is Hermitian and positive semidefinite. Iterating the identities $\ii\partial_t\cK=\bra{\cD\eta(t)}U(t,s)\ket{\eta(s)}$ and $-\ii\partial_s\cK=\bra{\eta(t)}U(t,s)\ket{\cD\eta(s)}$ gives
\begin{equation}
 (\ii\partial_t)^j(-\ii\partial_s)^k\cK(t,s)=\bra{v_j(t)}U(t,s)\ket{v_k(s)}.
 \label{eq:kerneljets}
\end{equation}
The Gram matrix of the jets, $M_{jk}(t)=\ip{v_j(t)}{v_k(t)}$, is the value of these derivatives at $s=t$, and the overlaps of $\ket{\psi(t)}=U(t,0)\ket{\eta(0)}$ with the jets are $d_j(t)=[(\ii\partial_t)^j\cK(t,s)]_{s=0}=(\ii\,\dd/\dd t)^j\phi_0(t)$, with $\phi_0(t)=\cK(t,0)=\ip{\eta(t)}{\psi(t)}$ the first amplitude. These determine the Gram--Schmidt coefficients and, through Eq.~\eqref{eq:tailsum}, the spread. At a readout with independent jets the probability within the first $n+1$ sites is $d_{\le n}^\dagger M_{\le n}^{-1}d_{\le n}$, with $M_{\le n}$ the leading block of $M$, so that for a chain that contains $\ket{\psi(t)}$, with $n$ running over its sites,
\begin{equation}
 \cC(t)=\sum_n\bigl(1-d_{\le n}^\dagger M_{\le n}^{-1}d_{\le n}\bigr).
 \label{eq:kernelspread}
\end{equation}
The full two-time return kernel therefore determines the covariant spread. The single function $\phi_0(t)$ determines the vector $d$, but evaluating Eq.~\eqref{eq:kernelspread} also requires the jet Gram matrix $M(t)$. If $H(t)$ and the reference are known, this additional matrix can be computed from their derivatives at the readout. This is the precise conditional sense in which the first amplitude, a survival amplitude for a constant reference and a fidelity amplitude for an eigenvector reference, determines the spread, as the survival amplitude alone does for a stationary chain. At an isolated rank loss the same projection formula uses the ordered independent jets $\ket{v_{\ell_0}},\dots,\ket{v_{\ell_n}}$ and their Gram matrix, so that $n$ still counts sites, whatever the raw derivative orders. For analytic data the full chain has $\operatorname{rank}\cK=\dim\Sigma$ sites.

The derivative basis is similarly determined by the trajectory kernel $\ip{\psi(t)}{\psi(s)}$ near preparation. For a constant reference the two kernels read
\begin{equation}
 \begin{aligned}
 \cK(t,s)&=\bra\chi U(t,0)U(0,s)\ket\chi,\\
 \ip{\psi(t)}{\psi(s)}&=\bra\chi U(0,t)U(s,0)\ket\chi.
 \end{aligned}
 \label{eq:twokernels}
\end{equation}
When the Hamiltonians at different times commute, they are complex conjugates; in general they differ.
Differentiating $M_{jk}$ with $\ket{\dot v_j}=\ii(\ket{v_{j+1}}-H\ket{v_j})$ gives
\begin{equation}
 M_{j+1,k}(t)-M_{j,k+1}(t)=\ii\dot M_{jk}(t),
 \label{eq:twistedHankel}
\end{equation}
so the time dependence of the Gram matrix measures exactly the failure of the Hankel symmetry $M_{jk}=\mu_{j+k}$, which the Gram matrix of a stationary chain has in terms of the moments $\mu_m=\bra\chi H^m\ket\chi$. Iterating Eq.~\eqref{eq:twistedHankel} gives $M_{jk}=\sum_{a=0}^{j}\binom ja(\ii\partial_t)^aM_{0,j+k-a}$, so the Gram data at a readout, and with them the products $b_1\cdots b_n=(\det M_{\le n}/\det M_{\le n-1})^{1/2}$ (the ratio of successive orthogonalization volumes, Appendix~\ref{app:geometry}), are fixed by the covariant moments $M_{0n}(t)=\ip{\eta(t)}{\cD^n\eta(t)}$ and their time derivatives, as the Hankel determinants of the moments fix a stationary chain.

This non-Hankel Gram matrix also gives the covariant chain a time-dependent polynomial recursion. In the basis of jets, $\ket{K_n}=\sum_k\mathsf L_{nk}(t)\ket{v_k}$, the polynomials $p_n(t,z)=\sum_k\mathsf L_{nk}(t)z^k$ obey $b_{n+1}p_{n+1}=(z-a_n-\ii\partial_t)p_n-b_np_{n-1}$ by the Leibniz rule and are orthonormal for the sesquilinear form $\langle z^j,z^k\rangle_t=M_{jk}(t)$, which has Hankel form throughout an interval precisely under the stationarity condition of Proposition~\ref{prop:stationary}. In the covariant recursion the shift $-\ii\partial_t$ of the spectral variable acts on the time-dependent coefficients $\mathsf L_{nk}(t)$.

The links also follow from two-time determinants. Let $\mathcal T_n(t,s)$ be the leading $(n+1)\times(n+1)$ determinant of the matrix in Eq.~\eqref{eq:kerneljets}, so that $\mathcal T_n(t,t)=\det M_{\le n}$. It is the return kernel of the derivative subspace spanned by the first $n+1$ jets, $\mathcal T_n(t,s)=\ip{\Lambda_n(t)}{\Lambda_n(s)}$ for the Pl\"ucker vector $\ket{\Lambda_n}=\ket{\xi}\wedge\ket{\dot\xi}\wedge\cdots\wedge\ket{\xi^{(n)}}$, the exterior product representing this subspace. For any curve $\ket{f}$ the squared Fubini--Study speed of its ray is $\partial_t\partial_s\ln\ip{f(t)}{f(s)}|_{s=t}$, so by Eq.~\eqref{eq:linkspeed} and Appendix~\ref{app:geometry}
\begin{equation}
 b_n(t)^2=\partial_t\partial_s\ln\mathcal T_{n-1}(t,s)\big|_{s=t}.
 \label{eq:Toda}
\end{equation}
Since $\partial_t$ and $\partial_s$ change only the last row and the last column of $\mathcal T_{n-1}$, the Desnanot--Jacobi identity gives $\partial_t\partial_s\ln\mathcal T_{n-1}=\mathcal T_n\mathcal T_{n-2}/\mathcal T_{n-1}^2$ wherever these determinants are nonzero, with $\mathcal T_{-1}=1$. This is the two-dimensional Toda lattice satisfied by the leading principal minors of a two-dimensional Wronskian \cite{DemskoiTran2014}, so the return kernel seeds a Toda lattice in the times of preparation and readout whose determinant functions, called tau functions, give the links at $s=t$. For a stationary kernel it reduces to the Toda flow of the Lanczos coefficients in imaginary time \cite{DymarskyGorsky2020}, and for an initial vector evolved in a complex parameter by a fixed operator the Krylov Gram determinants are tau functions of the same lattice \cite{Miura2026}. The real-time Jacobi path is unconstrained, and Eq.~\eqref{eq:Toda} is an identity for every $H(t)$ and reference, which computes the links from the kernel without constructing the frame.

A time-independent Hamiltonian with a constant reference gives a chain with constant coefficients. The next proposition identifies, from the return kernel alone, every covariant chain that behaves in this way. Its kernel depends only on the difference of the two preparation times, its interaction curve is the orbit of one fixed generator, and the chain is the Krylov chain of that generator. Section~\ref{sec:emulation} then asks which bounded drives produce such curves.

\begin{proposition}[Stationary covariant chains]\label{prop:stationary}
In finite dimension, for a smooth Hamiltonian and a smooth normalized reference on an interval containing $0$, the following are equivalent.
\begin{enumerate}[label=(\roman*),leftmargin=*]
\item $M_{j+1,k}=M_{j,k+1}$ for all $j,k$ at every time.
\item The matrix $M_{jk}(t)$ is constant.
\item The return kernel is stationary, $\cK(t,s)=f(t-s)$.
\item There is a self-adjoint $L$ on $\Sigma$ with $\ket{\xi(t)}=\ee^{\ii Lt}\ket{\xi(0)}$.
\end{enumerate}
In this case $\ket{K_n(t)}=U(t,0)\ee^{\ii Lt}\ket{K^{(L)}_n}$, with $\ket{K^{(L)}_n}$ the Krylov basis of $L$ at $\ket{\xi(0)}=\ket{\eta(0)}$, and the Lanczos coefficients are constant and equal to those of $(L,\ket{\eta(0)})$.
\end{proposition}
\begin{proof}
Equation~\eqref{eq:twistedHankel} gives (i)$\Leftrightarrow$(ii), and (iv)$\Rightarrow$(iii)$\Rightarrow$(ii) follow from $\cK(t,s)=\ip{\xi(t)}{\xi(s)}$ and Eq.~\eqref{eq:kerneljets}. Assume (ii) and let $m$ be the first order at which the derivatives of $\ket{\xi}$ become dependent at one time. Constancy of the Gram data makes $\ket{\xi},\dots,\ket{\xi^{(m-1)}}$ independent at every time and gives $\ket{\xi^{(m)}}=\sum_{k<m}c_k\ket{\xi^{(k)}}$ with constant coefficients $c_k$, fixed by the constant Gram system. The curve is therefore confined to the span of its first $m$ initial derivatives, which is $\Sigma$. Define $Y$ on $\Sigma$ by $Y\ket{\xi^{(j)}(0)}=\ket{\xi^{(j+1)}(0)}$ for $j<m-1$ and $Y\ket{\xi^{(m-1)}(0)}=\sum_kc_k\ket{\xi^{(k)}(0)}$. Then $\ee^{Yt}\ket{\xi(0)}$ and $\ket{\xi(t)}$ solve the same constant-coefficient equation with the same initial derivatives and coincide. The map $\ee^{Yt}$ preserves the constant Gram matrix of the derivatives $\ket{\xi^{(j)}}$, $j<m$, so it is a unitary operator and $Y=\ii L$ with $L$ self-adjoint. Under (iv), $U(0,t)\cD^j\ket{\eta(t)}=(-\ii\tfrac{\dd}{\dd t})^j\ket{\xi(t)}=\ee^{\ii Lt}L^j\ket{\xi(0)}$, and orthonormalization commutes with the unitary operator $U(t,0)\ee^{\ii Lt}$.
\end{proof}
The implication (iii)$\Rightarrow$(iv) holds in every dimension for continuous curves defined for all times. A stationary kernel makes $\ket{\xi(s)}\mapsto\ket{\xi(s+\tau)}$ preserve every inner product, so it extends to a strongly continuous unitary group on the closure of $\Sigma$, and by Stone's theorem $\ket{\xi(t)}=\ee^{\ii Lt}\ket{\xi(0)}$. The stationary chain is then the Lanczos chain of the measure $\mu$ with $f(\tau)=\int\ee^{-\ii\lambda\tau}\dd\mu(\lambda)$, the spectral measure that Bochner's theorem assigns to the stationary return kernel (Appendix~\ref{app:geometry}). The chain exists when all moments of $\mu$ are finite, as for a smooth curve, and its closed span is that of the curve when the moment problem of $\mu$ is determinate, that is, $\mu$ is the only measure with its moments. Carleman's condition $\sum_n1/b_n=\infty$ suffices for determinacy, as in the proof of Proposition~\ref{prop:emulation}, which inverts the present statement by realizing every stationary curve with finite moments as the interaction curve of a constant reference under a bounded time-dependent Hamiltonian.

A frame prescribed in advance gives a sufficient condition for a stationary chain that also covers a change of clock, a monotone reparametrization of time. Let $W(t)$ be a prescribed unitary frame with $W(0)=I$, $H_*$ a constant Hermitian operator and $\tau$ a smooth clock with $\tau(0)=0$ and $\dot\tau>0$, and suppose
\begin{equation}
 H(t)=\dot\tau(t)\,W(t)H_*W(t)^\dagger+\ii\dot W(t)W(t)^\dagger .
 \label{eq:framereduction}
\end{equation}
Then $U(t,0)=W(t)\ee^{-\ii\tau(t)H_*}$, and for the transported reference $\ket{\eta(t)}=W(t)\ket{\chi}$ the covariance identity $\cD(W\ket{v'})=W(\dot\tau H_*-\ii\partial_t)\ket{v'}$ for any smooth vector-valued function $\ket{v'(t)}$ makes the jets a triangular combination of $WH_*^n\ket{\chi}$ with positive diagonal, so $\ket{K_n(t)}=W(t)\ket{K^{(*)}_n}$, with $\ket{K^{(*)}_n}$ the Krylov basis of $(H_*,\ket{\chi})$, and $\Jac(t)=\dot\tau(t)\Jac_*$.

Conversely, on an interval containing $0$ where the chain closes with constant rank and $b_1\ne0$, a covariant chain has this reparametrized autonomous form, up to a phase of the reference, exactly when all ratios ${b_n(t)/b_1(t)}$ and ${(a_n(t)-a_0(t))/b_1(t)}$ are constant, a criterion we call the ratio test. Setting $\dot\tau=b_1(t)/b_1(0)$ gives $\Jac(t)=\dot\tau\Jac(0)+[a_0(t)-\dot\tau a_0(0)]I$, a phase of the reference removes the scalar term, and extending $K(t)K(0)^\dagger$ to the unitary operator $W(t)=K(t)K(0)^\dagger+U(t,0)(1-P(0))$ on $\HH$, with $P(0)=K(0)K(0)^\dagger$, puts the Hamiltonian in the form~\eqref{eq:framereduction} on the covariant Krylov space. The ratios are the invariants of the ray of $\ket{\xi}$ under constant unitary transformations, rephasing and change of clock, and their constancy characterizes the rays that are reparametrized orbits of one-parameter unitary groups (Appendix~\ref{app:geometry}).

Every propagator admits the representation above, with $W(t)=U(t,0)\ee^{\ii tH_*}$ and $\tau(t)=t$, but that frame is built from the solution, and for $H_*=0$ its transported reference is the solution-following reference $\ket{\eta}=\ket{\psi}$. The representation~\eqref{eq:framereduction} carries information only when the frame is prescribed independently of the solution, by a symmetry or by the way $H(t)$ is designed. Such a frame also fixes a class of moving bases in which a minimization has content. In a co-moving basis $W(t)\ket{B_n}$ with constant $\ket{B_n}$, the physical spread is $\sum_nn|\ip{B_n}{\ee^{-\ii\tau(t)H_*}\chi}|^2$, the stationary cost of the basis $\ket{B_n}$ for $(H_*,\ket{\chi})$ at the time $\tau(t)$. Since $\tau$ increases from $0$, the stationary short-time result recalled in Sec.~\ref{subsec:selection} applies in this class, so the covariant chain minimizes the physical spread there at short times, with $\cC(t)=\cC_*(\tau(t))$, $\cC_*$ being the stationary spread of $(H_*,\ket{\chi})$. The class excludes the zero-spread transported bases unless $\ket{\chi}$ is an eigenvector of $H_*$, and it concerns the transported reference. For the constant reference $\ket{\chi}$ the same Hamiltonian $H(t)$ gives a different chain unless $W(t)\ket{\chi}$ stays on the ray of $\ket{\chi}$.

Chains whose off-diagonal coefficients factorize as $b_n(t)=b(t)c_n$, with diagonal coefficients linear in $n$, occur, for example, for a spin in a time-dependent field, for an oscillator driven linearly in its ladder operators, for Lie-algebraic Hamiltonians \cite{Grabarits2026} and for scale- and rotation-invariant many-body Hamiltonians with a lowest-weight reference \cite{GrabaritsDelCampoManyBody}. For the spin and the oscillators this form simplifies the propagation bound~\eqref{eq:orderedproduct}. Factorized links are the off-diagonal half of the reparametrized form, and with $a_n-a_0$ linear in $n$, as in these chains, the ratio test reduces to the constancy of $(a_1-a_0)/b_1$. The ratio test decides from the chain alone when a chain has this reparametrized autonomous form, and prescribed frames of the same kind give the moving-reference forms of the other constructions in Appendix~\ref{subsec:discreterelations}.

In terms of the kernel, Eq.~\eqref{eq:frameJ} gives $U(t,s)K(s)=K(t)U_{\Jac}(t,s)$ on a closed frame, with $U_{\Jac}$ the propagator of the amplitude equation, $\ii\partial_tU_{\Jac}=\Jac U_{\Jac}$, so that $\cK(t,s)=[U_{\Jac}(t,s)]_{00}$, and a chain has the reparametrized autonomous form, up to a phase of the reference, exactly when $\cK(t,s)=\ee^{-\ii[\gamma(t)-\gamma(s)]}f(\tau(t)-\tau(s))$. A phase $\ee^{\ii\gamma(t)}$ of the reference multiplies the kernel by $\ee^{-\ii[\gamma(t)-\gamma(s)]}$ and shifts every $a_n$ by $\dot\gamma$, so Proposition~\ref{prop:stationary} depends on the phase of the reference, and this form is its statement for the ray, independent of that phase.

\subsection{Four constructions at short times}\label{subsec:fourconstructions}
Four ordered bases with first vector $\ket{\chi}$ compete for a generic time-dependent Hamiltonian. The derivative basis (\emph{der}) and the covariant chain (\emph{cov}) of the constant reference $\ket{\eta}=\ket{\chi}$ are the minimizers of Proposition~\ref{prop:characterization}. The instantaneous basis (\emph{inst}) is the Krylov basis of the frozen Hamiltonian $H(t)$ at $\ket{\chi}$. The effective-generator basis (\emph{eff}) is the Krylov basis at $\ket{\chi}$ of the generator $\Omega(t)=\ii\operatorname{Log}U(t,0)$, defined using the principal matrix logarithm so that $U(t,0)=\ee^{-\ii\Omega(t)}$. Evolution under this fixed generator for one unit of auxiliary time reaches $\ket{\psi(t)}$. At stroboscopic times of a periodic drive $\Omega$ is the Floquet Hamiltonian times the elapsed time while the accumulated quasienergy phases stay in $(-\pi,\pi)$. The principal logarithm is defined, and real analytic in $t$ for analytic $H$, while $-1$ is not an eigenvalue of $U(t,0)$, in particular while $\int_0^t\|H(t')\|\,\dd t'<\pi$, since the eigenphases of $U(t,0)$ move at most at the rate $\|H(t)\|$. When an eigenvalue with weight at $\ket{\chi}$ crosses $-1$, $\Omega(t)$ jumps by $\pm2\pi$ times its eigenprojector, and the effective-generator basis and spread jump with it in general. A scalar shift $H\to H+c(t)$ moves these crossings, so after the first such crossing the effective-generator basis depends on the origin of energy, unlike the other three constructions. Because the Hermitian generator has its spectrum in an interval of length $2\pi$, this basis has spread at most $\pi$ for every $H(t)$, preparation and dimension (Sec.~\ref{sec:emulation}). The cap and the jumps concern the principal logarithm alone. Generators with spectra outside $(-\pi,\pi]$, such as truncated Magnus generators at long times \cite{FarajiAstaneh2026} or the exact generators of oscillator drives, give effective-generator spreads that the cap does not limit.

By the stationary result recalled at the start of Sec.~\ref{subsec:selection}, the instantaneous and effective-generator bases are the short-time optima, in an auxiliary time $s$, of the curves $s\mapsto\ee^{-\ii sH(t)}\ket{\chi}$ and $s\mapsto\ee^{-\ii s\Omega(t)}\ket{\chi}$, the second of which reaches $\ket{\psi(t)}$ at $s=1$. Each construction is therefore the short-time optimum of one curve through $\ket{\chi}$, the trajectory for \emph{der}, the endpoint family for \emph{cov} and these two curves for \emph{inst} and \emph{eff}.

The four bases also differ in how they carry the amplitudes in physical time. In any moving orthonormal frame $B$ the amplitudes $\phi^B=B^\dagger\ket{\psi}$ obey $\ii\dot\phi^B=(B^\dagger HB-\ii B^\dagger\dot B)\phi^B$. The derivative basis has no connection, but $H(t)$ is in general not tridiagonal in it, since already $\ip{K^{\rm der}_3}{H(0)K^{\rm der}_1}$ is a multiple of $\ip{K^{\rm der}_3}{\dot H(0)\chi}$. The instantaneous basis makes $B^\dagger HB$ tridiagonal while its connection need not be, and the effective-generator basis is tridiagonal for the auxiliary evolution in $s$ alone. Only the covariant chain builds the connection into the orthogonalization, and by Eq.~\eqref{eq:frameJ} its frame moves so as to cancel every matrix element of $H$ two or more sites from the diagonal.

\begin{table}[htbp]
\centering
\small\renewcommand{\arraystretch}{1.3}
\begin{tabular}{@{}>{\raggedright\arraybackslash}p{0.21\textwidth}>{\raggedright\arraybackslash}p{0.43\textwidth}>{\raggedright\arraybackslash}p{0.3\textwidth}@{}}
\toprule
Basis & Curve defining its flag & Tridiagonal for\\
\midrule
derivative (\emph{der}) & trajectory $s\mapsto U(s,0)\ket{\chi}$ at $s=0$ & no evolution in general\\
covariant (\emph{cov}) & endpoint family $\delta\mapsto F_t(\delta)$ at $\delta=0$ & the amplitudes in physical time, $\Jac(t)$\\
instantaneous (\emph{inst}) & $s\mapsto\ee^{-\ii sH(t)}\ket{\chi}$ at $s=0$ & the frozen Hamiltonian $H(t)$\\
effective generator (\emph{eff}) & $s\mapsto\ee^{-\ii s\Omega(t)}\ket{\chi}$ at $s=0$, through $\ket{\psi(t)}$ at $s=1$ & the auxiliary evolution in $s$\\
\bottomrule
\end{tabular}
\caption{The four constructions of a Krylov basis for a generic time-dependent Hamiltonian. For a constant reference $\ket{\eta}=\ket{\chi}$, each basis is adapted to the osculating flag of the indicated curve through $\ket{\chi}$ and minimizes spread along it at short times. The derivative basis has no connection, but $H(t)$ is in general not tridiagonal in it, and the covariant chain builds the connection into the orthogonalization. For constant $H$ and $\ket{\eta}=\ket{\chi}$ their flags agree with that of $(H,\ket{\chi})$. For the effective generator, $\Omega(t)=tH$ while the spectrum of $tH$ lies in $(-\pi,\pi)$, so this holds at every such $t\ne0$ and needs no periodicity. At $t=0$ the limiting flag is obtained by continuation. Here $\ket{F_t(\delta)}=U(t,t-\delta)\ket{\eta(t-\delta)}$ is the endpoint family, $\Jac(t)$ is the tridiagonal covariant Jacobi matrix, and $\Omega(t)=\ii\operatorname{Log}U(t,0)$ is the Hermitian generator on the principal branch.}
\label{tab:constructions}
\end{table}
Table~\ref{tab:constructions} collects the four constructions. Appendix~\ref{app:relations} gives their forms for a moving reference, for evolution in discrete steps and for periodic drives. In the periodic case the stroboscopic covariant chain and the Floquet--Krylov chain, the Krylov chain of the Floquet Hamiltonian at $\ket{\chi}$ carried by the micromotion, whose spread at stroboscopic times is the stroboscopic Krylov complexity of Ref.~\cite{FarajiAstaneh2026}, are covariant chains of particular references. To see how the four constructions separate already near preparation, we now compute their leading short-time spreads.

Since the four constructions optimize four different curves, their short-time characterizations imply no ordering of the physical spreads, which differ already at fourth order in time by amounts that can be stated exactly. Let $H$ be real analytic in finite dimension at least two, and let $\ket{\chi}$ be cyclic for $H(0)$, that is, let $\ket{\chi},H(0)\ket{\chi},H(0)^2\ket{\chi},\dots$ span the Hilbert space. Cyclicity is an open condition and $\Omega(t)/t\to H(0)$, so $\ket{\chi}$ is also cyclic for $H(t)$ and for $\Omega(t)$ at small $t\ne0$, and the instantaneous and effective-generator chains have full length for small $t\ne0$. Put $\ket{h}=(1-P_0)H(0)\ket{\chi}$, which is nonzero by cyclicity, let $P_1$ project onto $\spanop\{\ket{\chi},H(0)\ket{\chi}\}$, set $\ket{u}=(1-P_1)H(0)^2\ket{\chi}$ and $\ket{w}=(1-P_1)\dot H(0)\ket{\chi}$, and let $\ket{K^{(0)}_m}$ be the Krylov basis of $H(0)$ at $\ket{\chi}$. Then, for $X\in\{{\rm der},{\rm cov},{\rm inst},{\rm eff}\}$,
\begin{equation}
 \cC^X(t)=1-|\ip\chi{\psi(t)}|^2+\kappa^Xt^4+O(t^5),
 \label{eq:fourspreads}
\end{equation}
where the fourth-order coefficients are
\begin{equation}
 \begin{gathered}
 \kappa^{\rm der}=\tfrac14\|\ket{u}+\ii\ket{w}\|^2,\qquad
 \kappa^{\rm cov}=\tfrac14\|\ket{u}-\ii\ket{w}\|^2,\qquad
 \kappa^{\rm eff}=\tfrac14\|\ket{u}\|^2,\\
 \kappa^{\rm inst}=\kappa^{\rm cov}+\tfrac14\sum_{m\ge3}(m-2)\,|\ip{K^{(0)}_m}{\dot H(0)\chi}|^2.
 \end{gathered}
 \label{eq:fourcoefficients}
\end{equation}
The different coefficients arise from the direction chosen for the second site. The part of the state expansion linear in the Hamiltonian is $-\ii\int_0^tH(t')\ket{\chi}\,\dd t'=-\ii tH(t/2)\ket{\chi}+O(t^3)$, so its average direction lies halfway between preparation and readout. The derivative basis uses $H(0)\ket{\chi}$, whereas the covariant and instantaneous bases use $H(t)\ket{\chi}$. Their contributions from $\dot H(0)$ miss this average in opposite directions. The effective-generator basis uses $\Omega(t)\ket{\chi}$, which follows it to this order. The second Dyson term has transverse component $-t^2\ket{u}/2$ beyond the first two sites and remains in all four residuals. These two contributions give the combinations $\ket{u}\pm\ii\ket{w}$ and $\ket{u}$ in Eq.~\eqref{eq:fourcoefficients}.

To see this, write $\cC^X(t)=\sum_{m\ge0}\dist^2(\ket{\psi(t)},\mathcal S^X_m(t))$ by Eq.~\eqref{eq:tailsum}, with $\mathcal S^X_m$ the span of the first $m+1$ vectors. The term $m=0$ is $1-|\ip\chi{\psi(t)}|^2$ for all four. Choosing its phase locally, write the second vector as $\ket{h}/\|\ket{h}\|+t\,\ket{e^X}+O(t^2)$, with $\ket{e^X}$ orthogonal to $\ket{\chi}$ and $\ket{h}$. The state expansion and its projection beyond the first two vectors give
\begin{gather}
 \ket{\psi(t)}=\ket{\chi}-\ii tH(0)\ket{\chi}-\tfrac{t^2}{2}\bigl(H(0)^2+\ii\dot H(0)\bigr)\ket{\chi}+O(t^3),\label{eq:stateTaylor}\\
 \dist^2\bigl(\ket{\psi(t)},\mathcal S^X_1(t)\bigr)=t^4\bigl\|\ii\|\ket{h}\|\ket{e^X}-\tfrac12(\ket{u}+\ii\ket{w})\bigr\|^2+O(t^5).
 \label{eq:secondresidual}
\end{gather} The derivative basis has $\ket{e^{\rm der}}=0$. The covariant and instantaneous second vectors are both along $(1-P_0)H(t)\ket{\chi}$, because $\cD\ket{\chi}=H(t)\ket{\chi}$ for a constant reference, so $\ket{e^{\rm cov}}=\ket{e^{\rm inst}}=\ket{w}/\|\ket{h}\|$, and $\Omega(t)=tH(0)+\tfrac12t^2\dot H(0)+O(t^3)$ gives $\ket{e^{\rm eff}}=\ket{w}/(2\|\ket{h}\|)$. For $m\ge2$ the subspaces $\mathcal S^{\rm der}_m$, $\mathcal S^{\rm cov}_m(t)$ and $\mathcal S^{\rm eff}_m(t)$ contain, respectively, $\ket{\psi^{(k)}(0)}$, the Taylor coefficients $(-\ii)^k\ket{v_k(t)}/k!$ of the endpoint family, whose value at duration $t$ is $\ket{\psi(t)}$, and $\Omega(t)^k\ket{\chi}$, for $k\le m$, so these terms enter at order $t^6$. The instantaneous subspaces tend to the Krylov subspaces of $H(0)$, and the component of $\ket{\psi(t)}$ outside them is $\tfrac{\ii t^2}{2}(1-P^{(0)}_m)\dot H(0)\ket{\chi}+O(t^3)$ for $m\ge2$, with $P^{(0)}_m$ the corresponding Krylov projector of $H(0)$. Summing over $m\ge2$ gives the last term.

Three consequences follow. First, $\kappa^{\rm cov}-\kappa^{\rm der}=\Imm\ip uw$, which changes sign under complex conjugation of all data in a fixed basis, so neither the covariant nor the derivative basis spreads less in general. Second, the parallelogram identity for $\ket{u}\pm\ii\ket{w}$ gives
\begin{equation}
 \kappa^{\rm eff}=\tfrac12(\kappa^{\rm cov}+\kappa^{\rm der})-\tfrac14\|\ket{w}\|^2,
 \label{eq:effaverage}
\end{equation}
so the effective-generator basis spreads less than both whenever $\|\ket{w}\|^2>2|\Imm\ip uw|$, in particular for every $H(t)$ and preparation that are real in a common fixed basis, with $\ket{w}\ne0$. Third, $\kappa^{\rm inst}\ge\kappa^{\rm cov}$, with equality in the cyclic case exactly when $\dot H(0)\ket{\chi}\in\spanop\{\ket{\chi},H(0)\ket{\chi},H(0)^2\ket{\chi}\}$. The instantaneous basis loses the direction of $\dot H(0)\ket{\chi}$ at every site beyond the second. At the level of the Lanczos coefficients the connection first appears in $a_1$. For a constant reference the covariant and instantaneous chains share $\ket{K_0}=\ket{\chi}$, $\ket{K_1}=(1-P_0)H(t)\ket{\chi}/b_1$ and $b_1$, and differentiating $\ket{K_1}$ gives $a_1^{\rm cov}(t)-a_1^{\rm inst}(t)=\Imm\ip{H(t)\chi}{\dot H(t)\chi}/b_1(t)^2$ wherever $b_1(t)\ne0$, which vanishes for real data and changes sign under conjugation, as $\kappa^{\rm cov}-\kappa^{\rm der}$ does.

Up to sign, $\ket{u}+\ii\ket{w}$ and $\ket{u}-\ii\ket{w}$ are the parts beyond the first two sites of the second derivatives at $s=0$ of the trajectory and of the interaction curve of Sec.~\ref{subsec:selection}. The coefficients $\kappa^{\rm der}$, $\kappa^{\rm cov}$ and $\kappa^{\rm eff}$ use only $\ket{h}\ne0$. Cyclicity matters for the instantaneous basis, whose spread is defined only when the Krylov space of $H(t)$ at $\ket{\chi}$ contains $\ket{\psi(t)}$, and this can fail, as for $H(t)=\cos t\,H_1$ at $t=\pi/2$, where it is the span of $\ket{\chi}$ while $\ket{\psi}=\ee^{-\ii H_1}\ket{\chi}$. If $\ket{\chi}$ is not cyclic for $H(0)$ while $\ket{\psi(t)}$ lies in the instantaneous Krylov space at small $t\ne0$, $\kappa^{\rm inst}-\kappa^{\rm cov}$ is one quarter of $\sum_{m\ge2}\|(1-P^{\rm inst}_m(0^+))\dot H(0)\ket{\chi}\|^2$, with $P^{\rm inst}_m(0^+)$ the limit as $t\to0^+$ of the projector onto $\spanop\{\ket{\chi},H(t)\ket{\chi},\dots,H(t)^m\ket{\chi}\}$. For cyclic $\ket{\chi}$ these limits are the Krylov projectors $P^{(0)}_m$ of $H(0)$, and one quarter of the sum is the last term of Eq.~\eqref{eq:fourcoefficients}. The coefficients are also read from the links at preparation. The coefficient of $\ket{K_2(0)}$ in $\ket{v_2(0)}$ is $b_1(0)b_2(0)=\|(1-P_1)\ket{v_2(0)}\|=\|\ket{u}-\ii\ket{w}\|$, so $4\kappa^{\rm cov}=b_1(0)^2b_2(0)^2$, and in the same way $4\kappa^{\rm eff}=b_1(0)^2b^{\rm inst}_2(0)^2$, with $b^{\rm inst}_2$ the second link of the instantaneous chain. Both are the stationary relation $\cC-(1-|\phi_0|^2)=\tfrac14b_1^2b_2^2t^4+O(t^5)$ with the links at preparation.

If $\ket{\chi}$ is an eigenvector of $H(0)$, so that $\ket{h}=0$ and $P_1=P_0$, and $\ket{w}\ne0$, every construction has the second vector $\ket{w}/\|\ket{w}\|+O(t)$ up to phase. The spreads of the derivative, covariant and effective-generator bases, and that of the instantaneous basis wherever its Krylov space contains $\ket{\psi(t)}$, for instance when $\ket{\chi}$ is cyclic for $H(t)$ at small $t\ne0$, equal $1-|\ip\chi{\psi(t)}|^2+O(t^6)$, with $1-|\ip\chi{\psi(t)}|^2=\tfrac14\|\ket{w}\|^2t^4+O(t^5)$.

Complex conjugation alone exchanges $\kappa^{\rm cov}$ and $\kappa^{\rm der}$ at fourth order but is no exact symmetry; the exact symmetry combines it with time reversal. For the Hamiltonian $\overline{H(-t)}$ and the preparation $\ket{\bar\chi}$ the solution is $\ket{\overline{\psi(-t)}}$, the jets, derivatives and frozen Hamiltonians are conjugated and reflected in time in the same way, the generator on the principal branch becomes $-\overline{\Omega(-t)}$, and every spread becomes $\cC^X(-t)$. For example, for an anisotropic spin in a field rotating about the $z$ axis, $H(t)=S_z^2+\cos(\nu t)S_x+\sin(\nu t)S_y$, with a preparation real in the eigenbasis of $S_z$, conjugation in that basis reverses the sense of rotation, so reversing the helicity reverses the fourth-order ordering, which also depends on the preparation. For data real in a fixed basis, $\kappa^{\rm cov}=\kappa^{\rm der}$, and the time-reversed Hamiltonian $H(-t)$ changes the sign of every odd-order term of $\cC^{\rm cov}-\cC^{\rm der}$, so a nonzero fifth-order term lets either basis spread less.

A direct example, also valid beyond the cyclic setup above, is a spin-one system with axial anisotropy and a transverse field switched on linearly, $H(t)=D S_z^2+vtS_x$, with $D>0$ and field sweep rate $v$. The anisotropy separates the $m_z=0$ level from $m_z=\pm1$, and the transverse field mixes adjacent spin projections. Prepare the coherent state along $(\sin\theta_0,0,\cos\theta_0)$, with its polarization in the field plane. The anisotropy takes this problem outside the drives linear in the spin, for which all four constructions agree, as shown below. The fourth-order difference vanishes for real data, while the sweep rotates the plane spanned by $\ket{\chi}$ and $H(t)\ket{\chi}$. The resulting fifth-order difference is
\begin{equation}
 \cC^{\rm cov}(t)-\cC^{\rm der}(t)=\frac{v^3}{D}\,\frac{\sin\theta_0\cos^4\theta_0}{2(1+\cos^2\theta_0)^2}\,t^5+O(t^6).
 \label{eq:fifthorder}
\end{equation}

For real data with $\ket{h}\ne0$, Eq.~\eqref{eq:generalfifth} gives the general fifth-order coefficient in $\cC^{\rm cov}-\cC^{\rm der}$. Equation~\eqref{eq:fifthorder} is its spin-one specialization. When $\ket{w}=0$ all four coefficients $\kappa^X$ coincide. If also $(1-P_1)\ddot H(0)\ket{\chi}=0$, so that $H(t)\ket{\chi}$ stays in the plane of $\ket{\chi}$ and $H(0)\ket{\chi}$ through second order, real data with $(1-P_1)H(0)^2\ket{\chi}\ne0$ give $\cC^{\rm cov}-\cC^{\rm der}=-\tfrac1{12}\|(1-P_2)[H(0),\dot H(0)]\ket{\chi}\|^2t^6+O(t^7)$, with $P_2$ the projector onto $\spanop\{\ket{\chi},H(0)\ket{\chi},H(0)^2\ket{\chi}\}$, so the covariant spread is smaller to this order whenever the projected commutator is nonzero. If it vanishes, the sixth-order terms agree. The condition $\ket{w}=0$ alone does not fix the ordering. Appendix~\ref{subsec:higherorders} derives both the fifth- and sixth-order statements.

Two situations make three or all four constructions agree. If $H(t)=\dot\tau(t)H_1$ with $H_1$ constant and a clock $\tau$ with $\tau(0)=0$ and $\dot\tau>0$, all four return the Krylov basis of $H_1$, the effective-generator basis as long as the spectrum of $\tau(t)H_1$ lies in $(-\pi,\pi)$, so that $\Omega(t)=\tau(t)H_1$. Indeed a change of clock, $H_\tau(t)=\dot\tau(t)H(\tau(t))$, maps the derivative basis to itself and the other three bases to their values at the time $\tau(t)$, with $\Jac_\tau(t)=\dot\tau(t)\Jac(\tau(t))$ for the covariant chain, by the Leibniz rule and Fa\`a di Bruno's formula.
For $H(t)=f(t)H_1$ with $f$ real analytic and not identically zero, the accumulated clock $\tau(t)=\int_0^tf(s)\,\dd s$ may also reverse. The covariant flags continue through its isolated stationary points by skipping dependent jets (Sec.~\ref{subsec:selection}), and the derivative basis skips them when $f(0)=0$. The instantaneous chain agrees with them where $f(t)\ne0$, but at a zero of $f$ its raw Krylov space is just $\operatorname{span}\{\ket{\chi}\}$. Assigning the neighbouring limiting basis is an additional convention. Likewise the effective-generator chain agrees where $\tau(t)\ne0$ and the accumulated spectrum lies in $(-\pi,\pi)$, collapses when $\tau(t)=0$, and can change when an eigenvalue of $U(t,0)$ crosses $-1$. Wherever the respective chains agree and contain the state, their spread is the stationary spread at $|\tau(t)|$, since the Jacobi matrix of $(H_1,\ket{\chi})$ is real.

If $H(t)$ is tridiagonal with nonvanishing links in a fixed orthonormal basis whose first vector is $\ket{\chi}$, the covariant, derivative and instantaneous bases all equal that basis up to phases, although $H(t)$ and $H(s)$ need not commute. The effective-generator basis differs in general, because $\Omega(t)$ need not be tridiagonal in that basis. Noncommutation alone therefore does not separate the covariant, derivative and instantaneous bases.
The tridiagonal class is the only one in which the covariant flags stand still. On an interval where the chain of a constant reference $\ket{\chi}$ closes with independent jets, its flags are constant exactly when $H(t)$ is tridiagonal, on a fixed invariant subspace containing $\ket{\chi}$, in a fixed basis that starts at $\ket{\chi}$, because constant spans $\mathcal S^{\rm cov}_m$ give $\partial_t\cD^m\ket{\chi}\in\mathcal S^{\rm cov}_m$, hence $H(t)\mathcal S^{\rm cov}_m\subseteq\mathcal S^{\rm cov}_{m+1}$, and Hermiticity makes the matrix tridiagonal. Such a chain differs from the stationary chains of Proposition~\ref{prop:stationary}, whose constant coefficients are carried by a moving frame. Examples are a spin in a time-dependent field and an oscillator prepared in its ground state and driven linearly in its ladder operators.
For a Hamiltonian linear in a spin, $H(t)=\bm\omega(t)\cdot\bm S$, with a spin-coherent preparation $\ket{\bm n;j}$, $H(t)$ is tridiagonal in the fixed ladder of $\bm n\cdot\bm S$, with links proportional to the component of $\bm\omega(t)$ transverse to $\bm n$ \cite{ChowdhuryMahapatraOptical}. Since $U(t,0)=\ee^{-\ii\bm\beta(t)\cdot\bm S}$, the effective generator $\bm\beta(t)\cdot\bm S$ is tridiagonal in the same ladder while $j|\bm\beta(t)|<\pi$, and all four constructions coincide, up to phases, at readouts where the components of $\bm\omega(t)$ and $\bm\beta(t)$ transverse to $\bm n$ are nonzero, the derivative basis when $\bm\omega(0)$ is not parallel to $\bm n$.

Read in reverse, the drive $\Jac(t)$ in a fixed basis realizes every smooth path of finite Jacobi matrices with positive links as the covariant chain of its first basis vector, the existence half of the correspondence between Jacobi paths and interaction curves (Appendix~\ref{app:geometry}). The constructions differ when the time dependence of $H$ turns the state into directions that the frozen Hamiltonian at the readout does not reach in the same order. Section~\ref{subsec:linearchain} follows this difference to long times under an explicit bounded drive, where the derivative and covariant spreads grow exponentially while the instantaneous and effective-generator constructions stay within three sites (Fig.~\ref{fig:linearchain}).

\section{Lanczos growth from bounded drives}\label{sec:emulation}
For a time-independent Hamiltonian the growth of the Lanczos coefficients is read as dynamical information. For a local operator in a lattice system with bounded finite-range interactions, the growth bounds allow links of order $n$ in more than one spatial dimension and at most order $n/\ln n$ in one spatial dimension, for sequences that vary regularly with $n$. The operator growth hypothesis proposes saturation for generic chaotic dynamics. For the symmetric infinite-temperature spectral measure of a Hermitian operator, regular linear growth $b_n=\alpha n+O(1)$ puts the nearest autocorrelation singularities at imaginary times $\pm\pi/(2\alpha)$. In the setting of that hypothesis $2\alpha$ also bounds the Lyapunov exponent, and at inverse temperature $\beta$ the rate is at most $\pi/\beta$ for the Wightman (symmetrized) thermal inner product $\operatorname{Tr}(\ee^{-\beta H/2}A^\dagger\ee^{-\beta H/2}B)/\operatorname{Tr}\ee^{-\beta H}$ of operators \cite{Parker2019}. Conversely, bounds on the growth of operators in imaginary time bound the growth of the Lanczos coefficients \cite{AvdoshkinDymarsky2020}. This reading has stationary exceptions. Free and rational conformal field theories show linear growth set by the analytic structure of the thermal correlator \cite{DymarskySmolkin2021,AvdoshkinDymarskySmolkin2024}, and in a quadratic resonant-level model suitably chosen couplings give essentially arbitrary Lanczos coefficients, including linear growth without operator growth \cite{Fullgraf2026}. In all these examples the spectrum of the generator is unbounded. A bounded stationary Hamiltonian cannot produce such growth. Its links obey $b_n=\ip{K_n}{HK_{n-1}}\le\|H\|$, and the chain equation $\ii\dot\phi=\Jac\phi$ of Sec.~\ref{subsec:covariantchain} gives
\begin{equation}
 \Bigl|\frac{\dd\cC}{\dd t}\Bigr|
 \le\|\Jac_{\rm off}\|
 \le\inf_{\lambda\in\RR}\|H-\lambda I\|,
 \label{eq:staticbound}
\end{equation}
where $\Jac_{\rm off}$ is the off-diagonal part of the stationary Jacobi matrix and the last bound is half the spectral width. A related limit, $|\dd\cC/\dd t|\le2b_1\Delta\cC$ with $\Delta\cC$ the dispersion of the site index, follows from the Robertson uncertainty relation \cite{Hornedal2022}.\par
For the site index $\widehat n$, the diagonal unitary operator with entries $\ii^n$ maps the current $\ii[\Jac,\widehat n]$, whose expectation is $\dd\cC/\dd t$, onto $\pm\Jac_{\rm off}$. Alternating site signs, represented by $\mathsf S\ket n=(-1)^n\ket n$, give $\Jac_{\rm off}=[(\Jac-\lambda I)-\mathsf S(\Jac-\lambda I)\mathsf S]/2$, so $\|\Jac_{\rm off}\|\le\|\Jac-\lambda I\|\le\|H-\lambda I\|$, since the Jacobi matrix represents $H$ on its cyclic subspace. On an infinite chain the clipped site index $\min(\widehat n,m)$ restricts the current to the compression onto sites $0,\ldots,m$, the matrix $\Jac$ cut down to these sites, with the same norm bound. Integration and monotone convergence bound the spread from site zero by $t$ times half the spectral width. In particular, for the effective-generator basis of Sec.~\ref{subsec:fourconstructions}, the Hermitian generator $\Omega(t)$ has spectrum inside $(-\pi,\pi]$ of half-width at most $\pi$, and $\ket{\psi(t)}=\ee^{-\ii\Omega(t)}\ket{\chi}$ corresponds to unit auxiliary time, so $\cC^{\rm eff}(t)\le\pi$ in every dimension, and the same cap holds for any logarithm of $U(t,0)$ whose spectrum lies in an interval of length $2\pi$.\par A driven covariant chain is free of both restrictions in this form, $b_n\le\|H\|$ and the bound on $\dd\cC/\dd t$, because its flag, the nested spans of its first sites, moves. The Robertson relation bounds $|\dd\cC/\dd t|$ by twice the product of the dispersions of $\Jac(t)$ and of the site index in the amplitudes, a bound of the form derived for Lie-algebraic drives in Ref.~\cite{Grabarits2026}, where the dispersion of $\Jac(t)$ is limited neither by $b_1$ nor by $\|H\|$. The current bound by $\|\Jac_{\rm off}(t)\|$ still applies when that norm is integrable, and Eqs.~\eqref{eq:depthspeed} and~\eqref{eq:orderedproduct} constrain propagation through individual links. Under a drive the links can also grow through the motion of the flag while $\|H(t)\|$ stays bounded. The chain is the osculating flag of the interaction curve of the reference (Sec.~\ref{subsec:selection}), and the next proposition shows that, once spatial locality is dropped, every stationary orbit is the interaction curve of a bounded drive of rank at most two. The mechanism is a rotation. To carry a fixed vector along a prescribed curve, a rotation in the plane of the vector and its velocity suffices at each instant, and the inverse of this transport makes the prescribed curve the interaction curve of the fixed reference. Analyticity then bounds link growth and depth from above (Secs.~\ref{subsec:analyticcontrol}--\ref{subsec:linearchain}), and a grading of the Hilbert space bounds depth from below (Sec.~\ref{subsec:general}).

\subsection{Every stationary chain realized by a bounded drive}\label{subsec:emulationtheorem}

Two questions decide whether link growth under a drive says anything about the drive itself. Given a stationary orbit $\ee^{\ii Lt}\ket{O}$, which bounded time-dependent Hamiltonians have it as the interaction curve of a constant reference, and what is their covariant chain? Part~(a) of the next proposition shows that the chain is the stationary chain of $(L,\ket{O})$ for every such Hamiltonian, so the Lanczos coefficients record the interaction curve and nothing else about the drive. Part~(b) builds the realization of least norm, a rotation of rank two whose norm equals the first link, so that links of any growth need no large Hamiltonian. Part~(a) is the stationary case of Proposition~\ref{prop:stationary} carried to infinite dimension and read in the interaction picture, and the weight of the proposition lies in part~(b), whose least-norm drive is the counterdiabatic term that carries the curve along itself.

\begin{proposition}[Stationary interaction curves and their minimal drives]\label{prop:emulation}
Let $L$ be self-adjoint on a Hilbert space $\HH$, finite or infinite dimensional, and let $\ket{O}$ be a unit vector in the domain of every power of $L$, with Krylov basis $\ket{K^{(L)}_0}=\ket{O},\ket{K^{(L)}_1},\dots$ and Lanczos coefficients $a_n,b_n$. Drives are strongly continuous families of bounded self-adjoint operators.
\begin{enumerate}[label=(\alph*),leftmargin=*]
\item Let $H(t)$ be a bounded drive and $\ket{\eta(t)}$ a reference trajectory whose interaction curve is the stationary orbit, $\ket{\xi(t)}=U(0,t)\ket{\eta(t)}=\ee^{\ii Lt}\ket{O}$. Then the covariant chain is $\ket{K_n(t)}=U(t,0)\ee^{\ii Lt}\ket{K^{(L)}_n}$ at every time, its Lanczos coefficients are the constants $a_n,b_n$, and the amplitudes of $\ket{\psi(t)}=U(t,0)\ket{O}$ on it are the stationary amplitudes $\ip{K^{(L)}_n}{\ee^{-\ii Lt}O}$. The state lies in the closed span of the chain whenever the vectors $L^j\ket{O}$, $j\ge0$, span a dense subspace of the cyclic subspace of $\ket{O}$, the closed span of the vectors $\ee^{-\ii Lt}\ket{O}$ over all real $t$. This is the case when the chain terminates and whenever $\sum_n1/b_n=\infty$.
\item Suppose $a_0=\ip O{LO}=0$, so that $b_1=\|L\ket{O}\|$, and $b_1>0$. Put $\cA(t)=\ket{\dot\xi}\bra{\xi}-\ket{\xi}\bra{\dot\xi}$, let $\Xi(t)$ solve $\dot\Xi=\cA\Xi$ with $\Xi(0)=I$, and set $H(t)=-\ii\,\Xi(t)^\dagger\cA(t)\Xi(t)$. Then $H(t)$ is a drive of rank two and constant norm $\|H(t)\|=b_1$, its propagator is $U(t,0)=\Xi(t)^\dagger$, and the interaction curve of the constant reference $\ket{O}$ is $\ket{\xi(t)}$. Every drive that has $\ket{\xi}$ as the interaction curve of $\ket{O}$ satisfies $\|H(t)\|\ge\|H(t)\ket{O}\|=b_1$.
\end{enumerate}
\end{proposition}
\begin{proof}
(a) For a bounded strongly continuous drive the propagator is strongly differentiable, and $\frac{\dd}{\dd t}[U(0,t)\ket{f}]=\ii U(0,t)\cD\ket{f}$ for every differentiable vector-valued function $\ket{f}$. Since $\ket{\eta(t)}=U(t,0)\ee^{\ii Lt}\ket{O}$, induction gives $\cD^n\ket{\eta}=U(t,0)\ee^{\ii Lt}L^n\ket{O}$, which is differentiable because $L^n\ket{O}$ lies in the domain of $L$ and the unitary group preserves the domains of the powers of $L$. Equivalently, ${U(0,t)\cD^n\ket{\eta}=(-\ii\frac{\dd}{\dd t})^n\ket{\xi}}$. Ordered orthonormalization commutes with the unitary operator $U(t,0)\ee^{\ii Lt}$, which gives $\ket{K_n(t)}$ and the constant coefficients, and $\ip{K_n(t)}{\psi(t)}=\ip{\ee^{\ii Lt}K^{(L)}_n}{O}=\ip{K^{(L)}_n}{\ee^{-\ii Lt}O}$. The vector $\ee^{-\ii Lt}\ket{O}$ lies in the cyclic subspace of $\ket{O}$, which is the closed span of the $\ket{K^{(L)}_n}$ under the density hypothesis. A terminating chain spans a finite-dimensional invariant subspace, and the condition $\sum_n1/b_n=\infty$ makes the moment problem of the spectral measure of $\ket{O}$ determinate, so that the measure is fixed by its moments, which implies the density \cite{Simon1998}.

(b) Since $\ip{\xi}{\dot\xi}=\ii\ip{O}{LO}=0$ and $\|\ket{\xi}\|=1$, $\cA\ket{\xi}=\ket{\dot\xi}$, so the curve and $\Xi(t)\ket{O}$ solve the same linear equation with the same initial value, and $\Xi(t)\ket{O}=\ket{\xi(t)}$. The operator $\cA(t)$ is anti-Hermitian, of rank two and norm continuous, and it acts in the plane of $\ket{\xi}$ and $\ket{\dot\xi}$ as a rotation generator with eigenvalues $\pm\ii\|\ket{\dot\xi}\|=\pm\ii\|L\ket{O}\|$, so $\|H(t)\|=\|\cA(t)\|=b_1$. From $\dot\Xi=\cA\Xi$, $\ii\frac{\dd}{\dd t}\Xi^\dagger=-\ii\Xi^\dagger\cA=H\Xi^\dagger$, hence $U(t,0)=\Xi(t)^\dagger$ and $U(0,t)\ket{O}=\Xi(t)\ket{O}=\ket{\xi(t)}$. For any drive with this interaction curve, $\ket{\dot\xi}=\ii U(0,t)H(t)\ket{O}$, so $\|H(t)\ket{O}\|=\|\ket{\dot\xi}\|=b_1$.
\end{proof}
Applying (b) to $L-a_0$ realizes the sequence $(a_n-a_0,b_n)$, and the reference $\ee^{\ii a_0t}\ket{O}$, constant up to a phase that changes no probability, restores the shift. Every stationary Lanczos sequence is therefore, up to a common shift of its diagonal coefficients, the covariant chain of a constant reference under a drive of rank at most two whose norm equals its first link. No drive does better with a constant reference $\ket{\chi}$, since $\|H(t)\|\ge\|H(t)\ket{\chi}\|=(a_0^2+b_1^2)^{1/2}\ge b_1(t)$, and a sequence with $a_0\ne0$ needs the norm $(a_0^2+b_1^2)^{1/2}$ at least. The drive of part~(b), with eigenvalues $\pm b_1$ in its plane, minimizes every unitarily invariant norm at once (Appendix~\ref{app:geometry}), whereas rank one cannot realize the exact horizontal orbit, one with $\ip\xi{\dot\xi}=0$, that is $a_0=0$. Indeed a rank-one Hermitian operator with zero expectation in the reference also annihilates that reference. If only the ray of $\ket{\xi}$ must be followed, its phase being free, the least rank-one norm is $2b_1$, since the variance of a rank-one drive is at most one quarter of its squared norm. For a horizontal lift with $b_1>0$, set $\ket{e}=-\ii\ket{\dot\xi}/b_1$. The Hermitian operator $G_{\xi,1}=b_1(\ket{\xi}+\ket{e})(\bra{\xi}+\bra{e})$ has norm $2b_1$ and obeys $\ii G_{\xi,1}\ket{\xi}=\ket{\dot\xi}+\ii b_1\ket{\xi}$. Its transport therefore follows the required ray, and the inverse transport gives the drive as in part~(b).

The spectral-norm lower bound for a specified stationary orbit with $a_0\ne0$ is attained as well. With $\ket{\xi(t)}=\ee^{\ii Lt}\ket{O}$ and $b_1>0$, put $\ket{e(t)}=(-\ii\ket{\dot\xi}-a_0\ket{\xi})/b_1$. The vectors $\ket{\xi},\ket{e}$ are orthonormal, and the Hermitian operator
\begin{equation}
 G_\xi(t)=a_0\bigl(\ket{\xi}\bra{\xi}-\ket{e}\bra{e}\bigr)+b_1\bigl(\ket{e}\bra{\xi}+\ket{\xi}\bra{e}\bigr)
 \label{eq:exactphasegenerator}
\end{equation}
has $G_\xi\ket{\xi}=-\ii\ket{\dot\xi}$ and matrix $\left(\begin{smallmatrix}a_0&b_1\\b_1&-a_0\end{smallmatrix}\right)$ on their plane. Solving $\dot\Xi=\ii G_\xi\Xi$, $\Xi(0)=I$, gives $\Xi\ket{O}=\ket{\xi}$, so $H=\Xi^\dagger G_\xi\Xi$ realizes the exact orbit with a constant reference and the minimum norm $(a_0^2+b_1^2)^{1/2}$. It realizes the original diagonal coefficients without rephasing. For $b_1=0$ the orbit is one ray and $H=a_0\ket{O}\bra{O}$ suffices. The simultaneous minimum for every unitarily invariant norm above concerns the horizontal case $a_0=0$. When $a_0\ne0$, different norms need not prefer the same completion, the choice of $H(t)$ beyond its prescribed action on the reference.

Since $\cA=[\partial_t(\ket{\xi}\bra{\xi}),\ket{\xi}\bra{\xi}]$, $\ii\cA$ is the counterdiabatic term of the curve $\ket{\xi}$ in transitionless driving \cite{DemirplakRice2003,Berry2009}, which carries $\ket{\xi}$ along itself, and for a horizontal curve it is the Hermitian rank-two generator that follows the curve at the least spectral norm \cite{Uzdin2012}. Part~(b) uses it in inverse transport, $H(t)=\Xi(t)^\dagger(-\ii\cA)\Xi(t)$, which makes that curve the interaction curve of a constant reference and thereby realizes its full covariant chain at the least drive norm, $b_1$.

For the realization of part~(b), whose orbit is horizontal, that is, has $\ip\xi{\dot\xi}=0$ and so no phase velocity along the curve, $\Xi(t)$ is the parallel transport of the Levi-Civita connection of the Fubini--Study metric along the ray of $\ket{\xi}$. The Hamiltonian of this realization is $H(t)=\ii(\ket{O}\bra{u}-\ket{u}\bra{O})$ with $\ket{u}=\Xi^\dagger\ket{\dot\xi}$ the velocity of the ray carried back to $\ket{O}$, which is why $H$ has rank two and norm $b_1$. It is constant exactly when $b_1$ is constant and the ray is a geodesic in the ambient projective Hilbert space, and in general $\|\dot H\|^2=\dot b_1^2+b_1^2[(a_1-a_0)^2+b_2^2]$ (Eq.~\eqref{eq:Grate} of Appendix~\ref{app:geometry}), so the minimal drive pays for the curvature of the ray. In the laboratory frame $H(t)$ acts in the plane of $\ket{O}$ and $H(t)\ket{O}$, the image of the plane of $\ket{\xi}$ and $\ket{\dot\xi}$ under $\Xi(t)^\dagger$, and its norm $b_1$ is the Fubini--Study speed of $\ket{\xi}$.

For the stationary orbit the transport is known in closed form. Let $V$ be a bounded Hermitian operator with $V\ket{O}=L\ket{O}$, either $V=b_1\bigl(\ket{K^{(L)}_1}\bra{O}+\ket{O}\bra{K^{(L)}_1}\bigr)$ when $a_0=0$ or $V=G_\xi(0)$ of Eq.~\eqref{eq:exactphasegenerator} in general, and let $L_\perp=L-V$, self-adjoint on the domain of $L$, so that $L_\perp\ket{O}=0$. Then
\begin{equation}
 U(t,0)=\ee^{\ii L_\perp t}\ee^{-\ii Lt},\qquad H(t)=\ee^{\ii L_\perp t}\,V\,\ee^{-\ii L_\perp t},\qquad \ket{K_n(t)}=\ee^{\ii L_\perp t}\ket{K^{(L)}_n},
 \label{eq:closedformdrive}
\end{equation}
because $\ii\partial_tU=\ee^{\ii L_\perp t}(L-L_\perp)\ee^{-\ii Lt}=HU$ and $U(0,t)\ket{O}=\ee^{\ii Lt}\ket{O}$, and these are the drives of part~(b) and of Eq.~\eqref{eq:exactphasegenerator}. The minimal drive is $V$, which acts in the plane of the reference and the first Krylov vector, taken in the interaction picture of the remainder $L_\perp$, and the driven problem is the stationary one seen from the frame that rotates with the part of $L$ that annihilates the reference. When $a_0=0$, $L_\perp$ is the compression $(1-\ket{O}\bra{O})L(1-\ket{O}\bra{O})$, which acts on $\ket{K^{(L)}_1},\ket{K^{(L)}_2},\dots$ as the Jacobi matrix with the first site removed, with diagonal coefficients $a_1,a_2,\dots$ and links $b_2,b_3,\dots$. Since $L_\perp\ket{O}=0$, the $k$-fold commutator of $L_\perp$ with $V$ is $b_1\bigl(\ket{w}\bra{O}+(-1)^k\ket{O}\bra{w}\bigr)$ with $\ket{w}=L_\perp^k\ket{K^{(L)}_1}$ orthogonal to $\ket{O}$, so that
\begin{equation}
 \Bigl\|\frac{\dd^kH}{\dd t^k}\Bigr\|=b_1\,\bigl\|L_\perp^k\ket{K^{(L)}_1}\bigr\|,\qquad k\ge0,\quad a_0=0,
 \label{eq:drivederivatives}
\end{equation}
which is $b_1$ times the square root of the moment of order $2k$ of that stripped chain. At $k=1$ this is Eq.~\eqref{eq:Grate} at constant $b_1$. Since $\ip{K^{(L)}_{k+1}}{L_\perp^kK^{(L)}_1}=b_2\cdots b_{k+1}$, Eq.~\eqref{eq:drivederivatives} gives $\|H^{(k)}(t)\|\ge b_1\cdots b_{k+1}$ for $a_0=0$. The drive norm therefore fixes the first link, and the derivative norms control these deeper products in this realization. For $a_0\ne0$ the norm is $(a_0^2+b_1^2)^{1/2}$ and the derivatives acquire terms in $a_0$. The drive is analytic in time exactly when $\ket{K^{(L)}_1}$ is an analytic vector of $L_\perp$. For $a_0=0$ the splitting $L=L_\perp+V$ is that of the memory-function formalism \cite{Mori1965,Linz2025}.\footnote{In that formalism, for $a_0=0$, the return amplitude $\phi_0(t)=\ip O{\ee^{-\ii Lt}O}$ obeys $\dot\phi_0(t)=-b_1^2\int_0^t\ip{K^{(L)}_1}{\ee^{-\ii L_\perp(t-s)}K^{(L)}_1}\phi_0(s)\,\dd s$, whose kernel is the first memory function.} Equation~\eqref{eq:closedformdrive} reads the coupling $V$ of this interaction picture as a drive, whose covariant chain from the constant reference $\ket{O}$ is the chain of $L$.

For a constant reference the norm of a drive thus bounds only the speed $b_1$ of the interaction curve, attained in part~(b) with $\ket{O}$ an equal superposition of the two eigenvectors of $H(t)$ so that the energy uncertainty $b_1$ is half its spectral width. The higher links measure how fast the derivative subspaces turn, Eq.~\eqref{eq:linkspeed}, unrestricted by $\|H\|$. For $b_1=0$ the horizontal sequence has one site, realized by $H=0$. The drive exists for all real $t$, since $\cA$ is norm continuous with norm $b_1$, and it is real analytic when $\ket{O}$ is an analytic vector of $L$, that is, when $\sum_n\|L^n\ket{O}\|s^n/n!<\infty$ for some $s>0$. The input pair $(L,O)$ may also be a Liouvillian and an operator in a Hilbert space of operators, whenever the trace inner product and the stated domain hypotheses are defined. Its Lanczos sequence is then among the sequences realized as abstract Hilbert-space dynamics, though the rank-two output need not be a commutator superoperator $[h(t),\cdot\,]$ and carries no spatial locality. Covariant Lanczos data alone therefore do not identify the drive, and a realization within local many-body operator dynamics needs those additional constraints.

Conjugation by $U(t,0)$ is generated by $[H(t),\cdot\,]$. The covariant derivative $\cD=[H(t),\cdot\,]-\ii\partial_t$ acts on operator-valued functions of time. The interaction curve of a constant operator reference $O$ is $U(s,0)^\dagger OU(s,0)$. Its osculating flag at $s=t$ is the covariant flag in the interaction picture. In that picture the operator whose spread is measured is the fixed $O$. Conjugating both by $U(t,0)$ gives the laboratory flag and the evolved operator $U(t,0)OU(t,0)^\dagger$ with the same site probabilities.
\par The least-norm statement needs the constant reference. For a moving reference, Eq.~\eqref{eq:firstlink} gives $b_1\le\|H(t)\|+\|(1-P_0)\ket{\dot\eta(t)}\|$, and part (a) with $H\equiv0$ and $\ket{\eta(t)}=\ee^{\ii Lt}\ket{O}$ gives the same chain and the same spread for a state that does not move, all of the motion being in the reference. Stationarity enters part~(b) only through the constant norm, and the construction extends to every covariant chain. By Sec.~\ref{subsec:selection} the chain is $\ket{K_n(t)}=U(t,0)\ket{\widetilde K_n(t)}$, with $\widetilde K(t)$ the ordered orthonormalization of $\ket{\xi(t)},-\ii\ket{\dot\xi(t)},(-\ii)^2\ket{\ddot\xi(t)},\dots$, so its Jacobi matrix is the connection $-\ii\widetilde K^\dagger\dot{\widetilde K}$ and the amplitudes of $\ket{\psi(t)}$ are $\ip{\widetilde K_n(t)}{\xi(0)}$, both determined by the interaction curve. A phase that makes $\ket{\xi}$ orthogonal to its velocity shifts every $a_n$ by one function of time and changes no probability. Part~(b) applied to the rephased curve gives, for every $H(t)$ and reference, a drive of rank at most two whose norm at each time is $b_1(t)$ and whose constant reference has the same chain up to that shift and the same spread. With the tridiagonal realization of Sec.~\ref{subsec:fourconstructions}, every smooth path of finite Jacobi matrices with positive links is thus the covariant chain of a rank-two drive whose norm at each time is its first link, for the reference $\ee^{\ii\int_0^ta_0}\ket{O}$, constant up to phase.

\subsection{Analyticity in complex time and link growth}\label{subsec:analyticcontrol}
The realization separates a real-time norm constraint from control of higher derivatives. Analyticity of the drive is not needed for the realization. When $\ket{O}$ lies in the domain of every power of $L$ but outside its analytic vectors, part (b) gives a bounded smooth drive whose diagonal and off-diagonal coefficients cannot both be $O(n)$, since $|a_n|\le C(n+1)$ and $b_n\le Cn$ would give $\|L^n\ket{O}\|\le(3C)^nn!$ and make $\ket{O}$ analytic. Analyticity controls the growth. The recurrence~\eqref{eq:drivenrec} makes $b_1\cdots b_n$ the coefficient of $\ket{K_n}$ in $\cD^n\ket{\eta}$, and $U(0,t)\cD^n\ket{\eta}=(-\ii\frac{\dd}{\dd t})^n\ket{\xi}$ for every $H(t)$ and reference. If the interaction curve continues analytically to a disk $|s-t|\le\rho$, Cauchy's estimate gives
\begin{equation}
 b_1(t)\cdots b_n(t)\le\|\cD^n\ket{\eta(t)}\|=\|\ket{\xi^{(n)}(t)}\|\le\frac{n!}{\rho^n}\max_{|s-t|=\rho}\|\ket{\xi(s)}\|.
 \label{eq:analyticbound}
\end{equation}
For a constant reference and a drive with a uniformly bounded holomorphic continuation to the strip $|\Imm s|\le\rho$, the propagator continues to the strip with $\|U(0,s)\|\le\exp\bigl(\rho\sup_{|\Imm s'|\le\rho}\|H(s')\|\bigr)$, which bounds the maximum.

The disk is one choice of domain, and the estimate becomes sharp when the domain is adapted to the curve. Let $\mathcal G$ be a proper simply connected domain of the complex plane that contains $t$, on which $\ket{\xi}$ is holomorphic and bounded. Let $\Phi$ map the unit disk holomorphically and one-to-one onto $\mathcal G$ with $\Phi(0)=t$.\footnote{Such a map is called conformal because it preserves angles in the complex time plane. The term is unrelated to conformal field theory.} Call $R_{\mathcal G}(t)=|\Phi'(0)|$ the conformal radius of $\mathcal G$ at $t$, which is the radius when $\mathcal G$ is a disk centred at $t$. For a unit vector $\ket{y}$ orthogonal to $\ket{\xi(t)},\ket{\dot\xi(t)},\dots,\ket{\xi^{(n-1)}(t)}$, the function $w\mapsto\ip y{\xi(\Phi(w))}$ is holomorphic on the unit disk, bounded by $\sup_{\mathcal G}\|\ket{\xi}\|$, and vanishes to order $n$ at $w=0$. Its coefficient of $w^n$, which is $\ip y{\xi^{(n)}(t)}\,\Phi'(0)^n/n!$, therefore has modulus at most that supremum, and the supremum over $\ket{y}$ gives
\begin{equation}
 b_1(t)\cdots b_n(t)\le\frac{n!}{R_{\mathcal G}(t)^n}\,\sup_{\mathcal G}\|\ket{\xi}\| .
 \label{eq:conformalbound}
\end{equation}
A disk of radius $\rho$ about the readout has $R_{\mathcal G}=\rho$, a half-plane whose edge lies at the distance $d$ from the readout has $R_{\mathcal G}=2d$, and a strip whose edges lie at the distances $d$ and $d'$ on either side has $R_{\mathcal G}=\tfrac2\pi(d+d')\sin[\pi d/(d+d')]$, which is $4r/\pi$ for the strip $|\Imm(s-t)|<r$. Applied to the images of the disks $|w|<1-\varepsilon$, on which $\ket{\xi}$ is bounded, Eq.~\eqref{eq:conformalbound} gives
\begin{equation}
 \limsup_{n\to\infty}\Bigl(\frac{b_1(t)\cdots b_n(t)}{n!}\Bigr)^{1/n}\le\frac1{R_{\mathcal G}(t)}
 \label{eq:conformalrate}
\end{equation}
for every infinite chain and every proper simply connected domain $\mathcal G$ containing $t$ on which $\ket{\xi}$ is holomorphic, bounded or not, and the left-hand side vanishes when $\ket{\xi}$ is entire. The linear chain attains this bound. It has $b_1\cdots b_n/n!=R^{-n}$, its orbit continues to the strip $|\Imm s|<\pi R/4$ and no further (Appendix~\ref{app:hardy}). The conformal radius of that strip is exactly $R$, whereas the largest disk inside it has the radius $\pi R/4$, for which Eq.~\eqref{eq:analyticbound} allows the larger rate $4/(\pi R)$.\footnote{Equation~\eqref{eq:conformalrate} holds for every simply connected subdomain of $\mathcal G$ that contains $t$, with the conformal radius of the subdomain, which is no larger than that of $\mathcal G$. Partial knowledge of the domain of holomorphy of $\ket{\xi}$ therefore already bounds the rate, as the disk does here.}

Equations~\eqref{eq:analyticbound} and~\eqref{eq:conformalrate} are one direction of the driven form of the relation between link growth and complex-time singularities recalled at the start of this section, with the return kernel continued to a pair of conjugate complex times, $\|\ket{\xi(s)}\|^2=\cK(\bar s,s)$, in the role of the return amplitude. For a stationary orbit $\|\ket{\xi(t+\ii y)}\|^2=\bra O\ee^{-2yL}\ket O=\int\ee^{-2yE}\,\dd\mu(E)$, with $\mu$ the spectral measure of $L$ at $\ket{O}$, is the return amplitude at the imaginary time $-2\ii y$. If the integral is finite on an open interval of $y$ containing zero, the interior of its convergence set gives the maximal horizontal strip of holomorphy of the orbit, possibly a half-plane or the whole plane. Its finite edges correspond to imaginary-time singularities of the return amplitude, reflected and halved. The integral can still converge at an edge. For the symmetric linear chain of Appendix~\ref{app:hardy} this gives $|\Imm s|<\pi R/4$. The diagonal data matter for a general state, and they enter through the position of the real axis in that domain. For example, the normalized measure $\alpha^{-1}\ee^{-E/\alpha}\dd E$ on $E\ge0$ has Laguerre links $b_n=\alpha n$ and diagonals $a_n=\alpha(2n+1)$. Its return amplitude $(1+\ii\alpha t)^{-1}$ has a single pole at $t=\ii/\alpha$, its orbit is holomorphic on the half-plane $\Imm s>-1/(2\alpha)$, of conformal radius $1/\alpha$ at every real point, and Eq.~\eqref{eq:conformalrate} is again an equality. \par The same holds for the chains with $a_n=\gamma(n+\nu/2)$ and $b_n=\alpha\sqrt{n(n+\nu-1)}$, where $\nu>0$ and $|\gamma|<2\alpha$, whose spectral measure is the Meixner--Pollaczek weight \cite{KoekoekLeskySwarttouw2010}. With $\cos\varphi=-\gamma/(2\alpha)$, $0<\varphi<\pi$, and $c=(4\alpha^2-\gamma^2)^{1/2}$, the orbit has $\|\ket{\xi(t+\ii y)}\|^2=[\sin\varphi/\sin(\varphi-cy)]^{\nu}$, so it is holomorphic exactly on the strip $-(\pi-\varphi)/c<\Imm s<\varphi/c$, of width $\pi/c$, whose conformal radius at a real point is $(2/c)\sin\varphi=1/\alpha$. As the real axis is moved across the strip these coefficients follow the Toda flow of the Lanczos coefficients in imaginary time, with this norm as its first tau function, and for that solution the two slopes were related to the position of the singularity of the return amplitude \cite{DymarskyGorsky2020}. In all these chains the growth rate $\alpha$ of the links is the inverse conformal radius of the domain of the orbit, and the diagonal slope $\gamma$ fixes where the real axis lies in that domain. The equality does not rest on solvable chains. For the measure with density $r\,\ee^{-2r|E|}$, whose orbit is holomorphic exactly on $|\Imm s|<r$, the theorem that settled Freud's conjecture on the recurrence coefficients of exponential weights gives $b_n/n\to\pi/(4r)$ \cite{LubinskyMhaskarSaff1988}, the inverse conformal radius of that strip.

Two readings tie the estimate to depth and to temperature. For a time-independent Hamiltonian and a constant reference the propagation bound~\eqref{eq:orderedproduct} limits the part of the state beyond depth $n-1$ to the norm $(t/\tau_n)^n$, with $\tau_n=(n!/b_1\cdots b_n)^{1/n}$ the characteristic time to reach depth $n$ \cite{MartinezAzcona2026}. For a normalized reference Eq.~\eqref{eq:conformalbound} reads $\tau_n\ge R_{\mathcal G}(t)\,(\sup_{\mathcal G}\|\ket{\xi}\|)^{-1/n}$, so $\liminf_{n\to\infty}\tau_n\ge R_{\mathcal G}(t)$. The second reading concerns a nonzero bounded operator $O$ in the thermal state of a time-independent Hamiltonian $H$ at inverse temperature $\beta$, for which $\operatorname{Tr}\ee^{-\beta H}$ is finite, with the thermal inner product recalled at the start of this section and the orbit $\xi(s)=\ee^{\ii sH}O\,\ee^{-\ii sH}$. At $s=t+\ii y$ its squared norm is $\operatorname{Tr}\bigl(\ee^{-(\beta/2-2y)H}O_t^\dagger\,\ee^{-(\beta/2+2y)H}O_t\bigr)/\operatorname{Tr}\ee^{-\beta H}$, with $O_t$ the Heisenberg operator at the real time $t$, and for $|y|\le\beta/4$ H\"older's inequality for traces bounds it by the square of the operator norm $\|O\|_{\rm op}$. The matrix elements of the orbit between eigenvectors of $H$ are entire functions of $s$, so with this uniform bound the orbit is a holomorphic vector-valued function on the open strip. The strip $|\Imm s|<\beta/4$ has the conformal radius $\beta/\pi$, so Eq.~\eqref{eq:conformalbound} gives
\begin{equation}
 b_1\cdots b_n\le n!\,\Bigl(\frac\pi\beta\Bigr)^n\,\frac{\|O\|_{\rm op}}{\ip OO^{1/2}}
 \label{eq:thermalbound}
\end{equation}
for every $n$. Thus the geometric mean divided by $n$ has upper limit at most $\pi/(\ee\beta)$, without any regularity assumption. If $b_n/n\to\alpha>0$, Stirling's formula gives $\alpha\le\pi/\beta$. The relation $\lambda_L\le2\alpha$ recalled at the start of this section, between the out-of-time-ordered Lyapunov exponent $\lambda_L$ and the linear Lanczos slope, is proved at infinite temperature in the setting of the operator growth hypothesis and conjectured at finite temperature, where it was noted to imply the chaos bound $\lambda_L\le2\pi/\beta$ of Maldacena, Shenker and Stanford \cite{MaldacenaShenkerStanford2016}. The estimate above gives the step $\alpha\le\pi/\beta$ of that implication without any smoothness assumption on the links. The trace estimate above assumes $\operatorname{Tr}\ee^{-\beta H}<\infty$. For an infinite-volume thermal state that obeys the Kubo--Martin--Schwinger condition, the modular operator of the state takes the place of $\ee^{-\beta H}$. Hadamard's three-lines theorem, which bounds a holomorphic function on a strip by its bounds on the two edges, then bounds the orbit by $\|O\|_{\rm op}$ on the same strip $|\Imm s|<\beta/4$, and Eq.~\eqref{eq:thermalbound} follows unchanged. It is an instance of the principle recalled at the start of this section, that a bound on growth in imaginary time bounds the links, with H\"older's inequality as the bound in imaginary time. The factor $\pi/4$ of the finite-frequency bound~\eqref{eq:frequencycontrol} below has the same origin, the conformal radius of a strip.

Conversely, a complex-time singularity at finite distance from the readout does not by itself force growth of the links. A term proportional to the identity multiplies $\ket{\xi}$ by a scalar factor and changes no subspace or link, a term of $H(t)$ on an invariant block orthogonal to the reference is invisible to the chain, and the maximum in Eqs.~\eqref{eq:analyticbound} and~\eqref{eq:conformalbound} may be taken of $f(s)\ket{\xi(s)}$ for any $f$ holomorphic on the domain with $f(t)=1$, since $f$ changes each Taylor coefficient of $\ket{\xi}$ only by earlier ones.

Where the propagator continues holomorphically and invertibly, a singularity of the reference limits the analytic continuation of the interaction curve. For an eigenvector reference such a singularity can arise from a complex degeneracy, a level crossing at complex time, even when $H(t)$ is entire. For a slow analytic two-level sweep with an isolated dominant complex crossing and asymptotic preparation and readout away from it, the imaginary part of the gap integral controls the exponentially small transition probability through the Dykhne--Davis--Pechukas exponent \cite{Dykhne1962,DavisPechukas1976}. Abrupt ends at finite times can contribute algebraic terms. Equation~\eqref{eq:analyticbound} concerns a different use of complex analyticity, through the distance from the readout.

The Cauchy--Hadamard formula makes the radius of convergence $\rho_\xi(t)$ of the Taylor series of $\ket{\xi}$ at $t$ a functional of the return kernel of Sec.~\ref{subsec:kernel},
\begin{equation}
 \frac1{\rho_\xi(t)}=\limsup_n\left(\frac{M_{nn}(t)^{1/2}}{n!}\right)^{1/n}.
 \label{eq:kernelradius}
\end{equation}
Here $M_{nn}=\|\ket{\xi^{(n)}(t)}\|^2$. The inequality $b_1\cdots b_n\le M_{nn}^{1/2}$ lets the links bound $\rho_\xi(t)$ from above only. Since $(n!)^{1/n}\sim n/\ee$, a constant reference under an entire drive, such as a polynomial in time or a finite Fourier series, has $(b_1\cdots b_n)^{1/n}=o(n)$, so its links cannot grow asymptotically as $b_n\sim\alpha n$ with $\alpha>0$. This product constraint does not bound each coefficient separately.

\subsection{Bandwidth, link growth and propagation to depth}\label{subsec:drivebandwidth}
For an entire drive, the time profile of $H(t)$ turns the complex-time constraint of Sec.~\ref{subsec:analyticcontrol} into explicit link-product bounds without solving the propagator. Fix a real readout $t$ and a constant normalized reference. Assume that $H$ is entire with bounded operator coefficients. Propagating along each radius $t+s\ee^{\ii\theta}$ from $t$ gives
\begin{equation}
 \bigl[b_1(t)\cdots b_n(t)\bigr]^{1/n}
 \le \frac{(n!)^{1/n}}{r}
 \exp\!\left[\frac1n\int_0^r
       \sup_\theta\|H(t+s\ee^{\ii\theta})\|\,\dd s\right],\qquad r>0.
 \label{eq:controlenvelope}
\end{equation}
The integral bounds the logarithm of the maximum in Eq.~\eqref{eq:analyticbound}, and along each radius the bounded-operator evolution obeys the corresponding norm inequality. For a polynomial $H(t+z)=\sum_{j=0}^dH_j(t)z^j$ of degree $d\ge1$, that integral is at most $\sum_j\|H_j(t)\|r^{j+1}/(j+1)$. Choosing $r=(n/\|H_d\|)^{1/(d+1)}$ and using Stirling's formula gives
\begin{equation}
 \bigl[b_1\cdots b_n\bigr]^{1/n}
 \le \left(\frac{\|H_d\|}{\ee^d}\right)^{1/(d+1)}
 n^{d/(d+1)}[1+o(1)].
 \label{eq:polynomialcontrol}
\end{equation}
In particular, a Hamiltonian linear in time has a geometric-mean envelope of order $\sqrt n$ at a constant reference. The next example attains the order $n^{d/(d+1)}$ for every degree $d$, and with it the order $\sqrt n$ at $d=1$. Let $H(t)=H_0+H_dt^d$ with commuting coefficients whose joint spectral measure in the reference is uniform on the square $[-1,1]^2$. Its jets $\cD^n\ket{\chi}$ at $t=0$ are polynomials in the spectral variables $x$ of $H_0$ and $y$ of $H_d$, the jet of order $n=(d+1)k$ contains the power $y^k$ with a coefficient of modulus $n!/[k!(d+1)^k]$, and every earlier jet has a lower power of $y$. Because $b_1\cdots b_n$ is the distance of this jet from the span of the earlier ones, all of lower degree in $y$, it is at least this coefficient times the least norm of a monic polynomial of degree $k$ in $y$ for the uniform measure on $[-1,1]$, the marginal of the joint measure in $y$. The Legendre polynomials are the orthogonal polynomials of that measure, so the least norm is $2^k(k!)^2/[(2k)!\sqrt{2k+1}]$, that of the monic Legendre polynomial of degree $k$. Along this sequence of orders the geometric mean of the first $n$ links is at least $2^{-1/(d+1)}$ times the right-hand side of Eq.~\eqref{eq:polynomialcontrol} at large $n$. \par For a finite sum $H(t)=\sum_\omega H_\omega\ee^{\ii\omega t}$ with real frequencies, $H_{-\omega}=H_\omega^\dagger$, and $\omega_{\max}=\max|\omega|>0$, the real-time evolution is unitary at every starting point on the real axis. This makes a horizontal strip, with no restriction on real time, available for the derivative estimate. On $|\Imm z|<r$, propagation vertically from $\Ree z$ bounds $\|\ket{\xi(z)}\|$ by $M_r=\exp[A(\ee^{\omega_{\max}r}-1)/\omega_{\max}]$, where $A=\sum_\omega\|H_\omega\|$. Equation~\eqref{eq:conformalbound} for this strip, which the coordinate $w=\tanh[\pi(z-t)/(4r)]$ maps onto the unit disk, bounds $b_1\cdots b_n$ by $n!M_r[\pi/(4r)]^n$. The factor $\pi/4$ is the ratio of the radius $r$ of the largest disk inside the strip to its conformal radius $4r/\pi$. Taking $r=(\ln n-2\ln\ln n)/\omega_{\max}$ gives
\begin{equation}
 \bigl[b_1\cdots b_n\bigr]^{1/n}
 \le\frac{\pi\omega_{\max}}{4\ee}\,\frac{n}{\ln n}[1+o(1)].
 \label{eq:frequencycontrol}
\end{equation}
\par The same proof applies to a bounded band of drive frequencies. In the Fourier representation $H(t)=\int_{-\omega_{\max}}^{\omega_{\max}}\ee^{\ii\omega t}\,\dd\mathsf A(\omega)$ it suffices that the operator-valued amplitude have finite total variation and that $H(t)$ be Hermitian on the real axis. Its total variation replaces the sum of the coefficient norms in $M_r$. The finite-$n$ estimate applies below chain termination. The asymptotic constants concern a fixed drive whose chain is infinite with all links positive. Families of finite chains of growing length obey the same order bounds when Eq.~\eqref{eq:controlenvelope} has a common polynomial or exponential norm envelope, with constants uniform in the family. A finite many-body Hamiltonian's norm can grow with system size, so this uniformity must be checked.\par These estimates constrain products even for drives whose terms do not commute. They constrain the links at one readout time, whereas the ordered product of Eq.~\eqref{eq:orderedproduct} takes each link at its own time and needs bounds on the separate links along the interval. Their premise is a constant reference. An instantaneous ground-state reference can have complex degeneracies even when the Hamiltonian is a polynomial in time, and the finite radius of its interaction curve then enters Eq.~\eqref{eq:analyticbound}. The Hamiltonian $H(t)$ and the chosen reference therefore enter the growth problem through distinct analytic data.
\par In the extended-space description of Sec.~\ref{subsec:selection}, each application of the covariant operator $\cD=H(t)-\ii\partial_t$ moves along the ladder of drive harmonics by at most $\omega_{\max}$. A drive of bounded bandwidth is therefore local in frequency space, and this locality limits link growth as spatial locality does for a local operator in a static one-dimensional lattice, whose links, when they vary regularly with $n$, grow at most as $n/\ln n$ by the bounds recalled at the opening of Sec.~\ref{sec:emulation}. The bound proved here concerns the geometric mean of the first $n$ links, which needs no regularity of the sequence. One fixed drive with three frequencies attains the order $n/\ln n$. Unlike the rank-two drives of Sec.~\ref{subsec:emulationtheorem} it is spatially local. It is the bounded nearest-neighbour Hamiltonian, with the frequencies $0$ and $\pm\omega_{\max}$, of a particle hopping on a square lattice in a static longitudinal electric field (a transverse Stark lattice), written in the gauge where the field enters as a rotating phase of the longitudinal hopping (the Peierls phase). Take a particle on the infinite square lattice with unit translations $\mathsf T_x,\mathsf T_y$ in the two directions, and prepare $\ket{\chi}=\ket{0,0}$ at the origin. Let $\widehat n_x$ be the longitudinal site coordinate, $X=(\mathsf T_y+\mathsf T_y^\dagger)/4$, $\omega>0$, and $0<\kappa<1$. The bounded Hamiltonian has transverse hopping and a longitudinal hopping phase that rotates at rate $\omega$,
\begin{equation}
 H(t)=\omega\bigl[X+\kappa(\ee^{\ii\omega t}\mathsf T_x+\ee^{-\ii\omega t}\mathsf T_x^\dagger)\bigr],
 \qquad L=\widehat n_x+X+\kappa(\mathsf T_x+\mathsf T_x^\dagger).
 \label{eq:starkcontrol}
\end{equation}
The propagator is $U(t,0)=\ee^{\ii\omega t\widehat n_x}\ee^{-\ii\omega tL}$ by $[\widehat n_x,\mathsf T_x]=\mathsf T_x$. This is the hopping-phase representation of a constant longitudinal field. Since $\widehat n_x\ket{\chi}=0$, the interaction curve of the constant reference is $\ee^{\ii\omega tL}\ket{\chi}$, so Proposition~\ref{prop:emulation}(a) identifies its links with those of $\omega L$.

The longitudinal spectrum of $L$ is a Wannier--Stark ladder, the equally spaced spectrum of a lattice particle in a uniform field \cite{Wannier1960}, and transverse hopping broadens each rung into a band of unit width \cite{AucarBoidi2026}. In the Wannier--Stark basis the origin carries longitudinal amplitudes $J_m(2\kappa)$, whose squares decay as $(|m|!)^{-2}$ across bands and act at polynomial degree $n$ like an exponential weight of slope $2\ln n$. A weight $\ee^{-2r|E|}$ gives links $b_n\simeq\pi n/(4r)$ (Sec.~\ref{subsec:analyticcontrol}). With $r\simeq\ln n$ this suggests the scale $\pi n/(4\ln n)$ for individual links. Their product can be determined directly. Comparing the monic-polynomial norm for the band measure with that for the scaled hyperbolic-secant density of the linear chain (Appendix~\ref{subsec:starkproof}) fixes the asymptotic geometric mean,
\begin{equation}
 (b_1\cdots b_n)^{1/n}
 =\frac{\pi\omega n}{4\ee\ln n}\,[1+o(1)]\qquad(n\to\infty).
 \label{eq:starksharp}
\end{equation}
For each fixed $0<\kappa<1$ the leading coefficient is independent of the longitudinal hopping strength and attains the general upper coefficient in Eq.~\eqref{eq:frequencycontrol}. This asymptotic concerns products of links. It is nonuniform as $\kappa\to0$. At $\kappa=0$ the measure occupies a single transverse band, so all links stay bounded, although each fixed number of first links varies continuously at $\kappa=0$. A square box with open boundaries and half-width at least $n$ has the same first $n$ links, since $L^j\ket{\chi}$ for $j\le n$ remains within $j$ lattice steps of the origin. On the infinite lattice the Hamiltonians commute at different times. The longitudinal motion returns after each period, since the integral of its hopping vanishes, while the transverse evolution continues. The covariant links are those of $\omega L$ at every readout time, within and between periods. The growth of these links therefore persists despite longitudinal refocusing.\par The same sharp coefficient occurs with noncommuting Hamiltonians and time-varying links. Add an independent spin with $H_{\rm s}(t)=\Delta\sigma^z+h\cos(\omega t)\sigma^x$, where $\Delta h\ne0$, and prepare the product of the lattice origin and the up spin. The total drive is the sum on the two factors, with the same three frequencies. Write its interaction curve as $\ket{\xi}\otimes\ket{\zeta}$, with $\ket{\xi}$ the lattice curve. If $\ket{y_n}$ is the normalized part of $\ket{\xi^{(n)}}$ perpendicular to the earlier lattice derivatives, then $\ket{y_n}\otimes\ket{\zeta}$ is perpendicular to all product derivatives of order below $n$. Its overlap with the $n$th derivative is exactly $\ip{y_n}{\xi^{(n)}}$ by the product rule. The product of the first $n$ links is thus at least the lattice product and still obeys the same sharp upper bound. Meanwhile the squared first link acquires the spin variance $h^2\cos^2(\omega t)$, so the composite chain itself varies in time. The two degrees of freedom are independent in this realization.
The coefficient of the finite-frequency bound is also attained by a local density operator. Second-quantize the hopping Hamiltonian in Eq.~\eqref{eq:starkcontrol} and take the constant reference $O=2c_0^\dagger c_0-I$, where $c_0$ annihilates a fermion at the origin. With the normalized infinite-temperature trace, the centred quadratic operators $2(c_x^\dagger c_y-\delta_{xy}I/2)$ are orthonormal. Their closed span is invariant under the commutator, which acts on the coefficient matrices as $[H(t),\cdot\,]$ with norm at most $2\|H(t)\|$ in Hilbert--Schmidt space. Thus the finite-frequency bound~\eqref{eq:frequencycontrol} applies in this sector with the same frequencies as for the hopping problem, uniformly in box size. The gauge factor $\ee^{\ii\omega t\widehat n_x}$ is diagonal in the sites and leaves the projector onto the origin unchanged. With $\mu$ the spectral measure of $\omega L$ there, the operator return kernel and the monic-polynomial norms obey
\begin{equation}
 \begin{aligned}
 \mathcal K_O(t,s)&=\left|\int \ee^{-\ii(t-s)E}\dd\mu(E)\right|^2,
 \qquad \mu_O=\mu*\check\mu,\quad \check\mu(A)=\mu(-A),\\
 \|p\|_{L^2(\mu_O)}^2&=\int\dd\mu(E')\int\dd\mu(E)\,|p(E-E')|^2
 \ge \inf_{\substack{q\ {\rm monic}\\\deg q=n}}\|q\|_{L^2(\mu)}^2.
 \end{aligned}
 \label{eq:starkdensity}
\end{equation}
The kernel is the squared modulus because the quadratic operator corresponds to the origin projector in Hilbert--Schmidt space. For monic $p$ of degree $n$, the lower bound uses monicity in $E$ at each $E'$. Minimizing on the left and using Eq.~\eqref{eq:starksharp} gives the same sharp geometric mean for the density links. On a finite open box every fixed number of first links agrees once the box contains all sites reached by that many hops. The growth persists for a local observable whose evolution stays quadratic throughout.

Every coefficient also obeys the bound $b_{n+1}(t)\le\|H(t)\|+\|\ket{\dot K_n(t)}\|$. Indeed, Eq.~\eqref{eq:drivenrec} gives $b_{n+1}=\ip{K_{n+1}}{HK_n}-\ii\ip{K_{n+1}}{\dot K_n}$, so whatever exceeds the norm of the drive is carried by the motion of the basis. While the first $n+1$ jets are independent, the links $b_1,\dots,b_n$ depend continuously on the drive and on the derivatives that enter these jets. Convergence of the propagators alone can leave the higher links uncontrolled. For example, on $\CC^4$ with $H_1=\ket0\bra1+\ket1\bra2+{\rm h.c.}$, $V=\ket0\bra3+\ket3\bra0$ and the constant reference $\ket0$, the drive $H_1+\varepsilon\sin(t/\varepsilon^2)V$ moves the propagator by at most $\varepsilon|t|$, yet whenever $\sin(t/\varepsilon^2)=0$ its chain has $b_2=(1+\varepsilon^{-2})^{1/2}$, against $b_2=1$ for $H_1$. Complex time accounts for this, since the perturbation grows as $\varepsilon\cosh(\Imm s/\varepsilon^2)$ off the real axis. Choose zero crossings $t_\varepsilon\in\pi\varepsilon^2\mathbb Z$ tending to $\pi/\sqrt2$, the time at which $H_1$ takes $\ket0$ to $-\ket2$, since $\bra2\ee^{-\ii H_1t}\ket0=(\cos\sqrt2t-1)/2$. At these readouts $\ket{K_2}$ and $\ket{K_3}$ approach $\ket3$ and $\ket2$ up to phases, whereas the physical state approaches $-\ket2$ for both drives. Its covariant depth therefore tends to three for the perturbed drive and two for $H_1$. For stationary sequences Proposition~\ref{prop:emulation} shows that the real-time norm need not exceed $b_1$, while Eq.~\eqref{eq:analyticbound} limits the products of the coefficients through the analyticity of the drive and the reference in complex time.

Analyticity along the whole duration controls the depth of the state in the same way, since the state is the endpoint family $\ket{F_t(\delta)}=U(t,t-\delta)\ket{\eta(t-\delta)}$ of Eq.~\eqref{eq:endpointfamily} at the full duration, $\ket{\psi(t)}=\ket{F_t(t)}$, while the chain is built from its derivatives at zero duration. Let $\ket{F_t}$ continue holomorphically to a proper simply connected domain containing $0$ and $t$, let $\Phi$ map the unit disk onto it with $\Phi(0)=0$ and $|\Phi^{-1}(t)|=q<r<1$, and let $\mathcal M(r)=\max_{|w|=r}\|\ket{F_t(\Phi(w))}\|$. For a unit vector $\ket{y}$ orthogonal to the first $m+1$ sites, $h(\delta)=\ip y{F_t(\delta)}$ vanishes to order $m+1$ at $\delta=0$ by Eq.~\eqref{eq:endpointfamily}, and the maximum principle for $h(\Phi(w))/w^{m+1}$ on $|w|\le r$ bounds $|h(t)|=|\ip y{\psi(t)}|$ by $\mathcal M(r)(q/r)^{m+1}$. Maximizing over $\ket{y}$ gives
\begin{equation}
 \|(1-P_m)\ket{\psi(t)}\|^2\le\mathcal M(r)^2\Bigl(\frac qr\Bigr)^{2m+2}
 \label{eq:analytictail}
\end{equation}
in any dimension. The right-hand side tends to zero with depth, so $\ket{\psi(t)}$ lies in the closed span of the chain with a finite spread. This is the quantitative counterpart, in any dimension, of the span statement of Proposition~\ref{prop:characterization}(c). For a holomorphic scalar $f$ with $f(t)\ne0$, the product $fh$ still vanishes to order at least $m+1$, and the bound holds with $\mathcal M(r)$ computed for $f\ket{F_t}$ and divided by $|f(t)|$. Analyticity thus bounds the products of the links and the depth of the state from above, and it bounds neither a single link nor the spread from below. A locality structure, a grading of the Hilbert space that $\cD$ raises by at most one step per application, constrains the chain in a different way, by bounding the spread of every state from below by its mean grade (Secs.~\ref{subsec:covariantchain} and~\ref{subsec:general}).

\subsection{The linear chain from a bounded drive}\label{subsec:linearchain}
The chain singled out by the operator growth hypothesis shows what Proposition~\ref{prop:emulation} allows. On $\ell^2(\NN_0)$ with orthonormal basis $\ket n$, let $\Jlin\ket n=n\ket{n-1}+(n+1)\ket{n+1}$, a generator in the lowest-weight representation of $SU(1,1)$ with Bargmann index $\tfrac12$ (its lowest weight) \cite{Bargmann1947}, a limit of the discrete series of $SL(2,\RR)$, realized as a self-adjoint operator in Appendix~\ref{app:hardy}. For a time scale $R>0$, set $L=\Jlin/R$ and $\ket{O}=\ket0$. The Lanczos coefficients are $a_n=0$ and $b_n=n/R$, so $\sum_n1/b_n=\infty$, and the return amplitude is $\bra0\ee^{-\ii Lt}\ket0=\sech(t/R)$. The drive of Proposition~\ref{prop:emulation}(b) then has rank two and constant norm $1/R$, and its covariant chain from the constant reference $\ket0$ carries
\begin{equation}
 b_n=\frac nR,\qquad
 |\phi_n(t)|^2=\sech^2\frac tR\,\tanh^{2n}\frac tR,\qquad
 \cC^{\rm cov}(t)=\sinh^2\frac tR
 \label{eq:linearchain}
\end{equation}
at every time, the stationary coherent-state solution of this chain \cite{CaputaMaganPatramanis2022}. The points of the interaction curve are $SU(1,1)$ coherent states, $\ee^{\ii tL}\ket0=(1-|w|^2)^{1/2}\sum_n\bar w^n\ket n$ with $\bar w=\ii\tanh(t/R)$, on which the Fubini--Study metric induces the hyperbolic metric $|\dd w|^2/(1-|w|^2)^2$ of the unit disk, of curvature $-4$, which Eq.~\eqref{eq:GGauss} recovers from $b_2=2b_1$. The orbit runs along a diameter, a geodesic of this induced hyperbolic metric, at the speed $b_1=1/R$, and $\cC^{\rm cov}=|w|^2/(1-|w|^2)=\sinh^2(t/R)$ is the squared hyperbolic sine of its length, while the ambient Fubini--Study distance between its ends, $\arccos\sech(t/R)$, stays below $\pi/2$. These are different distances. The real orbit has ambient geodesic curvature $\kappa_g=b_2/b_1=2$ by Eq.~\eqref{eq:Gcurvature}, and its turning is the extrinsic curvature of the coherent-state disk along this intrinsic geodesic. It therefore requires a changing minimal drive, with $\|\dot H\|=2/R^2$ by Eq.~\eqref{eq:Grate}, even though its intrinsic speed is constant. Continued to complex time the orbit fills the disk (Appendix~\ref{app:hardy}), so the hyperbolic geometry that the near-horizon readings of the next paragraph attach to this chain belongs to its interaction curve, here produced by a bounded drive.

The probability captured within the first $n+1$ sites is $1-\tanh^{2(n+1)}(t/R)$, so the fraction $p$ of the weight lies beyond depth $n$ at the time $\tfrac R2\ln[4n/\ln(1/p)]$ up to corrections of order $R/n$, which is $\tfrac R2\ln(4n)$ for $p=1/\ee$. This logarithmic transit and the linear coefficients are the features read as near-horizon propagation in Ref.~\cite{Dodelson2025} and as propagation in AdS$_2$ in Refs.~\cite{Jeong2026,Alishahiha2026}. Here they arise from a Hamiltonian whose norm is $1/R$ at every time, while by Eq.~\eqref{eq:staticbound} any time-independent Hamiltonian of that norm has $b_n\le1/R$ and spread at most $t/R$. The rate $2/R$ of the exponential spread is twice the norm of the drive, and it arises without spatial locality or operator growth. The norm of the state beyond site $n$ is $\tanh^{n+1}(t/R)$, which attains the bound $(t/R)^{n+1}$ of Eq.~\eqref{eq:orderedproduct} at leading order in $t/R$ at every depth. The analytic bound~\eqref{eq:analytictail} has the exact rate on this chain. The strip $|\Imm\delta|<\pi R/4$ with $\Phi(w)=R\operatorname{artanh}w$ gives $q=\tanh(t/R)$ and $\mathcal M(r)^2=(1+r^2)/(1-r^2)$, so the bound decays at the geometric rate of the exact tail $\tanh^{2m+2}(t/R)$ and, optimized in $r$, exceeds it by the factor $2\ee(m+1)[1+O(1/m)]$.

For links bounded by $n/R$ the ordered product of Eq.~\eqref{eq:orderedproduct} restricts nothing once $t\ge R$ (Sec.~\ref{subsec:covariantchain}), while the spread itself obeys a sharp comparison bound at every time, which the linear chain attains. Suppose the amplitudes satisfy $\ii\dot\phi=\Jac(t)\phi$ with $\|\phi\|=1$ and any real diagonal, start at site zero, and the nonnegative links obey
\begin{equation}
 b_{n+1}(t)\le\alpha(t)\sqrt{(n+1)(n+\nu)},\qquad \nu>0,\quad \alpha(t)\ge0.
 \label{eq:linkenvelope}
\end{equation}
Here $\alpha$ is locally integrable. The probability current and Cauchy--Schwarz imply $|\dot\cC|\le2\alpha\sqrt{\cC(\cC+\nu)}$, and hence
\begin{equation}
 \cC(t)\le\nu\sinh^2\!\left(\int_0^t\alpha(s)\,\dd s\right),\qquad t\ge0.
 \label{eq:sharpgrowth}
\end{equation}
For an infinite chain this argument need not assume a finite first moment. Set $\cC_m=\sum_n\min(n,m)|\phi_n|^2$. Its derivative involves the finitely many link currents~\eqref{eq:bondcurrent} with $n<m$, and
\begin{equation}
 |\dot\cC_m|\le2\alpha\left[\sum_{j=1}^mj|\phi_j|^2\sum_{n=0}^{m-1}(n+\nu)|\phi_n|^2\right]^{1/2}
 \le2\alpha\sqrt{\cC_m(\cC_m+\nu)}.
 \label{eq:clippedcurrent}
\end{equation}
Integrating the comparison inequality, with a positive regularization at zero, and then taking $m\to\infty$ proves Eq.~\eqref{eq:sharpgrowth}. The coordinate $\operatorname{arsinh}\sqrt{\cC/\nu}$ can advance at most at speed $\alpha$. The $SU(1,1)$ chain of Bargmann index $\nu/2$ with a site-independent diagonal \cite{CaputaMaganPatramanis2022,Hornedal2022} saturates this bound with constant $\alpha$, and the linear chain is the case $\nu=1$, $\alpha=1/R$. With all links on the envelope~\eqref{eq:linkenvelope}, a site-independent diagonal gives equality for any profile $\alpha(t)$, since $\int_0^t\alpha$ is the time of the $SU(1,1)$ evolution and a common diagonal contributes a phase.\footnote{Where $\alpha$ vanishes, Eq.~\eqref{eq:linkenvelope} forces all links to vanish, and arbitrary site-dependent diagonal coefficients leave the populations fixed. Equality at the end of an interval on which $\alpha$ vanishes therefore allows site-dependent phases.} If $\alpha>0$ almost everywhere on $(0,t)$, equality at a positive time $t$ also forces these envelope links and a common diagonal. Indeed equality at time $t$ forces $\operatorname{arsinh}\sqrt{\cC/\nu}$ to advance at rate $\alpha$ almost everywhere on $(0,t)$. Equality in the estimate $\dot\cC\le2\alpha\sqrt{\cC(\cC+\nu)}$ then fixes every ratio $\phi_{n+1}/\phi_n$ to $-\ii\sqrt{\cC/(\cC+\nu)}\sqrt{(n+\nu)/(n+1)}$. These ratios give a common phase after the site phases $(-\ii)^n$ are removed. The chain equation therefore forces a common diagonal. The estimate for $\dot\cC$ itself follows from the clipped currents by dominated convergence, using the finite bound~\eqref{eq:sharpgrowth}. The linear chain thus attains the full envelope $\sinh^2(t/R)$, including its short-time normalization, for stationary and covariant evolution alike. This comparison complements the depth bounds for linearly growing links \cite{MartinezAzcona2026}. The bounded drive generates those links through the motion of the higher sites of the frame, in the connection term of Eq.~\eqref{eq:frameJ}.

\begin{figure}[t]
\centering
\begin{tikzpicture}
\begin{groupplot}[group style={group size=2 by 1, horizontal sep=1.9cm},
  width=0.47\textwidth, height=5.4cm, xmin=0, xmax=3, xlabel={$t/R$},
  tick label style={font=\footnotesize}, label style={font=\small},
  legend style={font=\scriptsize, draw=none, fill=none, cells={anchor=west}, at={(0.5,-0.27)}, anchor=north}]
\nextgroupplot[ymode=log, ymin=1e-3, ymax=300, ylabel={spread},
  title={(a)}, title style={font=\small}]
\addplot[domain=0.03:3, samples=160, very thick] {sinh(x)^2};
\addlegendentry{$\cC^{\rm cov}=\cC^{\rm der}=\sinh^2(t/R)$, sharp envelope}
\addplot[domain=0.03:3, samples=160, gray, thick] {sqrt(2)*x};
\addlegendentry{static bound $\sqrt2\,t/R$ for $\|H\|\le\sqrt2/R$}
\addplot[domain=0.03:3, samples=160, thick, dashed] {tanh(x)^2*(1+tanh(x)^2)};
\addlegendentry{$\cC^{\rm inst}=x^2(1+x^2)$}
\addplot[domain=0.03:3, samples=160, thick, dotted] {tanh(x)^2};
\addlegendentry{$\cC^{\rm eff}=x^2$}
\nextgroupplot[ymin=0, ymax=4.6, ylabel={$R\times$ norm or link},
  title={(b)}, title style={font=\small}]
\addplot[gray!60!black, densely dotted, thick, forget plot] coordinates {(0,2) (3,2)};
\addplot[gray!60!black, densely dotted, thick, forget plot] coordinates {(0,3) (3,3)};
\addplot[gray!60!black, densely dotted, thick, forget plot] coordinates {(0,4) (3,4)};
\addplot[gray!60!black, densely dotted, thick] coordinates {(0,1) (3,1)};
\addlegendentry{covariant links $Rb_n=n$}\node[font=\scriptsize, text=gray!60!black, anchor=north west] at (axis cs:0.05,1) {$n=1$};\node[font=\scriptsize, text=gray!60!black, anchor=south east] at (axis cs:2.95,2) {$n=2$};\node[font=\scriptsize, text=gray!60!black, anchor=south east] at (axis cs:2.95,3) {$n=3$};\node[font=\scriptsize, text=gray!60!black, anchor=south east] at (axis cs:2.95,4) {$n=4$};
\addplot[domain=0:3, samples=160, very thick] {sqrt(1+(1-1/cosh(x))^2)};
\addlegendentry{$R\|H_R(t)\|$}
\addplot[domain=0:3, samples=160, thick, dashed] {1-1/cosh(x)};
\addlegendentry{instantaneous link $Rb^{\rm inst}_2$}
\end{groupplot}
\end{tikzpicture}
\caption{The linear chain from the bounded drive $H_R$ of Sec.~\ref{subsec:linearchain}, drawn from the exact Eqs.~\eqref{eq:linearchain}--\eqref{eq:HRinst}, with $x=\tanh(t/R)$. (a) The derivative and covariant spreads grow as $\sinh^2(t/R)$, and saturate the sharp bound~\eqref{eq:sharpgrowth} for links $b_n\le n/R$. The gray curve is the upper bound $\sqrt2\,t/R$ for every time-independent Hamiltonian with norm at most $\sqrt2/R$, the common norm envelope of $H_R$. The instantaneous and effective-generator spreads stay below $2$ and $1$. (b) The norm of the drive stays between $1/R$ and $\sqrt2/R$, while the covariant links are $n/R$ at every time. For $t\ne0$ the instantaneous chain has three sites, with the second link $(1-\sech(t/R))/R$.}
\label{fig:linearchain}
\end{figure}
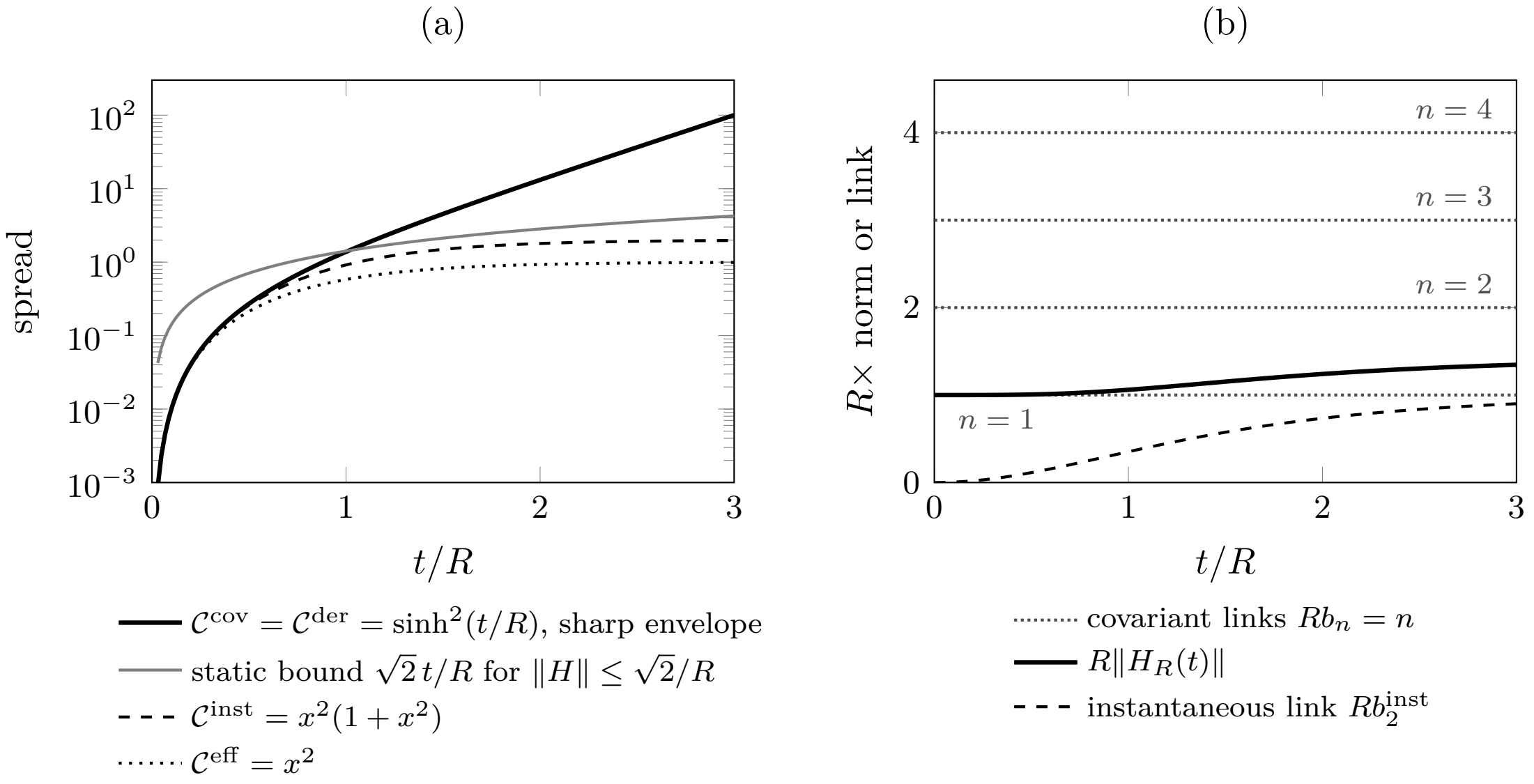
For the linear chain the drive of Eq.~\eqref{eq:closedformdrive} involves the orbit of the stripped chain, with links $2/R,3/R,\dots$, for which we have no elementary form. A second drive with the same chain, given in closed form below, makes the comparison between constructions explicit. Recall that the four constructions of Table~\ref{tab:constructions} are the derivative basis of the physical state at $t=0$, the covariant chain, the Krylov basis of the instantaneous Hamiltonian and that of the effective generator $\Omega(t)$, with $U(t,0)=\ee^{-\ii\Omega(t)}$. Let $c=\sech(t/R)$, $x=\tanh(t/R)$ and $\ket{\zeta(t)}=c\sum_{n\ge0}x^n\ket{n+1}$, a unit vector orthogonal to $\ket0$, and let the real orthogonal operator $\Xi_R(t)$ rotate the plane of $\ket0$ and $\ket{\zeta(t)}$ by the angle whose cosine is $c$ and whose sine is $x$, so that $\Xi_R\ket0=c\ket0+x\,\ket{\zeta}$, and act as the identity on its orthogonal complement. The drive $H_R=-\ii\,\Xi_R^{\mathsf T}\dot\Xi_R$ is Hermitian and real analytic. The vector $R\ket{\dot\zeta}$ is a unit vector orthogonal to $\ket0$ and $\ket{\zeta}$, and the real antisymmetric operator $\Xi_R^{\mathsf T}\dot\Xi_R$ maps the span of $\ket0$, $\ket{\zeta}$ and $R\ket{\dot\zeta}$ into itself, with the matrix
\begin{equation}
 \Xi_R^{\mathsf T}\dot\Xi_R=\frac1R\begin{pmatrix}0&-c&-x\\c&0&1-c\\x&-(1-c)&0\end{pmatrix}
 \label{eq:HRframe}
\end{equation}
in this orthonormal frame, and vanishes on its orthogonal complement. A nonzero antisymmetric matrix has even rank, so $H_R$ has rank two, and
\begin{equation}
 \|H_R(t)\|=R^{-1}\sqrt{1+\bigl(1-\sech(t/R)\bigr)^2}\in\bigl[R^{-1},\sqrt2\,R^{-1}\bigr).
 \label{eq:HRnorm}
\end{equation}

Its interaction curve is $\Xi_R(t)\ket0=c\sum_nx^n\ket n$, which is $\mathsf P\,\ee^{\ii t\Jlin/R}\ket0$ for the constant site phases $\mathsf P\ket n=(-\ii)^n\ket n$ by Eq.~\eqref{eq:Hardyorbit}. It is therefore the stationary orbit of $(\mathsf P\Jlin\mathsf P^\dagger/R,\ket0)$, which has the coefficients $b_n=n/R$, and Proposition~\ref{prop:emulation}(a) gives Eq.~\eqref{eq:linearchain} for this drive as well. Appendix~\ref{app:hardy} constructs its complete covariant frame on a common domain. The physical state is
\begin{equation}
 \ket{\psi_R(t)}=\Xi_R(t)^{\mathsf T}\ket0=c\ket0-x\,\ket{\zeta(t)}=\sech\frac tR\Bigl(\ket0-\sum_{n\ge1}\tanh^n\frac tR\,\ket n\Bigr).
 \label{eq:psiR}
\end{equation}

Its Taylor coefficient of order $n$ in $x$ has a nonzero component along $\ket n$ and none beyond (the map $t\mapsto x$ is analytic with nonzero slope at $0$, so derivatives in $x$ and in $t$ span the same nested spaces), so the derivative basis is $\ket n$ up to signs, and $\cC^{\rm der}=\sinh^2(t/R)$. The propagator $\Xi_R^{\mathsf T}$ is a rotation by an angle below $\pi/2$ in one plane, so its generator $\Omega(t)$ on the principal branch acts in that plane, for $t\ne0$ its Krylov chain at $\ket0$ has the two sites $\ket0$ and $\ket{\zeta(t)}$, and $\cC^{\rm eff}=1-|\ip{0}{\psi_R}|^2=x^2$. For $t\ne0$, Eq.~\eqref{eq:HRframe} gives the frozen Hamiltonian the three-site chain
\begin{equation}
 \begin{gathered}
 \ket0,\qquad -\ii\bigl(c\,\ket{\zeta}+xR\ket{\dot\zeta}\bigr),\qquad cR\ket{\dot\zeta}-x\,\ket{\zeta},\\
 a^{\rm inst}_n=0,\qquad b^{\rm inst}_1=\frac1R,\qquad b^{\rm inst}_2=\frac{1-\sech(t/R)}R,
 \end{gathered}
 \label{eq:HRinst}
\end{equation}
which contains $\ket{\psi_R(t)}$ with the probabilities $c^2$, $c^2x^2$ and $x^4$, so that $\cC^{\rm inst}=x^2(1+x^2)<2$. Exponential spreading belongs to the two constructions built from time derivatives, while the two built from a generator at one time stay within three sites (Fig.~\ref{fig:linearchain}). The site index labels the basis in which the protocol is written, and $H_R$ couples $\ket0$ directly to $\ket{\zeta(t)}$, which is spread over all sites, so depth on this chain is by itself neither an energy nor a distance.

\subsection{Two bounds for general time dependence}\label{subsec:general}
Neither bound in this subsection assumes a bounded Hamiltonian or a finite frequency content. The graded bound assumes either a product reference of two-level systems with a generator or Hamiltonian that acts on one factor at a time, or a Hamiltonian $H_0+g(t)V$ whose static part conserves a grading that the coupling raises by at most one, with an eigenvector reference and a field that vanishes at the readout. The effective-generator bounds assume a generator that is a sum of commuting single-mode terms, acting on a product reference. Depth on a covariant chain counts the jets needed to reach the state. A grading of the Hilbert space that $\cD$, or a stationary generator, raises by at most one step per application ties depth to an observable. Let $\cN$ be a self-adjoint operator on a finite-dimensional space with eigenvalues $0,1,\dots,n_{\max}$, and let $\cR_n$ be its spectral subspace for eigenvalues at most $n$. If an ordered orthonormal basis $\ket{K_0},\ket{K_1},\dots$ satisfies $\ket{K_n}\in\cR_n$ for every $n$, the probability that a state $\ket{\psi}$ in its closed span is found beyond depth $m-1$ is at least the probability that $\cN\ge m$. Summing over $m\ge1$ through Eq.~\eqref{eq:tailsum} bounds the spread from below by the mean grade. The first bound identifies two situations in which each step along a Krylov chain raises the grade by at most one.

\begin{proposition}[Graded lower bound]\label{prop:graded}
In each of the following cases the chain satisfies $\ket{K_n}\in\cR_n$ for every $n$, and every $\ket{\psi}$ in its closed span obeys
\begin{equation}
 \cC\ge\bra\psi\cN\ket\psi.
 \label{eq:graded}
\end{equation}
\begin{enumerate}[label=(\alph*),leftmargin=*]
\item The space is $\HH=\bigotimes_k\CC^2$, the first vector is a product $\ket{\eta}=\bigotimes_k\ket{\eta_k}$, and $\cN=\sum_k\cN_k$, with $\cN_k=1-\ket{\eta_k}\bra{\eta_k}$ acting on the factor $k$, counts the factors excited relative to $\ket{\eta}$. The chain is the Krylov chain at $\ket{\eta}$ of a time-independent Hermitian generator $G=\sum_kG_k$, or the covariant chain of $H(t)=\sum_kH_k(t)$ with a product reference state, $\cN$ then taken relative to $\ket{\eta(t)}$. Each $G_k$ and $H_k$ acts on the factor $k$ alone. For a product state $\ket{\psi}=\bigotimes_k\ket{\psi_k}$, $\bra\psi\cN\ket\psi=\sum_k(1-|\ip{\eta_k}{\psi_k}|^2)$. The jets through order $n_{\max}$ are independent whenever every factor has a nonzero first link $b_{1,k}=\|\cN_k\cD_k\ket{\eta_k}\|$, where $\cD_k=H_k-\ii\partial_t$ acts on the factor $k$, and then $b_1^2=\sum_kb_{1,k}^2$ and $b_1\cdots b_n\ge n!\,e_n^{1/2}$ for $n\le n_{\max}$, with $e_n$ the elementary symmetric polynomial of degree $n$ in the squares $b_{1,k}^2$.
\item The Hamiltonian is $H(t)=H_0+g(t)V$ with $[H_0,\cN]=0$ and $V\cR_n\subseteq\cR_{n+1}$, where $g$ is real analytic with $g(t_f)=0$. The reference $\ket{\eta(t)}$ is a real-analytic normalized instantaneous eigenvector of $H(t)$ near $t_f$ whose value $\ket{\eta(t_f)}$ is a nondegenerate eigenvector of $H_0$ lying in $\cR_0$. The chain is the covariant chain at $t_f$, and its jets $\cD^j\ket{\eta(t_f)}$, $j<n_{\max}$, are linearly independent.
\end{enumerate}
\end{proposition}
\begin{proof}
If $\ket{K_n}\in\cR_n$ for every $n$, then the span of $\ket{K_0},\dots,\ket{K_{m-1}}$ lies in $\cR_{m-1}$, so $\sum_{n\ge m}|\ip{K_n}\psi|^2\ge\|(1-\Pi_{m-1})\ket{\psi}\|^2$, with $\Pi_{m-1}$ the projector onto $\cR_{m-1}$. This squared norm is the probability that $\cN\ge m$, and summing over $m\ge1$ gives Eq.~\eqref{eq:graded}. It remains to show $\ket{K_n}\in\cR_n$ for $n<n_{\max}$, since all larger grades already include the whole space.

In case (a), a single-mode term moves at most one factor away from its reference vector or back, and for $\cD$ the product frame $\bigotimes_k(\ket{\eta_k(t)},\ket{\eta_k^\perp(t)})$ turns $-\ii\partial_t$ into a derivative of the coefficients, which does not change this count, plus single-mode connection terms, which change it by at most one. Thus the $n$th jet lies in $\cR_n$, which proves the inclusion for independent jets and for a stationary chain up to termination. At a readout with skipped jets, consider a product configuration with $q$ excited factors. Its scalar component along the endpoint family is a product. If it first appears at finite Taylor order, turning on those $q$ factors one at a time gives $q$ smaller, strictly increasing orders, each the first appearance of a component and hence a new chain direction. The configuration has zero overlap with the first $q$ chain sites. A component flat to all orders has zero overlap with every site. This proves the same inclusion for the skipped-jet flag (Appendix~\ref{subsec:starkproof}). For the covariant chain, first assign each factor its own time and act with the sum of $\cD_k$ on that product. Restricting to equal times recovers $\cD$ by the product rule, including after repeated applications. The multinomial expansion can reach grade $n$ at order $n$ only by acting once on each of $n$ distinct factors. With $Q_n$ the projector onto $\cN=n$, $Q_n\cD^n\ket{\eta}=n!\sum_{|S|=n}\bigotimes_{k\in S}\cN_k\cD_k\ket{\eta_k}\bigotimes_{k\notin S}\ket{\eta_k}$, of norm $n!\,e_n^{1/2}$, while the earlier jets lie in $\cR_{n-1}$. This norm bounds $b_1\cdots b_n$ from below, with equality at $n=1$, where it is the additivity of the squared first links, and it is nonzero when every $b_{1,k}$ is.

In case (b), let $\mathcal V_n$ be the space of real-analytic vector-valued functions near $t_f$ whose Taylor coefficient of order $m$ in $t-t_f$ lies in $\cR_{n+m}$ for every $m\ge0$. Multiplication by an analytic scalar function and $H_0$ preserve $\mathcal V_n$, and so does $gV$, because $g$ vanishes at $t_f$ and every factor of $V$ therefore comes with at least one power of $t-t_f$. The operator $-\ii\partial_t$ maps $\mathcal V_n$ into $\mathcal V_{n+1}$. Hence $\cD\mathcal V_n\subseteq\mathcal V_{n+1}$. The reference lies in $\mathcal V_0$. Indeed, the Riesz projection $(2\pi\ii)^{-1}\oint(z-H_0-\gamma V)^{-1}\dd z$ around the nondegenerate eigenvalue is analytic in $\gamma$, its coefficient of order $q$ applied to $\ket{\eta(t_f)}$ contains $q$ factors of $V$ and lies in $\cR_q$, normalization and an analytic phase multiply by analytic scalar functions, and $g(t)=O(t-t_f)$ turns the coefficient of $\gamma^q$ into terms of order at least $q$ in $t-t_f$. Therefore $\cD^n\ket{\eta}\in\mathcal V_n$ and its value at $t_f$ lies in $\cR_n$. The independence assumed in (b) makes $\ket{K_n(t_f)}$ a combination of the jets through order $n$ for $n<n_{\max}$, proving the inclusion.
\end{proof}
For stationary products the same sum of factor grades gives the additivity of the squared first links and the superadditivity of Krylov complexity for tensor products \cite{MuruganVanZyl2026,MuruganVanAswegenVanZyl2026}. Superadditivity extends to covariant chains of subsystems that evolve independently from a product reference. By the Leibniz rule for the jets, a depth measurement on the product state exceeds any given value at least as often as the sum of independent depth measurements in the factor chains, so the spread is superadditive, including at readouts with skipped jets, while tail probabilities themselves do not add\footnote{Two factors that are each at depth one with certainty give a product state at depth two with certainty, so the probability of exceeding depth zero is one for the product, whereas the factor probabilities add to two.} (Appendix~\ref{subsec:starkproof}). The product-rule argument above applies the grading to a moving reference and gives the factorial bound from its top grade, the component of grade exactly $n$ of the $n$th jet.\par In both cases the proof places the jets in nested spaces of time-dependent state vectors that the generator raises by one step, those with values of grade at most $n$ in case~(a) and $\mathcal V_n$ in case~(b), and by the minimality noted in Sec.~\ref{subsec:covariantchain} these spaces contain the chain. A grading raised by a bounded amount per step is also how Krylov complexity bounds operator size for a stationary generator in Ref.~\cite{Parker2019}. For a covariant chain the time derivative in $\cD$ also changes the grade, and the proofs above bound the combined rise by one step per jet. Any chain with first vector $\ket{\eta_k}$ in a single two-level factor is $(\ket{\eta_k},\ket{\eta_k^\perp})$, after completion if it stops at $\ket{\eta_k}$, so the mode-summed spread $\sum_k(1-|\ip{\eta_k}{\psi_k}|^2)$ depends only on the first vectors, and mode-summed spread complexities, used for free fermions in Ref.~\cite{CaputaKitaev2023}, cannot distinguish constructions that share these first vectors. In case (b) the proof also locates the top grade. In the expansion of $\cD^n=(-\ii\partial_t+H_0+gV)^n$, every term that contains $H_0+gV$ maps $\mathcal V_0$ into $\mathcal V_{n-1}$, so with $Q_n$ the projector onto the eigenspace $\cN=n$,
\begin{equation}
 Q_n\cD^n\ket{\eta(t_f)}=(-\ii)^nQ_n\,\partial_t^n\ket{\eta(t_f)}.
 \label{eq:topgrade}
\end{equation}
Only the reference derivative can reach grade $n$ at jet order $n$. The jet reaches that grade precisely when $Q_n\partial_t^n\ket{\eta(t_f)}\ne0$. This is an extra property of the reference. The bound holds for every state in the span of the chain and depends on the dynamics only through the distribution of $\cN$ in that state.
The same nested-space argument extends to a coupling $g(t)$ that vanishes to any finite order $p$ at the readout, where the first jets are dependent and the $n$th new direction of the skipped-jet flag still lies in $\cR_n$ under a matching top-grade condition (Appendix~\ref{app:zerofieldrefinements}).

The second bound concerns effective generators. For a stationary generator $G$, a unit vector $\ket{\eta}$ and $\ket{\psi}=\ee^{-\ii G}\ket{\eta}$, a polynomial $f$ of degree below $m$ gives a vector $f(G)\ket{\eta}$ in the span of the first $m$ Krylov vectors, so the probability beyond depth $m-1$ is at most $\|\ket{\psi}-f(G)\ket{\eta}\|^2=\int|\ee^{-\ii\lambda}-f(\lambda)|^2\dd\mu(\lambda)$, with $\mu$ the spectral measure of $G$ at $\ket{\eta}$. Taking for $f$ the Taylor polynomial of degree $m-1$ of $\ee^{-\ii\lambda}$ about a real point $\lambda_0$ bounds this by $\int(\lambda-\lambda_0)^{2m}\dd\mu/(m!)^2$, the polynomial argument behind error bounds for Krylov approximations of the exponential \cite{HochbruckLubich1997}.

If $G=\sum_kG_k$ is a sum of commuting single-mode terms with eigenvalues $\pm\vartheta_k$ and $\ket{\eta}$ is a product, $\mu$ is the distribution of a sum of independent variables taking the values $\pm\vartheta_k$. With $\lambda_0$ its mean, Hoeffding's lemma \cite{Hoeffding1963} makes the centred sum sub-Gaussian with variance proxy $\Theta=\sum_k\vartheta_k^2$, meaning that its moment generating function is at most that of a Gaussian of variance $\Theta$, so $\int(\lambda-\lambda_0)^{2m}\dd\mu\le2\,m!\,(2\Theta)^m$, and the probability beyond depth $m-1$ is at most $2(2\Theta)^m/m!$, which is below $2^{1-m}$ for $m\ge4\ee\Theta$. Together with Proposition~\ref{prop:graded}(a), this gives
\begin{equation}
 \sum_k\bigl(1-|\ip{\eta_k}{\psi_k}|^2\bigr)\le\cC\le4\ee\,\Theta+2,\qquad\Theta=\sum_k\vartheta_k^2.
 \label{eq:effbounds}
\end{equation}
Summing the tail bounds over all $m\ge1$ without the truncation gives $\cC\le2(\ee^{2\Theta}-1)$, the smaller bound for small $\Theta$, which vanishes with $\Theta$. If instead the spectrum of $G$ lies in an interval of length $2\pi$, as for the Hermitian generator of a unitary operator on the principal branch, choosing $\lambda_0$ at its midpoint gives $|\lambda-\lambda_0|\le\pi$ and
\begin{equation}
 \cC\le\sum_{m\ge1}\min\Bigl\{1,\frac{\pi^{2m}}{(m!)^2}\Bigr\}
 \label{eq:principalcap}
\end{equation}
in every dimension. Equation~\eqref{eq:principalcap} is the unit-time case of the ordered-product bound~\eqref{eq:orderedproduct} for links bounded by $\pi$, and its $m$th term bounds the probability beyond depth $m-1$. For the complexity itself, the bound~\eqref{eq:staticbound} on the site-index current uses the whole off-diagonal matrix and lowers the cap to $\pi$. This is the cap $\cC^{\rm eff}\le\pi$ derived at the opening of Sec.~\ref{sec:emulation}. It holds at all times and, at a readout where $U(t,0)$ has the eigenvalue $-1$, for either choice of the logarithm. The effective-generator spread $\cC^{\rm eff}=x^2<1$ of $H_R$ in Sec.~\ref{subsec:linearchain} is one instance. A mode-wise logarithm, a sum of single-mode terms, obeys the lower bound of Eq.~\eqref{eq:effbounds}. The principal logarithm of a many-body unitary operator is in general not a sum of single-mode terms. Its spread is bounded by a constant independent of the system size and can lie below that lower bound.
\section{Covariant and diabatic spreads after an Ising Kibble--Zurek ramp}\label{sec:kz}
To see the complexities at work as diagnostics in a concrete spatially local many-body protocol, we turn to the transverse-field Ising ring. A slow ramp through the Ising critical point produces a dilute gas of kinks, the walls between ferromagnetic domains. At zero field the kinks are the elementary excitations of the ring, free fermions in the Jordan--Wigner description, and a single reversed spin, the analogue of a magnon, is a pair of kinks. Their number and the lengths of the domains they enclose are different properties of the same state. We ask which of them a Krylov depth resolves. In momentum space both the state and its ground-state reference factorize over pairs. Each application of a mode-wise diabatic generator can excite at most one more pair. In real space the zero-field Ising Hamiltonian preserves the number of spins opposite to the majority orientation, while each transverse-field insertion can change it by one. The general bounds of Sec.~\ref{subsec:general} turn these restrictions into bounds on depth.
Section~\ref{subsec:ramp} fixes the ramp and its reference and relates the diabatic spread to the number of excited pairs, while Sec.~\ref{subsec:isingcov} bounds the covariant spread from below by the minority volume. Section~\ref{subsec:separation} combines locality with kink-fermion parity to prove the separation across the entire Kibble--Zurek window, and Sec.~\ref{subsec:limitorders} follows the crossover from many domains to a single rare pair and fixed-size adiabaticity. Section~\ref{subsec:orderedreadout} moves the readout into the ordered phase, Sec.~\ref{subsec:criticalpreparation} prepares the ring near the critical field, and Sec.~\ref{subsec:depthsummary} collects the fixed-rate size bounds and the evidence for growth beyond the minority volume.

\subsection{The ramp, its reference and the mode-wise diabatic generator}\label{subsec:ramp}\label{subsec:isingeff}
We take the transverse-field Ising ring
\begin{equation}
 H(t)=-J\sum_{j=1}^N\bigl[\sigma^z_j\sigma^z_{j+1}+g(t)\,\sigma^x_j\bigr],\qquad
 g(t)=g_i-\frac{t-t_i}{\tau_Q},
 \label{eq:TFIM}
\end{equation}
with ferromagnetic coupling $J>0$, ramp scale $\tau_Q>0$ and an even number $N\ge4$ of spins, start at the time $t_i$ in the ground state at $g_i>1$, read out at $g_f=g(t_f)$, and write $\Lambda=J\tau_Q$ for the dimensionless ramp time. The initial ground state is even under the global spin flip $\prod_j\sigma^x_j$, which commutes with the Hamiltonian throughout the ramp, so the evolution stays in the even sector. There the Jordan--Wigner momenta are antiperiodic. Mode sums use the $N/2$ positive momenta $k=(2m-1)\pi/N$, $1\le m\le N/2$, one per pair, unless both signs are indicated. The quadratic Hamiltonian preserves the two-dimensional space spanned by the vacuum and the doubly occupied state of each pair $(k,-k)$. The tensor product of these planes contains the initial ground state, and the two-level Hamiltonian on each pair is
\begin{equation}
 H_k(t)=2J\bigl[(g(t)-\cos k)\,\sigma^z+\sin k\,\sigma^x\bigr],
 \label{eq:TFIMmode}
\end{equation}
whose eigenvalues are $\pm\|H_k(t)\|$ with $\|H_k\|=2Jr_k(g)$, where $r_k(g)=[(g-\cos k)^2+\sin^2k]^{1/2}\ge\sin k$. The ground state lies in the $2^{N/2}$-dimensional pair space of these modes, where its gap $2\min_k\|H_k\|$ is at least $4J\sin(\pi/N)$ for every real $g$, because $\sin k\ne0$ on these momenta. The instantaneous ground state is therefore real analytic along the whole real ramp at each finite $N$ \cite{Kato1995}. As $N$ grows, the complex degeneracies $g=\ee^{\pm\ii k}$ of the modes nearest to the critical field approach the real axis, so this analyticity, and with it Proposition~\ref{prop:characterization}(c), is used at fixed $N$.

A mode with $g_f<\cos k<g_i$ passes an avoided crossing. When its preparation and readout lie far from that crossing compared with the Landau--Zener transition time of the mode, its excitation probability, the readout population of its excited level, is $p_k\simeq\exp(-2\pi\Lambda\sin^2k)$ \cite{Landau1932,Zener1932}. For a ramp through $g=1$ to a fixed $-1<g_f<1$, the low-momentum modes $k=O(\Lambda^{-1/2})$, which carry the excitations, meet this condition at large $\Lambda$, and $n_{\rm ex}=\sum_kp_k$ scales as $N\Lambda^{-1/2}$ for $N\gg\sqrt\Lambda\gg1$, the Kibble--Zurek window \cite{Dziarmaga2005}. Appendix~\ref{app:finitetransport} controls the error made by replacing the finite ramp to zero field by the infinite sweep and derives the leading pair density. The upper bound on the excitation probabilities derived there holds when the ramp starts and ends at finite fields.

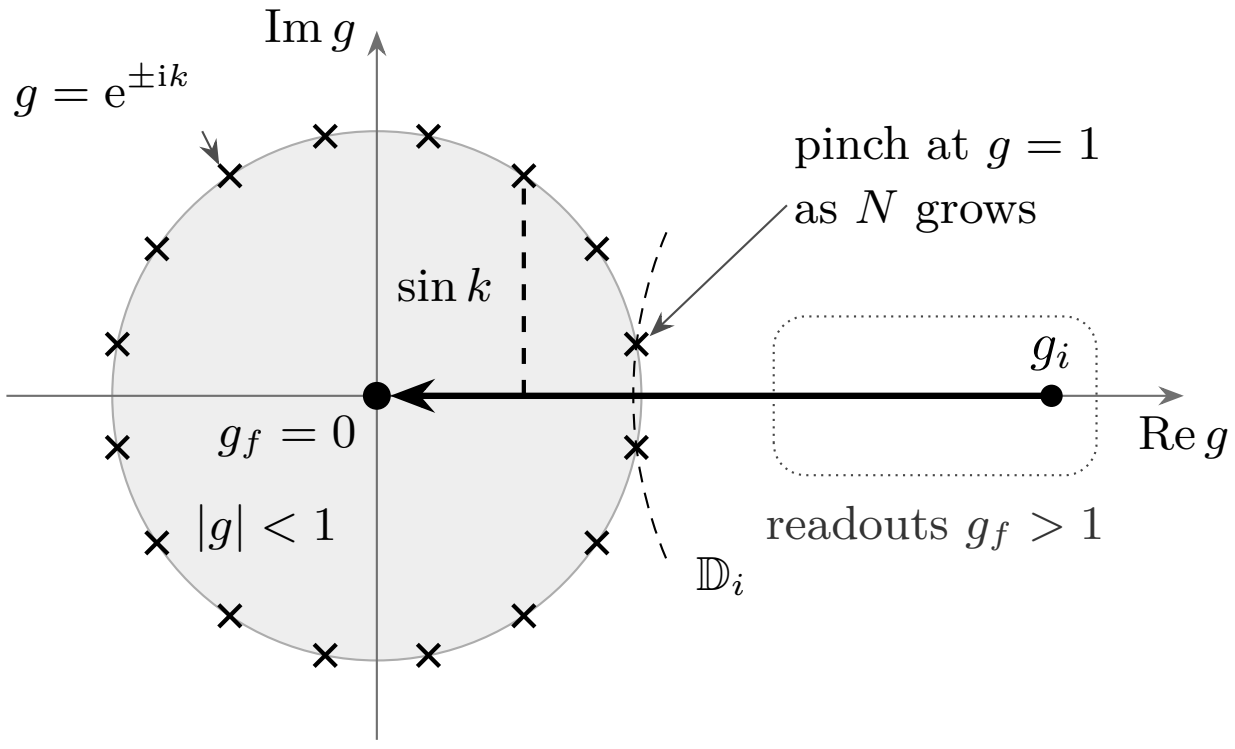
\begin{figure}[t]
\centering
\begin{tikzpicture}[>=Stealth, font=\small, scale=1.75]
  \fill[gray!13] (0,0) circle (1);
  \draw[gray!65] (0,0) circle (1);\draw[densely dashed] (2.55,0) ++(157:1.581) arc (157:203:1.581);\node[font=\footnotesize, anchor=west] at (1.13,-0.68) {$\mathbb D_i$};
  \draw[->, black!56] (-1.4,0) -- (3.05,0) node[below, text=black, font=\footnotesize] {$\Ree g$};
  \draw[->, black!56] (0,-1.3) -- (0,1.38) node[left, text=black, font=\footnotesize] {$\Imm g$};
  \draw[gray!55!black, densely dotted, rounded corners=6pt] (1.5,-0.3) rectangle (2.72,0.3);
  \node[gray!40!black, font=\footnotesize] at (2.11,-0.5) {readouts $g_f>1$};
  \draw[->, very thick] (2.55,0) -- (0.05,0);
  \fill (2.55,0) circle (1.2pt) node[above, yshift=1pt] {$g_i$};
  \fill (0,0) circle (1.5pt);
  \node[below left, font=\footnotesize] at (0,0) {$g_f=0$};
  \pgfmathsetmacro{\ck}{cos(56.25)}
  \pgfmathsetmacro{\sk}{sin(56.25)}
  \draw[dashed, thick] (\ck,0) -- (\ck,\sk);
  \node[anchor=east, font=\footnotesize] at (\ck-0.04,0.42) {$\sin k$};
  \foreach \m in {1,...,16} {
    \pgfmathsetmacro{\a}{(2*\m-1)*180/16}
    \draw[thick] ($(\a:1)+(-0.042,-0.042)$) -- ($(\a:1)+(0.042,0.042)$);
    \draw[thick] ($(\a:1)+(-0.042,0.042)$) -- ($(\a:1)+(0.042,-0.042)$);
  }
  \node[anchor=south east, font=\footnotesize] at (-0.62,0.98) {$g=\ee^{\pm\ii k}$};
  \draw[->, gray!60!black] (-0.66,1.0) -- ($(123.75:1)+(-0.04,0.04)$);
  \draw[->, gray!60!black] (1.55,0.72) -- ($(11.25:1)+(0.05,0.03)$);
  \node[anchor=west, font=\footnotesize, align=left] at (1.5,0.82) {pinch at $g=1$\\as $N$ grows};
  \node[font=\footnotesize] at (-0.42,-0.5) {$|g|<1$};
\end{tikzpicture}
\caption{The complex field plane of the Ising ramp, schematic for $N=16$. The two levels of mode $k=(2m-1)\pi/N$ meet at the complex fields $g=\ee^{\pm\ii k}$, the $N$ roots of $g^N=-1$ on the unit circle (crosses). The ramp (thick arrow) runs along the real axis from $g_i$ to the readout $g_f=0$. For a mode that crosses, the excitation probability $p_k$ is set in the Landau--Zener regime by the gap integral along the dashed path from the avoided crossing $g=\cos k$ to the degeneracy, and hence by $\sin k$, while the abrupt ends of the ramp add terms algebraic in $1/\Lambda$, with $\Lambda=J\tau_Q$ (Sec.~\ref{subsec:limitorders}). As $N$ grows, the degeneracies pinch the real axis at the critical field $g=1$. The reference continues analytically into the disk $|g|<1$ (shaded), of radius $\tau_Q$ in time, which is the scale appearing in the finite-depth factorial lower bound~\eqref{eq:Catalanbound} on the covariant link products. Together with the disk $\mathbb D_i$ about $g_i$ (dashed arc), it forms the two-disk domain $\mathcal G_N$ used for the fixed-rate size bounds of Sec.~\ref{subsec:depthsummary}. Ramps that end at $g_f>1$ stay in a neighbourhood free of degeneracies that does not depend on $N$ (dotted), and their covariant spread is at most extensive (Sec.~\ref{subsec:depthsummary}).}
\label{fig:complexg}
\end{figure}

The two levels of mode $k$ meet at the complex fields $g=\ee^{\pm\ii k}$, the $N$ roots of $g^N=-1$ on the unit circle (Fig.~\ref{fig:complexg}). Along $g=\cos k+\ii y$ the analytically continued level gap $4J(\sin^2k-y^2)^{1/2}$ is real, and twice the absolute imaginary part of its integral from the avoided crossing to the degeneracy, with $\dd t=-\tau_Q\,\dd g$, is $2\pi\Lambda\sin^2k$. The Landau--Zener exponent is thus the Dykhne--Davis--Pechukas exponent discussed in Sec.~\ref{subsec:analyticcontrol}, and in the Landau--Zener regime the excitation of a crossing mode is set by the imaginary part $\sin k$ of its degeneracy. The same degeneracies lie a time $\tau_Q$ from the zero-field readout and set the analyticity radius that Sec.~\ref{subsec:isingcov} compares with the factorial lower bound~\eqref{eq:Catalanbound}, and ramps that end at $g_f>1$ stay at a distance from them independent of $N$, which keeps the covariant spread at most extensive (Sec.~\ref{subsec:depthsummary}). At the zero-field readout the degeneracies are equidistant, so disks about the readout are the natural domains for Eq.~\eqref{eq:conformalbound}, with conformal radius equal to their radius. The plane cut along radial slits from the $N$ degeneracies is also a domain of continuation, with the slightly larger conformal radius $4^{1/N}\tau_Q$.\footnote{At a readout $0<g_f<1$ the disks $|g|<\rho<1$ about the origin of the field plane remain adapted, and their conformal radius at the readout, $\tau_Q(\rho^2-g_f^2)/\rho$, approaches $(1-g_f^2)\tau_Q$, a factor $1+g_f$ above the distance to the unit circle in time units. The actual nearest degeneracy on the finite ring lies at distance $\tau_Q[ (1-g_f)^2+2g_f(1-\cos(\pi/N))]^{1/2}$, tending to $(1-g_f)\tau_Q$ at fixed $g_f$.}

We compare constructions for one state with one reference, the instantaneous ground state $\ket{\eta(t)}=\bigotimes_k\ket{0_k(t)}$, the reference of the diabatic-generator construction below. Here $\ket{0_k(t)}$ and $\ket{1_k(t)}$ are the real instantaneous ground and excited vectors of $H_k(t)$, chosen real analytic in $t$, the state is a product $\ket{\psi}=\bigotimes_k\ket{\psi_k}$, and $p_k=|\ip{1_k(t_f)}{\psi_k}|^2$ at the readout. Because the ramp Hamiltonian is a sum of mode terms and the reference a product, the return kernel factorizes, $\cK(t,s)=\prod_k\bra{0_k(t)}U_k(t,s)\ket{0_k(s)}$ with $U_k$ the propagator of mode $k$, so by Sec.~\ref{subsec:kernel} the covariant chain of the ramp is a functional of $N/2$ two-level kernels, although it lives in a space of dimension $2^{N/2}$.

The sum of the individual two-level spreads is $\sum_k(1-|\ip{0_k}{\psi_k}|^2)=n_{\rm ex}$ for any completed mode bases whose first vectors are $\ket{0_k(t_f)}$. This mode-summed spread differs from the global Krylov-chain spread. Proposition~\ref{prop:graded}(a) bounds the latter below by $n_{\rm ex}$ for every stationary sum of single-mode terms whose chain starts at $\ket{\eta(t_f)}$ and whose Krylov space contains $\ket{\psi}$, including the mode-wise diabatic generator defined next. We write $\cC^{\rm dia}$ for the spread of $\ket{\psi}$ in the Krylov chain of that generator started at $\ket{\eta(t_f)}$ and call it the diabatic spread. Proposition~\ref{prop:graded}(a) also bounds the covariant spread from below by $n_{\rm ex}$, because the Hamiltonian is the sum of the mode terms~\eqref{eq:TFIMmode} and the reference is a product. At every readout field each single-mode first link of Proposition~\ref{prop:graded}(a) is nonzero on these momenta, so the global jets through order $N/2$ are independent. The link is $b_{1,k}=|\dot g|\sin k/[2r_k(g)^2]$, half the rate at which the Bloch vector of the mode turns. The covariant chain contains $\ket{\psi}$ by Proposition~\ref{prop:characterization}(c), since the instantaneous ground state is analytic along the real ramp. The derivative basis starts at the initial paramagnet, and the instantaneous chain at an eigenvector reference stops at its first site, so these two constructions do not enter the comparison. The number of excited pairs is therefore the common lower bound of the covariant and diabatic-generator constructions.

The mode-wise diabatic generator is built from the diabatic unitary operators $D_k=U_kU_{{\rm ad},k}^\dagger$ of the modes, where $U_k$ is the exact evolution and $U_{{\rm ad},k}$ the adiabatic evolution, through the mode-wise logarithms $\Omega_k$, with $\ket{\psi}=\ee^{-\ii\sum_k\Omega_k}\ket{\eta(t_f)}$ up to a phase. It is the effective-generator construction for a moving reference (Appendix~\ref{subsec:discreterelations}), with the adiabatic evolution of the reference as the moving frame and the logarithm taken mode by mode. With $H_k$ traceless, $D_k\in SU(2)$ has eigenvalues $\ee^{\pm\ii\vartheta_k}$, $0\le\vartheta_k\le\pi$, and $\Omega_k$ is the traceless logarithm with eigenvalues $\pm\vartheta_k$, with any rotation axis at $D_k=-I$, where only the angle $\vartheta_k=\pi$ enters the bounds below. The definition of the adiabatic evolution fixes the angles $\vartheta_k$, which enter the upper bound below. Reference~\cite{GrabaritsDelCampoQPT} reports Kibble--Zurek scaling for the parallel-transport version, $U_{{\rm ad},k}=\sum_{n=0,1}\ket{n_k(t)}\bra{n_k(t_i)}$, under which an adiabatic mode keeps its dynamical phase in $D_k$ and $\vartheta_k$ can be close to $\pi$ while the mode carries almost no excitation. We include the dynamical phases,
\begin{equation}
 U_{{\rm ad},k}(t)=\sum_{n=0,1}\exp\Bigl(\mp\ii\int_{t_i}^t\|H_k(s)\|\,\dd s\Bigr)\ket{n_k(t)}\bra{n_k(t_i)},
 \label{eq:adiabatic}
\end{equation}
with the upper sign for the excited vector, so that the diabatic unitary operator of an adiabatic mode is close to the identity and $\vartheta_k$ is small. The principal logarithm of the many-body diabatic unitary operator $\bigotimes_kD_k$ is in general not a sum of single-mode generators, and it equals $\sum_k\Omega_k$ exactly when $\sum_k\vartheta_k<\pi$. By the cap of Sec.~\ref{subsec:general}, which follows from Eq.~\eqref{eq:staticbound}, its spread is at most $\pi$ for every $N$, and it falls below $n_{\rm ex}$ once the ramp creates more than a few pairs.

Appendix~\ref{app:finitetransport} bounds the unitary operator that a swept two-level mode accumulates relative to its adiabatic evolution with both dynamical phases, by one integration by parts. For a ramp to $g_f=0$ it gives
\begin{equation}
 \|D_k-I\|\le
 \begin{cases}
 \min\{2,(3\Lambda\sin^2k)^{-1}\},&0<k\le\pi/2,\\
 \min\{2,(4+g_i)/(16\Lambda)\},&\pi/2\le k<\pi,
 \end{cases}
 \label{eq:Dkbound}
\end{equation}
and, through $\vartheta_k\le\frac\pi2\|D_k-I\|$ and a comparison of the momentum sum with an integral,
\begin{equation}
 \sum_k\vartheta_k^2\le\frac{\pi^2}{3\sqrt6}\frac N{\sqrt\Lambda}+\pi^2+\frac{\pi^2(4+g_i)^2}{1024\Lambda^2}\Bigl(\frac N4+1\Bigr).
 \label{eq:anglesum}
\end{equation}
Equation~\eqref{eq:effbounds} then bounds the diabatic spread of the exact finite ramp by
\begin{gather}
 n_{\rm ex}\le\cC^{\rm dia}\le A_1\frac N{\sqrt\Lambda}+A_0\qquad(\Lambda\ge1),
 \label{eq:diaKZ}\\*
 A_1=4\ee\pi^2\Bigl[\frac1{3\sqrt6}+\frac{(4+g_i)^2}{4096}\Bigr],\qquad
 A_0=4\ee\pi^2\Bigl[1+\frac{(4+g_i)^2}{1024}\Bigr]+2,
 \label{eq:Aconstants}
\end{gather}
where the constants follow from Eq.~\eqref{eq:anglesum} with $\Lambda\ge1$. At $g_i=5$ they give $A_1\approx16.7$, so asymptotically the two bounds on $\cC^{\rm dia}/n_{\rm ex}$ differ by a factor of about $300$, and Eq.~\eqref{eq:diaKZ} fixes the Kibble--Zurek exponent of the diabatic spread while determining its coefficient only within that factor. In the computed range, rings of $200$ to $800$ spins with $2\le\Lambda\le32$ at $g_i=5$, the ratio $\cC^{\rm dia}/n_{\rm ex}$ lies between $1.09$ and $1.15$ (Appendix~\ref{app:checks}). Appendix~\ref{app:finitetransport} extends the upper bound to nonzero readout fields, with absolute constants. The scaling has the freeze-out reading of the Kibble--Zurek mechanism~\cite{Zurek1985,ZurekDornerZoller2005}. For $k\le\pi/2$, Eq.~\eqref{eq:Dkbound} allows an order-one departure from adiabatic evolution in the $O(N/\sqrt\Lambda)$ modes near $k=0$. For the other modes with $k\le\pi/2$ the first bound decreases as $(3\Lambda\sin^2k)^{-1}$, and its squares sum to the same order. For $\pi/2\le k<\pi$ the second bound is $O(\Lambda^{-1})$ at fixed $g_i$. The first bound holds for every mode and every readout field (Appendix~\ref{app:finitetransport}), the form used in Sec.~\ref{subsec:limitorders}. The upper bound uses no Landau--Zener approximation. For the lower bound, the finite-ramp matching in Appendix~\ref{app:finitetransport} gives $n_{\rm ex}\sim N/(4\pi\sqrt{2\Lambda})$ for $N\gg\sqrt\Lambda\gg1$.\footnote{Each excited pair carries two kinks, so the kink density at zero field, $2n_{\rm ex}/N$, is twice the pair density used here.} Thus the number of excited pairs fixes the exponent of $\cC^{\rm dia}$ for the same finite ramp as the upper bound.

With parallel transport the angles $\vartheta_k$ of the adiabatic modes are set by their dynamical phases, which depend on where the ramp starts, so Eq.~\eqref{eq:anglesum} does not hold and the present upper bound does not cover the parallel-transport generator. For the same readout state and reference, the spread of the principal logarithm of $\bigotimes_kD_k$ stays bounded, the mode-wise diabatic generator follows the Kibble--Zurek scaling, and Secs.~\ref{subsec:isingcov} and~\ref{subsec:separation} show that the covariant spread is at least extensive for $N\gg\sqrt\Lambda\gg1$, while it vanishes adiabatically at fixed $N$.

\subsection{The covariant chain at zero field}\label{subsec:isingcov}
\begin{figure}[t]
\centering
\begin{tikzpicture}[>=Stealth, font=\small]
  \def\R{1.75}
  \draw[gray!50] (0,0) circle (\R);
  \foreach \j in {0,...,15} {
    \pgfmathsetmacro{\ang}{90-22.5*\j}
    \coordinate (S\j) at (\ang:\R);
  }
  \foreach \j in {0,1,5,6,7,8,11,12,13,14,15} {
    \draw[->, thick] ($(S\j)+(0,-0.22)$) -- ($(S\j)+(0,0.22)$);
  }
  \foreach \j in {2,3,4,9,10} {
    \fill[gray!25] (S\j) circle (0.27);
    \draw[->, thick] ($(S\j)+(0,0.22)$) -- ($(S\j)+(0,-0.22)$);
  }
  \foreach \a in {1.5,4.5,8.5,10.5} {
    \pgfmathsetmacro{\ang}{90-22.5*\a}
    \draw[gray!60!black, line width=1.1pt] (\ang:\R-0.32) -- (\ang:\R+0.32);
  }
  \node[align=center, font=\footnotesize] at (0,0) {grade $5$\\four kinks};
  \begin{scope}[xshift=2.75cm, yshift=0.95cm,
    nd/.style={circle, draw, inner sep=0pt, minimum size=4.2mm, font=\scriptsize}, lk/.style={thick}]
    \def\dx{0.4}\def\dy{0.52}
    \node[font=\footnotesize, anchor=west] at (-0.1,0.8) {histories of a block of three reversed spins};
    \node[nd] (a0) at (0,0) {1}; \node[nd] (a1) at (\dx,-\dy) {2}; \node[nd] (a2) at (2*\dx,-2*\dy) {3};
    \draw[lk] (a0)--(a1); \draw[lk] (a1)--(a2);
    \node[font=\scriptsize] at (0.4,-1.55) {$3\,2\,1$};
    \node[nd] (b0) at (1.5,0) {1}; \node[nd] (b1) at (1.5+2*\dx,-\dy) {3}; \node[nd] (b2) at (1.5+\dx,-2*\dy) {2};
    \draw[lk] (b0)--(b1); \draw[lk] (b1)--(b2);
    \node[font=\scriptsize] at (1.9,-1.55) {$2\,3\,1$};
    \node[nd] (c0) at (3.0+\dx,0) {2}; \node[nd] (c1) at (3.0,-\dy) {1}; \node[nd] (c2) at (3.0+2*\dx,-\dy) {3};
    \draw[lk] (c0)--(c1); \draw[lk] (c0)--(c2);
    \node[font=\scriptsize, align=center] at (3.4,-1.55) {$1\,3\,2$\\$3\,1\,2$};
    \node[nd] (d0) at (4.5+2*\dx,0) {3}; \node[nd] (d1) at (4.5,-\dy) {1}; \node[nd] (d2) at (4.5+\dx,-2*\dy) {2};
    \draw[lk] (d0)--(d1); \draw[lk] (d1)--(d2);
    \node[font=\scriptsize] at (4.9,-1.55) {$2\,1\,3$};
    \node[nd] (e0) at (6.0+2*\dx,0) {3}; \node[nd] (e1) at (6.0+\dx,-\dy) {2}; \node[nd] (e2) at (6.0,-2*\dy) {1};
    \draw[lk] (e0)--(e1); \draw[lk] (e1)--(e2);
    \node[font=\scriptsize] at (6.4,-1.55) {$1\,2\,3$};
    \node[font=\footnotesize, anchor=west] at (-0.1,-2.3) {each tree carries $4^{-3}$, and $\mathrm{Cat}_3=5$};
  \end{scope}
\end{tikzpicture}
\caption{The minority-volume grading at zero field. Left, a configuration of a ring of sixteen spins with two minority domains, of three and two spins, bounded by four kinks. Its grade, the number of spins in minority domains, is $5$. The field term reverses one spin and changes the grade by at most one, so the covariant vector at site $n$ has grade at most $n$, Proposition~\ref{prop:graded}(b). Right, the six orders in which a block of three reversed spins can be created, listed under the binary trees they form. The spin reversed last is the root, and it separates the earlier ones into blocks on either side. A history weighs $\prod_j(4\nu_j)^{-1}$, with $\nu_j$ the number of minority domains after $j$ reversals (energy denominator $4J\nu_j$ per flip of matrix element $J$). The two histories of the middle tree weigh $4^{-3}/2$ each and the others $4^{-3}$, so every tree carries $4^{-3}$, and the histories of the block sum to $\mathrm{Cat}_3/4^3=5/64$, as in Eq.~\eqref{eq:Catalanbound}.}
\label{fig:grading}
\end{figure}
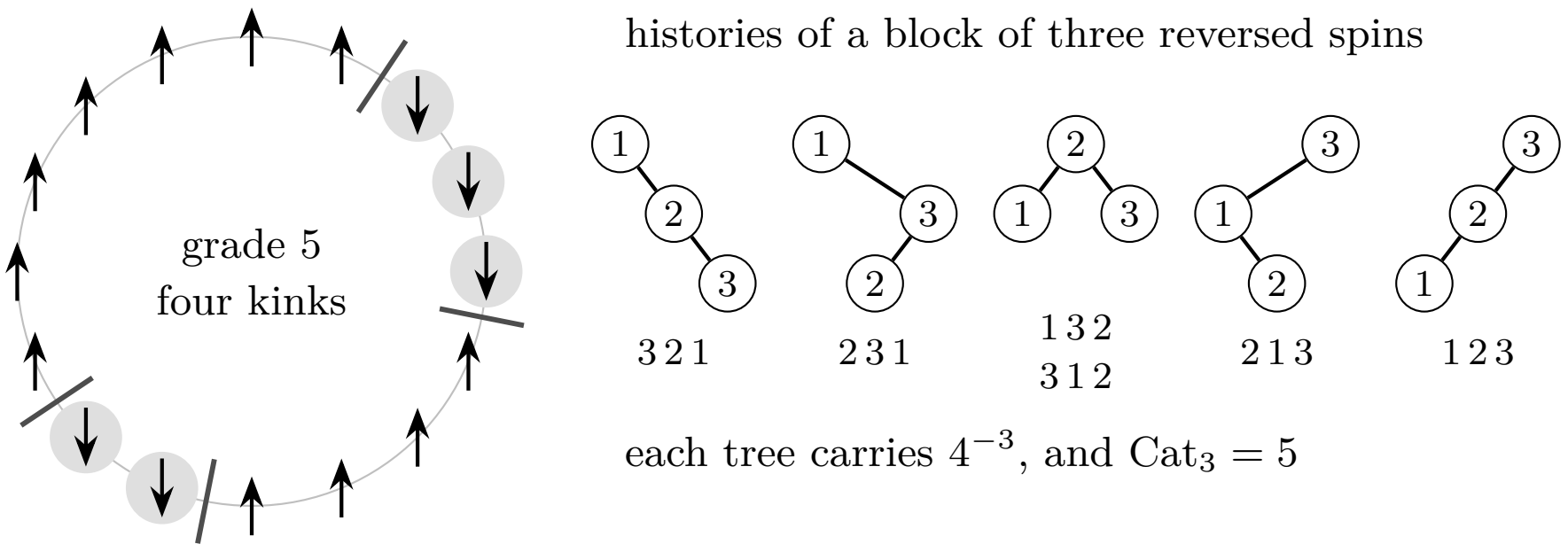

The covariant chain is built from data at the readout, while the excitations were created near the critical field, a time of order $\tau_Q$ earlier. Proposition~\ref{prop:characterization}(c) guarantees that the chain built from these data contains the state, and the grading below shows at what depth. As in Fig.~\ref{fig:endpoint}, the chain is built at zero duration and the state lies at the full duration of the ramp. At zero field the spin-configuration basis makes the grading transparent. The jets are derivatives with respect to the field, so a configuration enters the chain no earlier than the order of perturbation theory around the cat state at which the transverse field first reaches it, and that order is the number of its minority spins. The covariant chain stays in the even sector, so configurations enter through symmetric combinations with their global spin reversals. At $g_f=0$ the readout Hamiltonian $H_0=-J\sum_j\sigma^z_j\sigma^z_{j+1}$ is diagonal in this basis, and its excitations are the kinks. On a ring, define the grading
\begin{equation}
 \cN=\min(\hat N_\downarrow,\hat N_\uparrow)=\tfrac12\bigl(N-|\hat M_z|\bigr),\qquad \hat M_z=\sum_j\sigma^z_j,
 \label{eq:minority}
\end{equation}
the number of spins in minority domains (Fig.~\ref{fig:grading}), which we call the minority volume, with eigenvalues $0,\dots,N/2$. The operator $H_0$ commutes with $\cN$, and $V=-J\sum_j\sigma^x_j$ reverses one spin and changes $\cN$ by at most one. In the even sector the ground state of $H_0$ is the cat state $(\ket{{\Uparrow}}+\ket{{\Downarrow}})/\sqrt2$, nondegenerate and of grade zero. Near the readout the ramp~\eqref{eq:TFIM}, restricted to the even sector that it preserves, has the form of Proposition~\ref{prop:graded}(b), with $g(t_f)=0$, and the reference is the real-analytic instantaneous ground state of $H(t)$ through this cat state.

The first $N/2+1$ jets are linearly independent at the readout. Write $H(\gamma)=H_0+\gamma V$ in the even sector, expand an analytically phased, normalized ground-state vector as $\ket{\eta(\gamma)}=\sum_{n\ge0}\gamma^n\ket{\eta_{(n)}}$ with $\ket{\eta_{(0)}}$ the positive cat state, and let $Q_n$ project onto configurations with $\cN=n$. For $1\le n\le N/2$, projecting the eigenvector equation onto grade $n$ gives
\begin{equation}
 Q_n\ket{\eta_{(n)}}=-(H_0-E_0)^{-1}Q_nV\ket{\eta_{(n-1)}},
 \label{eq:regularpaths}
\end{equation}
because energy corrections and normalization multiply earlier coefficients, which have no component of grade $n$. Every configuration of grade $n$ has positive excitation energy and is reached by a single spin flip that raises the grade from $n-1$, and $-V$ has positive matrix elements, so by induction every configuration of grade $n$ has a positive coefficient in $Q_n\ket{\eta_{(n)}}$. Near the readout $g(t)=(t_f-t)/\tau_Q$, so $\partial_t^n\ket{\eta(t_f)}=(-1)^nn!\,\tau_Q^{-n}\ket{\eta_{(n)}}$, and Eq.~\eqref{eq:topgrade} gives
\begin{equation}
 Q_n\cD^n\ket{\eta(t_f)}=\ii^n\,n!\,\tau_Q^{-n}\,Q_n\ket{\eta_{(n)}}\ne0,\qquad0\le n\le N/2.
 \label{eq:regularflag}
\end{equation}
Each jet $\cD^n\ket{\eta(t_f)}$ lies in $\cR_n$ and has a nonzero component of grade exactly $n$, so the first $N/2+1$ jets are linearly independent, and Proposition~\ref{prop:graded}(b) applies with $n_{\max}=N/2$. Since $\langle|\hat M_z|\rangle\le\langle\hat M_z^2\rangle^{1/2}$, it gives
\begin{equation}
 \cC^{\rm cov}\ge\bigl\langle\min(\hat N_\downarrow,\hat N_\uparrow)\bigr\rangle_\psi\ge\frac12\Bigl(N-\langle\hat M_z^2\rangle_\psi^{1/2}\Bigr).
 \label{eq:minoritybound}
\end{equation}
\par The covariant spread is bounded below by the mean volume of the minority domains. On a ring the number of kinks is even, and when it is nonzero each orientation forms half as many domains as there are kinks, so the minority domains are half as many as the kinks, and each contains at least one spin. A polarized configuration has neither kinks nor minority spins. At zero field each excited pair contributes two kinks \cite{Dziarmaga2010}, so the mean number of kinks is $2n_{\rm ex}$, the mean number of minority domains is $n_{\rm ex}$, and Eq.~\eqref{eq:minoritybound} sharpens the lower bound $n_{\rm ex}$ from the number of minority domains to their volume. The bound refers to the readout at the instant the ramp reaches zero field. A hold at $g=0$ leaves every $z$ statistic unchanged but reduces the covariant chain to its first site (Sec.~\ref{subsec:selection}), whose span no longer contains the state, so the covariant depth, unlike a spin snapshot, belongs to the state together with the arrival of the ramp at the readout. The correlations between the kinks after a slow ramp involve the Kibble--Zurek length, of order $\sqrt\Lambda$. Section~\ref{subsec:separation} turns this picture into bounds on the magnetization, first from real-space locality at every ramp rate and then from kink-fermion parity across the entire Kibble--Zurek window.

The top grade also bounds the covariant Lanczos coefficients at the readout. The first $n$ jets lie in $\cR_{n-1}$, so Eq.~\eqref{eq:regularflag} gives $b_1\cdots b_n(t_f)=\|(1-P_{n-1})\cD^n\ket{\eta(t_f)}\|\ge\|Q_n\cD^n\ket{\eta(t_f)}\|=n!\,\tau_Q^{-n}\|Q_n\ket{\eta_{(n)}}\|$ for $n\le N/2$. It remains to bound an explicit family of top-grade amplitudes. By Eq.~\eqref{eq:regularpaths} the coefficient of a configuration of grade $n<N/2$ is $2^{-1/2}$ times a sum over the sequences in which its $n$ reversed spins can be flipped, each sequence contributing $\prod_j(4\nu_j)^{-1}$, with $\nu_j$ the number of minority domains after $j$ flips. This weight arises because $\nu$ minority domains carry $2\nu$ kinks, an energy $4J\nu$ above the cat state, and each flip has the matrix element $J$. For a union of separated blocks of lengths $l_1,\dots,l_r$ this sum is $4^{-n}\prod_{i=1}^r\mathrm{Cat}_{l_i}$, with the Catalan numbers $\mathrm{Cat}_l=\binom{2l}l/(l+1)$. To see the factorization directly, let $W(S)$ be the path sum for the flipped set $S$ with the factor $4^{-|S|}$ removed, so $W(\varnothing)=1$. Grouping paths by the last flipped site gives $\nu(S)W(S)=\sum_{x\in S}W(S\setminus\{x\})$. For the proposed product of Catalan numbers, deleting a site in a block of length $l$ replaces its factor by $\mathrm{Cat}_a\mathrm{Cat}_{l-1-a}$. Summing over that block restores $\mathrm{Cat}_l$ by the Catalan recursion. Each of the $\nu(S)$ blocks therefore contributes the full product once, proving the formula by induction.

For a single block the choice of last reversal is the root of the binary tree in Fig.~\ref{fig:grading}, with its two subtrees describing the remaining blocks. The normalized even combination of a single block of $n<N/2$ reversed spins and its reversal therefore has the coefficient $\mathrm{Cat}_n/4^n$, the $N$ such combinations are orthonormal, $\|Q_n\ket{\eta_{(n)}}\|\ge\sqrt N\,\mathrm{Cat}_n/4^n$, and
\begin{equation}
 b_1\cdots b_n(t_f)\ge\frac{n!\,\mathrm{Cat}_n\sqrt N}{(4\tau_Q)^n},\qquad 1\le n<N/2,
 \label{eq:Catalanbound}
\end{equation}
with equality $b_1(t_f)=\sqrt N/(4\tau_Q)$ at $n=1$. This first link is the speed $|\dot g|\,\|\ket{\eta_{(1)}}\|$ of the reference, with $\|\ket{\eta_{(1)}}\|^2=N/16$ the quantum metric of the ground-state family at zero field (Sec.~\ref{subsec:covariantchain}). At the critical field $g_f=1$ the same metric, the fidelity susceptibility of the ground state, takes the value $g_{\lambda\lambda}=\sum_{k>0}\sin^2k/[4r_k(1)^4]=N(N-1)/32$ \cite{Damski2013}, which lifts the first link from $O(\sqrt N/\tau_Q)$ to $O(N/\tau_Q)$.\footnote{By Eq.~\eqref{eq:firstlink} this first link is also the uncertainty in the reference of the counterdiabatic term that would keep the ramp in its ground state, a term constructed for this ramp in Ref.~\cite{delCampoRamsZurek2012}.}
Keeping every grade-$n$ configuration adds a binomial term to Eq.~\eqref{eq:Catalanbound}. The result, Eq.~\eqref{eq:Catalancombined} of Appendix~\ref{app:zerofieldrefinements}, matches the scale $\sqrt{n!}\,b_1^n$ of independent factors for $n\ll\sqrt N$, gives the exact second link $b_2=\tau_Q^{-1}[(N+5)/8]^{1/2}$ for $N\ge6$, and strictly strengthens Proposition~\ref{prop:graded}(a), whose factor $4^ne_n(\sin^2k)$ counts isolated reversed spins.

For $1\ll n<N/2$, the lower envelope of the geometric mean $[b_1\cdots b_n]^{1/n}$ from Eq.~\eqref{eq:Catalanbound} is $(n!)^{1/n}\tau_Q^{-1}(\mathrm{Cat}_n/4^n)^{1/n}N^{1/(2n)}$, whose first two factors behave as $n/(\ee\tau_Q)$ up to factors tending to one. This lower envelope is a finite-depth statement, since at fixed $N$ the chain terminates. The reference is singular at the complex degeneracies $g=\ee^{\pm\ii k}$, all a time-distance $\tau_Q$ from the readout (Fig.~\ref{fig:complexg}), and the interaction curve has the analyticity radius $\rho_\xi(t_f)=\tau_Q$. The Hamiltonian of the ramp is linear in time, yet the envelope of order $\sqrt n$ of Eq.~\eqref{eq:polynomialcontrol} does not apply, because that envelope assumes a constant reference and the instantaneous ground state moves, with these degeneracies setting its radius. This identifies the same time scale on both sides of Eq.~\eqref{eq:analyticbound}. The prefactors of the two sides may still differ in their dependence on $N$, because the maximum in that estimate on a complex circle can grow exponentially with $N$, while Eq.~\eqref{eq:Catalanbound} controls a growing number of first links.\footnote{At every fixed depth the single-block coefficients stabilize once $N>2n$. Their generating function in this order of limits shows the same radius, since $\sum_n\mathrm{Cat}_n(g/4)^n=2(1-\sqrt{1-g})/g$ has its branch point at the critical field $g=1$.}
At order $n$, Eq.~\eqref{eq:topgrade} fixes the amplitude at minority volume $n$ from the time derivatives of the reference alone, so the resulting lower bound on the products of links contains no $J$, just as the links of Sec.~\ref{sec:emulation} are not limited by the norm of the drive.

\subsection{Separation across the Kibble--Zurek window}\label{subsec:separation}\label{subsec:longparity}
The diabatic-generator upper bound~\eqref{eq:diaKZ} and the covariant minority-volume bound~\eqref{eq:minoritybound} concern the same physical state and the same reference. Controlling the magnetization by locality turns them into a separation that grows without bound with the ramp time when $N\gg\Lambda$. The kink correlations extend the same asymptotic lower bound per spin to the whole Kibble--Zurek window $N\gg\sqrt\Lambda\gg1$, including rings on which the pair phases can refocus. Two light cones enter, the grading of Proposition~\ref{prop:graded}(b) in the space of configurations, which excludes configurations of minority volume greater than the depth from the corresponding cumulative Krylov subspace, and the Lieb--Robinson bound in real space, which limits the correlations of the final state and with them its magnetization.
\begin{proposition}[Separation of the diabatic and covariant spreads]\label{prop:separation}
Fix $g_i>1$ and $J>0$, ramp linearly to $g_f=0$ on even rings $N\ge4$ from the even ground state, let $\cC^{\rm dia}$ be the spread in the chain of the mode-wise diabatic generator with the dynamical phases carried by the adiabatic evolution, and let $\cC^{\rm cov}$ be the spread in the covariant chain of the instantaneous ground-state reference.
\begin{enumerate}[label=(\alph*),leftmargin=*]
\item There are positive constants $B_0,B_1$, depending on $g_i$ but independent of $N$ and $\Lambda$, such that, with $A_0,A_1$ from Eq.~\eqref{eq:Aconstants}, the first of the following inequalities holds for $\Lambda\ge1$ and the second for every $\Lambda>0$,
\begin{equation}
 \cC^{\rm dia}\le A_1\frac N{\sqrt\Lambda}+A_0,\qquad
 \cC^{\rm cov}\ge\frac12\Bigl[N-\sqrt{N(B_0+B_1\Lambda)}\Bigr].
 \label{eq:separation}
\end{equation}
\item Along $\Lambda\to\infty$ with $N/\Lambda\to\infty$,
\begin{equation}
 \liminf\frac{\cC^{\rm cov}}N\ge\frac12,\qquad
 \frac{\cC^{\rm dia}}N=O(\Lambda^{-1/2}),\qquad
 \liminf\frac{\cC^{\rm cov}}{\sqrt\Lambda\,\cC^{\rm dia}}\ge\frac1{2A_1}.
 \label{eq:separationlimits}
\end{equation}
\item The relations of Eq.~\eqref{eq:separationlimits} hold along $\Lambda\to\infty$ with $N/\sqrt\Lambda\to\infty$, that is, throughout the Kibble--Zurek window, Eq.~\eqref{eq:windowhalf}.
\end{enumerate}
\end{proposition}
\begin{proof}
The first inequality in Eq.~\eqref{eq:separation} is Eq.~\eqref{eq:diaKZ}. For the second, the initial paramagnet has a unique ground state with a gap bounded below uniformly in $N$ at fixed $g_i>1$, the local terms of the ramp are bounded by $J(1+g_i)$, and the ramp lasts $T=g_i\tau_Q$. Appendix~\ref{app:correlations} combines the exponential clustering of the initial ground state with the Lieb--Robinson bound for the time-dependent ramp and obtains, for the final state,
\begin{equation}
 |\langle\sigma^z_0\sigma^z_j\rangle_c|\le\min\bigl\{1,A_{\rm LR}\,\ee^{-\mu_{\rm LR}[\dist(0,j)-v_{\rm LR}T]}\bigr\},
 \label{eq:LRcorrelations}
\end{equation}
with positive constants $A_{\rm LR}$, $\mu_{\rm LR}$ and $v_{\rm LR}=O(J)$ that depend on $J$ and $g_i$ alone. The global spin flip keeps $\langle\sigma^z_j\rangle=0$, so the connected correlations in Eq.~\eqref{eq:LRcorrelations} equal the full correlations $\langle\sigma^z_0\sigma^z_j\rangle$, and each distance $r\ge1$ occurs at most twice on the ring. Bounding the terms with $r\le v_{\rm LR}T$ by $1$ and summing the geometric tail gives
\begin{equation}
 \sum_j\langle\sigma^z_0\sigma^z_j\rangle\le1+2\sum_{r\ge1}\min\bigl\{1,A_{\rm LR}\,\ee^{-\mu_{\rm LR}(r-v_{\rm LR}T)}\bigr\}\le B_0+B_1\Lambda,
 \label{eq:susceptibility}
\end{equation}
with $B_0=1+2A_{\rm LR}/(1-\ee^{-\mu_{\rm LR}})$ and $B_1=2g_iv_{\rm LR}/J$. Translation invariance gives $\langle\hat M_z^2\rangle=N\sum_j\langle\sigma^z_0\sigma^z_j\rangle\le N(B_0+B_1\Lambda)$, and Eq.~\eqref{eq:minoritybound} gives the second inequality. Dividing both bounds by $N$ in the stated limit gives Eq.~\eqref{eq:separationlimits}, with the ratio read as $+\infty$ where $\cC^{\rm dia}$ vanishes. The lower bound holds for every $\Lambda>0$ because its proof uses the ramp time only through the duration $T$ in Eq.~\eqref{eq:susceptibility}, and Eq.~\eqref{eq:regularflag} holds for every $\tau_Q$. Part~(c) is proved below, where Proposition~\ref{prop:windowparity} (Appendix~\ref{subsec:windowparity}) gives $\langle\hat M_z^2\rangle=o(N^2)$ throughout the window.
\end{proof}
The constants come from worst-case estimates, so Eq.~\eqref{eq:separationlimits} is asymptotic. With Eq.~\eqref{eq:Aconstants} at $g_i=5$, a preparation deep in the paramagnet that also serves as the benchmark for the computations of Sec.~\ref{subsec:depthsummary} and Appendix~\ref{app:checks}, the guaranteed ratio $\sqrt\Lambda/(2A_1)$ exceeds one only once $\Lambda$ is of order $10^3$. Appendix~\ref{app:checks} lists the exact and high-precision computations that corroborate Eqs.~\eqref{eq:diaKZ}, \eqref{eq:minoritybound} and~\eqref{eq:Catalanbound} independently of the proofs.
In the sudden limit the state is the initial paramagnet and $\cC^{\rm cov}\ge\tfrac12\bigl(N-\sqrt{NB_0}\bigr)$, while the number of excited pairs, and with it $\cC^{\rm dia}$, is of order $N$ as well.\footnote{For $g_i\to\infty$ the spins are independent, the down-spin number $\hat N_\downarrow$ is binomial and the minority volume is $\min(\hat N_\downarrow,N-\hat N_\downarrow)$, and the first bound of Eq.~\eqref{eq:minoritybound} is $N/2-N\binom N{N/2}/2^{N+1}=N/2-\sqrt{N/(2\pi)}\,[1+O(1/N)]$, so a deficit of order $\sqrt N$ belongs to the count itself.} For $N\gg1+\Lambda$ the minority-volume lower bound is $N/2$ up to a relative correction of order $((1+\Lambda)/N)^{1/2}$. This is a one-sided statement about the covariant spread, whose growth above that bound Eq.~\eqref{eq:cubicbound} of Sec.~\ref{subsec:depthsummary} limits to the order $N^3$.

By Eq.~\eqref{eq:separationlimits}, for $N\gg\Lambda\gg1$ the covariant and diabatic-generator constructions differ, for the same post-ramp state and ground-state reference, by a factor that grows at least as $\sqrt\Lambda$. The two constructions assign different spread per excited pair. The kinks are twice as many as the excited pairs, so $N/(2n_{\rm ex})$ is the inverse mean kink density, and Eqs.~\eqref{eq:diaKZ} and~\eqref{eq:separation} give
\begin{equation}
 \frac{\cC^{\rm cov}}{n_{\rm ex}}\ge\frac N{2n_{\rm ex}}\Bigl[1-\Bigl(\frac{B_0+B_1\Lambda}N\Bigr)^{1/2}\Bigr],\qquad
 \frac N{2n_{\rm ex}}\ge\frac{\sqrt\Lambda}{2A_1+2A_0\sqrt\Lambda/N}.
 \label{eq:separationratios}
\end{equation}
The second inequality holds for $\Lambda\ge1$, as Eq.~\eqref{eq:diaKZ} does, and both assume $n_{\rm ex}>0$. Combining the first inequality with Eq.~\eqref{eq:finitepairdensity} ($n_{\rm ex}\sim N/(4\pi\sqrt{2\Lambda})$) gives $\liminf\,\cC^{\rm cov}/(\sqrt\Lambda\,n_{\rm ex})\ge 2\pi\sqrt2$ as $\Lambda\to\infty$ and $N/\Lambda\to\infty$. On average, each excited pair thus accounts for at least a Kibble--Zurek length on the covariant chain, while its cost on the chain of the mode-wise diabatic generator remains bounded. Since the minority-volume bound is the same half ring at every rate in this regime, the factor $\sqrt\Lambda$ comes from the diabatic spread, which counts the kinks. Each application of the mode-wise diabatic generator changes at most one pair factor, and the two-sided bounds put its spread on the scale of the number of excited pairs. At zero field each covariant jet raises the minority volume by at most one, so resolving a configuration with $\ell$ minority spins requires depth at least $\ell$. The covariant lower bound therefore weights the domains by their volume. The size condition $N\gg\Lambda$ comes from the general locality estimate, which treats every pair of spins inside the Lieb--Robinson light cone of the whole ramp, of length of order $\Lambda$, as fully correlated, whereas the Kibble--Zurek length is of order $\sqrt\Lambda$. The kink correlation across a segment permits a sharper test at every size in the Kibble--Zurek window.

\par The state at the readout is a pure Gaussian state of kinks, so a spin correlation measures the parity of the kinks in the intervening segment. At zero field the kinks are free fermions. With the Jordan--Wigner fermions $c_j$ on the sites, whose momenta are those of Sec.~\ref{subsec:ramp}, put $A_j=c_j^\dagger+c_j$ and $B_j=c_j^\dagger-c_j$, so that $\sigma^z_j\sigma^z_{j+1}=B_jA_{j+1}$. The bond operators $f_j=\tfrac12(A_{j+1}+B_j)$ obey canonical anticommutation relations, $f_j^\dagger f_j=\tfrac12(1-\sigma^z_j\sigma^z_{j+1})$ is the indicator of a kink on the bond between the spins $j$ and $j+1$, and $H_0=2J\sum_jf_j^\dagger f_j$ up to a constant. Up to conventions they are the kink fermions of Refs.~\cite{NowakDziarmaga2021,DziarmagaRams2022}, where their correlations after this ramp were obtained. The final state is a product, over the pairs $(k,-k)$ of their momentum modes, of superpositions of the empty and the doubly occupied pair, with the occupations $p_k$ \cite{Dziarmaga2005}, so the kinks are created in independent pairs, with the number statistics of Ref.~\cite{delCampo2018}. Such a state is fixed by its normal correlations $\varrho_m$, which conserve the number of kinks, and its pair correlations $\Delta_m$,
\begin{equation}
 \begin{gathered}
 \langle f_j^\dagger f_{j+m}\rangle=\varrho_m=\frac1N\sum_kp_k\cos(km),\qquad
 \langle f_jf_{j+m}\rangle=\Delta_m=\frac1N\sum_k\hat\Delta_k\,\ee^{-\ii km},\\
 \hat\Delta_{-k}=-\hat\Delta_k,\qquad|\hat\Delta_k|^2=p_k(1-p_k),\qquad\varrho_0=\frac{2n_{\rm ex}}N,
 \end{gathered}
 \label{eq:kinkcorrelations}
\end{equation}
where the sums run over the $N$ momenta $\pm k$ with $p_{-k}=p_k$, $\varrho_0$ is the mean density of kinks, and the phase of the pair amplitude $\hat\Delta_k$ is the relative phase of the doubly occupied and the empty pair.\footnote{Because $\hat\Delta_{-k}=-\hat\Delta_k$, the pair correlation $\Delta_m$ is a sine series in $m$. The harmonic $\sin(km)$ is proportional to the amplitude of the doubly occupied pair $(k,-k)$ for two kinks at separation $m$, which enclose a domain of $m$ reversed spins.}

The two-spin operator $\sigma^z_0\sigma^z_d=\prod_{j=0}^{d-1}(1-2f_j^\dagger f_j)$ is the parity of the number of kinks between the two spins. By Wick's theorem the expectation of the parity of a set of modes in a Gaussian state is, up to a sign, the Pfaffian of their covariance matrix $\Gamma_{ab}=\tfrac\ii2\langle[\gamma_a,\gamma_b]\rangle$, where $\gamma_{2j+1}=f_j+f_j^\dagger$ and $\gamma_{2j+2}=-\ii(f_j-f_j^\dagger)$ are the Majorana operators of the modes. The modulus of this Pfaffian is the product of the numbers $0\le\lambda_i\le1$ in the eigenvalue pairs $\pm\ii\lambda_i$ of that real antisymmetric matrix. Since $\lambda\le\exp[-\tfrac12(1-\lambda^2)]$,
\begin{equation}
 \begin{gathered}
 |\langle\sigma^z_0\sigma^z_d\rangle|=\prod_i\lambda_i\le\ee^{-\mathcal J_d},\qquad
 \mathcal J_d=\frac12\sum_i(1-\lambda_i^2)=2\bigl(\Upsilon_d+\widetilde\Upsilon_d\bigr),\\
 \Upsilon_d=\sum_{m=1}^{N-1}\min(m,d,N-m)\,\varrho_m^2,\qquad
 \widetilde\Upsilon_d=\sum_{m=1}^{N-1}\min(m,d,N-m)\,|\Delta_m|^2,
 \end{gathered}
 \label{eq:kinkparity}
\end{equation}
for $1\le d\le N/2$. The second expression for $\mathcal J_d$ is where the purity of the final state enters. The covariance matrix of the whole ring then squares to minus the identity, so $2\sum_i(1-\lambda_i^2)$ is the sum of the squares of its entries that connect the segment to its complement, each such pair of Majorana operators counted once, which is $8\sum(|\langle f_j^\dagger f_l\rangle|^2+|\langle f_jf_l\rangle|^2)$ over the bonds $j$ inside and $l$ outside. The number $\mathcal J_d$ is the impurity $\operatorname{Tr}\Pi(1-\Pi)$ of the segment, where $\Pi$ is the matrix of the correlations of its operators $f_j$ and $f_j^\dagger$. It vanishes when the segment is in a pure state. Reference~\cite{Cincio2007} used it for a block of spins after this ramp, as a measure of the entanglement of the block with the rest of the chain (see also Ref.~\cite{CherngLevitov2006} for the entropy and correlations of a driven chain). For large $\Lambda$ its pair part saturates at $\ln\Lambda/(2\pi^2)$, to leading order in $\ln\Lambda$, once the block is longer than the dephasing length, the distance by which the two kinks of a pair move apart before the readout. Kinks of momenta $\pm k$ separate at the relative group velocity $4Jgk/(1-g)$ after the crossing and end about $4\Lambda k\ln(1/k)$ apart, which is of order $\sqrt\Lambda\ln\Lambda$ for the typical momenta $k\sim\Lambda^{-1/2}$. Equation~\eqref{eq:kinkparity} holds at every distance and for every set of pair amplitudes, and it uses no clustering. An order-parameter correlation close to one would need the bonds between the two spins to be almost unentangled with the rest of the ring.

The normal correlations $\varrho_m$ alone already keep $\Upsilon_d\ge1/(2\pi)$ along $d\gg\sqrt\Lambda$ (Eq.~\eqref{eq:kinklimit}), giving an occupation-only extensive lower bound $\liminf\cC^{\rm cov}/N\ge c_\ast=(1-\ee^{-1/(2\pi)})/2\approx0.074$ across the entire Kibble--Zurek window (Eq.~\eqref{eq:windowlimits} of Appendix~\ref{app:finitetransport}). Recovering the full minority fraction $1/2$, and hence the inverse mean kink density $N/(2n_{\rm ex})$ per excited pair, brings in pair coherence.

On sufficiently long rings, $N\gg\sqrt{\Lambda\ln\Lambda}$, the pair phases disperse over many separations. The two kinks of a pair leave the critical region with opposite momenta and move apart during the rest of the ramp, so the pair correlations spread over separations up to the dephasing length, wrapping around the ring when it is shorter, while carrying total weight $\sum_m|\Delta_m|^2=N^{-1}\sum_kp_k(1-p_k)\simeq(\sqrt2-1)/(4\pi\sqrt\Lambda)$. A segment shorter than the dephasing length therefore holds kinks whose partners lie outside it, and its impurity grows linearly with its length. Appendix~\ref{app:finitetransport} proves that, along $\Lambda\to\infty$ with $N/\sqrt{\Lambda\ln\Lambda}\to\infty$ and for every fixed $K>0$, a distance measured in units of the Kibble--Zurek length $\sqrt\Lambda$,
\begin{equation}
 \liminf\ \min_{K\sqrt\Lambda\le d\le N/2}\widetilde\Upsilon_d\ \ge\ \frac{(\sqrt2-1)K}{4\pi}.
 \label{eq:pairweight}
\end{equation}
By Eq.~\eqref{eq:kinkparity} the order-parameter correlation at every distance $d\ge K\sqrt\Lambda$ is then at most $\exp[-(\sqrt2-1)K/(2\pi)]$ in the limit. Since at most $2K\sqrt\Lambda+1$ spins lie closer than $K\sqrt\Lambda$ to a given spin, $\langle\hat M_z^2\rangle/N^2\le(2K\sqrt\Lambda+1)/N+\max_{d\ge K\sqrt\Lambda}|\langle\sigma^z_0\sigma^z_d\rangle|$, and sending $K\to\infty$ last gives $\langle\hat M_z^2\rangle/N^2\to0$.

On shorter rings ($\sqrt\Lambda\ll N\lesssim\sqrt{\Lambda\ln\Lambda}$) different pair phases can refocus at the sampled momenta, yet arbitrary pair phases still cannot evade the loss of magnetic order. Two cases cover all phases, and the second is topological in origin. If the impurity of a long segment grows, Eq.~\eqref{eq:kinkparity} forces its parity to vanish directly. If instead its impurity stays bounded along a subsequence, nearby momenta carry nearly equal pair amplitudes on average, and a limiting pure, translation-invariant covariance of a paired (Bogoliubov--de Gennes) fermion state emerges on the Kibble--Zurek length scale $\sqrt\Lambda$. Because the limiting kink occupation inverts from $p(0)=1$ at zero momentum to $p(\infty)=0$ far outside the excited band, this paired fermion state carries the topological value of the Kitaev $\mathbb Z_2$ Majorana index \cite{Kitaev2001}.\footnote{By Kitaev's criterion the index is the product of the signs of $1-2p$ at the two particle--hole invariant momenta, here zero and infinity, which is $-1$, as for a weak-pairing $p$-wave superconductor.} Any open cut (splitting the ring at the ends of a finite spin segment) of such a state hosts an unpaired Majorana zero mode in its entanglement spectrum, the spectrum of the state reduced to one side \cite{Fidkowski2010}. This zero mode forces a zero eigenvalue in the half-line covariance, the correlation matrix restricted to that side, and makes even and odd segment parity equally probable. Proposition~\ref{prop:windowparity} in Appendix~\ref{subsec:windowparity} proves this dichotomy for arbitrary pair phases without regularity assumptions and transfers the boundary zero mode back to the finite ring, giving $\langle\hat M_z^2\rangle/N^2\to0$ throughout the Kibble--Zurek window. With Eqs.~\eqref{eq:minoritybound}, \eqref{eq:finitepairdensity} and~\eqref{eq:diaKZ}, along $\Lambda\to\infty$ with $N/\sqrt\Lambda\to\infty$,
\begin{equation}
 \liminf\frac{\cC^{\rm cov}}N\ge\frac12,\qquad
 \liminf\frac{\cC^{\rm cov}}{\sqrt\Lambda\,n_{\rm ex}}\ge2\pi\sqrt2,\qquad
 \liminf\frac{\cC^{\rm cov}}{\sqrt\Lambda\,\cC^{\rm dia}}\ge\frac1{2A_1}.
 \label{eq:windowhalf}
\end{equation}
Since the minority volume equals $(N-|\hat M_z|)/2$, its mean divided by $N$ tends to $1/2$ whenever $\langle\hat M_z^2\rangle=o(N^2)$. A typical outcome also has a depth of at least half the ring up to a subextensive correction. Indeed, for any fixed $0<u<1/2$, the projector inclusion used to prove Proposition~\ref{prop:graded}, applied in its case~(b) to the minority volume~\eqref{eq:minority}, bounds the probability of a depth below $(1/2-u)N$ by $\Pr(|M_z|>2uN)\le\langle\hat M_z^2\rangle/(4u^2N^2)$, which tends to zero. In the ratio of means, Eq.~\eqref{eq:windowhalf} bounds $\cC^{\rm cov}/n_{\rm ex}$ from below by the inverse mean kink density to leading order. The cubic upper bound~\eqref{eq:cubicbound} of Sec.~\ref{subsec:depthsummary} still leaves room for additional depth among configurations of equal minority volume.

The dephasing estimate guarantees only a slow approach on large rings. With the saturation value $2\widetilde\Upsilon_d\simeq\ln\Lambda/(2\pi^2)$ that Ref.~\cite{Cincio2007} obtains for slow ramps and blocks longer than the dephasing length, and the asymptotic lower bound $2\Upsilon_d\ge1/\pi$ of Eq.~\eqref{eq:kinklimit}, the impurity of such a segment is at least $1/\pi+\ln\Lambda/(2\pi^2)$ to leading order, and Eq.~\eqref{eq:kinkparity} then bounds the order-parameter correlation by $\Lambda^{-1/(2\pi^2)+o(1)}$, a small power of the ramp time. Within the dephasing length the correlation itself is known asymptotically from that evaluation, an oscillating decay with rate $-(\pi\sqrt\Lambda)^{-1}\int_0^\infty \ln|1-2\ee^{-2\pi x^2}|\,\dd x$ per site, with $x=k\sqrt\Lambda$ the scaled momentum. The rate $(\sqrt2-1)/(2\pi\sqrt\Lambda)$ of Eq.~\eqref{eq:pairweight} is the first term of the expansion of that integral in powers of $p_k(1-p_k)$. For $\sqrt\Lambda\ll N\lesssim\sqrt{\Lambda\ln\Lambda}$ the boundary-mode argument gives the limit without a rate. The size $\sqrt{\Lambda\ln\Lambda}$ is the one below which the phases of the pairs can coincide at the sampled momenta, since the pair phase has curvature of order $\Lambda\ln\Lambda$ in momentum and its second differences on the momentum grid, of order $\Lambda\ln\Lambda/N^2$, are small only above that size. This size is shorter than the dephasing length $\sqrt\Lambda\ln\Lambda$ over which the two kinks of a pair separate.

\subsection{Adiabaticity at fixed and growing size}\label{subsec:limitorders}
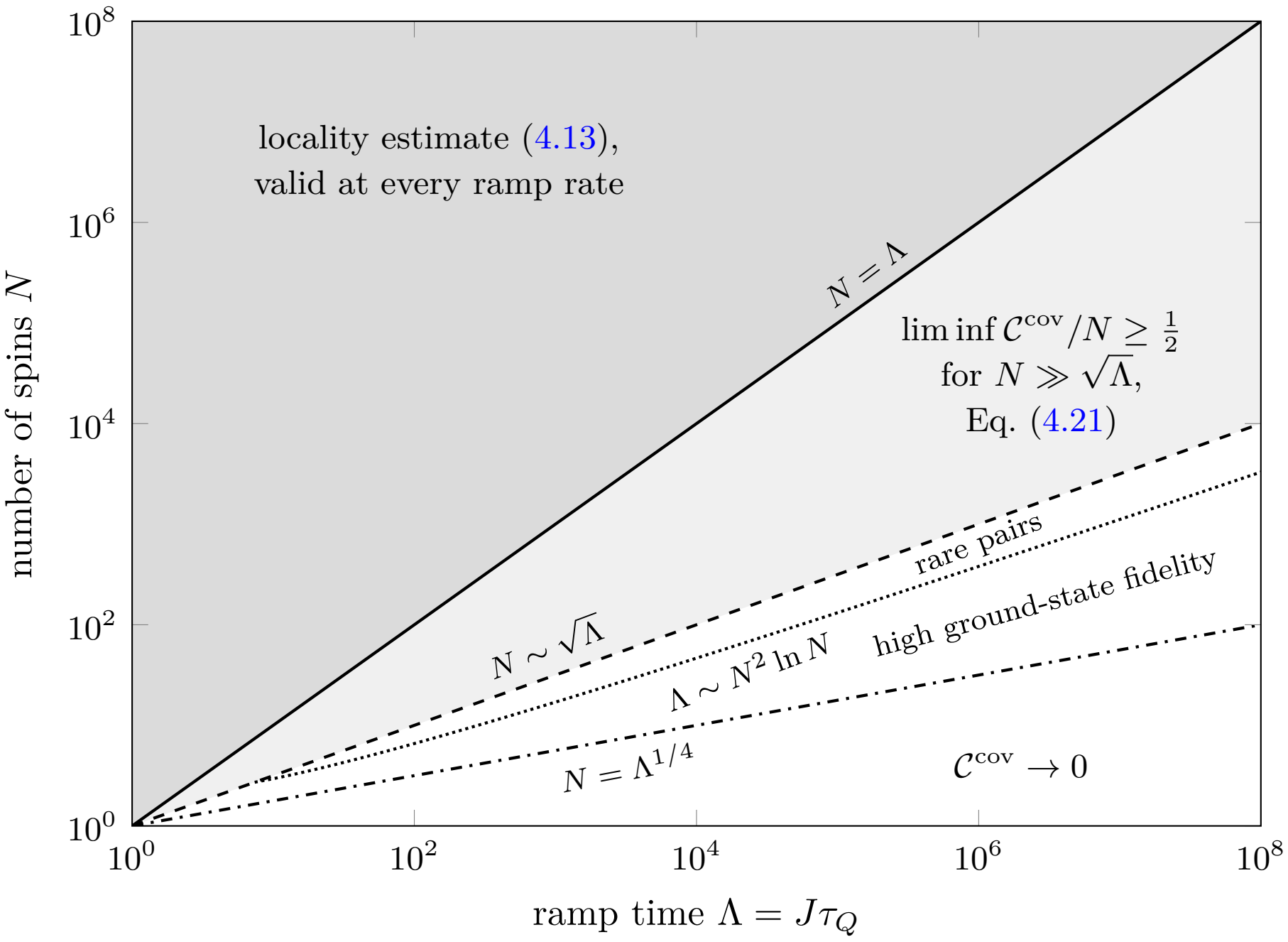
\begin{figure}[t]
\centering
\begin{tikzpicture}
\begin{axis}[xmode=log, ymode=log, xmin=1, xmax=1e8, ymin=1, ymax=1e8,
  width=0.8\textwidth, height=0.6\textwidth, axis on top,
  xlabel={ramp time $\Lambda=J\tau_Q$}, ylabel={number of spins $N$},
  xtick={1,1e2,1e4,1e6,1e8}, ytick={1,1e2,1e4,1e6,1e8},
  tick label style={font=\footnotesize}, label style={font=\small}]
\fill[gray!28] (axis cs:1,1) -- (axis cs:1,1e8) -- (axis cs:1e8,1e8) -- cycle;
\fill[gray!12] (axis cs:1,1) -- (axis cs:1e8,1e8) -- (axis cs:1e8,1e4) -- cycle;
\addplot[thick, domain=1:1e8, samples=2] {x};
\addplot[thick, dashed, domain=1:1e8, samples=2] {sqrt(x)};
\addplot[thick, densely dotted, domain=7.39:1e8, samples=60] {sqrt(2*x/ln(x))};
\addplot[thick, dash dot, domain=1:1e8, samples=2] {x^(0.25)};
\node[font=\footnotesize, align=center] at (axis cs:150,4e6) {locality estimate~\eqref{eq:separation},\\valid at every ramp rate};
\node[font=\footnotesize, align=center] at (axis cs:2.8e6,3e4) {$\liminf\cC^{\rm cov}/N\ge\tfrac12$\\for $N\gg\sqrt\Lambda$,\\Eq.~\eqref{eq:windowhalf}};
\node[font=\scriptsize, rotate=15] at (axis cs:3e6,162) {high ground-state fidelity};
\node[font=\footnotesize] at (axis cs:2e6,4) {$\cC^{\rm cov}\to0$};
\node[font=\scriptsize, rotate=20.5] at (axis cs:1e6,620) {rare pairs};
\node[font=\scriptsize, rotate=20.5, anchor=north] at (axis cs:2e4,64) {$\Lambda\sim N^2\ln N$};
\node[font=\scriptsize, rotate=10.6, anchor=north] at (axis cs:3e3,7.4) {$N=\Lambda^{1/4}$};
\node[font=\scriptsize, rotate=37, anchor=south] at (axis cs:2e5,2e5) {$N=\Lambda$};
\node[font=\scriptsize, rotate=20.5, anchor=south] at (axis cs:1e3,31.6) {$N\sim\sqrt\Lambda$};

\end{axis}
\end{tikzpicture}
\caption{Regimes of the separation, schematic, with the lines $N=\Lambda$ (solid), $N=\sqrt\Lambda$ (dashed), $\Lambda\sim N^2\ln N$ (dotted) and $N=\Lambda^{1/4}$ (dash-dotted). The two shaded regions together are the Kibble--Zurek window $N\gg\sqrt\Lambda\gg1$, where the diabatic spread obeys $\cC^{\rm dia}=O(N/\sqrt\Lambda)$. Above the solid line locality alone gives the covariant-spread bound $\cC^{\rm cov}\ge\tfrac12N-O(\sqrt{N\Lambda})$, Eq.~\eqref{eq:separation}. Throughout the Kibble--Zurek window the long-segment parity bound gives $\liminf\cC^{\rm cov}/N\ge\tfrac12$, Eq.~\eqref{eq:windowhalf}. For $\Lambda/N^2\to\infty$ ground-state fidelity tends to one. On the scale of the dotted curve, for example along $\Lambda=N^2\ln N/(4\pi^3)$, rare delocalized pairs still make the mean depth grow although the fidelity tends to one (Sec.~\ref{subsec:limitorders}). The covariant spread vanishes along paths with $N^4/\Lambda\to0$, Eq.~\eqref{eq:jointadbound}. The diabatic spread vanishes along every path with $N^2/\Lambda\to0$. The adiabatic limit at fixed size ends in the lowest region and the joint limit with $N/\Lambda\to\infty$ in the uppermost one, Eqs.~\eqref{eq:limitorders} and~\eqref{eq:separationlimits}.}
\label{fig:regimes}
\end{figure}

The loss of order assumes a growing number of Kibble--Zurek domains on the ring. At fixed size the covariant spread decays in the adiabatic limit. The complete covariant flag spans the $2^{N/2}$-dimensional pair space, as follows by continuation around the mode degeneracies in Appendix~\ref{app:modesums}, and starts at $\ket{\eta(t_f)}$, so every site index is at most $2^{N/2}-1$ and
\begin{equation}
 \cC^{\rm cov}\le(2^{N/2}-1)\Bigl[1-\prod_k(1-p_k)\Bigr]\le(2^{N/2}-1)\min\Bigl\{1,\sum_kp_k\Bigr\}.
 \label{eq:finiteNoverlapbound}
\end{equation} The bracket is the infidelity $I_\psi=1-|\ip{\eta(t_f)}{\psi}|^2$, the probability of leaving the ordered ground state. The transport estimate of Appendix~\ref{app:finitetransport} gives $p_k\le\|D_k-I\|^2\le(9\Lambda^2\sin^4k)^{-1}$ for every mode, and $\sum_k\csc^4k=(N^4+8N^2)/48$ by Eq.~\eqref{eq:csc4}, so
\begin{equation}
 \cC^{\rm cov}(N,\Lambda)\le(2^{N/2}-1)\min\Bigl\{1,\frac{N^4+8N^2}{432\Lambda^2}\Bigr\}.
 \label{eq:finiteNadiabatic}
\end{equation}
Together with Eq.~\eqref{eq:separation} this gives, over even rings,
\begin{equation}
 \lim_{N\to\infty}\lim_{\Lambda\to\infty}\frac{\cC^{\rm cov}(N,\Lambda)}N=0,\qquad
 \liminf_{\Lambda\to\infty}\,\liminf_{N\to\infty}\frac{\cC^{\rm cov}(N,\Lambda)}N\ge\frac12 .
 \label{eq:limitorders}
\end{equation}
The adiabatic limit at fixed size and the joint limit of Eq.~\eqref{eq:separationlimits} are different procedures (Fig.~\ref{fig:regimes}), and the covariant spread distinguishes the two limits. In physical terms, its lower bound~\eqref{eq:minoritybound} reads the magnetization of the final state, and the two procedures differ in whether that state keeps long-range order. At fixed $N$ the state approaches the cat state $\ket{\eta(t_f)}$, of grade zero with $\langle\hat M_z^2\rangle=N^2$, and $\cC^{\rm cov}\to0$. When $N$ grows faster than $\Lambda$, Eq.~\eqref{eq:LRcorrelations} confines the correlations to distances of order $\Lambda$, $\langle\hat M_z^2\rangle=O(N\Lambda)$ is small compared with $N^2$, the order is lost, and the minority domains fill about half the ring. By Eq.~\eqref{eq:windowhalf} the order is lost whenever the ring is much longer than the Kibble--Zurek length $\sqrt\Lambda$. The lower bound on the covariant spread counts the domains that destroy the order by their volume, which is how it distinguishes the two limits. Slow ramps of low-dimensional gapless systems can have noncommuting limits of rate and size already for local quantities \cite{PolkovnikovGritsev2008}. Here the pair density vanishes in either order, and the covariant chain distinguishes the orders through the long-range order of the final state.

\par When $\Lambda/N^2\to\alpha$ with $0<\alpha<\infty$, the lowest momentum pair is excited with limiting probability $\ee^{-2\pi^3\alpha}$. Even though the expected number of pairs stays finite, the two kinks of a single pair can enclose a macroscopic domain. Equation~\eqref{eq:rarefixedratio} gives a strictly positive lower bound on $\cC^{\rm cov}/N$ for each $\alpha$, independent of the phases, while Eq.~\eqref{eq:diaKZ} bounds the diabatic spread by a constant. \par There is a further distinction on approaching adiabaticity. In terms of the infidelity $I_\psi$, when the lowest crossing dominates the excitations from the ends of the ramp, Eq.~\eqref{eq:rarecoefficient} gives $\langle\cN\rangle\sim(1/4+\pi^{-2})NI_\psi$. For example, along $\Lambda=N^2\ln N/(4\pi^3)$, $I_\psi\sim N^{-1/2}$, yet the mean covariant depth is at least $(1/4+\pi^{-2}+o(1))\sqrt N$. The zero-depth probability is exactly the ground-state fidelity, since the ordered ground state is site zero. Thus almost every run on this path returns depth zero. Conditional on a nonzero outcome, the mean depth is at least $(1/4+\pi^{-2}+o(1))N$. The coefficient is the mean minority fraction enclosed by the lowest pair, whose kink separation has probability density $2\sin^2(\pi x)$ at a fraction $x$ of the ring (Appendix~\ref{app:rarevolume}).
 \par The bound~\eqref{eq:finiteNadiabatic} has an exponentially large prefactor and locates no turnover between the two regimes. It uses only the dimension of the pair space and the infidelity, so it holds for every chain in the pair space that starts at $\ket{\eta(t_f)}$ and contains the evolved state, the diabatic one included. By Eq.~\eqref{eq:diaKZ}, $\cC^{\rm dia}/N$ tends to zero in either order. The noncommuting order of limits is a property of the covariant chain. For the covariant chain the depth tail~\eqref{eq:analytictail} on the domain $\mathcal G_N$ of Fig.~\ref{fig:complexg} and Sec.~\ref{subsec:depthsummary} removes that prefactor. The probability beyond every depth is at most the infidelity, and at large depth the analytic tail gives a second bound. Combining them with the excitation probability of the finite sweep proves $\cC^{\rm cov}\to0$ whenever $N^4/\Lambda\to0$, and already $\cC^{\rm cov}/N\to0$ when $N^3/\Lambda\to0$, Eq.~\eqref{eq:jointadbound}. This sufficient condition leaves a range of ramp times above the rare-pair window where the mean depth is undetermined. For the mode-wise diabatic generator the condition is weaker. The transport bound of Appendix~\ref{app:finitetransport} gives $\vartheta_k\le\pi/(6\Lambda\sin^2k)$ for every mode, every $\Lambda>0$ and all initial and readout fields, so Eq.~\eqref{eq:csc4} gives $\Theta\le\pi^2(N^4+8N^2)/(1728\Lambda^2)$, and the untruncated bound of Sec.~\ref{subsec:general} gives $\cC^{\rm dia}\le2\bigl(\exp[\pi^2(N^4+8N^2)/(864\Lambda^2)]-1\bigr)$, which vanishes along every path with $N^2/\Lambda\to0$.

For the discrete-time covariant construction, whose subspaces tend to those of the covariant chain as the step shrinks (Appendix~\ref{subsec:discreterelations}), a $24$-spin linear interpolation from pure transverse field to pure Ising coupling shows exponential suppression of the spread in the ramp time \cite{TakahashiDelCampo2025}. At fixed size every mode becomes adiabatic once the ramp is slow on the scale of the smallest gap, $2\pi\Lambda\sin^2(\pi/N)\gg1$ for the linear ramp, so this suppression has the form of the fixed-size adiabatic decay of the first limit in Eq.~\eqref{eq:limitorders}. No fixed size reaches the second limit, in which the covariant spread per spin is asymptotically at least $\tfrac12$. This observed exponential suppression is compatible with a Landau--Zener regime over the sampled ramp times. For a field profile $g(t)$ that stops with nonzero slope, as the linear ramp of Eq.~\eqref{eq:TFIM} does at zero field, boundary terms generically make the fixed-size decay eventually algebraic. By a second integration by parts in Appendix~\ref{app:finitetransport}, which isolates the boundary terms of adiabatic perturbation theory for a sweep over a finite range \cite{DeGrandiPolkovnikov2010}, the abrupt ends of the ramp excite even the modes with $k\ge\pi/2$, which encounter no avoided crossing in the interior of the ramp. Their excitation probabilities obey $p_k\ge\sin^2k\,\bigl(1-|g_i-\ee^{\ii k}|^{-3}\bigr)^2/(64\Lambda^2)-O(\Lambda^{-3})$, so $\cC^{\rm cov}\ge I_\psi\ge\max_kp_k$ decays as $\Lambda^{-2}$, the power of Eq.~\eqref{eq:finiteNadiabatic}, once the Landau--Zener factors $\ee^{-2\pi\Lambda\sin^2k}$ have fallen below these terms. The two boundary terms also explain the prefactor at fixed size. Their interference makes $\Lambda^2\cC^{\rm cov}$ oscillate for the linear ramp, while flattening the start and keeping the same final slope gives $\Lambda^2\cC^{\rm cov}\to N/256$ at fixed $N$ as $\Lambda\to\infty$, because the final deformation points along the first covariant direction (Appendix~\ref{app:finitetransport}).

\subsection{Readout inside the ordered phase}\label{subsec:orderedreadout}
At a nonzero readout field even the ground state contains minority spins. A slow ramp can approach this reference with arbitrarily small spread. The minority-volume bound~\eqref{eq:minoritybound} is therefore special to zero field. Indeed the minority volume of each spin configuration is at least half its number of kinks. In the reference $\ket{\eta(t_f)}$, the ground state at a readout field with $0<|g_f|<1$, half the mean number of kinks is the population of zero-field kink pairs. The occupations follow from the relative angle of the ground spinors at $g_f$ and $0$, giving
\begin{equation}
 \liminf_{N\to\infty}\frac{\langle\cN\rangle_{\eta(t_f)}}{N}\ge
 \frac{1}{4\pi}\int_0^\pi\left(1-\frac{1-g_f\cos k}{\sqrt{1+g_f^2-2g_f\cos k}}\right)\dd k>0.
 \label{eq:orderedbarefloor}
\end{equation}
Strict positivity follows from $1+g_f^2-2g_f\cos k-(1-g_f\cos k)^2=g_f^2\sin^2 k$. At each fixed size the finite-gap adiabatic limit has zero spread by the dimension bound~\eqref{eq:finiteNoverlapbound}. Taking the ramp sufficiently slowly as each new size is reached gives vanishing spread along growing rings, while the minority fraction retains the positive lower bound in Eq.~\eqref{eq:orderedbarefloor}. In the Kibble--Zurek window a momentum-space uncertainty obstruction takes over at every fixed ordered readout $-1<g_f<1$. Each order-$m$ covariant jet applies a low-degree rational function of $\cos k$ and $\sin k$ to the ground spinors, so a single-pair wave function built from the first $m$ jets cannot vary faster in momentum than a trigonometric polynomial of degree of order $m$ (by Bernstein's bound on the derivative of a trigonometric polynomial in terms of its degree). Resolving a pair localized inside the narrow Kibble--Zurek momentum band of width $\Delta k\sim\Lambda^{-1/2}$ therefore requires order $\sqrt\Lambda$ derivatives per pair, and partitioning the modes into order $N/\sqrt\Lambda$ independent interlaced groups forces a total depth of order $N$.
\begin{proposition}[Depth at ordered readout]\label{prop:ordereddepth}
For the linear ramp at fixed $g_i>1$ and fixed $-1<g_f<1$, with the instantaneous even ground state as reference, let $\Pr_{\psi}(n<n_0)$ denote the total probability of covariant sites of index below $n_0$. There are constants $c,c'>0$ and thresholds, all depending on $g_i$ and $g_f$ alone, such that, for $\Lambda$ and $N/\sqrt\Lambda$ above the thresholds,
\begin{equation}
 \Pr_{\psi}(n<cN)\le\exp(-c'N/\sqrt\Lambda),\qquad
 \cC^{\rm cov}\ge cN[1-\exp(-c'N/\sqrt\Lambda)] .
 \label{eq:ordereddepth}
\end{equation}
If $\Lambda/N^2\to\alpha\in(0,\infty)$, then $\liminf\cC^{\rm cov}/N>0$, with a lower constant that can depend on $\alpha$. On the dilute side, if $\Lambda/N^2\to\infty$ and $N/\Lambda^2=o(p_{\rm LZ})$ for the Landau--Zener probability $p_{\rm LZ}=\exp[-2\pi\Lambda\sin^2(\pi/N)]$ of the lowest pair, then $\cC^{\rm cov}\ge c_{g_i,g_f}Np_{\rm LZ}$ for all sufficiently large $N$.
\end{proposition}
The proof in Appendix~\ref{app:orderedreadout} adds the depths of the order $N/\sqrt\Lambda$ interlaced groups, each containing a bounded mean number of excited pairs, by superadditivity for tensor products (Sec.~\ref{subsec:general}). When $\Lambda/N^2$ stays finite, a single delocalized pair already carries the depth to a finite fraction of the ring, as in Sec.~\ref{subsec:limitorders}. On the dilute side the condition $N/\Lambda^2=o(p_{\rm LZ})$ makes the excitations from the ends of the ramp, of total order $N/\Lambda^2$, small compared with the Landau--Zener excitation of the lowest pair. The same occupation estimates give the pair density~\eqref{eq:finitepairdensity} at every fixed ordered readout. The pair lower bound and the all-field diabatic upper bound of Appendix~\ref{app:finitetransport} therefore bound the diabatic spread above and below by positive multiples of $N/\sqrt\Lambda$ in this regime. The separation by at least a factor of order $\sqrt\Lambda$ survives stopping the ramp at any fixed field inside the ordered phase. Even for a moving readout $g_f=1-\delta_f$ with $\delta_f\downarrow0$, the ratio is at least of order $\delta_f\sqrt\Lambda$ whenever $\delta_f\sqrt\Lambda\to\infty$, Eq.~\eqref{eq:orderedmovingreadout}. At zero field the minority volume identifies a spin observable behind the separation and fixes the stronger lower bound, asymptotically $N/2$.
\subsection{Preparation near the critical field}\label{subsec:criticalpreparation}
Section~\ref{subsec:orderedreadout} moved the readout into the ordered phase after a gapped paramagnetic preparation. Here the readout stays at zero field, and the preparation approaches the critical field. The covariant chain at the readout depends only on the ramp near zero field, so on a given ring every preparation is measured in the same basis and only the amplitudes change. Varying the preparation field $g$ traces the endpoint family of Sec.~\ref{subsec:selection}. Its derivatives at $g=0$ generate the readout basis. At $\Lambda=0$ the propagator is the identity, and the sites are those of the osculating flag of the ground states $g\mapsto\ket{\eta(g)}$ at $g=0$, the flag of the exactly sudden ramp. The flags at small $\Lambda>0$ converge to it site by site up to the first order at which a field derivative of the ground states depends linearly on the lower ones, an order above $\lfloor(N+2)^2/16\rfloor$ (Appendix~\ref{app:criticalexchange}), and they can differ from it beyond that order.\footnote{At $\Lambda=0$ the rotation $P=\prod_j\sigma^z_j$ by $\pi$ about the $z$ axis reverses the transverse field, so $\ket{\eta(-g)}=P\ket{\eta(g)}$ for real ground states, and each order of the field reverses one spin. The field derivative of order $m$ therefore contains only configurations whose number of reversed spins has the parity of $m$. On eight spins the odd derivatives up to order $11$ already span the odd sector of the pair space, so the derivative of order $13$ adds no direction, and the exactly sudden flag takes its next site from order $14$. A ramp of finite duration adds to the endpoint family, at first order in $\tau_Q$ and up to a scalar factor, the term $(\ii\tau_Qg^2/2)V\ket{\eta(g)}$, one spin reversal carrying two powers of the field, one of them from the time the ramp spends near each field. Its part at order $13$ has even parity, survives the projection on the earlier sites and, once normalized, gives a different site, so the two flags first differ at depth $13$ (Appendix~\ref{app:checks}).} \par To see which spin configurations the derivatives can reach, expand the amplitude of each pair, a function of its momentum $k$, in the harmonics $\sin(rk)$. In real space the pair harmonic of order $r$ creates two kinks a distance $r$ apart, reversing an arc of $r$ spins, summed over translations. The transverse field couples a pair only through $\cos k$ and $\sin k$, harmonics of order at most one, and the ground spinor at field $g$ contains at order $g^m$ only harmonics of order at most $m$, so a derivative of order $m$ at the readout creates only products of pair harmonics whose orders add to at most $m$. The harmonic degree $\widehat D_{\mathcal F}$ grades states by these orders. With $\mathcal F_m$ the span of the products of pair harmonics whose orders add to at most $m$, it takes the value $m$ on the part of $\mathcal F_m$ orthogonal to $\mathcal F_{m-1}$, as in Sec.~\ref{subsec:general}. Thus the sum of the arc lengths bounds the degree of a product, and the first $m$ derivatives reach degree at most $m$. The degree adds the arc lengths of all pairs, overlaps included, while the minority volume counts each reversed spin once, so the degree, and with it the depth, can exceed $N/2$ although no configuration has minority volume above $N/2$. To translate derivative order into chain depth we also need to know whether any of those derivatives are skipped. Appendix~\ref{app:criticalexchange} proves consecutive independence through the largest harmonic degree. A covariant depth measurement therefore exceeds each threshold at least as often as a measurement of $\widehat D_{\mathcal F}$ does. A critical preparation populates pairs coherently down to the smallest allowed momentum, and the harmonic degree counts how many derivatives it takes to build those coherences, even when the number of excited pairs grows only linearly with the ring. The next proposition turns this count into a depth of at least order $N\ln\ell_i$ on both sides of the critical field, and of exactly that order within the detuning window of its parts~(b) and~(c), with coefficients between $1/(4\pi^2)$ and $1/(2\pi^2)$. At the critical field this is $N\ln N$.
\begin{proposition}[Critical preparation at fixed rate]\label{prop:criticalpreparation}
Let an even ring of $N$ spins, prepared in the even ground state at $g_i=1+\delta_i$, be ramped linearly to the readout field $g_f=0$ in a fixed dimensionless ramp time $0\le\Lambda<\infty$. At $\Lambda=0$ the ramp is sudden, and the prepared state reaches the readout unchanged. Set $\ell_i=\min(N,|\delta_i|^{-1})$, with $\ell_i=N$ at criticality. The larger of the momentum spacing and the detuning sets the infrared cutoff of order $1/\ell_i$. \begin{enumerate}[label=(\alph*),leftmargin=*]
\item At every even $N\ge4$, a covariant depth measurement exceeds every threshold at least as often as a measurement of the harmonic degree $\widehat D_{\mathcal F}$ or of the coherent pair-exchange observable $H_{\rm ex}$ of Eq.~\eqref{eq:criticalexchange}, which moves an excited momentum pair between two momenta with a weight that grows as the inverse square of their momentum difference, so $\cC^{\rm cov}\ge\langle\widehat D_{\mathcal F}\rangle\ge\langle H_{\rm ex}\rangle$.
\item For sufficiently large $N$ and sufficiently small $|\delta_i|$,
\begin{equation}
 \cC^{\rm cov}\ge\frac{N}{4\pi^2}\ln\ell_i-O_\Lambda(N),
 \qquad
 \cC^{\rm cov}
 \le\frac{N}{2\pi^2}\ln\ell_i+O_\Lambda\bigl(N+N^3(\delta_i)_+^2\bigr).
 \label{eq:criticalprepspread}
\end{equation}
Here $(\delta_i)_+=\max(0,\delta_i)$.
\item Along any sequence of growing even rings with $\delta_i\to0$, a depth measurement returns less than $[1/(4\pi^2)-\epsilon]N\ln\ell_i$ with probability tending to zero, for every fixed $\epsilon>0$. If $(\delta_i)_+=o(\sqrt{\ln N}/N)$, a measurement returns more than $[1/(2\pi^2)+\epsilon]N\ln\ell_i$ with probability tending to zero as well, so for every fixed $\epsilon>0$ a single depth measurement lies between $[1/(4\pi^2)-\epsilon]N\ln\ell_i$ and $[1/(2\pi^2)+\epsilon]N\ln\ell_i$ with probability tending to one, and by part~(b) the mean lies in that range at large $N$.
\end{enumerate}
\end{proposition}
\par Both bounds in Proposition~\ref{prop:criticalpreparation} (proved in Appendices~\ref{app:criticalpreparation} and~\ref{app:criticalexchange}) draw their logarithm from the long-wavelength pairs. As $k\to0^+$, a momentum pair in the critical ground state approaches an equal-weight coherent superposition of empty and occupied. The limiting mode Hamiltonian is diagonal, so at finite ramp time the two amplitudes retain equal moduli in this limit and acquire a relative phase common to the soft modes. Because an occupied pair can reside in either of two soft modes $k,k'$, the exchange observable $H_{\rm ex}$ of Eq.~\eqref{eq:criticalexchange} weighs the symmetric and antisymmetric two-mode combinations $(\ket{1_k0_{k'}}\pm\ket{0_k1_{k'}})/\sqrt2$ with $[N\sin^2((k\pm k')/2)]^{-1}$ and each occupied pair with $(N\sin^2k)^{-1}$. On the pair occupations this observable is an open Haldane--Shastry operator of the type studied in Ref.~\cite{EncisoBC}. As both momenta tend to zero, their spinors approach the same state. The antisymmetric overlap vanishes in this limit while the symmetric overlap stays finite. These weights are the momentum-space form of the harmonic order. Acting on differences of pair amplitudes, the kernel $[2N\sin^2((k-k')/2)]^{-1}$ multiplies $\sin(rk)$ by $r-r^2/N$, and the reflection $k'\to-k'$ turns the difference into the sum, so $H_{\rm ex}$, which preserves every space $\mathcal F_m$ and therefore commutes with the harmonic degree, never exceeds that degree. The symmetric weight falls as $(k+k')^{-2}$ while the number of soft pairs with sum near $s$ grows as $s$, so the pairs with sums between $s$ and $s+\dd s$ contribute in proportion to $\dd s/s$, and each octave of soft momenta adds the same amount to $\langle H_{\rm ex}\rangle/N$. The ring spacing cuts off this sum at $\pi/N$, or a detuning cuts it off at momentum of order $|\delta_i|$, whichever is larger. Even an ordered-side preparation with $|\delta_i|=N^{-\gamma}$, $\gamma>0$, retains the logarithmic enhancement.\par The comparison holds on every even ring $N=2M\ge4$. The harmonic degree never exceeds $\lfloor(M+1)^2/4\rfloor$ (a ceiling set by the degree of the Schur polynomials, symmetric polynomials in the values of $\cos k$, that express the pair amplitudes). Up to that order the covariant jets stay linearly independent, so the first $m+1$ covariant sites are spanned by jets of order at most $m$ at every depth the harmonic degree can reach. Moreover, $H_{\rm ex}$ fluctuates by at most order $N$, small compared with its mean of order $N\ln\ell_i$, so the lower coefficient $1/(4\pi^2)$ also bounds single depth measurements, up to any fixed $\epsilon>0$, with probability tending to one.

The upper bound is an averaged form of the analyticity tail~\eqref{eq:analytictail}. The covariant sites at the readout are built from derivatives with respect to the preparation field $g$, so the depth-$n$ component of the state prepared at $g$ vanishes to order $n$ as $g\to0$, like the $n$th Taylor term of the endpoint family. On the ordered side, $1/2<g_i\le1$,\footnote{The bound concerns preparations near the critical field, and the lower limit $1/2$ only fixes the range in which its constants are uniform.} the endpoint family $\ket{F(g)}$, labelled by the preparation field, is holomorphic inside the unit circle of complex degeneracies. The Cauchy estimate in subharmonic form then bounds the mean depth by the average of the logarithm of the norm of the family on that circle, taken with the Poisson weight of the preparation point and divided by $-\ln g_i$. Since $\|\ket{F(1)}\|=1$, this ratio tends to a finite boundary integral as $g_i\to1^-$. As $g_i\to1$ this weight is largest near the critical field, and the pair of momentum $k$ contributes $\cot(k/2)/(2\pi)\approx1/(\pi k)$, so the long-wavelength pairs, whose degeneracies $\ee^{\pm\ii k}$ crowd the critical field, give the logarithm with coefficient $1/(2\pi^2)$, while finite-rate transport adds only order $N$. The same estimate controls the exponential moment of the depth at a preparation moved a distance $(N\sqrt{\ln\ell_i})^{-1}$ into the disk. Moving it back changes the final state by a vanishing amount, because the state turns with speed at most $N/4$ per unit field. Indeed, the ground-state fidelity susceptibility, $N/16$ at zero field and $N(N-1)/32$ at the critical field (Sec.~\ref{subsec:isingcov}), never exceeds $N^2/16$ (Appendix~\ref{app:criticalexchange}). Depths above $[1/(2\pi^2)+\epsilon]N\ln\ell_i$ therefore also have vanishing probability. From the paramagnetic side the analytic domain extends through the gap between the two nearest degeneracies. Away from this gap the harmonic measure divided by the Green function reduces to the same critical angular weight. The added boundary near the gap gives the detuning error in Eq.~\eqref{eq:criticalprepspread}, leaving the leading logarithmic bounds unchanged for $(\delta_i)_+=o(\sqrt{\ln N}/N)$ (Appendix~\ref{app:criticalexchange}). The same states carry a finite pair density, since the occupation tends to $1/2$ at small positive $k$ at criticality and by continuity stays bounded away from zero on a fixed momentum interval for nearby preparations. The two-sided bound~\eqref{eq:effbounds}, with $\Theta\le\pi^2N/2$ since every angle $\vartheta_k$ is at most $\pi$, then places $n_{\rm ex}$ and $\cC^{\rm dia}$ between positive multiples of $N$.

Two further results in Appendix~\ref{app:criticalexchange} show what the $N\ln N$ depth measures and what fixes each of its two coefficients. First, the logarithm is collective across momentum scales, even though the final state is a product over momentum pairs. Splitting the modes at $q_N=1/\ln N$ in the variable $q_k=\tan(k/2)$ and building separate covariant chains on the soft and hard blocks at $g_i=1$ gives
\begin{equation}
 \cC_{\le q_N}=O_\Lambda(N),\qquad
 \cC_{>q_N}=O_\Lambda\bigl(N(1+\ln\ln N)\bigr),\qquad
 \frac{\cC^{\rm cov}-\cC_{\le q_N}-\cC_{>q_N}}{\cC^{\rm cov}}\longrightarrow1
 \label{eq:momentumsplit}
\end{equation}
at every fixed $\Lambda\ge0$. Superadditivity of the covariant spread for tensor products (Sec.~\ref{subsec:general}) already places the full depth above the sum of the two block depths. Separate chains reach a product of a soft and a hard derivative at the sum of their orders, about $m^2/2$ directions within total order $m$, whereas the full chain differentiates the whole state with respect to the single preparation field and gains one new direction per order. Analyticity caps the two block depths. Unlike the full endpoint family, whose natural domain is the unit disk bounded by the degeneracies of all modes, the soft block alone continues across the unit circle everywhere except on the short arc that carries its own degeneracies, and in that larger domain its depth is at most of order $N$. The hard block, whose degeneracies keep a distance of order $q_N$ from the critical field, has depth at most of order $N(1+\ln\ln N)$. The exchange lower bound of Proposition~\ref{prop:criticalpreparation} keeps the full depth of order $N\ln N$, so the difference carries the whole leading term.

Second, the lower coefficient is optimal in a specific family of exchange bounds. In this family the direct and reflected couplings are values of the same even nonnegative function $w$ at $k-k'$ and $k+k'$, with diagonal occupation weight $2w(2k)$. The observable must lie below the harmonic degree up to a state-independent allowance $c_wN$, with $c_w$ independent of $N$. In the product final state such an observable depends, up to order $N$, only on the profile of the pair Bloch vectors along the momentum axis. That profile has a single singularity, a jump by a full diameter across zero momentum, where the limiting spinors are half occupied with a common relative phase on the positive-momentum side. The jump gives the $m$th Fourier harmonic a weight of order $1/m^2$. For $1\le m\le N/2$ the comparison with harmonic degree bounds the exchange eigenvalue by $m+O_{c_w}(\sqrt m+1)$. Summing over harmonics gives the upper bound $N\ln N/(4\pi^2)+O_{\Lambda,c_w}(N)$ in Eq.~\eqref{eq:exchangeoptimal}. The lower coefficient is thus the full exchange content of this class, and the upper coefficient $1/(2\pi^2)$ is the analyticity bound.
\subsection{Size dependence at fixed ramp rate}\label{subsec:depthsummary}
For ramps at a fixed finite ramp time $\Lambda>0$, the complex-time analyticity tail~\eqref{eq:analytictail} of Sec.~\ref{subsec:drivebandwidth} limits how the covariant depth can grow with $N$ as the initial and readout fields move relative to the unit circle of complex degeneracies (Fig.~\ref{fig:complexg}). For a ramp entirely inside the paramagnet, $g_i>g_f>1$, the covariant spread grows linearly with $N$ at every fixed $\Lambda>0$. Each mode factor of the endpoint family then continues holomorphically to a complex neighbourhood of the duration that does not depend on $N$, where it is bounded uniformly in $k$. Equation~\eqref{eq:analytictail} bounds the probability beyond depth $m$ by $\ee^{c_0N}\rho_*^{2m}$ with $\rho_*<1$ and $c_0$ independent of $N$, so $\cC^{\rm cov}\le c_1N+c_2$, with constants depending on $\Lambda$, $g_i$ and $g_f$ (Appendix~\ref{app:modesums}). The matching lower bound comes from the pair density. Each mode has a nonzero first link for this linear ramp, so Proposition~\ref{prop:graded}(a) gives $\cC^{\rm cov}\ge\sum_{k>0}p_k$. The density is strictly positive even if interference cancels the transition at particular momenta, because perfect transport at every real $k$ would analytically continue the initial ground projector to the final one by conjugation with an invertible propagator entire in $k$, whereas the final projector has a square-root singularity at $k=\ii\ln g_f$ where the initial one is regular (Appendix~\ref{app:modesums}). For fixed paramagnetic initial and readout fields the pair density is therefore positive and $\cC^{\rm cov}/N$ stays between two positive constants. At zero-field readout the critical preparation gives a depth of order $N\ln N$. The lower bound of order $N\ln\ell_i$ holds on both sides as $\delta_i\to0$. The matching upper order holds on the ordered side and for positive detuning up to order $\sqrt{\ln N}/N$ (Proposition~\ref{prop:criticalpreparation}).\footnote{For a ramp that stays inside the ferromagnet, from a small field $g_i$ to zero, first-order perturbation theory places the state at depth one with weight $g_i^2\|\ket{\eta_{(1)}}\|^2=Ng_i^2/16$, so $\cC^{\rm cov}=Ng_i^2/16+O(g_i^4)$ at fixed $N$ and $\Lambda$.}
\par For a ramp that crosses the critical field to zero readout, the analyticity estimate~\eqref{eq:analytictail} gives a polynomial upper bound in the size. In the complex field plane of Fig.~\ref{fig:complexg} let $\mathcal G_N$ be the union of the unit disk and the disk centred at $g_i$ whose boundary passes through $\ee^{\pm\ii\pi/N}$, the two degeneracies nearest the critical field. This domain contains the whole ramp and no degeneracy, so the endpoint family is holomorphic on it, and its two disks meet in a lens of height $2\sin(\pi/N)$, the neck through which the ramp passes the critical field. In Eq.~\eqref{eq:analytictail} the weight beyond depth $m$ is at most $\mathcal M(r)^2(q/r)^{2m+2}$, where $q<r<1$, $q$ is the modulus of the preimage of the preparation under the conformal map from the unit disk onto $\mathcal G_N$ centred at the readout, and $\mathcal M(r)$ bounds the endpoint family on $|w|=r$. The conformal map onto $\mathcal G_N$ is elementary and gives $1-q\ge1/(2g_iN^2)$ at $g_f=0$, while $\mathcal M(r)$ is at most $C^N$ times a power of $N$, with $C$ depending on $\Lambda$ and $g_i$ (Appendix~\ref{app:modesums}). Hence there is a constant $B_2$, depending on $g_i$ alone, such that
\begin{equation}
 \cC^{\rm cov}\le B_2\,(1+\Lambda)\,N^3
 \label{eq:cubicbound}
\end{equation}
for every $\Lambda>0$ and every even $N\ge4$. Summing the tail bound over $m$ bounds the mean by about $\ln\mathcal M(r)^2/[2\ln(r/q)]$, so at zero field the cubic bound is the product of $\ln\mathcal M(r)^2=O((1+\Lambda)N)$ and the neck factor $N^2$, the inverse square of the critical gap. The exponent three is the sharp limit of scalar analyticity, set by the neck. Optimizing over all simply connected field domains and scalar harmonic majorants gives $N^{3-o(1)}$, Eq.~\eqref{eq:planarlimit} of Appendix~\ref{app:modesums}. For fixed $g_i>1$ and fixed finite $\Lambda$, the covariant spread at zero field is proved to lie between order $N$ and order $N^3$. For a readout within $K/N$ of the critical field, with $K$ fixed, the neck factor drops from $N^2$ to $N$ and the upper bound improves to $B_K(1+\Lambda)N^2$, Eq.~\eqref{eq:criticalreadout}, while the pair-density lower bound remains extensive.

After a paramagnetic preparation the harmonic degree of Proposition~\ref{prop:criticalpreparation} stays extensive, and in the infinite-field sudden limit its distribution is that of the minority volume $\cN$, at most $N/2$ (Proposition~\ref{prop:gappedexcess}(a)). Depth beyond $N/2$ therefore requires distinguishing spin configurations of equal minority volume, and two reversed spins make it explicit. In an otherwise up-polarized ring the five-site patterns $01100$, $01010$ and $00110$, with $1$ denoting a reversed spin, all have minority volume two. Five sites are the fewest that do two jobs at once. The three inner sites hold two reversed spins both adjacent and separated, whose different kink energies make their amplitudes unequal, and the two outer up spins isolate the inner sites from the rest of the ring whenever they do not flip, so that the cancellation below is a local statement.\footnote{A four-site segment admits only the reflection-odd combination $\ket{0100}-\ket{0010}$, which cancels by symmetry and has no weight in the infinite-field sudden limit, where the state is a product of $\sigma^x$ eigenstates. Larger segments contain more cancelling combinations, but fewer segments fit on the ring.} On a ring of at least six spins, a first reversal costs $4J$ in kink energy. After the second reversal the adjacent spins still cost $4J$, whereas the separated spins cost $8J$. Each configuration is reached through two flip histories, one for each order of the two reversals, both with first-step energy $4J$, so the second-order ground-state amplitudes are inversely proportional to the final energies and stand in the proportions $2:1:2$, the path sums of Fig.~\ref{fig:grading}. The normalized combination
\begin{equation}
 \ket{v_+}=\frac{-\ket{01100}+4\ket{01010}-\ket{00110}}{\sqrt{18}},\qquad
 \ket{v_-}=\Bigl(\prod_{j=1}^5\sigma^x_j\Bigr)\ket{v_+},
 \label{eq:fivespinstate}
\end{equation}
is orthogonal to the amplitude vector $(2,1,2)$, so the ground state has no component along $\ket{v_+}$ at order $g^2$, and spin-flip symmetry gives the same for $\ket{v_-}$. Transport from a preparation field $g$ close to zero preserves this cancellation because a transverse flip during transport over duration $\tau_Q g$ costs two powers of $g$, one from the field and one from the duration, while the zero-field diagonal phase acts on one-flip states at order $g^2$ and leaves two-flip states untouched until order $g^3$. At that order the zero-field phases acquired during transport and the transverse flips add amplitudes proportional to $(1,1,1)$, which $\ket{v_+}$ detects. The dynamical phase shifts the amplitude of each pattern in proportion to its energy times its second-order amplitude, the same for all three because the amplitudes are inversely proportional to the energies. A flip during transport reaches each pattern from its two one-flip parents, whose first-order amplitudes are equal. Relative to the up-polarized configuration, where the second-order amplitudes are $g^2/8$, $g^2/16$ and $g^2/8$, the phases add $-\ii\Lambda g^3/2$ to each pattern and the flips add $\ii\Lambda g^3/4$, so the two contributions do not cancel, and $\ket{v_+}$ acquires the amplitude $-\ii\Lambda g^3/(2\sqrt{18})$ for every $\Lambda>0$. At $\Lambda=0$ reversed-spin-number parity ($\prod_j\sigma^z_j$, which sends $g\to-g$) excludes order three, the selection rule that also shapes the exactly sudden flag of Sec.~\ref{subsec:criticalpreparation}. An isolated five-spin segment first acquires a component along $\ket{v_+}$ at order four (Appendix~\ref{app:gappeddepth}), which gives the factor $1+\mathbf1_{\Lambda=0}$ in Eq.~\eqref{eq:fivespinexcess}. Tiling the ring with disjoint five-spin segments turns this cancellation into a lower bound above $N/2$ by an extensive amount, for every fixed $g_i>1$ and $\Lambda\ge0$.

\begin{proposition}[Extensive harmonic degree and depth beyond the minority volume]\label{prop:gappedexcess}
Fix a gapped paramagnetic preparation $g_i>1$, readout $g_f=0$, and a ramp time $0\le\Lambda<\infty$.
\begin{enumerate}[label=(\alph*),leftmargin=*]
\item The harmonic degree $\widehat D_{\mathcal F}$ of Sec.~\ref{subsec:criticalpreparation} has mean $\langle\widehat D_{\mathcal F}\rangle$ of order $N$ and exponential tails beyond a multiple of $N$. In the infinite-field sudden limit ($g_i\to\infty$, $\Lambda=0$), $\widehat D_{\mathcal F}$ has the same distribution as the minority volume $\cN$, including after resolving by the number of excited pairs.
\item Let $w_5(g_i,\Lambda)$ be the infinite-chain probability of observing the five-spin state $\ket{v_+}$ of Eq.~\eqref{eq:fivespinstate} on five consecutive sites of the evolved state. Then $w_5(g_i,\Lambda)>0$ for every fixed $g_i>1$ and $\Lambda\ge0$, with $w_5(\infty,0)=1/144$, and for every fixed $\epsilon>0$
\begin{equation}
 \begin{gathered}
 \liminf_{N\to\infty}\frac{\cC^{\rm cov}}{N}\ge\frac12+\frac{(1+\mathbf1_{\Lambda=0})\,w_5(g_i,\Lambda)}{5}>\frac12,\\
 \Pr\Bigl(n<\Bigl[\frac12+\frac{(1+\mathbf1_{\Lambda=0})\,w_5(g_i,\Lambda)}{5}-\epsilon\Bigr]N\Bigr)\longrightarrow0 .
 \end{gathered}
 \label{eq:fivespinexcess}
\end{equation}
\end{enumerate}
\end{proposition}

Appendix~\ref{app:gappeddepth} proves both parts. Part~(a) uses the real-space picture of Sec.~\ref{subsec:criticalpreparation}, in which the pair harmonic of order $r$ reverses an arc of $r$ spins. In the uniform infinite-field state every configuration of minority volume $\ell$ is assembled from arcs of total length $\ell$, and an exact Pfaffian identity places the part of the state with minority volume $\ell$ in the layer of harmonic degree exactly $\ell$. The harmonic degree of Sec.~\ref{subsec:criticalpreparation} and the minority-volume grading behind Eq.~\eqref{eq:minoritybound} then coincide in distribution. A finite field $g_i>1$ dresses this state with pairs of kinks at separation $r$ whose amplitudes fall as $g_i^{-r}$, and in the zero-field basis the ramp Hamiltonian contains only harmonics $r\le1$. A harmonic of order $r$ changes the degree by at most $r$, so for $0<\mu<\ln g_i$ the decay $g_i^{-r}$ of the dressing amplitudes outweighs the growth $\ee^{\mu r}$, and Gr\"onwall's inequality bounds $\langle\ee^{2\mu\widehat D_{\mathcal F}}\rangle$ by $\ee^{O(N)}$. Part~(a) thus places the $N\ln N$ enhancement of Proposition~\ref{prop:criticalpreparation} in the infrared coherence of the critical state, which a finite initial gap cuts off.

Part~(b) turns the orthogonality in Eq.~\eqref{eq:fivespinstate} into a count. A segment found along $\ket{v_+}$ needs extra orders in the field beyond the two that reverse its spins, one for $\Lambda>0$ and two at $\Lambda=0$, that is $1+\mathbf1_{\Lambda=0}$. Either its two boundary spins flip as well, at a cost of at least two further orders, or they stay fixed, the interior evolves as an isolated three-spin system, and $\ket{v_+}$ appears only at the order found above. The proof separates the two cases by giving the boundary spins their own transverse-field parameters. Flips on disjoint segments are distinct and isolated segments evolve independently, so these extra orders add over segments. The depth is at least the number of spins reversed relative to one polarized state plus $1+\mathbf1_{\Lambda=0}$ for every segment found along the matching state, $\ket{v_+}$ for the up-polarized state and $\ket{v_-}$ for the down-polarized one, whichever orientation gives the smaller count. Exponential clustering of the gapped initial ground state and finite-time locality (Appendix~\ref{app:correlations}) concentrate the number of reversed spins near $N/2$, as in Proposition~\ref{prop:separation}, and the number of such segments near $w_5N/5$, the same for $\ket{v_-}$ by spin-flip symmetry, which gives the bound $\bigl[\frac12+(1+\mathbf1_{\Lambda=0})w_5(g_i,\Lambda)/5\bigr]N$.\par The probability $w_5$ is positive because the five-site reduced density matrix has no zero eigenvalue. A zero eigenvalue would require a fermion mode on the five sites in an exact eigenstate of the correlations of the whole chain, and a finitely supported mode cannot be one. As in the argument for the pair density above, the initial correlations carry a square-root branch point at $\ee^{\ii k}=g_i$, the singularity that sets their correlation length $1/\ln g_i$, and finite-time evolution, holomorphic in $\ee^{\ii k}$ away from zero, preserves this branch point. At $g_i\to\infty$, $\Lambda=0$ the evolved state is the product of $\sigma^x$ eigenstates, whose overlap with $\ket{v_+}$ is $1/12$, so $w_5=1/144$ and the excess is $N/360$. At $g_i=5$, $\Lambda=2$, the weight is $w_5\approx2.744\times10^{-4}$ (Appendix~\ref{app:checks}). A grouping in momentum space gives a stronger bound for the benchmark ramp. Interlacing the momenta in groups of twelve lets each group sample the whole band. Superadditivity (Sec.~\ref{subsec:general}) bounds the full depth from below by the sum of their independent depths. Clipping each depth at $27$ keeps its variance bounded, so the sum concentrates about its mean. Interval arithmetic bounds this mean per spin from below by averaging over the momentum offsets of the groups. For the ramp $5\to0$ at $\Lambda=2$, both the mean and, with probability tending to one, a single depth measurement eventually exceed $77N/125>3N/5$ (Appendix~\ref{app:checks}, Eq.~\eqref{eq:interlacedlower}), well above the maximum minority volume $N/2$.
\par
\begin{figure}[t]
\centering
\begin{tikzpicture}\pgfplotsset{every axis post/.append style={ymin=0.08}}
\begin{axis}[xmode=log, xmin=5.6, xmax=362, ymin=0.09, ymax=0.36,
  width=0.49\textwidth, height=0.42\textwidth,
  xlabel={number of spins $N$}, ylabel={depth per spin},
  xtick={8,16,32,64,128,256}, xticklabels={8,16,32,64,128,256}, minor xtick={},
  tick label style={font=\footnotesize}, label style={font=\small}]
\addplot[thick] coordinates {(8,0.1470399944) (16,0.1819949561) (32,0.2170696711) (64,0.2521747550) (96,0.2727139740) (128,0.2872874588) (192,0.3078280903) (256,0.3224020695)};
\addplot[only marks, mark=*, mark size=1.7pt] coordinates {(8,0.1369) (16,0.1679) (32,0.1981) (64,0.2283) (96,0.2463) (128,0.2592) (192,0.2778) (256,0.2912)};
\addplot[only marks, mark=square, mark size=1.7pt] coordinates {(8,0.0956582068) (16,0.1198809697) (32,0.1416311588) (64,0.1617170106) (96,0.1729497970) (128,0.1807546570) (192,0.1915782458) (256,0.1991601590)};
\node[font=\footnotesize, anchor=south east] at (axis cs:40,0.250) {$\mathcal B_N/N$};
\node[font=\footnotesize, anchor=north east] at (axis cs:238,0.226) {$\cC^{\rm cov}/N$};
\node[font=\footnotesize, anchor=north west] at (axis cs:92,0.153) {$\langle H_{\rm ex}\rangle/N$};
\node[font=\small, anchor=north west] at (rel axis cs:0.03,0.97) {(a)};
\end{axis}
\end{tikzpicture}\hfill
\begin{tikzpicture}
\begin{axis}[xmode=log, ymode=log, xmin=12, xmax=260, ymin=4, ymax=3000,
  width=0.49\textwidth, height=0.42\textwidth,
  xlabel={number of spins $N$}, ylabel={depth},
  xtick={16,32,64,128}, xticklabels={16,32,64,128}, minor xtick={},
  tick label style={font=\footnotesize}, label style={font=\small}]
\addplot[thin, domain=12:260, samples=2] {0.036*x^2};
\addplot[only marks, mark=*, mark size=1.7pt] coordinates {(16,16) (24,31) (32,49) (48,92) (64,169) (96,336) (128,590) (192,1328)};
\addplot[only marks, mark=square, mark size=1.7pt] coordinates {(32,28.44) (48,58.79) (64,98.38) (96,207.04) (128,356.35) (192,797.99)};
\node[font=\footnotesize, anchor=south east] at (axis cs:44,95) {$n_{9/10}$};
\node[font=\footnotesize, anchor=north east, align=right] at (axis cs:245,170) {mean,\\lower bound};
\node[font=\footnotesize, anchor=south east] at (axis cs:150,1000) {$0.036\,N^2$};
\node[font=\small, anchor=north west] at (rel axis cs:0.03,0.97) {(b)};
\end{axis}
\end{tikzpicture}
\caption{Covariant depth at zero-field readout for two preparations of the Ising ring. (a) Critical ground state, exactly sudden ramp ($\Lambda=0$). The circles show the computed mean depth per spin. The solid line connects the exact upper bounds $\mathcal B_N/N$, where $\mathcal B_N=(2\pi)^{-1}\sum_{k>0}\cot(k/2)$ is the $\Lambda=0$ evaluation of Eq.~\eqref{eq:criticalboundarymean} (cf.\ Eq.~\eqref{eq:criticalboundaryupper}). The squares show the coherent exchange observable $\langle H_{\rm ex}\rangle/N$ from Eq.~\eqref{eq:criticalexchange}, an exact finite-ring lower bound on $\cC^{\rm cov}/N$ whose infrared contribution fixes the lower logarithmic coefficient. (b) Ramp from initial field $g_i=5$ at ramp time $\Lambda=2$. Circles give the nine-tenths depth $n_{9/10}$ (smallest depth capturing $90\%$ of the weight), squares the mean lower estimate from the probability resolved within the truncated chain in Eq.~\eqref{eq:resolvedprefixmean}. The line $0.036\,N^2$ is a guide to the finite-size trend. Appendix~\ref{app:checks} gives the data and methods.}
\label{fig:depthdata}
\end{figure}
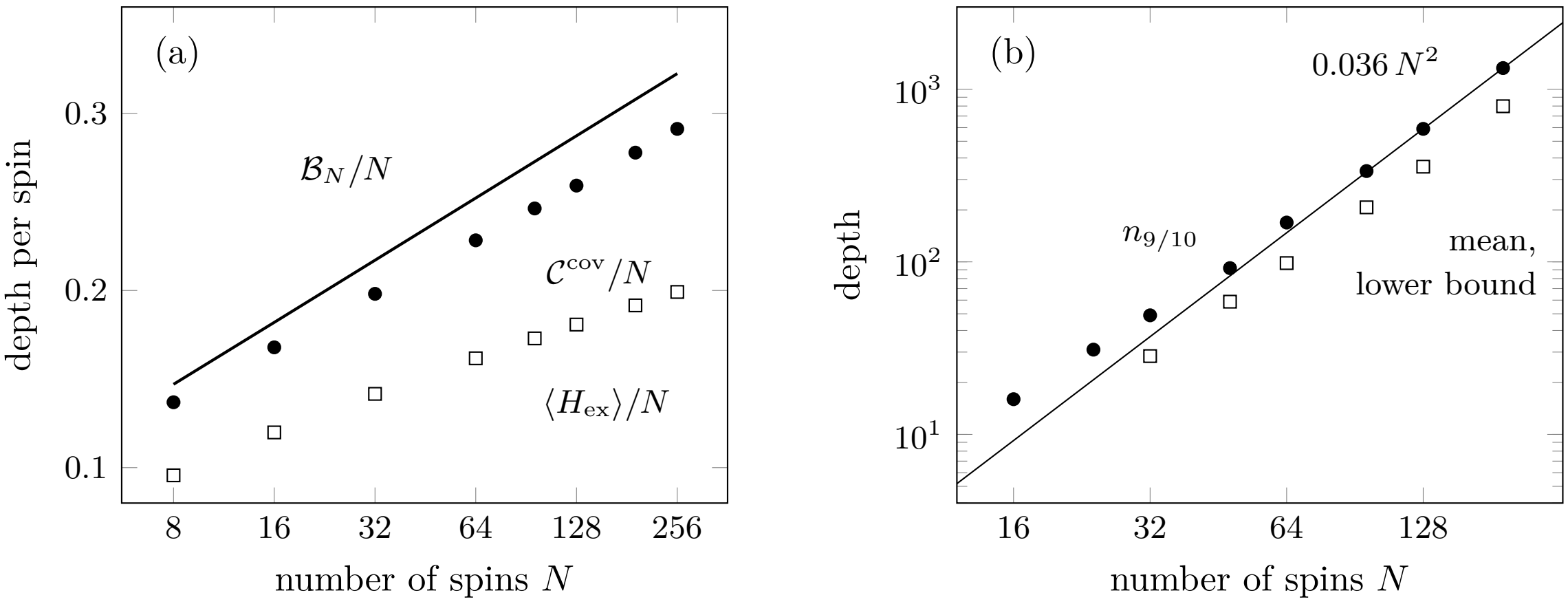

 The depth of a configuration can greatly exceed its minority volume, since the grading only excludes the configuration from the sites below that volume. Table~\ref{tab:depthsummary} collects the proved bounds for each protocol and limit, one of them computer-assisted.
\begin{table}[htbp]
\centering

\small
\begin{tabular}{@{}>{\raggedright\arraybackslash}p{0.34\textwidth}>{\raggedright\arraybackslash}p{0.60\textwidth}@{}}
\toprule
Protocol and limit & Analytical result \\
\midrule
Fixed ramp inside the paramagnet, $g_i>g_f>1$, fixed $\Lambda>0$ & of order $N$, Eqs.~\eqref{eq:extensivebound} and~\eqref{eq:gappedpositive} \\
\midrule
Readout within $K/N$ of the critical field, fixed $\Lambda$ & between order $N$ and order $N^2$, Eq.~\eqref{eq:criticalreadout} \\
\midrule
Zero-field readout at fixed $\Lambda$ and fixed $g_i>1$ & mean, and single depths with probability tending to one, at least $[\tfrac12+(1+\mathbf1_{\Lambda=0})w_5/5-\epsilon]N$ for each $\epsilon>0$ at large $N$, above $3N/5$ at $g_i=5$, $\Lambda=2$ (computer-assisted), and mean at most of order $N^3$, Propositions~\ref{prop:separation} and~\ref{prop:gappedexcess}, Eqs.~\eqref{eq:cubicbound} and~\eqref{eq:interlacedlower} \\
\midrule
Zero-field readout, $N\gg\sqrt\Lambda\gg1$ & mean per spin asymptotically at least $1/2$ ($\liminf\cC^{\rm cov}/N\ge1/2$), and depth at least $(1/2-u)N$ with probability tending to one for each $u>0$, Eq.~\eqref{eq:windowhalf} \\
\midrule
Fixed ordered readout, $-1<g_f<1$, in the Kibble--Zurek window & depth at least $cN$ with probability tending to one, Proposition~\ref{prop:ordereddepth} \\
\midrule
Zero-field readout at fixed $\Lambda$, $\delta_i\to0$ with $(\delta_i)_+=o(\sqrt{\ln N}/N)$ & mean, and single depths with probability tending to one, within $\epsilon N\ln\ell_i$, for each $\epsilon>0$ at large $N$, of $[1/(4\pi^2),1/(2\pi^2)]N\ln\ell_i$, Proposition~\ref{prop:criticalpreparation} \\
\midrule
Zero-field readout, $\Lambda/N^2\to\alpha>0$ & mean per spin bounded below by a positive constant, Eq.~\eqref{eq:rarefixedratio} \\
\midrule
Fixed size, $\Lambda\to\infty$ & tends to zero, Eq.~\eqref{eq:finiteNadiabatic} \\
\bottomrule
\end{tabular}
\caption{ Covariant depth for linear Ising ramps on even rings of $N$ spins from initial field $g_i$ to readout $g_f$ in dimensionless ramp time $\Lambda=J\tau_Q$ ($g_i>1$ unless stated otherwise, $K>0$ fixed), with the instantaneous even ground state as reference. Each row is one protocol and limit, and the second column states the proved bounds for the mean depth and, where indicated, for single depth measurements. For comparison, at zero-field readout with $g_i>1$ the diabatic spread obeys $n_{\rm ex}\le\cC^{\rm dia}\le A_1N/\sqrt\Lambda+A_0$ for $\Lambda\ge1$, Eq.~\eqref{eq:diaKZ}. The corresponding all-field estimate uses the constants in Appendix~\ref{app:finitetransport}. The spread of the principal logarithm of $\bigotimes_kD_k$ is at most $\pi$.}
\label{tab:depthsummary}
\end{table}
Figure~\ref{fig:depthdata} compares two preparations at zero-field readout. At critical preparation and $\Lambda=0$, the computed mean stays between about $90\%$ and $93\%$ of the exact finite-ring upper bound $\mathcal B_N=(2\pi)^{-1}\sum_{k>0}\cot(k/2)$, the $\Lambda=0$ evaluation of Eq.~\eqref{eq:criticalboundarymean} (cf.\ Eqs.~\eqref{eq:criticalboundaryupper} and~\eqref{eq:suddenoffsets}), through $256$ spins. Both bounds, $\mathcal B_N$ and $\langle H_{\rm ex}\rangle$, and the computed mean grow as $N\ln N$, and the extensive offsets of Eq.~\eqref{eq:suddenoffsets} separate them on these rings. At finite rate the extensive term of the bound, about $0.95N$ at $\Lambda=2$, still dominates on these rings (Appendix~\ref{app:checks}), so $\Lambda=0$ is where the logarithmic coefficients meet the data.

At the paramagnetic preparation $g_i=5$, $\Lambda=2$, the expected number of excited pairs grows from about four to eight between $96$ and $192$ spins. Over the same interval the nine-tenths depth $n_{9/10}$, the smallest depth within which nine tenths of the probability lies, a fraction that every computed chain resolves because each retains more than $98\%$ of the weight (Appendix~\ref{app:checks}), grows from $336$ to $1328$, and $n_{9/10}/N^2$ stays close to $0.036$ (Table~\ref{tab:depthquantile}). Over all computed sizes, from $16$ to $192$ spins, the local exponents of $n_{9/10}$ range from $1.55$ to $2.11$ and are close to $2$ on the three largest rings (Appendix~\ref{app:checks}), which motivates the conjecture that $n_{9/10}$ grows at least quadratically for this particular ramp. Since $\Pr(n\ge n_{9/10})>1/10$, it would also give a quadratic lower bound on the mean. The resolved lower bounds on the mean equal $1.11$, $1.08$ and $1.07$ times $n_{\rm ex}N/2$ at $N=96$, $128$ and $192$, as if each excited pair added about half the ring to the depth. Each $n_{9/10}$ lies below the truncation depth of the computed chain.

\section{Discussion}\label{sec:discussion}

How far a driven state spreads depends on the curve along which its basis is built, and for analytic data each Krylov construction is optimal for its own curve. The derivative basis follows the physical trajectory from the preparation, the covariant chain follows the endpoint family of preparations made just before the readout, and the instantaneous and effective-generator bases follow the evolutions of their frozen generators in an auxiliary time (Proposition~\ref{prop:characterization}, Sec.~\ref{subsec:fourconstructions} and Appendix~\ref{app:relations}). Once the construction and the reference are fixed, the covariant chain is the moving frame of one curve, the interaction curve, and its links are the turning rates of that frame. The overlaps of two preparations of the reference transported to a common readout determine the chain, the frame up to a common unitary transformation, and the covariant spread. The first amplitude and its derivatives give the overlaps of the evolved state with the jets, and the jet Gram matrix converts them into site weights (Sec.~\ref{subsec:kernel}). The same kernel ties the squared links to two-time tau functions, which for stationary chains become Hankel determinants of the spectral moments.

This geometry separates what limits link growth from what does not. A bounded drive of rank at most two turns its derivative subspaces fast enough to realize any stationary chain, including linear links and exponential spread (Secs.~\ref{subsec:emulationtheorem} and~\ref{subsec:linearchain}), so for a constant reference the norm of a drive constrains only the first link. For the linear chain $b_n=n/R$ the orbit of the reference lies on the hyperbolic disk of $SU(1,1)$ coherent states. This disk belongs to the chain, whatever system realizes it, and in the bounded realization it is the geometry of the interaction curve, which runs along a geodesic of the disk while turning in the ambient projective space. Its least-norm drive changes at the rate $\|\dot H\|=b_1b_2=2/R^2$, the value that the general rate~\eqref{eq:Grate} takes on this chain. Frequency content constrains the turns. For a constant reference the geometric mean of the links obeys the sharp bound~\eqref{eq:frequencycontrol}, which the local Stark density attains within an invariant quadratic sector of the many-body commutator dynamics, Eq.~\eqref{eq:starkdensity}. For an analytic interaction curve the conformal-radius bound ties link products to the domain of continuation in complex time, with the thermal estimate~\eqref{eq:thermalbound} as one application. Spatial locality, the commutator structure and the analytic domain thus enter the interpretation of link growth through the dynamics that produces the curve, and link growth by itself does not signal chaos under a drive.

In the Ising ramp two gradings give depth physical content. At zero-field arrival both chains compare the same evolved state with the same cat reference. A spin snapshot along $z$ resolves both observables, the number of kinks, twice the number of excited pairs in that shot, and the minority volume $(N-|M_z|)/2$. Two kinks can enclose one spin or half the ring, so the two observables part ways. One application of the mode-wise diabatic generator excites at most one momentum pair, and with the dynamical phases included its spread scales as the number of pairs. The covariant chain differentiates with respect to the common preparation field, and $m$ derivatives reach at most $m$ minority spins, so every tail probability of the covariant depth is at least the corresponding tail probability of the minority volume. On rings much longer than the correlation length the minority volume approaches half the ring at every rate, and in the slow-ramp regime the ratio of the two spreads grows at least as the Kibble--Zurek length. The covariant depth, unlike the minority volume, belongs to the state together with the arrival of the ramp. This bound holds for the linear ramp and, under the conditions of Sec.~\ref{subsec:general}, for fields that vanish at the readout to finite order, whereas a switch-off with all derivatives vanishing can leave the state outside the chain.

The depth exceeds this bound through coherence between spin configurations, by two mechanisms. After a critical preparation the soft pairs keep a common relative phase, and each octave of long wavelengths adds to the harmonic degree. The covariant chain differentiates all momentum factors with respect to one field and adds at most one direction per derivative, so it builds a depth of order $N\ln N$ that separate chains for the soft and the hard modes cannot build, Eq.~\eqref{eq:momentumsplit}. After a gapped preparation the harmonic degree is only extensive, and a five-spin combination in which the second-order amplitudes cancel forces depth beyond half the ring.\par Moving the readout or the limit changes what sets the depth. At a fixed nonzero ordered readout the reference itself has an extensive minority volume, and the depth bound comes instead from the derivative order needed to resolve the excited momentum band (Proposition~\ref{prop:ordereddepth}). At fixed size the adiabatic limit restores the cat state, and the ends of the protocol set how the spread vanishes. The two boundary amplitudes of a linear ramp interfere and make $\Lambda^2\cC^{\rm cov}$ oscillate, while a start at zero slope with the same final slope leaves only the final deformation, along the first covariant site, which gives $\Lambda^2\cC^{\rm cov}\to N/256$ at fixed $N$ (Eq.~\eqref{eq:adiabaticoscillation} and Appendix~\ref{app:finitetransport}). When the ring grows along with the ramp time, a rare pair can still enclose a macroscopic domain, and in part of that regime the probability of depth zero approaches one while rare outcomes sustain a growing mean (Sec.~\ref{subsec:limitorders}).

\par

The minority-volume bound also suggests how to extend the comparison to interacting ramps. Adding a ferromagnetic $\sigma^z\sigma^z$ interaction between next-nearest neighbours preserves the zero-field cat state and the one-spin change of grade under the transverse field. For a preparation in the gapped paramagnet of the interacting ring, the locality estimate still applies (Appendix~\ref{app:correlations}). The top-grade coefficients remain nonzero because their spin-flip paths carry positive weights, and the finite-ring ground-state branch stays analytic in the even sector by Perron--Frobenius at nonzero field and the isolated even ground state at zero field. The minority-volume bound and its locality estimate consequently extend to this interacting ramp. A corresponding diabatic result would require a generator whose spread is controlled by the excitations it creates.\par The bounds also point to measurements of the depth. In the Ising ring the minority-volume bound is already available from spin snapshots, alongside proposed readouts in other driven many-body systems \cite{GrabaritsDelCampoManyBody}. Recovering the full flag requires overlaps of different preparations, in analogy with reconstruction from evolved states in stationary systems \cite{CindrakPaschke2024}. At a regular readout the weight through site $n$ uses kernel derivatives through order $n$ in each preparation time. Spin snapshots and projections of five consecutive spins onto the cancelling combination give complementary tests of the depth before that full reconstruction is attempted.

These results pose several well-defined problems. The coefficient of the $N\ln N$ depth after a critical preparation lies between $1/(4\pi^2)$ and $1/(2\pi^2)$. The exchange observable that gives the lower value is an open Haldane--Shastry operator, a pair exchange with inverse-square weight, and exactly solvable relatives of this operator are known \cite{EncisoBC}. The exchange bound is optimal among bounds of its kind (Appendix~\ref{app:criticalexchange}), so fixing the coefficient asks whether the mean depth per $N\ln N$ converges and what the depth beyond this exchange adds at leading order. After a gapped preparation the lower estimates of the mean suggest a depth of about $n_{\rm ex}N/2$, which would make the depth grow quadratically with the ring at fixed rate. Deriving this cost per pair, and testing it across ramp times and initial fields, would identify what the covariant depth measures beyond the minority volume. On rings that grow with the ramp time, the boundary of the regime in which rare pairs sustain a growing mean is a question of uniform control in $N$. For preparations at $g_i=1+\delta_i$ with $\sqrt{\ln N}/N\ll\delta_i\ll1$, on the paramagnetic side of the critical window, the depth lies between the lower order $N\ln(1/\delta_i)$ and an upper bound of order $N^3\delta_i^2$, and locating it connects the critical and the gapped preparations.

Structures in the paper also point to farther connections. For a periodic drive the operator $H(t)-\ii\partial_t$ acts on the Floquet frequency lattice, where the finite-frequency bound becomes a statement about hopping in a synthetic dimension. Orthonormalizing the jets in the period-averaged inner product of this extended space gives the Krylov chain of the quasienergy operator, which differs from the covariant chain already at its first link (Appendix~\ref{app:relations}). Local many-body drives combine the two sources of link growth found here, spatial operator growth and the turning of derivative subspaces, and with the frequency content fixed they offer a setting in which covariant Krylov complexity can be tested as a diagnostic of chaos. For an eigenvector reference the squared first link is the quantum metric of the family, its fidelity susceptibility, times the squared rate of change of the parameter, and the higher links extend it into a hierarchy of geometric susceptibilities along the path of eigenstates. The complex degeneracies that limit the Ising depth accumulate on the unit circle of the complex transverse field and reach the real axis at the critical field, as the complex-temperature zeros of the two-dimensional Ising model lie on two circles in the plane of $\tanh K$, with $K$ the reduced coupling~\cite{Fisher1965}, the transverse field playing the role of temperature. The Catalan numbers that fix the top grades are the moments of the free Poisson law, and their generating function, written in the field as $\sum_n\mathrm{Cat}_n(g/4)^n$, has its branch point at the critical field, two hints that covariant depth may be read through the zeros that govern phase transitions and through free probability.

\acknowledgments
A.C. acknowledges the support and hospitality of the International Centre for Theoretical Sciences (ICTS), Bengaluru, during participation in the programs \emph{Refinements in Enumerative Geometry and Physics 2026} (ICTS/REGP2026/06) and \emph{Monopole Moduli 2026} (ICTS/MM2026/09).

\section*{Use of large language models}
The authors acknowledge the use of the free versions of ChatGPT (GPT-5 series) and Claude (Claude 4/5 series) for assistance with organizing the literature, secondary numerical cross-checking, and LaTeX formatting. All primary research, derivations, and conclusions remain the sole work of the authors, who retain full responsibility for the manuscript.

\section*{Data availability}
The programs and data supporting the findings of this study are available from the authors upon reasonable request.

\appendix
\section{Geometry of the covariant chain}\label{app:geometry}
This appendix develops the geometry stated in Sec.~\ref{subsec:covariantchain} and used in Secs.~\ref{sec:framework} and~\ref{sec:emulation}. The operator $\cD$ is $-\ii$ times a covariant derivative whose parallel transport is the propagator. In the frame that transports every vector back to the preparation time the reference becomes the interaction curve, and the covariant chain becomes the moving frame adapted to the osculating flag of this curve. The osculating flag is the sequence of nested spans of $\ket{\xi}$, of $\ket{\xi},\ket{\dot\xi}$, of $\ket{\xi},\ket{\dot\xi},\ket{\ddot\xi}$, and so on, and a frame is adapted to it when its first $n+1$ vectors span the $n$th of these spaces. The Lanczos coefficients are then unitary invariants of the curve, unchanged by $\ket{\xi}\mapsto V\ket{\xi}$ with $V$ constant, the links are the speeds at which its osculating spaces (derivative subspaces) turn, the Jacobi path $t\mapsto\Jac(t)$ determines the curve up to a constant unitary transformation, and every smooth path of Jacobi matrices with positive links occurs for some curve. These facts give Eq.~\eqref{eq:Toda} its meaning, identify the minimal drive of Proposition~\ref{prop:emulation}(b) with parallel transport, and turn the analytic bounds of Sec.~\ref{subsec:analyticcontrol} into statements about one holomorphic curve.

\subsection{Interaction curves and their adapted frames} Figure~\ref{fig:frenet} in Sec.~\ref{subsec:covariantchain} draws the interaction curve with its adapted frame. With $\nabla_t=\partial_t+\ii H(t)$ and $\cD=-\ii\nabla_t$, Eqs.~\eqref{eq:Leibniz} and~\eqref{eq:metricidentity} read
\begin{equation}
 \nabla_t(f\ket{v})=\dot f\,\ket{v}+f\,\nabla_t\ket{v},\qquad
 \frac{\dd}{\dd t}\ip uv=\ip{\nabla_tu}{v}+\ip{u}{\nabla_tv},
 \label{eq:Gnabla}
\end{equation}
and $\nabla_t\ket{\psi}=0$ is the Schr\"odinger equation, so parallel transport from $s$ to $t$ is $U(t,s)$. A unitary frame $W(t)$ changes $\nabla_t$ into $W^\dagger\nabla_tW=\partial_t+\ii(W^\dagger HW-\ii W^\dagger\dot W)$, which is the covariance of Sec.~\ref{subsec:covariantchain}, and $W(t)=U(t,0)$ removes the Hamiltonian. Viewing time-dependent state vectors $t\mapsto\ket{f(t)}\in\HH$ as sections of the product bundle $I\times\HH$, in this frame a section $\ket{f}$ is represented by $U(0,t)\ket{f(t)}$, the reference by the interaction curve~\eqref{eq:interactioncurve}, and the chain by $\ket{\widetilde K_n}=U(0,t)\ket{K_n}$, the ordered orthonormalization of $\ket{\xi},-\ii\ket{\dot\xi},(-\ii)^2\ket{\ddot\xi},\dots$ with positive leading coefficients.\footnote{Orthonormalizing $\ket{\xi},\ket{\dot\xi},\ket{\ddot\xi},\dots$ instead gives the vectors $\ii^n\ket{\widetilde K_n}$, whose links are imaginary.} Howland's group of Sec.~\ref{subsec:selection} is translation of sections followed by parallel transport, which is translation in this frame, and for a periodic drive and reference the monodromy $U_\Jac$, the propagator of $\Jac$ defined below, over one period is the holonomy of $\nabla_t$ around the period, written in the covariant frame.

\paragraph{Frenet equations and Jacobi paths.}
Let the chain be closed of length $d$ on an interval $I$, with $\ket{v_0},\dots,\ket{v_{d-1}}$ independent and $\ket{v_d}$ in their span, and let $U_\Jac(t,s)$ be the propagator of $\Jac$, $\ii\partial_tU_\Jac=\Jac\,U_\Jac$. Equation~\eqref{eq:frameJ} becomes the Frenet equations of the interaction curve, which expand the derivative of each frame vector in the frame itself, as the Frenet--Serret formulas do for a space curve,
\begin{equation}
 \nabla_tK=\ii K\Jac,\qquad \dot{\widetilde K}=\ii\widetilde K\Jac,\qquad \Jac=-\ii\widetilde K^\dagger\dot{\widetilde K} .
 \label{eq:GFrenet}
\end{equation}
The Jacobi matrix $\Jac=K^\dagger\cD K$ contains the coefficients of $\cD\ket{K_n}=-\ii\nabla_t\ket{K_n}$ in the frame adapted to the osculating flag. Its entries vanish below the subdiagonal because $\nabla_t$ raises the flag by at most one step, and it is Hermitian because $\nabla_t$ preserves the inner product, so it is tridiagonal. The split of Eq.~\eqref{eq:frameJ} into $K^\dagger HK$ and the connection depends on the frame. In the interaction picture all of $\Jac$ is connection, and a fixed laboratory basis for the tridiagonal class of Sec.~\ref{subsec:fourconstructions} has zero connection. Its flags also admit the Lanczos frame with positive links. The two frames can differ by site phases $\ee^{\ii\theta_n(t)}$, whose derivatives contribute $+\dot\theta_n$ to the diagonal of $\Jac$.

The Jacobi path determines the interaction curve up to a constant unitary transformation. If two references, under any Hamiltonians on any Hilbert spaces, have closed chains with the same Jacobi path on $I$, then $V(t)=\widetilde K^{(2)}(t)\widetilde K^{(1)}(t)^\dagger$ obeys $\dot V=\ii\widetilde K^{(2)}\Jac\widetilde K^{(1)\dagger}-\ii\widetilde K^{(2)}\Jac\widetilde K^{(1)\dagger}=0$, so $\ket{\xi_2(t)}=V\ket{\xi_1(t)}$ with a constant unitary map $V$ from $\Sigma_1$ onto $\Sigma_2$, the spans of the two interaction curves (Proposition~\ref{prop:characterization}). Every Jacobi path occurs. For a smooth path $\Jac(t)$ of real symmetric tridiagonal $d\times d$ matrices with positive links and the canonical basis $\ket{e_0},\dots,\ket{e_{d-1}}$ of $\CC^d$, the curve $\ket{\xi(t)}=U_\Jac(0,t)\ket{e_0}$ in $\CC^d$ has the frame $\widetilde K(t)=U_\Jac(0,t)$, since $(-\ii\,\dd/\dd t)\widetilde K\ket{e_n}=\widetilde K\Jac\ket{e_n}=b_{n+1}\widetilde K\ket{e_{n+1}}+a_n\widetilde K\ket{e_n}+b_n\widetilde K\ket{e_{n-1}}$ and the jet of order $n$ is $b_1\cdots b_n\widetilde K\ket{e_n}$ plus earlier sites. This curve is the interaction curve of the constant reference $\ket{e_0}$ under the drive $\Jac(t)$. Hence
\begin{equation}
 \cK(t,s)=[U_\Jac(t,s)]_{00},\qquad \phi_n(t)=\bra{e_n}U_\Jac(t,0)\ket{e_0} ,
 \label{eq:Gkernel}
\end{equation}
and the Jacobi path, the return kernel and the interaction curve up to a constant unitary transformation are equivalent data. The drive is fixed by the curve only up to a time-dependent unitary operator that fixes the reference, or that preserves its ray if the chain is taken up to the phase of the reference. These are the statements of Secs.~\ref{subsec:kernel} and~\ref{subsec:fourconstructions} that the covariant spread is a functional of the return kernel and that every Jacobi path is realized, and the reason why covariant Lanczos data do not determine the dynamics.

\subsection{Osculating speeds and homogeneous curves}
Let $\ket{\Lambda_n}=\ket{\xi}\wedge\ket{\dot\xi}\wedge\cdots\wedge\ket{\xi^{(n)}}$ be the Pl\"ucker vector of the derivative subspace of dimension $n+1$. Its squared norm is the Gram determinant $\det M_{\le n}$, the phases $\ii^j(-\ii)^k$ of the jets cancelling, so
\begin{equation}
 b_1\cdots b_n=\frac{\|\ket{\Lambda_n}\|}{\|\ket{\Lambda_{n-1}}\|},\qquad
 b_n^2=\frac{\det M_{\le n}\,\det M_{\le n-2}}{(\det M_{\le n-1})^2},\qquad \det M_{\le-1}=1 .
 \label{eq:GPlucker}
\end{equation}
The second form is unchanged by $\ket{\xi}\mapsto f\ket{\xi}$ for every smooth nonvanishing scalar $f$, because $\ket{\Lambda_n}\mapsto f^{n+1}\ket{\Lambda_n}$, so it gives the links of the ray from any nonvanishing vector curve representing that ray. For a curve $\gamma$ in $\RR^N\subset\CC^N$, the second form of Eq.~\eqref{eq:GPlucker} applied to $\ket{\xi}=\ket{\gamma'}$ gives $|\gamma'|$ times the Frenet curvatures of $\gamma$, and the diagonal coefficients of the normalized frame vanish, so the links generalize the curvatures of a Euclidean curve and Eq.~\eqref{eq:GPlucker} contains the Gram-determinant formulas for these curvatures.

Let $\widetilde P_n$ project onto the span of $\ket{\xi},\dots,\ket{\xi^{(n)}}$, so that $P_n=U(t,0)\widetilde P_nU(0,t)$. For an orthonormal frame $F$ of the range of a projector $P$, $\dot P=(1-P)\dot FF^\dagger+F\dot F^\dagger(1-P)$, so $\|\dot P\|_{\rm HS}^2=2\|(1-P)\dot F\|_{\rm HS}^2$. By Eq.~\eqref{eq:GFrenet} only $\ket{\widetilde K_n}$ leaves the span of the first $n+1$ frame vectors, with the component $\ii b_{n+1}\ket{\widetilde K_{n+1}}$, and $\dot{\widetilde P}_n=U(0,t)\bigl(\dot P_n+\ii[H,P_n]\bigr)U(t,0)$, which proves Eq.~\eqref{eq:linkspeed}. The link $b_{n+1}$ is the speed of the derivative subspace of dimension $n+1$ in the Grassmannian, whose metric is the Fubini--Study metric of the ray of $\ket{\Lambda_n}$, and $b_1$ is the Fubini--Study speed of the ray of $\ket{\xi}$ in the normalization $\dd s^2=\|\dd\ket{\xi}\|^2-|\ip\xi{\dd\xi}|^2$.

Summing the derivatives of $\ket{\widetilde K_k}\bra{\widetilde K_k}$ over $k\le n$ with Eq.~\eqref{eq:GFrenet} telescopes to $\dot{\widetilde P}_n=\ii b_{n+1}\bigl(\ket{\widetilde K_{n+1}}\bra{\widetilde K_n}-\ket{\widetilde K_n}\bra{\widetilde K_{n+1}}\bigr)$, and minus its expectation value in $\ket{\xi(0)}$ is Eq.~\eqref{eq:bondcurrent}. Because $|\phi_{n+1}|\le\|(1-P_n)\ket{\psi}\|$ and $|\phi_n|^2=\|(1-P_{n-1})\ket{\psi}\|^2-\|(1-P_n)\ket{\psi}\|^2$, Eq.~\eqref{eq:bondcurrent} gives
\begin{equation}
 \frac{\dd}{\dd t}\|(1-P_n)\ket{\psi}\|\le b_{n+1}\bigl(\|(1-P_{n-1})\ket{\psi}\|^2-\|(1-P_n)\ket{\psi}\|^2\bigr)^{1/2},
 \label{eq:depthhierarchy}
\end{equation}
of which the two bounds of Sec.~\ref{subsec:covariantchain} are relaxations. The norms $\|P_n\ket{\psi}\|$ and $\|(1-P_n)\ket{\psi}\|$ are Lipschitz in time and do not vanish together, so the angle in Eq.~\eqref{eq:depthspeed} is Lipschitz and the bound on its rate, valid where both norms are positive, integrates; the hierarchy behind Eq.~\eqref{eq:orderedproduct} integrates for the same reason. Equation~\eqref{eq:linkspeed} and both bounds need only the first $n+1$ jets to be independent, with $b_{n+1}$ read as $\|(1-P_n)\cD\ket{K_n}\|$; links continued through a zero enter through $|b_{n+1}|$.

The determinant $\mathcal T_n$ of Eq.~\eqref{eq:Toda} is the return kernel of the curve $\ket{\Lambda_n}$, $\mathcal T_n(t,s)=\ip{\Lambda_n(t)}{\Lambda_n(s)}$. For any curve $\ket{f}$, $\partial_t\partial_s\ln\ip{f(t)}{f(s)}|_{s=t}=(\|\ket{f}\|^2\|\ket{\dot f}\|^2-|\ip f{\dot f}|^2)/\|\ket{f}\|^4$ is the squared Fubini--Study speed of its ray, and with $\ket{f}=\ket{\Lambda_{n-1}}$ this is Eq.~\eqref{eq:Toda}. The phase of $\ket{\Lambda_{n-1}}$ gives the diagonal coefficients. Since $\ket{\Lambda_{n-1}}$ is a positive multiple of $\ii^{n(n-1)/2}\,\ket{\widetilde K_0}\wedge\cdots\wedge\ket{\widetilde K_{n-1}}$, and Eq.~\eqref{eq:GFrenet} gives $\ip\omega{\dot\omega}=\ii(a_0+\dots+a_{n-1})$ for $\ket{\omega}=\ket{\widetilde K_0}\wedge\cdots\wedge\ket{\widetilde K_{n-1}}$,
\begin{equation}
 a_0+\dots+a_{n-1}=\tfrac\ii2(\partial_t-\partial_s)\ln\mathcal T_{n-1}(t,s)\big|_{s=t}.
 \label{eq:Gdiag}
\end{equation}
For a stationary curve $\ket{\xi(t)}=\ee^{\ii Lt}\ket{\xi_0}$, $\mathcal T_{n-1}(t,s)$ is the Hankel determinant of the moments of $\ee^{-\ii\lambda(t-s)}\dd\mu(\lambda)$, with $\mu$ the spectral measure of $L$ at $\ket{\xi_0}$. Whenever the measure has exponential moments in a neighbourhood of zero (in particular in finite dimension), setting $t-s=-\ii\sigma$ turns Eq.~\eqref{eq:Toda} into $b_n^2=\partial_\sigma^2\ln\det\bigl[\int\lambda^{j+k}\ee^{-\sigma\lambda}\dd\mu\bigr]_{j,k<n}\big|_{\sigma=0}$, the Toda form of the Lanczos coefficients in imaginary time.

A phase of the reference, $\ket{\eta}\mapsto\ee^{\ii\gamma}\ket{\eta}$, acts as $\ket{K_n}\mapsto\ee^{\ii\gamma}\ket{K_n}$, $\Jac\mapsto\Jac+\dot\gamma I$ and $\mathcal T_n(t,s)\mapsto\ee^{-\ii(n+1)[\gamma(t)-\gamma(s)]}\mathcal T_n(t,s)$, so the links and the differences $a_n-a_0$ are invariants of the ray of $\ket{\xi}$, and the ratios $b_n/b_1$ and $(a_n-a_0)/b_1$ are also independent of an orientation-preserving change of clock. The phase with $\dot\gamma=-a_0$ makes the lift horizontal, $\ip\xi{\dot\xi}=0$, which is the gauge of Proposition~\ref{prop:emulation}(b). Where $b_1>0$, the unit tangent of a horizontal lift is $\ket{T}=\ii\ket{\widetilde K_1}$, and its derivative per unit Fubini--Study length, written in terms of the gauge-invariant difference $a_1-a_0$ (equal to $a_1$ in the horizontal gauge $a_0=0$), is
\begin{equation}
 (1-\widetilde P_0)\,\frac{\ket{\dot T}}{b_1}=\ii\,\frac{a_1-a_0}{b_1}\,\ket{T}-\frac{b_2}{b_1}\,\ket{\widetilde K_2},\qquad
 \kappa_g^2=\frac{(a_1-a_0)^2+b_2^2}{b_1^2}.
 \label{eq:Gcurvature}
\end{equation}
The first term lies along $\ii\ket{T}$, tangent to the projective line defined by $\ket{\xi}$ and $\ket{T}$. The second is orthogonal to their complex span. The ray is a geodesic exactly when $a_1=a_0$ and $b_2=0$. The curvature and torsion of Ref.~\cite{AlsingCafaro2024I} for stationary trajectories are $\kappa_g^2$ and $b_2^2/b_1^2$, and the geodesic curvature of Ref.~\cite{AlishahihaBanerjee2025} is $b_2/b_1$ for chains with vanishing diagonal.

At an isolated readout $t_0$ where the jets become dependent, write $\ket{\xi(s)}=\sum_jc_j(s)\ket{\bm e_j}$ with constant independent $\ket{\bm e_j}$ and scalar analytic $c_j$ that vanish at $t_0$ to the orders $\ell_0=0<\ell_1<\cdots$, where $\ell_r$ is the order at which the $r$th new direction appears among the Taylor coefficients of $\ket{\xi}$. Then $\ket{\Lambda_k}=\sum_I\operatorname{Wr}(c_I)\,\ket{\bm e_I}$, with $I$ running over sets of $k+1$ indices and $\ket{\bm e_I}$ the wedge product of the $\ket{\bm e_j}$ with $j\in I$, where the Wronskian $\operatorname{Wr}(c_I)$ of the $c_j$ with $j\in I$ has the order $\sum_{j\in I}\ell_j-\tfrac12k(k+1)$, uniquely smallest for $I=\{0,\dots,k\}$. The derivative subspaces therefore converge to the spans of $\ket{\bm e_0},\dots,\ket{\bm e_k}$, and $\det M_{\le n}$ vanishes to the order $2\sum_{j\le n}(\ell_j-j)$. The Pl\"ucker vectors divided by the powers $(t-t_0)^{\sum_{j\le k}(\ell_j-j)}$ are analytic and nonzero at $t_0$, hence $(1-\widetilde P_{k-1})\ket{\xi^{(k)}}=(t-t_0)^{\ell_k-k}\ket{w_k(t)}$ with $\ket{w_k}$ analytic and nonzero at $t_0$, so the frame continues analytically through $t_0$, and by Eq.~\eqref{eq:GPlucker} the continued link obeys
\begin{equation}
 b_n(t)\propto(t-t_0)^{\ell_n-\ell_{n-1}-1}\qquad(t\to t_0)
 \label{eq:Gorders}
\end{equation}
with a nonzero constant. It changes sign at $t_0$ exactly when $\ell_n-\ell_{n-1}-1$ is odd, so keeping that link positive contributes a sign change on every site $m\ge n$. When several links vanish together their signs multiply. The net factor on site $m$ is $(-1)^{\ell_m-m}$, which leaves its probability continuous as used in Sec.~\ref{subsec:selection}.

\paragraph{Homogeneous curves.}
If a continuous curve $\xi:\RR\to\HH$, in any dimension, has a stationary return kernel, $\cK(t,s)=f(t-s)$, the map $\ket{\xi(s)}\mapsto\ket{\xi(s+\tau)}$ preserves every inner product of finite combinations and extends to a strongly continuous unitary group on the closure of $\Sigma$. By Stone's theorem $\ket{\xi(t)}=\ee^{\ii Lt}\ket{\xi(0)}$ with $L$ self-adjoint on the closure of $\Sigma$, and $f(\tau)=\int\ee^{-\ii\lambda\tau}\dd\mu(\lambda)$ with $\mu$ the spectral measure of $L$ at $\ket{\xi(0)}$, Bochner's representation of the positive-definite function $f$. When $\ket{\xi}$ is smooth, $\ket{\xi(0)}$ lies in the domain of every power of $L$, and the covariant chain has the constant Lanczos coefficients of $\mu$. Curves whose links and differences $a_n-a_0$ are constant are the analogues of helices. By the correspondence above, a Jacobi path $\Jac(t)=\dot\tau(t)\Jac_*+c(t)I$ with $\dot\tau>0$ belongs to the curve $\ket{\xi(t)}=V\ee^{\ii\int_0^tc}\ee^{\ii\tau(t)\Jac_*}\ket{e_0}$, a reparametrized orbit of a one-parameter unitary group up to a phase. After the phase $\ee^{-\ii\int_0^tc}$ of the reference, which removes $c$, the frame $W(t)=K(t)K(0)^\dagger$ puts $H(t)$, restricted to the covariant Krylov space, in the form~\eqref{eq:framereduction} with $H_*=K(0)\Jac_*K(0)^\dagger$.

\subsection{Minimal transport and complex-time geometry}
In the setting of Proposition~\ref{prop:emulation}(b), with $\ket{\xi}$ horizontal, $\Xi(t)\ket{O}=\ket{\xi(t)}$, and for every $\ket{v}$ orthogonal to $\ket{O}$ the vector $\Xi(t)\ket{v}$ obeys $\partial_t(\Xi\ket{v})=\cA\Xi\ket{v}=-\ket{\xi}\ip{\dot\xi}{\Xi v}$. It stays orthogonal to $\ket{\xi}$, and its derivative has no component orthogonal to $\ket{\xi}$, so $\Xi(t)$ is the parallel transport of the Levi-Civita connection of the Fubini--Study metric along the ray of $\ket{\xi}$. The drive is
\begin{equation}
 H(t)=-\ii\,\Xi^\dagger\cA\,\Xi=\ii\bigl(\ket{O}\,\bra{u}-\ket{u}\,\bra{O}\bigr),\qquad \ket{u(t)}=\Xi(t)^\dagger\ket{\dot\xi(t)},
 \label{eq:Gdevelop}
\end{equation}
with $\ket{u}$ orthogonal to $\ket{O}$ and $\|\ket{u}\|=b_1$, the velocity of the ray carried back to the reference by parallel transport, which gives the rank two and the eigenvalues $\pm b_1$. Minimality for every unitarily invariant norm follows from compression. The compression of any drive with this chain to the plane of $\ket{O}$ and $\ket{K_1}$ is a Hermitian $2\times2$ matrix with the off-diagonal entry $b_1$, whose singular values $s_1\ge s_2$ obey $s_1\ge b_1$ and $s_1+s_2\ge2b_1$, so they weakly majorize $(b_1,b_1)$; compression does not increase singular values, and the dominance theorem of Ky Fan \cite{KyFan1951} gives the claim. Since $\cA\ket{\dot\xi}=-\|\ket{\dot\xi}\|^2\ket{\xi}$ and $\ip\xi{\ddot\xi}=-\|\ket{\dot\xi}\|^2$, $\ket{\dot u}=\Xi^\dagger(1-\ket{\xi}\bra{\xi})\ket{\ddot\xi}$, and in the horizontal gauge (where $a_0=0$, restored in gauge-invariant form as $a_1-a_0$) $(1-\widetilde P_0)\ket{\ddot\xi}=[\ii\dot b_1-b_1(a_1-a_0)]\ket{\widetilde K_1}-b_1b_2\ket{\widetilde K_2}$, so in the spectral norm
\begin{equation}
 \|\dot H(t)\|^2=\dot b_1^2+b_1^2\bigl[(a_1-a_0)^2+b_2^2\bigr].
 \label{eq:Grate}
\end{equation}
In general, the minimal drive is constant exactly when $b_1$ is constant and the ray is an ambient projective geodesic, that is, for a two-site chain with constant link and equal diagonal coefficients, $a_1=a_0$. The linear chain of Sec.~\ref{subsec:linearchain} is a specific case with constant $b_1$ whose minimal drive still rotates, $\|\dot H\|=2/R^2$. Its ray is a geodesic of the hyperbolic metric induced on its orbit, but this geodesic curves in the ambient projective space because $b_2=2b_1$ (Appendix~\ref{app:hardy}).

\paragraph{Complex-time geometry.}
Real-time parallel transport determines the least drive norm. Analytic continuation instead constrains how the same curve extends away from the real axis and relates its induced metric to the higher links. For real-analytic data the interaction curve continues to a holomorphic map $z\mapsto\xi(z)$ on a complex neighbourhood of the real interval. The return kernel and the determinants of Eq.~\eqref{eq:Toda} continue to $\cK(t,s)=\ip{\xi(\bar t)}{\xi(s)}$ and $\mathcal T_n(t,s)=\ip{\Lambda_n(\bar t)}{\Lambda_n(s)}$, holomorphic in both arguments, with $\cK(\bar z,z)=\|\ket{\xi(z)}\|^2$. The maximum in Eq.~\eqref{eq:analyticbound} is the maximum of $\cK(\bar z,z)^{1/2}$ on a circle about the readout, and $\rho_\xi$ of Eq.~\eqref{eq:kernelradius} is the radius of convergence of this holomorphic curve there. Since $\partial_z\partial_{\bar z}F(\bar z,z)=(\partial_t\partial_sF)(\bar z,z)$, the Desnanot--Jacobi form of Eq.~\eqref{eq:Toda} becomes, where the denominator is nonzero,
\begin{equation}
 \partial_z\partial_{\bar z}\ln\|\ket{\Lambda_{n-1}(z)}\|^2=\frac{\|\ket{\Lambda_{n-2}(z)}\|^2\,\|\ket{\Lambda_n(z)}\|^2}{\|\ket{\Lambda_{n-1}(z)}\|^4},
 \label{eq:GPluckerformula}
\end{equation}
the infinitesimal Pl\"ucker formulas~\cite{GriffithsHarris1994,Doliwa1997} of the holomorphic curve $z\mapsto[\xi(z)]$ in projective space. The two Toda variables are therefore complex time and its conjugate, as in the two-dimensional Toda lattice obtained for an initial vector evolved holomorphically by a fixed operator, where the logarithm of each Gram determinant is the K\"ahler potential of the Fubini--Study metric of the corresponding Krylov subspace~\cite{Miura2026}. For a stationary curve $\|\ket{\xi(x+\ii y)}\|^2=\ip{\xi_0}{\ee^{-2yL}\xi_0}$ depends on $y$ alone, which is the imaginary-time reduction above with $\sigma=2y$, and time dependence of $H$ or of the reference adds the dependence on real time.

The holomorphic curve carries the metric $b_1(z)^2|\dd z|^2$, with the real function $b_1(z)^2=\partial_z\partial_{\bar z}\ln\|\ket{\xi(z)}\|^2$, which is not the continuation of $b_1(t)^2$ but equals the squared first link on the real axis. On the real axis Eq.~\eqref{eq:GPluckerformula} with $n=1,2$ gives $(\partial_z\partial_{\bar z}\ln b_1^2)|_{z=t}=b_2(t)^2-2b_1(t)^2$, so the Gaussian curvature at a regular readout, $b_1(t)>0$, is
\begin{equation}
 K_{\rm G}(t)=-\frac{2}{b_1^2}\,\partial_z\partial_{\bar z}\ln b_1^2\Big|_{z=t}=4-2\,\frac{b_2(t)^2}{b_1(t)^2}.
 \label{eq:GGauss}
\end{equation}
The second link thus measures how the complex-time sheet of the interaction curve bends. The rays of a two-site chain lie in a complex projective line $\mathbb{CP}^1$, a round sphere of curvature $4$. For the coherent-state chains of $SU(2)$ with spin $j$, of the oscillator and of $SU(1,1)$ with Bargmann index $\nu/2$ the curvature is $2/j$, $0$ and $-4/\nu$, and the linear chain, with $b_2=2b_1$, has the curvature $-4$ of the hyperbolic disk of Appendix~\ref{app:hardy}.

\section{Further relations between the constructions}\label{app:relations}
This appendix completes the comparisons of Sec.~\ref{subsec:fourconstructions}. It first treats optimization over a finite observation window and derives the fifth- and sixth-order coefficients used in the main text. It then extends the definitions to moving references, discrete steps and periodic drives, where the reference and the inner product introduce further choices.

\subsection{Optimization over a finite observation window}\label{subsec:finitewindow}
The comparison of fixed bases in Proposition~\ref{prop:characterization}(a) holds on a time interval that depends on the competitor. The spread averaged over a finite window is minimized by diagonalizing a single positive operator. For a weight $\varpi\ge0$ supported on such a window let $\mathsf M_\varpi=(1-P_0)\bigl[\int\varpi(t)\ket{\psi(t)}\bra{\psi(t)}\dd t\bigr](1-P_0)$, with $P_0=\ket\chi\bra\chi$, and let $\lambda_1\ge\lambda_2\ge\cdots$ be its eigenvalues on the complement of $\ket{\chi}$. Every fixed orthonormal basis with first vector $\ket{\chi}$, complete on that complement, has $\int\varpi\,\cC^B\,\dd t=\sum_{n\ge1}n\ip{B_n}{\mathsf M_\varpi B_n}\ge\sum_{n\ge1}n\lambda_n$, because the first $k$ diagonal entries of $\mathsf M_\varpi$ sum to at most $\lambda_1+\dots+\lambda_k$ \cite{KyFan1949} and the weights $n$ increase, with equality precisely for ordered eigenbases of $\mathsf M_\varpi$ in decreasing eigenvalue order. The window and weight thus specify the optimal subspaces up to rotations within degenerate eigenspaces.
\par A shrinking window recovers the derivative subspaces even when some successive derivatives are dependent. Write the physical time as $t=\epsilon s$ on a normalized window with fixed nonnegative integrable weight of positive integral on $0\le s\le1$. After projecting off $\ket{\chi}$, the component along the $j$th new direction starts with $c_j(\epsilon s)^{\ell_j}$, where $c_j\ne0$ and the orders $\ell_j$ are strictly increasing. In finite dimension the covariance on the active span is $D_\epsilon G_\epsilon D_\epsilon$, with $D_\epsilon=\operatorname{diag}(\epsilon^{\ell_j})$. The matrix $G_\epsilon$ tends to the positive definite weighted Gram matrix of the independent monomials $c_js^{\ell_j}$. The min--max principle bounds the $j$th eigenvalue above and below by fixed positive multiples of $\epsilon^{2\ell_j}$. Beyond the first $m$ directions the compression has norm $O(\epsilon^{2\ell_{m+1}})$. Since the covariance dominates each eigenvalue times its eigenprojector, the squared leakage of eigenvector $j\le m$ out of that subspace is $O(\epsilon^{2(\ell_{m+1}-\ell_j)})$ whenever a next direction exists.\par The same argument applies at a fixed readout $t$ to the endpoint states $\ket{F_t(\delta)}$ with durations $0\le\delta\le\epsilon$, fixing the first vector at $\ket{\eta(t)}$. Their optimal finite-window subspaces converge to the covariant subspaces, including at isolated readouts where dependent derivatives are skipped. This gives both variational statements of Proposition~\ref{prop:characterization} a finite-window interpretation. An experiment prepared at time zero probes the single duration $\delta=t$ and is subject to the distinct finite-duration comparison of Sec.~\ref{subsec:selection}.

\subsection{Analytical higher-order comparisons}\label{subsec:higherorders}
The higher-order examples of Sec.~\ref{subsec:fourconstructions} distinguish effects that fourth order cannot decide. As at fourth order, the fifth-order term of $\cC^{\rm cov}-\cC^{\rm der}$ comes entirely from the direction chosen for the second site. The first site is common to both bases, and each tail after the first three sites is $O(t^6)$ or smaller. Let $A=H(0)$ and $B=\dot H(0)$, and let $b_1=\|\ket{h}\|>0$, with $\ket{h}$, $\ket{u}$, $\ket{w}$ and $P_1$ as in Sec.~\ref{subsec:fourconstructions}. Take real data in a common fixed basis and write $\beta=\ip h{B\chi}/b_1^2$. The moving second vector $\ket{K_1(t)}=(1-P_0)H(t)\ket{\chi}/\|(1-P_0)H(t)\ket{\chi}\|$ has transverse part
\begin{equation}
 (1-P_1)\ket{K_1(t)}=\frac{t}{b_1}\,\ket{w}+\frac{t^2}{b_1}\bigl(\tfrac12(1-P_1)\ddot H(0)\ket{\chi}-\beta\ket{w}\bigr)+O(t^3).
 \label{eq:movingsecond}
\end{equation}
Write $\ket{r^{\rm der}}=(1-P_1)\ket{\psi(t)}$ and $\ket{r^{\rm cov}}=(1-P_1^{\rm cov}(t))\ket{\psi(t)}$ for the two residuals, with $P_1^{\rm cov}(t)$ the projector onto $\ket{\chi},\ket{K_1(t)}$. The Schr\"odinger series gives $\ket{r^{\rm der}}=-\tfrac12t^2(\ket{u}+\ii\ket{w})+t^3\ket{r_3}+O(t^4)$ with $\Imm\ket{r_3}=(1-P_1)(A^3-\ddot H(0))\ket{\chi}/6$. For the moving projector use $\ip{K_1(t)}{\psi(t)}=-\ii b_1t-\tfrac12b_1(a_0+a_1+\ii\beta)t^2+O(t^3)$, where $a_0,a_1$ are the first two diagonal entries of $A$ in the initial Krylov basis. Subtracting the moving projection gives
\begin{equation}
 (1-P_1)\ket{r^{\rm cov}}
 =-\tfrac12t^2(\ket{u}-\ii\ket{w})
   +t^3\bigl[\ket{r_3}+\tfrac12(a_0+a_1)\ket{w}+\tfrac\ii2\bigl((1-P_1)\ddot H(0)\ket{\chi}-\beta\ket{w}\bigr)\bigr]+O(t^4).
 \label{eq:movingresidual}
\end{equation}
The component of $\ket{r^{\rm cov}}$ along $\ket{K_1(0)}=\ket{h}/b_1$, that is, $P_1\ket{r^{\rm cov}}$, is $O(t^3)$ and contributes only at order $t^6$. Expanding the two squared norms and using $(1-P_1)A^3\ket{\chi}=(a_0+a_1)\ket{u}+(1-P_1)A\ket{u}$ gives
\begin{equation}
 \begin{gathered}
 \cC^{\rm cov}-\cC^{\rm der}=c_5t^5+O(t^6),\\
 c_5=\tfrac13\ip w{(H(0)-\tfrac12(a_0+a_1))u}
           +\tfrac16\ip w{\ddot H(0)\chi}-\frac{\ip h{\dot H(0)\chi}}{2\|\ket{h}\|^2}\|\ket{w}\|^2 .
 \end{gathered}
 \label{eq:generalfifth}
\end{equation}
For the spin-one system of Sec.~\ref{subsec:fourconstructions}, with $H(t)=DS_z^2+vtS_x$, the last direction can also be projected out directly. There we first set $D=v=1$, write $A=S_z^2$, $B=S_x$, and choose real coordinates. Write $\chi$ and $\psi(t)$ for the coordinate columns of $\ket{\chi}$ and $\ket{\psi(t)}$. For a real normalized preparation $\chi$, write $\langle X\rangle=\ip\chi{X\chi}$ and, for $b_1>0$, put $b_1^2=\langle A^2\rangle-\langle A\rangle^2$, $n_0=\chi\mathbin{\times}A\chi/b_1$, the unit vector orthogonal to $\chi$ and $A\chi$ given by the vector product of these real three-component vectors, $r=n_0\cdot B\chi$ and $c=\ip{A\chi}{B\chi}-\langle A\rangle\langle B\rangle$. The derivative basis has fixed last direction $n_0$, whereas the covariant chain has last direction $n(t)=\chi\mathbin{\times}H(t)\chi/\|\chi\mathbin{\times}H(t)\chi\|$. Since both share their first vector, their spread difference is $|n(t)\cdot\psi(t)|^2-|n_0\cdot\psi(t)|^2$. Expansion through cubic order in the amplitudes gives
\begin{equation}
 \begin{aligned}
 n_0\cdot\psi(t)&=-\tfrac\ii2rt^2+\text{a real multiple of }t^3+O(t^4),\\
 n(t)\cdot\psi(t)&=\tfrac\ii2rt^2+\tfrac\ii2[\dot n(0)\cdot B\chi]t^3+\text{a real multiple of }t^3+O(t^4),
 \end{aligned}
 \label{eq:spinonenormals}
\end{equation}
where $A^2=A$ and $\dot n(0)\cdot B\chi=-cr/b_1^2$. Thus $\cC^{\rm cov}-\cC^{\rm der}=-cr^2t^5/(2b_1^2)+O(t^6)$. For the coherent preparation at angle $\theta_0$,
\begin{equation}
 b_1^2=\frac{\sin^2\theta_0(1+\cos^2\theta_0)}4,\qquad
 c=-\frac{\sin\theta_0\cos^2\theta_0}2,\qquad
 r^2=\frac{\sin^2\theta_0\cos^2\theta_0}{2(1+\cos^2\theta_0)}.
 \label{eq:spinonescalars}
\end{equation}
Substitution gives the coefficient for $D=v=1$. Restoring $A=DS_z^2$ and $B=vS_x$ multiplies $b_1^2,c,r^2$ by $D^2,Dv,v^2$, respectively, so $-cr^2/(2b_1^2)$ acquires the factor $v^3/D$ in Eq.~\eqref{eq:fifthorder}. At $\theta_0=0$ and $\pi$, where $\ket{\chi}$ is an eigenvector of $A$ and $b_1=0$, the fifth-order coefficient vanishes by direct expansion, in agreement with the limiting expression.

For the sixth-order statement use $A=H(0)$, $B=\dot H(0)$, real data, $B\ket{\chi},\ddot H(0)\ket{\chi}\in\operatorname{ran}P_1$, and $\ket{u}=(1-P_1)A^2\ket{\chi}\ne0$. Define $\ket{y}=(1-P_2)BA\ket{\chi}=-(1-P_2)[A,B]\ket{\chi}$ and $\ket{z}=(1-P_2)A^3\ket{\chi}$. The derivative subspace of the first three vectors is $\operatorname{ran}P_2$. The covariant third vector acquires the transverse component $t\ket{y}/\|\ket{u}\|+O(t^2)$, since $(1-P_2)\partial_t(\cD^2\ket{\chi})|_0=\ket{y}$. The two residuals beyond those three vectors are consequently
\begin{equation}
 \begin{aligned}
 (1-P_2)\ket{\psi(t)}&=\tfrac16t^3(-2\ket{y}+\ii\ket{z})+O(t^4),\\
 (1-P_2^{\rm cov}(t))\ket{\psi(t)}&=\tfrac16t^3(\ket{y}+\ii\ket{z})+O(t^4).
 \end{aligned}
 \label{eq:sixthresiduals}
\end{equation}
Their squared norms differ by $-\|\ket{y}\|^2t^6/12$. The first-two-site projector changes no earlier than order $t^3$; its possible order-$t^6$ cross term pairs real and imaginary vectors and vanishes. Tails beyond the next site start at order $t^8$. The tail-sum identity therefore proves the sixth-order coefficient quoted in the main text. Cyclicity in dimension at least three ensures $\ket{u}\ne0$; in dimension two $1-P_2=0$. This argument also explains the second-derivative premise, which removes an independent transverse contribution to the rotating third vector.

\subsection{Moving references, discrete steps and periodic drives}\label{subsec:discreterelations}
A moving reference changes the first vector. If $\ket{\eta(t)}=W(t)\ket{\chi}$ for a prescribed unitary frame $W(t)$ with $W(0)=I$, the instantaneous and effective-generator bases take $\ket{\eta(t)}$ as their first vector, and $\Omega(t)=\ii\operatorname{Log}[U(t,0)W(t)^\dagger]$ on the principal branch, so $\ee^{-\ii\Omega(t)}$ maps $\ket{\eta(t)}$ to $\ket{\psi(t)}$. For the adiabatic evolution of an eigenvector, $U(t,0)W(t)^\dagger$ is a diabatic unitary operator, which depends on the phases that this evolution assigns to the eigenvectors. The derivative basis keeps its first vector $\ket{\chi}$.

For evolution in discrete steps, the discrete-time covariant construction propagates the earlier basis vectors by one step and orthogonalizes them against the new reference. Its subspaces are therefore spanned by the endpoint family at durations of whole steps, $U(t,t-j\tau)\ket{\eta(t-j\tau)}$ for $j=0,1,\dots$ and step $\tau$, and they tend to those of the covariant chain as the step shrinks, when the jets are independent, because divided differences of the endpoint family converge to its derivatives. For a fixed step unitary operator the Arnoldi construction is the Krylov basis of that operator \cite{NizamiShrestha2023,Suchsland2025}, whose cyclic subspace is that of the effective-generator basis after one step while its nested subspaces differ.

For a periodic drive and a reference of the same period, the jets, the chain and $\Jac(t)$ are periodic, so at stroboscopic readouts the covariant chain is the fixed basis $K(0)$. By Eq.~\eqref{eq:frameJ} the amplitudes are propagated by the monodromy $U_{\Jac}$ over one period, which is unitarily equivalent to the one-period propagator on the covariant Krylov space, whose eigenvalues $\exp(-\ii T\varepsilon)$ fix the quasienergies $\varepsilon$ modulo $2\pi/T$ for period $T$. In Floquet form, $U(t,0)=W(t)\ee^{-\ii tH_F}$ where the periodic factor $W(t)$, with $W(0)=I$, is the micromotion, the motion within each period on top of the stroboscopic evolution generated by $H_F$. Equation~\eqref{eq:framereduction} with $H_*=H_F$ then shows that the covariant chain of the micromotion reference $W(t)\ket{\chi}$ is $W(t)$ applied to the Krylov chain of $(H_F,\ket{\chi})$, with the same constant coefficients, for each branch of $H_F$. Since one period of the solution determines this reference, a Floquet--Krylov chain, the Krylov chain of $(H_F,\ket{\chi})$ carried by the micromotion $W(t)$, is a covariant chain with a reference built from the solution.

Orthonormalizing the jets in the period-averaged inner product of the Sambe space \cite{Sambe1973} gives a second chain for periodic drives. For a periodic drive and reference the period average of the right side of Eq.~\eqref{eq:twistedHankel} vanishes, so the averaged Gram data are Hankel and are the moments of $\cD$ in that space. Orthonormalization does not commute with the average, and that chain differs from the covariant one already at its first link, $(b_1^{\rm S})^2=\overline{b_1^2}+\overline{a_0^2}-\overline{a_0}^{\,2}$ with the bar the period average, which depends on the phase of the reference while the covariant probabilities do not. Within periodic phases, the phase with $\dot\gamma=\overline{a_0}-a_0$, periodic because $\overline{a_0}-a_0$ has zero average, makes $a_0$ constant and minimizes this link at $(b_1^{\rm S})^2=\overline{b_1^2}$.

\section{The linear chain and the Stark lattice}\label{app:hardy}
This appendix completes the infinite-dimensional constructions used in Sec.~\ref{sec:emulation}. Appendix~\ref{subsec:hardyrealization} realizes the linear-chain generator and its complete covariant frame on the Hardy space of the unit disk (Sec.~\ref{subsec:linearchain}), and Appendix~\ref{subsec:starkproof} proves the sharp finite-frequency attainment of the transverse Stark lattice together with superadditivity of the covariant spread for driven tensor products (Sec.~\ref{subsec:general}).

\subsection{Hardy-space realization of the linear chain}\label{subsec:hardyrealization}
This subsection realizes the generator $\Jlin$ of Sec.~\ref{subsec:linearchain} as a self-adjoint operator and builds the complete covariant frame of the drive $H_R$ on a common domain, so that the statements about its infinite chain concern actual vectors of $\ell^2(\NN_0)$. Identify $\ell^2(\NN_0)$ with the Hardy space $H^2(\mathbb D)$ of the unit disk, $\ket n\leftrightarrow z^n$, whose squared norm is the boundary mean of $|f|^2$. On polynomials,
\begin{equation}
 (\Jlin f)(z)=(1+z^2)f'(z)+zf(z),
 \label{eq:Hardygenerator}
\end{equation}
which reproduces $\Jlin\ket n=n\ket{n-1}+(n+1)\ket{n+1}$. For real $u$ define
\begin{equation}
 [\Gamma(u)f](z)=\frac1{\cosh u-\ii z\sinh u}\,f\Bigl(\frac{z\cosh u+\ii\sinh u}{\cosh u-\ii z\sinh u}\Bigr).
 \label{eq:Hardygroup}
\end{equation}
The argument is an automorphism of the disk whose angular Jacobian on the unit circle is $|\cosh u-\ii z\sinh u|^{-2}$, so a change of the boundary variable shows that $\Gamma(u)$ is isometric. The automorphisms and the prefactors compose by the same addition rule, so $\Gamma(u)\Gamma(v)=\Gamma(u+v)$, and continuity on polynomials extends by density to a strongly continuous unitary group with $\Gamma'(0)\ket{f}=\ii\Jlin\ket{f}$ for polynomials $f$. A deficiency vector of the polynomial operator would be an $H^2$ solution of $(1+z^2)f'+zf=\pm\ii f$. The analytic solutions are $C/(1\mp\ii z)$, whose Taylor coefficients all have modulus $|C|$, so both deficiency spaces vanish, the polynomial operator is essentially self-adjoint, and its closure is the Stone generator of $\Gamma$. The condition $\sum_n1/b_n=\infty$ of Sec.~\ref{subsec:emulationtheorem} gives the same conclusion. Directly from Eq.~\eqref{eq:Hardygroup},
\begin{equation}
 \Gamma(u)\ket0=\sech u\sum_{n\ge0}(\ii\tanh u)^n\ket n .
 \label{eq:Hardyorbit}
\end{equation}

On the strip $|\Imm u|<\pi/2$ about the real axis, the right-hand side lies in $\ell^2(\NN_0)$ exactly when $|\Imm u|<\pi/4$, where $\|\Gamma(u)\ket0\|^2=1/\cos(2\Imm u)$, and its norm diverges as $|\Imm u|\to\pi/4$. The orbit $\ee^{\ii t\Jlin/R}\ket0=\Gamma(t/R)\ket0$ of the linear chain therefore continues analytically to the strip $|\Imm t|<\pi R/4$ and no further. The strip is half that of the return amplitude $\sech(t/R)$, whose nearest poles are $t=\pm\ii\pi R/2$, because the norm of the continued orbit is the return amplitude at twice the imaginary time, $\|\Gamma(u)\ket0\|^2=\sech(2\ii\Imm u)$; with $b_n=n/R$ alone, Eq.~\eqref{eq:analyticbound} requires only $\rho\le R$. The drive $H_R$ is built from $\ket{\zeta(t)}$, which lies in $\ell^2(\NN_0)$ only while $|\tanh(t/R)|<1$, that is on the same strip.

The orbit~\eqref{eq:Hardyorbit} is $\sech u$ times the Szeg\H{o} kernel $(1-\bar wz)^{-1}$ at $\bar w=\ii\tanh u$, a coherent state of Bargmann index $\tfrac12$, and $u\mapsto\tanh u$ maps the strip $|\Imm u|<\pi/4$ conformally onto the unit disk and its boundary lines onto the unit circle without the points $\pm1$. The orbit thus continues exactly while its label stays in the disk, whose hyperbolic metric $|\dd w|^2/(1-|w|^2)^2$, of curvature $-4$, is the Fubini--Study metric of these states, and the continuation ends at the ideal boundary of the disk.

For the drive $H_R$ of Sec.~\ref{subsec:linearchain}, with $\mathsf P\ket n=(-\ii)^n\ket n$, put
\begin{equation}
 K(t)=\Xi_R(t)^{\mathsf T}\,\mathsf P\,\Gamma(t/R).
 \label{eq:completeframe}
\end{equation}
By Eq.~\eqref{eq:Hardyorbit}, $\mathsf P\Gamma(t/R)\ket0=\sech(t/R)\sum_n\tanh^n(t/R)\ket n=\Xi_R(t)\ket0$, so $K(t)\ket0=\ket0$. Every factor is unitary, so the frame is complete. Since $H_R=-\ii \Xi_R^{\mathsf T}\dot\Xi_R$ is imaginary and Hermitian, $\dot\Xi_R^{\mathsf T}=-\ii H_R\Xi_R^{\mathsf T}$, and for $\ket{f}$ in the domain of $\Jlin$,
\begin{equation}
 \frac{\dd}{\dd t}\bigl[K(t)\ket{f}\bigr]=-\ii H_RK(t)\ket{f}+\frac{\ii}RK(t)\Jlin\ket{f},\qquad
 \cD\bigl[K(t)\ket{f}\bigr]=K(t)\frac{\Jlin}R\ket{f} .
 \label{eq:frameintertwining}
\end{equation}
Each coordinate vector lies in this domain, and $\Jlin/R$ is tridiagonal with positive links $n/R$, so the positive-link recurrence~\eqref{eq:drivenrec} from the fixed first vector $\ket0$ selects exactly the vectors $K(t)\ket n$, with $a_n=0$ and $b_n=n/R$. The amplitudes of the physical state are $K(t)^\dagger\ket{\psi_R(t)}=\Gamma(-t/R)\ket0=\sech(t/R)\sum_n(-\ii\tanh(t/R))^n\ket n$, which lie in every power domain of $\Jlin$ and reproduce the probabilities of Eq.~\eqref{eq:linearchain}.

\subsection{Sharpness of the transverse Stark lattice and product superadditivity}\label{subsec:starkproof}
This subsection completes the proof of Eq.~\eqref{eq:starksharp} for the lattice drive~\eqref{eq:starkcontrol} of Sec.~\ref{subsec:drivebandwidth} and verifies superadditivity of the covariant spread for driven tensor products.
For the stationary generator $L=\widehat n_x+X+\kappa(\mathsf T_x+\mathsf T_x^\dagger)$ with $X=(\mathsf T_y+\mathsf T_y^\dagger)/4$ and $0<\kappa<1$, the unitary operator $\mathsf W_\kappa=\exp[-\kappa(\mathsf T_x-\mathsf T_x^\dagger)]$ obeys $\mathsf W_\kappa\widehat n_x\mathsf W_\kappa^\dagger=\widehat n_x+\kappa(\mathsf T_x+\mathsf T_x^\dagger)$ and commutes with $X$. In the longitudinal Fourier representation $\mathsf W_\kappa$ is multiplication by a smooth phase, which preserves the domain of $\widehat n_x$. The generating series of the Bessel functions gives the longitudinal amplitudes of $\mathsf W_\kappa^\dagger\ket{\chi}$ at $\ket{\chi}=\ket{0,0}$ as $J_m(2\kappa)$, while the transverse dispersion $\tfrac12\cos k_y$ has spectral density $1/[\pi\sqrt{1/4-\lambda^2}]\ge2/\pi$ for $|\lambda|<1/2$. The spectral measure $\mu$ of $L$ at $\ket{\chi}$ therefore has density $\dd\mu/\dd\lambda=J_m(2\kappa)^2/[\pi\sqrt{1/4-(\lambda-m)^2}]$ on each band $|\lambda-m|<1/2$. The adjacent bands cover the real line up to their endpoints, and the alternating Bessel series bounds $|J_{\pm m}(2\kappa)|$ below by $(1-\kappa^2)\kappa^m/m!$ and above by $\kappa^m/m!$ for $m\ge0$, so $\mu$ has exponential moments of every order and its polynomials are dense.

The product of the first $n$ links of $L$ is the least $L^2(\mu)$ norm of a monic polynomial of degree $n$. Compare $\mu$ with the probability densities $v_s(x)=(s/\pi)\sech(sx)$, whose Fourier transforms $\sech(\pi t/(2s))$ are the return amplitudes of the linear chain in Sec.~\ref{subsec:linearchain} after rescaling time; its links are $\pi j/(2s)$, so the least monic norm for $v_s$ is $n![\pi/(2s)]^n$. Set $s=2\ln n$. For $|x|\le\kappa n/2$ and sufficiently large $n$, the band index obeys $|m|\le\kappa n$. The lower Bessel bound and $|m|!\le(\kappa n)^{|m|}$ give $J_m(2\kappa)^2\ge(1-\kappa^2)^2\ee^{-s|m|}$, and since $|x-m|\le1/2$, the band density on this interval is at least $(1-\kappa^2)^2\ee^{-s/2}v_s(x)/s$. The three-term recurrence for $v_s$ bounds $\|xp\|_{v_s}$ by $\pi(n+1)\|p\|_{v_s}/s$ for every polynomial $p$ of degree at most $n$, so the fraction of its squared norm outside $|x|\le\kappa n/2$ is $O_\kappa((\ln n)^{-2})$. Comparing densities on the remaining interval costs only a polynomial factor in $n$, whence $\|p\|_\mu\ge\exp[-o(n)]\|p\|_{v_s}$ uniformly in $p$. Minimizing over monic polynomials, taking $n$th roots and applying Stirling's formula gives the lower coefficient $\pi/(4\ee)$, matching Eq.~\eqref{eq:frequencycontrol} and proving Eq.~\eqref{eq:starksharp} on restoring the frequency scale $\omega$.

For the composite product drive of Sec.~\ref{subsec:drivebandwidth} with interaction curve $\ket{\xi}\otimes\ket{\zeta}$, the product rule places the derivatives of $\ket{\xi}\otimes\ket{\zeta}$ up to order $m$ in the span of $\ket{\xi^{(i)}}\otimes\ket{\zeta^{(j)}}$ with $i+j\le m$, so by Eq.~\eqref{eq:tailsum} the spread of a product state in the product covariant chain is at least the sum of its factor spreads. The same inequality holds at readouts where jets are skipped. Indeed, if the first nonzero Taylor orders of the scalar amplitudes at factor sites $i$ and $j$ are $p_i$ and $q_j$, their product first enters at order $p_i+q_j$. Advancing the two site indices one step at a time from $(0,0)$ produces at least $i+j$ distinct smaller product orders, and at each such order the product curve gains a new direction because one of its scalar components vanishes to exactly that order. The component of the state at factor sites $(i,j)$ is therefore orthogonal to at least the first $i+j$ sites of the product chain, so the first $m+1$ sites of the product chain lie in the span of product sites with $i+j\le m$. By induction on the number of factors, a measurement of the full covariant site index exceeds every threshold at least as often as the sum of independent measurements of the factor site indices for any finite tensor product, which gives both superadditivity of the mean and the corresponding comparison of upper tails.

\section{Estimates for the Ising ramp}\label{app:transport}
A finite-interval estimate controls the full unitary evolution of each swept mode, including its channel phases. Applied to the two omitted tails of the infinite sweep, the same estimate recovers the leading pair density for the finite ramp. Keeping the boundary terms also explains the algebraic contribution to $p_k$ in Sec.~\ref{subsec:limitorders}. The occupation profile and the dispersal of the excited pairs give Eqs.~\eqref{eq:kinklimit} and~\eqref{eq:pairweight}. Appendix~\ref{subsec:windowparity} then treats arbitrary pair phases, and Appendix~\ref{app:modesums} estimates depth for paramagnetic, critical and zero-field readouts. Appendices~\ref{app:rarevolume}--\ref{app:criticalpreparation} resolve the contributions of a few pairs, the depth at ordered readouts and the effect of a near-critical preparation. Appendix~\ref{app:criticalexchange} develops coherent pair exchange, ordered-side concentration, momentum-scale collectivity and exchange optimality. Appendix~\ref{app:gappeddepth} proves that the harmonic degree stays extensive and the five-spin bound for paramagnetic preparation. Appendix~\ref{app:zerofieldrefinements} collects the zero-field binomial link bound and the flat-arrival filtration.

\subsection{Finite transport and boundary terms}
In terms of\label{app:finitetransport} $y=g-\cos k$ and $\beta=\sin k$, mode $k$ of the ramp~\eqref{eq:TFIM} obeys
\begin{equation}
 \ii\frac{\dd\ket{\psi}}{\dd y}=-\frac1\epsilon\bigl(y\,\sigma^z+\beta\,\sigma^x\bigr)\ket{\psi},\qquad\epsilon=\frac1{2\Lambda},
 \label{eq:twolevel}
\end{equation}
on the interval between $y_f=g_f-\cos k$ and $y_i=g_i-\cos k$. Let $U_{\rm ad}$ be the adiabatic evolution of Eq.~\eqref{eq:adiabatic}, which carries each instantaneous real eigenvector of $y\sigma^z+\beta\sigma^x$ forward with its dynamical phase, write $r(y)=\sqrt{y^2+\beta^2}$, and let $\widetilde D=U_{\rm ad}^\dagger U$ be the unitary operator accumulated in the adiabatic frame. Its generator is off diagonal, with modulus $\nu=|\beta|/(2r^2)$, the angular speed of the eigenframe, and phase $\ee^{\pm\ii\theta(y)}$ with $\theta'=2r/\epsilon$. Writing the off-diagonal entries as $\nu\,\ee^{\pm\ii\theta}=\mp\ii(\nu/\theta')\,\dd\ee^{\pm\ii\theta}/\dd y$ and integrating by parts once gives
\begin{equation}
 \|\widetilde D-I\|\le\epsilon\Bigl[q(y_i)+q(y_f)+\int|q'|\,\dd y+\int q\,\nu\,\dd y\Bigr],\qquad q=\frac{|\beta|}{4r^3},
 \label{eq:transportbound}
\end{equation}
with the integrals over the interval. The boundary terms have norm at most $\epsilon q$ at each end, the derivative of the envelope contributes $\epsilon\int|q'|$, and the derivative of $\widetilde D$ itself costs $\|\widetilde D'\|=\nu$, and unitarity introduces no growth factor. This is a direct two-level form of the gap-dependent adiabatic estimates of Ref.~\cite{Jansen2007}. It bounds the full unitary operator, including the relative phase of the two adiabatic channels, which a bound on the transition probability alone would leave open.

Two evaluations cover the ramp to $g_f=0$,
\begin{equation}
 \|\widetilde D-I\|\le
 \begin{cases}
 \tfrac23\,\epsilon\,\beta^{-2}, & y_f\le0\le y_i,\\
 \epsilon\bigl[\tfrac12+\tfrac18(y_i-y_f)\bigr], & 0\le y_f<y_i,\ r\ge1 .
 \end{cases}
 \label{eq:transportcases}
\end{equation}
In the first case the boundary and variation terms sum to $2q(0)=1/(2\beta^2)$, and
\begin{equation}
 \int q\nu\,\dd y\le\frac{\beta^2}8\int_{\RR}\frac{\dd y}{(y^2+\beta^2)^{5/2}}=\frac1{6\beta^2}\,.
 \label{eq:sweepintegral}
\end{equation} This case covers $0<k\le\pi/2$. In the second case $q$ decreases, the first three terms sum to $2q(y_f)\le\tfrac12$ because $|\beta|\le r$, and $q\nu=\beta^2/(8r^5)\le\tfrac18$, and this case covers $\pi/2\le k<\pi$, where $y\ge-\cos k\ge0$, $r\ge1$ and $y_i-y_f=g_i$. The diabatic unitary operator $D_k$ is unitarily conjugate to $\widetilde D$, which gives Eq.~\eqref{eq:Dkbound}. The whole-line estimate of the first case also bounds every subinterval, so $\|D_k-I\|\le(3\Lambda\sin^2k)^{-1}$ for every mode, the bound used for Eq.~\eqref{eq:finiteNadiabatic}. It bounds every mode for every $g_i$ and every readout field $g_f$, so with the symmetry $k\mapsto\pi-k$ of the momenta the envelope argument below gives $\sum_k\vartheta_k^2\le2\pi^2N/(3\sqrt{6\Lambda})+2\pi^2$ for every $\Lambda>0$. Inserted into Eq.~\eqref{eq:effbounds}, this makes the upper bound in Eq.~\eqref{eq:diaKZ} hold at every readout field and every $\Lambda>0$ when $A_1$ and $A_0$ are replaced by $\tilde A_1=8\ee\pi^2/(3\sqrt6)$ and $\tilde A_0=8\ee\pi^2+2$.

The boundary terms of Eq.~\eqref{eq:transportbound} are the leading part of the transition amplitude. Let $a(y)$ be the amplitude of $\widetilde D$ from the adiabatic ground channel to the excited one, so that $p_k=|a(y_f)|^2$. Integrating its equation once by parts, with $\nu/\theta'=\epsilon q$, gives $a(y_f)=\epsilon\bigl[q\,\ee^{\ii\theta}\bigr]_{y_i}^{y_f}$ up to phases and a remainder. A second integration by parts, with $1/\theta'=\epsilon/(2r)$, bounds the part of the remainder that carries $q'$ by a constant times $\epsilon^2$ for $\beta\ne0$, and the part that carries the change of the ground amplitude, which is at most $\nu|a|$, by $\epsilon\int q\nu|a|\,\dd y=O(\epsilon^2)$. Hence $|a(y_f)|\ge\epsilon|q(y_f)-q(y_i)|-O(\epsilon^2)$. For the ramp to $g_f=0$, $r(y_f)=1$, so $q(y_f)=\tfrac14|\beta|$ and $q(y_i)=\tfrac14|\beta|\,r(y_i)^{-3}$, with $r(y_i)=|g_i-\ee^{\ii k}|$ larger than one for $\pi/2\le k<\pi$, which gives the lower bound on $p_k$ in Sec.~\ref{subsec:limitorders}.

\paragraph{Interference of the boundary terms at fixed ring size.}
Keep $N$ and $g_i>1$ fixed. In the zero-field pair basis write $\ket{k}$ for the state with just pair $k$ occupied and choose real phases for the mode eigenvectors. The first-order boundary terms above, after removal of the common ground-state phase, give the excited component $\ii\Lambda^{-1}(\ket{f}-\ket{i_\Lambda})+O_N(\Lambda^{-2})$ up to a common sign, where
\begin{equation}
 \ket{f}=\sum_{k>0}\frac{\sin k}{8}\ket{k},\qquad
 \ket{i_\Lambda}=\sum_{k>0}\frac{\sin k}{8r_k(g_i)^3}\ee^{-\ii\Lambda\Phi_k}\ket{k},
 \qquad \Phi_k=4\int_0^{g_i}r_k(g)\,\dd g .
 \label{eq:adiabaticendpoints}
\end{equation}
The phase in the initial term is the excited-to-ground dynamical phase accumulated from preparation to readout. At the final end the mode gap is $4J$ for every $k$, so $\ket{f}$ is proportional to the first covariant direction $\ket{K_1}$ and $\|\ket{f}\|^2=N/256$.

Let $\widehat n_\Lambda$ be the site index operator on the full pair space. At fixed $N$ its matrix has a limit $\widehat n_\infty$, with error $O_N(\Lambda^{-1})$. To see this, use preparation field $g$ as the variable for the jets at zero. The coefficients of $U_k(0,g)$ at any fixed order in $g$ are polynomials in $\Lambda$ by the two-level evolution equation. The static reference coefficients are independent of $\Lambda$. A finite set of jets spans the pair space for at least one rate by Appendix~\ref{app:modesums}. A maximal minor is then a nonzero polynomial, so the same finite set of leading jets spans for all sufficiently large $\Lambda$. Within this set all jet ranks eventually stabilize. Each flag projector can be expressed using a fixed set of independent columns and its Gram inverse. Its matrix elements are bounded rational functions of the real parameter $\Lambda$, so they have limits and $O_N(\Lambda^{-1})$ errors. The corresponding site index has the same properties and satisfies $\widehat n_\infty\ket f=\ket f$. Thus
\begin{equation}
 \Lambda^2\cC^{\rm cov}
 =\frac{N}{256}+\bra{i_\Lambda}\widehat n_\infty\ket{i_\Lambda}
       -2\Ree\ip{f}{i_\Lambda}+O_N(\Lambda^{-1}).
 \label{eq:adiabaticoscillation}
\end{equation}
The actions $\Phi_k$ increase strictly with $k$, since $r_k(g)^2=1+g^2-2g\cos k$. The quadratic term contains only action differences. The largest action therefore appears only in the interference term and has a nonzero coefficient. The prefactor in the linear ramp oscillates as $\Lambda$ grows. Its average over $\Lambda$ removes all the oscillatory terms. That average is at least of order $N^2$ for fixed $g_i$ in the iterated limit. On any fixed bulk momentum interval the weights from the initial end of the ramp are bounded below, and the trace of $\widehat n_\infty$ on their $O(N)$-dimensional one-pair subspace is at least the sum of the same number of lowest site indices.

A smooth start changes this result at leading order. For example, in scaled time $s=t/\tau_Q$ take $g(s)=g_i[1-(s/(2g_i))^2]$ on $0\le s\le 2g_i$. The initial derivative vanishes and the final derivative is $-1$, the value for the linear ramp. The initial term in Eq.~\eqref{eq:adiabaticendpoints} then vanishes, while the final term stays along $\ket{K_1}$ with the same norm. Since the full depth operator stays bounded at fixed $N$, this protocol gives $\Lambda^2\cC^{\rm cov}\to N/256$. The coefficient measures the final boundary deformation in this case. For the linear ramp it also includes preparation errors whose phases depend on the entire sweep.

For the ramp from fixed $g_i>1$ to zero, the infinite-sweep transition probability can also be matched to the finite protocol in the momentum region that sets the pair density. Take $0<k\le\pi/3$ and $d=\min(g_i-1,1/2)>0$. On each of the two omitted tails $|y|\ge d$ and $q$ is monotone. Its boundary and variation terms in Eq.~\eqref{eq:transportbound} sum to at most $\beta/(2d^3)$, while $\int q\nu\,\dd y\le\beta^2/(32d^4)$. Compose the finite propagator with the two tail propagators and compare them with their adiabatic evolutions. Each adiabatic tail adds diagonal phases in the instantaneous channels, which preserve the transition modulus. The triangle inequality and the infinite-sweep formula of Sec.~\ref{subsec:ramp} give
\begin{equation}
 \left|\sqrt{p_k}-\ee^{-\pi\Lambda\sin^2 k}\right|
 \le \frac{\sin k}{\Lambda}
 \left(\frac{1}{2d^3}+\frac{1}{32d^4}\right).
 \label{eq:finiteLZmatch}
\end{equation}
In the scaled variable $x=\sqrt\Lambda\,k$, the finite-ramp probability therefore converges uniformly on each compact interval to $\ee^{-2\pi x^2}$. On $k\le\pi/2$, Eq.~\eqref{eq:Dkbound} bounds $p_k$ by $\min(1,C/x^4)$, and the remaining modes contribute $O(N/\Lambda^2)$ to the sum. The positive momenta have scaled spacing $2\pi\sqrt\Lambda/N$. Taking the Riemann sum first on a bounded interval and then sending its upper limit to infinity gives
\begin{equation}
 \lim_{\substack{\Lambda\to\infty\\N/\sqrt\Lambda\to\infty}}
 \frac{\sqrt\Lambda}{N}\,n_{\rm ex}
 =\frac{1}{2\pi}\int_0^\infty\ee^{-2\pi x^2}\,\dd x
 =\frac{1}{4\pi\sqrt2}.
 \label{eq:finitepairdensity}
\end{equation}
This is the density of excited momentum pairs. The kink density at zero field is twice as large.
By the same uniform convergence and the same envelope, the normal correlations of Eq.~\eqref{eq:kinkcorrelations} obey, at $m=y\sqrt\Lambda$ and uniformly for $y$ in compact sets,
\begin{equation}
 \begin{gathered}
 \sqrt\Lambda\,\varrho_m\to\frac1{2\pi}\int_{-\infty}^\infty\ee^{-2\pi x^2}\cos(xy)\,\dd x=\frac{\ee^{-y^2/(8\pi)}}{2\pi\sqrt2},\\
 \liminf\Upsilon_d\ge\frac1{4\pi^2}\int_0^\infty y\,\ee^{-y^2/(4\pi)}\,\dd y=\frac1{2\pi},
 \end{gathered}
 \label{eq:kinklimit}
\end{equation}
the second along $d/\sqrt\Lambda\to\infty$ with $d\le N/2$. Each separation $m\le K\sqrt\Lambda$ and its mirror image $N-m$ enter $\Upsilon_d$ of Eq.~\eqref{eq:kinkparity} with the weight $m$, and $K$ is sent to infinity last.
With $\langle\hat M_z^2\rangle=N\sum_j\langle\sigma^z_0\sigma^z_j\rangle$, Eq.~\eqref{eq:kinkparity} with $\widetilde\Upsilon_d\ge0$, Eq.~\eqref{eq:minoritybound} and Eq.~\eqref{eq:diaKZ}, the normal correlations alone already give the occupation-only limits along $\Lambda\to\infty$ with $N/\sqrt\Lambda\to\infty$,
\begin{equation}
 \begin{gathered}
 \limsup\frac{\langle\hat M_z^2\rangle}{N^2}\le\ee^{-1/\pi},\qquad
 \liminf\frac{\cC^{\rm cov}}N\ge c_\ast=\frac{1-\ee^{-1/(2\pi)}}2,\\
 \liminf\frac{\cC^{\rm cov}}{\sqrt\Lambda\,n_{\rm ex}}\ge4\pi\sqrt2\,c_\ast,\qquad
 \liminf\frac{\cC^{\rm cov}}{\sqrt\Lambda\,\cC^{\rm dia}}\ge\frac{c_\ast}{A_1},
 \end{gathered}
 \label{eq:windowlimits}
\end{equation}
before pair coherence is included to raise $c_\ast\approx0.074$ to $1/2$ in Eq.~\eqref{eq:windowhalf}.

The pair correlations need the phases of the modes. Measure the dynamical phases of the adiabatic frame of Eq.~\eqref{eq:transportbound} from the avoided crossing, so that $\theta(0)=0$. The unitary operator $\widetilde D$ of the infinite sweep then depends on $k$ and $\Lambda$ through the product $\Lambda\sin^2k$ alone, because the substitution $y=\sqrt\epsilon\,u$ leaves $\beta/\sqrt\epsilon$ as the only parameter of Eq.~\eqref{eq:twolevel}. Its entries are smooth functions of that product, and the infinite-sweep formula of Sec.~\ref{subsec:ramp} is $|\widetilde D_{10}|^2=\ee^{-2\pi\Lambda\sin^2k}$. For $0<k\le\pi/3$ the two omitted tails change $\widetilde D$ by at most the right-hand side of Eq.~\eqref{eq:finiteLZmatch}, and between the crossing and the readout the two channels acquire the relative dynamical phase $|\theta(y_f)|=4\Lambda\int_0^{\cos k}r\,\dd y=2\Lambda \mathcal S(k)$, with $\mathcal S(k)=\cos k+\sin^2k\,\ln[(1+\cos k)/\sin k]$. The pair amplitude of Eq.~\eqref{eq:kinkcorrelations}, which is the product of the conjugate amplitude of the empty pair with that of the doubly occupied pair up to a sign, is therefore
\begin{equation}
 \begin{gathered}
 \hat\Delta_k=\ee^{-2\ii\Lambda \mathcal S(k)}\,\mathfrak s(\Lambda\sin^2k)+\hat\Delta_k^{\rm rem},\qquad
 |\hat\Delta_k^{\rm rem}|\le C_i\,\frac{\sin k}\Lambda,\\
 |\mathfrak s(\Lambda\sin^2k)|^2=\ee^{-2\pi\Lambda\sin^2k}\bigl(1-\ee^{-2\pi\Lambda\sin^2k}\bigr),
 \end{gathered}
 \label{eq:pairamplitude}
\end{equation}
where $\mathfrak s$ is a smooth function of a positive argument, the same for every $\Lambda$, and $C_i$, twice the bracket of Eq.~\eqref{eq:finiteLZmatch}, depends on $g_i$ alone.

Fix $0<x_0<X$ and consider the window of momenta $x_0\le\sqrt\Lambda\,k\le X$. There $\mathcal S''(k)=-4\cos k+2\cos2k\,\ln\cot(k/2)=\ln\Lambda+O(1)$, and the phase of $\mathfrak s(\Lambda\sin^2k)$ has a second derivative in $k$ of order $\Lambda$, so the phase of the main term of Eq.~\eqref{eq:pairamplitude} has a second derivative between $-3\Lambda\ln\Lambda$ and $-\Lambda\ln\Lambda$ on the window once $\Lambda$ is large. The modulus of its first derivative is the separation at which the pair of momenta $\pm k$ is correlated. Up to terms of order $\sqrt\Lambda$ it equals $4\Lambda\sin k\,[\cos k\,\ln((1+\cos k)/\sin k)-1+\sin k]$, the distance by which two kinks with the group velocities $\pm\partial_k(2Jr)$ move apart between the avoided crossing and the readout, about $2x\sqrt\Lambda\ln\Lambda$ at $k=x/\sqrt\Lambda$. This is the origin of the dephasing length.

Let $\hat\Delta^{(0)}_k$ be the main term of Eq.~\eqref{eq:pairamplitude} on the window, continued to $-k$ with the opposite sign and equal to zero at all other momenta, and let $\Delta^{(0)}_m$ be its contribution to the correlation. Since $\hat\Delta_{-k}=-\hat\Delta_k$, the correlation is $\Delta_m=N^{-1}\sum_{k>0}\hat\Delta_k(\ee^{-\ii km}-\ee^{\ii km})$, so $\Delta^{(0)}_m$ is a difference of two sums over the momenta $k_j=(2j-1)\pi/N$ of the window, with the weights $|\mathfrak s|\le\tfrac12$, of total variation at most one, and with phases that differ from the phase above by $\mp k_jm$. As functions of $j$ these phases, divided by $2\pi$, have second derivatives between $2\pi\Lambda\ln\Lambda/N^2$ and three times that value in modulus. The second-derivative test of van der Corput~\cite{GrahamKolesnik1991} bounds an exponential sum over $n$ consecutive integers whose phase has second derivative between $\ell$ and $3\ell$ in modulus by an absolute constant times $n\ell^{1/2}+\ell^{-1/2}$, and summation by parts carries the bound to the weighted sums. The window holds $n\le XN/(2\pi\sqrt\Lambda)+1$ momenta, so for $\Lambda$ large
\begin{equation}
 |\Delta^{(0)}_m|\le C\Bigl[\frac{X\sqrt{\ln\Lambda}}N+\frac{\sqrt{\Lambda\ln\Lambda}}{N^2}+\frac1{\sqrt{\Lambda\ln\Lambda}}\Bigr]\qquad\text{for every }m,
 \label{eq:pairpointwise}
\end{equation}
with an absolute constant $C$. Let $m_K$ be the integer part of $K\sqrt\Lambda$. Fewer than $2m_K$ separations have $m<m_K$ or $m>N-m_K$, so by Eq.~\eqref{eq:pairpointwise} they carry a weight $\sum|\Delta^{(0)}_m|^2$ that is $o(\Lambda^{-1/2})$ when $\Lambda\to\infty$ and $N^2/(\Lambda\ln\Lambda)\to\infty$. The rest of the pair amplitude consists of the remainders $\hat\Delta_k^{\rm rem}$ on the window and of the momenta outside the window. By Parseval's identity on the ring the corresponding part of the correlation has the total weight $N^{-1}\sum_k|\hat\Delta_k-\hat\Delta^{(0)}_k|^2$, which the envelope used for Eq.~\eqref{eq:finitepairdensity} bounds by $[\tfrac23x_0^3+O(\ee^{-4X^2})+o(1)]/\sqrt\Lambda$. The excluded separations therefore carry at most twice the sum of these two weights, while the total weight is
\begin{equation}
 \begin{gathered}
 \sum_{m=1}^{N-1}|\Delta_m|^2=\frac1N\sum_kp_k(1-p_k),\\
 \sqrt\Lambda\sum_{m=1}^{N-1}|\Delta_m|^2\to\frac1\pi\int_0^\infty\bigl(\ee^{-2\pi x^2}-\ee^{-4\pi x^2}\bigr)\dd x=\frac{\sqrt2-1}{4\pi}.
 \end{gathered}
 \label{eq:pairmass}
\end{equation}
Since $\min(m,d,N-m)\ge m_K$ for $m_K\le m\le N-m_K$ and every segment length $d\ge m_K$ of Eq.~\eqref{eq:pairweight}, the sum $\widetilde\Upsilon_d$ is at least $m_K$ times the weight at those separations, and Eq.~\eqref{eq:pairweight} follows on letting $x_0\to0$ and $X\to\infty$ last.
\subsection{Parity on a long segment from the mode occupations}\label{subsec:windowparity}
On a ring shorter than about $\sqrt{\Lambda\ln\Lambda}$, the phases of the excited pairs can recur. The spin correlation nevertheless vanishes on segments longer than the Kibble--Zurek length. Large impurity suppresses their parity directly by Eq.~\eqref{eq:kinkparity}. If the impurity stays bounded instead, the change from occupied to empty modes forces a boundary mode of the segment covariance to have eigenvalue tending to zero. For a fixed gapped topological ground state the corresponding bare parity string decays \cite{BahriVishwanath2014}. Here the state, the ring and the segment change together, and the pair phases can vary with size. Both alternatives give the same parity limit for this occupation profile.

\begin{proposition}[Long-segment parity]\label{prop:windowparity}
Consider even rings of $N$ fermion sites with antiperiodic momenta and a pure translation-invariant state that is a product over $(k,-k)$ of superpositions of the empty and the doubly occupied pair. Let $p_k=p_{-k}$ be the occupation, and $\hat\Delta_{-k}=-\hat\Delta_k$ the pair amplitude, with $|\hat\Delta_k|^2=p_k(1-p_k)$. Suppose $\ell\to\infty$, $N/\ell\to\infty$, and in the rescaled momentum $x=\ell k$ the occupations converge uniformly on every compact interval to a continuous even profile $p(x)$. Assume that $p(0)$ and $p_\infty=\lim_{|x|\to\infty}p(x)$ are the opposite values zero and one, and that $p-p_\infty$ is integrable on $\RR$. Then, for every sequence $\ell\ll d\le N/2$, the absolute value of the expected fermion parity of a segment of $d$ sites tends to zero. In particular for the kinks of the ramp to zero field,
\begin{equation}
 |\langle\sigma^z_0\sigma^z_d\rangle|\to0
 \quad(\sqrt\Lambda\ll d\le N/2),\qquad
 \frac{\langle\hat M_z^2\rangle}{N^2}\to0
 \quad(\Lambda\to\infty,\ N/\sqrt\Lambda\to\infty).
 \label{eq:allwindowparity}
\end{equation}
\end{proposition}
\begin{proof}
The proof is by contradiction and has four parts. A bounded impurity makes the symbols of the states compact in $L^2_{\rm loc}$. The limiting symbol has a finite fractional Sobolev seminorm. The half-line compression of such a symbol has a kernel vector, by the parity of its kernel dimension. This vector gives the covariance of the finite segment a singular value that tends to zero. Suppose the parity modulus stays bounded away from zero along a subsequence. By Eq.~\eqref{eq:kinkparity} the impurity $\mathcal J_d$ then stays bounded. Put $h=2\pi\ell/N$, $x_j=(j+\tfrac12)h$, and write $\hat\Delta_j=\hat\Delta_{x_j/\ell}$ and $p_j=p_{x_j/\ell}$, with periodic indexing on the full grid. With $s_m=\min(m,N-m)$, the impurity bounds $\sum_m\min(s_m,d)(|\Delta_m|^2+|\varrho_m|^2)$. For any integer shift $u$, Parseval's identity therefore gives
\begin{equation}
 \begin{aligned}
 h\sum_j\big(|\hat\Delta_{j+u}-\hat\Delta_j|^2+|p_{j+u}-p_j|^2\big)
 &=2\pi\ell\sum_{m=0}^{N-1}
   |\ee^{2\pi\ii um/N}-1|^2\big(|\Delta_m|^2+|\varrho_m|^2\big)\\
 &\le C\big(|u|h+\ell/d\big).
 \end{aligned}
 \label{eq:windowtranslates}
\end{equation}
For $s_m\le d$ the squared difference of phases is at most $4\pi|u|s_m/N$, and for $s_m>d$ it is at most four. Regard the grid amplitudes as constant on cells of width $h$ centred at $x_j$. The squared change under a translation between $uh$ and $(u+1)h$ is the weighted average of the changes for the two grid translations on a full period. Thus the translates of these bounded functions are continuous in mean square, uniformly in the limit on every compact interval. By approximating them by averages on fixed small cells, which on a bounded interval belong to a finite-dimensional space, we obtain strong local $L^2$ convergence along a common subsequence. The occupation limit is $p$ by hypothesis, and the limiting pair amplitude $\hat\Delta$ is odd and obeys $|\hat\Delta|^2=p(1-p)$ almost everywhere. Its phase may still be irregular.

In the particle and hole basis the limiting Hermitian covariance acts on the Fourier component of rescaled wave number $x$ as multiplication by a $2\times2$ matrix, its Fourier symbol
\begin{equation}
 S(x)=\begin{pmatrix}1-2p(x)&2\hat\Delta(x)\\2\overline{\hat\Delta(x)}&2p(x)-1\end{pmatrix},
 \qquad S(x)^2=I,\qquad \sigma^x\overline{S(-x)}\sigma^x=-S(x).
 \label{eq:windowBdG}
\end{equation}
Let $S_N$ be the finite-ring covariance operator whose Fourier blocks have this form with $p_j,\hat\Delta_j$. Up to a constant change of basis and an overall sign this is $\ii\Gamma$ of Sec.~\ref{subsec:longparity}. Either Fourier convention for the pair amplitude gives the same argument. Write $S(D)$ for the multiplier in the rescaled position $y$, where $D=-\ii\partial_y$, $P$ for restriction to $y>0$, and $P_d$ for restriction to the finite segment. The finite interval has two ends. A test vector localized near its left end sees a half-line in the scaling limit.

Unwrap the ring about the left boundary, with spacing $1/\ell$ and total length $N/\ell$, and identify a lattice vector with its norm-preserving piecewise constant interpolation, extended by zero. Acting on any smooth compactly supported test vector sampled with normalization $\ell^{-1/2}$, the finite covariance converges strongly to $S(D)$ acting on that vector. Indeed, against another such test vector the discrete Fourier sums converge on every bounded momentum interval by the local $L^2$ convergence above, and the sampled Fourier transforms converge uniformly there by Riemann summation. Their tails are uniformly small by repeated summation by parts in position. This proves weak convergence on a dense set, and the full norms converge because $S_N^2=S^2=I$. Both $d/\ell$ and $(N-d)/\ell$ diverge, so $P_d$ converges strongly to $P$. The finite cross-boundary block has squared Hilbert--Schmidt norm
\begin{equation}
 \|(I-P_d)S_NP_d\|_{\rm HS}^2
 =\operatorname{Tr}_{P_d}\!\left[I-(P_dS_NP_d)^2\right]
 =2\sum_i(1-\lambda_i^2)=4\mathcal J_d .
 \label{eq:windowHS}
\end{equation}
Here the trace is over the segment particle and hole modes, and both ends contribute to the left-hand side. Passing to the limit in the matrix elements of any finite orthonormal families on opposite sides of $y=0$ shows that $B=(I-P)S(D)P$ also has finite Hilbert--Schmidt norm.

Put $S_\infty=(1-2p_\infty)\sigma^z$. The integrability hypothesis gives $S-S_\infty\in L^2(\RR)$ since its squared Hilbert--Schmidt norm is proportional to $|p-p_\infty|$. Let $K$ be its inverse Fourier transform. The kernel of $B$ on $y<0<y'$ is $K(y-y')$, and $K(-y)=K(y)^\dagger$. Thus Eq.~\eqref{eq:windowHS} implies $\int |y|\,\|K(y)\|_{\rm HS}^2\dd y<\infty$. By Plancherel's identity applied to translates, using $\int_{\RR}|\ee^{\ii uy}-1|^2\dd u/u^2=2\pi|y|$, this is equivalent to
\begin{equation}
 \int_{\RR^2}\frac{\|S(x)-S(x')\|_{\rm HS}^2}{|x-x'|^2}\,\dd x\,\dd x'<\infty .
 \label{eq:windowenergy}
\end{equation}
Consequently the mean squared oscillation of $S$ on any interval $I$ of length $2\varepsilon$ tends to zero uniformly as $\varepsilon\downarrow0$. The double average is bounded by the integral in Eq.~\eqref{eq:windowenergy} over $I\times I$, whose area tends to zero. Smooth $S$ in momentum with an even, nonnegative kernel $\phi_\varepsilon$ of integral one, supported in $[-\varepsilon,\varepsilon]$ and bounded by $C/\varepsilon$. The smoothed symbol $S_\varepsilon$ has the same particle--hole symmetry, and the identity $S^2=I$ gives
\begin{equation}
 I-S_\varepsilon(x)^2=
 \tfrac12\int\!\!\int \phi_\varepsilon(s)\phi_\varepsilon(t)
 [S(x-s)-S(x-t)]^2\,\dd s\,\dd t .
 \label{eq:windowvariance}
\end{equation}
Hence $S_\varepsilon^2\to I$ uniformly even when $S$ does not converge uniformly under smoothing. At zero momentum the odd off-diagonal entry of $S_\varepsilon$ vanishes, and the sign of its diagonal component is that of $1-2p(0)$ for small $\varepsilon$. At infinity $S_\varepsilon\to S_\infty$ because $|\hat\Delta|^2=p(1-p)\to0$. Its two limiting diagonal signs are opposite.

The sign change at the two particle--hole invariant momenta is the Majorana index \cite{Kitaev2001}. Its boundary mode also appears in the covariance of an entanglement cut \cite{Fidkowski2010}. We give the half-line argument because it must apply here after smoothing a limit of finite rings. To see this, use $b(x)=(x-\ii)/(x+\ii)$ to identify the real line with the unit circle after adjoining the point at infinity. The commutators of $P$ with the multipliers $b$ and $b^{-1}$ have finite rank because the nonconstant part of each has a one-sided exponential Fourier transform, which factorizes across the cut. Uniform approximation by Laurent polynomials in $b$ then gives compact commutators for continuous symbols. The compression of an invertible symbol is therefore Fredholm because compressing its inverse gives an inverse modulo compact operators. Along a continuous deformation through gapped Hermitian particle--hole symmetric symbols the parity of its kernel dimension is constant. A sufficiently small symmetric spectral interval about zero contains a finite cluster of locally constant rank, and complex conjugation in position followed by $\sigma^x$ pairs all nonzero eigenvalues in that cluster.

Flatten $S_\varepsilon$ continuously to $S_\varepsilon(S_\varepsilon^2)^{-1/2}$. Its traceless two-by-two matrices now define a path on the unit sphere of Pauli vectors for $0\le x\le\infty$, joining opposite poles. Any two such paths are homotopic with their ends fixed because the sphere is simply connected, and particle--hole symmetry extends the deformation to negative momenta. Choose the reference path with diagonal component $(x^2-1)/(x^2+1)$ and real off-diagonal component $2x/(x^2+1)$, reversing its overall sign if needed. In a basis diagonalizing $\sigma^y$ its off-diagonal entries are $b$ and $b^{-1}$ up to constant phases. On the Fourier image of the half-line, the Hardy space of one half-plane, the degree-one Blaschke factor of that half-plane acts isometrically with range the functions vanishing at its single zero. The range has codimension one because evaluation there is a nonzero bounded functional and division by the factor preserves the boundary norm of a function vanishing there. The two compressed entries are thus an isometry of cokernel dimension one and its adjoint. The reference compression has a one-dimensional kernel, so $PS_\varepsilon(D)P$ has an odd-dimensional kernel.

Let $u_\varepsilon$ be a unit vector in this kernel. Then $\|(I-P)S_\varepsilon(D)P u_\varepsilon\|^2=\|S_\varepsilon(D)u_\varepsilon\|^2\ge1-o(1)$ by Eq.~\eqref{eq:windowvariance}. The smoothed cross-boundary block converges to $B$ in Hilbert--Schmidt norm since its kernel is $K(y-y')$ times the Fourier transform of $\phi_\varepsilon$ at $y-y'$, which is bounded by one and tends to one. It follows that $\|B\|=1$. Since $B$ is compact, this norm is attained, and $(PS(D)P)^2=I-B^\dagger B$ on the half-line implies that the limiting compressed covariance has a unit vector in its kernel. Approximate it to any accuracy by a smooth unit vector supported on a compact subinterval of $y>0$. Strong convergence on this test vector and $P_d\to P$ then give a singular value of the finite segment covariance tending to zero. The parity modulus $\prod_i\lambda_i$ is at most its smallest singular value, contradicting the lower bound assumed at the start.

For the Ising ramp take $\ell=\sqrt\Lambda$. The finite-sweep estimate~\eqref{eq:finiteLZmatch} gives compact-uniform convergence to $p(x)=\exp(-2\pi x^2)$. This profile meets the endpoint and integrability hypotheses. The envelope and the estimates on the remaining modes before Eq.~\eqref{eq:finitepairdensity} also control the rescaled occupation sum outside any fixed momentum window. That tail control determines the pair density, while the parity argument used only the limiting integrability. The first conclusion in Eq.~\eqref{eq:allwindowparity} follows from the identity between spin correlation and kink parity. In $N^{-2}\langle\hat M_z^2\rangle=N^{-1}\sum_d\langle\sigma^z_0\sigma^z_d\rangle$, separations within $\varepsilon N$ of either end contribute at most $2\varepsilon+O(N^{-1})$ in modulus. The correlations for the rest tend uniformly to zero by the sequential result for $d$ and $N-d$. Sending $\varepsilon$ to zero proves the second conclusion.
\end{proof}
\subsection{Mode sums and uniform analyticity}\label{app:modesums}
In $SU(2)$, $\|D_k-I\|=2\sin(\vartheta_k/2)\ge2\vartheta_k/\pi$. With $\sin k\ge2k/\pi$ on $0<k\le\pi/2$, the first case of Eq.~\eqref{eq:Dkbound} bounds $\vartheta_k^2$ by the decreasing envelope $\min\{\pi^2,\pi^6/(576\Lambda^2k^4)\}$, whose integral over the positive half-line is $2\pi^3/(3\sqrt{6\Lambda})$. Bounding the momentum sum by this integral divided by the spacing $2\pi/N$, plus the maximum of the envelope, and adding at most $N/4+1$ modes of the second case gives Eq.~\eqref{eq:anglesum}. Finally, differentiating the identity $\sum_{m=0}^{N/2-1}\csc^2(x+2m\pi/N)=\tfrac14N^2\csc^2(Nx/2)$ twice with $(\csc^2x)''=6\csc^4x-4\csc^2x$, and setting $x=\pi/N$, gives
\begin{equation}
 \sum_k\csc^4k=\frac{N^4+8N^2}{48},
 \label{eq:csc4}
\end{equation}
since the points $x+2m\pi/N$ are then exactly the momenta $k=(2m+1)\pi/N$.

The extensive bound of Sec.~\ref{subsec:depthsummary} for ramps that avoid the critical fields follows from Eq.~\eqref{eq:analytictail}. Let $g_i>g_f>1$, read out at the time $t$ with $g(t)=g_f$, and let $T=(g_i-g_f)\tau_Q$ be the full duration. The endpoint family is the product over the modes $\ket{F_t(\delta)}=\bigotimes_kU_k(t,t-\delta)\ket{0_k(t-\delta)}$, with $g(t-\delta)=g_f+\delta/\tau_Q$. Let $\mathcal G_\varepsilon$ be the set of complex fields at distance less than $\varepsilon=\tfrac14(g_f-1)$ from the segment $[g_f,g_i]$. This field margin is unrelated to the $\epsilon=1/(2\Lambda)$ of the first subsection. Every $g\in\mathcal G_\varepsilon$ has $\Ree(g-\cos k)\ge3\varepsilon$ and $|\Imm g|<\varepsilon$, so $r_k(g)^2=(g-\cos k)^2+\sin^2k$ has positive real part and modulus at least $8\varepsilon^2$, uniformly in $k$, and the mixing angle $\theta_k$, with $\cos\theta_k=(g-\cos k)/r_k$, has $\Ree\cos\theta_k>0$. In the $\sigma^z$ ordering of Eq.~\eqref{eq:TFIMmode}, choose
\begin{equation}
 u_k(g)=\left[\frac{1+(g-\cos k)/r_k(g)}2\right]^{1/2},\qquad
 \ket{0_k(g)}=\begin{pmatrix}-\sin k/[2r_k(g)u_k(g)]\\u_k(g)\end{pmatrix}.
 \label{eq:analyticgroundvector}
\end{equation}
Direct multiplication gives $H_k\ket{0_k}=-2Jr_k\ket{0_k}$. The branch of $u_k$ positive on the real segment is holomorphic throughout $\mathcal G_\varepsilon$, and these components give a vector norm bounded by a constant $c_\varepsilon$ independent of $k$. The propagator of mode $k$ obeys $\|U_k(t,t-\delta)\|\le\exp(|\Imm\delta|\sup_{\mathcal G_\varepsilon}\|H_k\|)$ along vertical segments, and $\|H_k(g)\|\le2J(|g-\cos k|+1)\le2J(g_i+\varepsilon+2)$ on $\mathcal G_\varepsilon$, so on $\tau_Q(\mathcal G_\varepsilon-g_f)$ every mode factor of $\ket{F_t}$ is bounded by $C=c_\varepsilon\exp[2\varepsilon\Lambda(g_i+\varepsilon+2)]$ and $\|\ket{F_t(\delta)}\|\le C^{N/2}$.

The domain $\tau_Q(\mathcal G_\varepsilon-g_f)$ is a neighbourhood of $[0,T]$ whose shape, after scaling by $\tau_Q$, depends on $g_i$ and $g_f$ alone, so a conformal map of the unit disk onto it with $\Phi(0)=0$ gives $q=|\Phi^{-1}(T)|<1$ independent of $N$ and $\Lambda$. With $q$ and $r$ now those of Eq.~\eqref{eq:analytictail}, $r=\tfrac12(1+q)$ and $\rho_*=q/r$, Eq.~\eqref{eq:analytictail} bounds the probability beyond depth $m$ by $C^N\rho_*^{2m+2}$, and summing $\min\{1,C^N\rho_*^{2m+2}\}$ over $m\ge0$ gives
\begin{equation}
 \cC^{\rm cov}\le\frac{\ln C}{2\ln(1/\rho_*)}\,N+1+\frac1{1-\rho_*^2},
 \label{eq:extensivebound}
\end{equation}
with constants independent of $N$ that depend on $\Lambda$, $g_i$ and $g_f$.

The upper bound~\eqref{eq:extensivebound} has the correct order for the linear ramp at fixed $g_i>g_f>1$ and $0<\Lambda<\infty$. Denote the ground projector of mode $k$ at field $g$ by $P_g(k)=[I-H_k(g)/(2Jr_k(g))]/2$. The finite-time propagator $V(k)$ and its inverse are entire in $k$ by the uniformly convergent Dyson series on compact sets. If $p_k$ vanished at every $0<k<\pi$, perfect transport of the ground line would give $V(k)P_{g_i}(k)V(k)^{-1}=P_{g_f}(k)$ there. Both sides continue to $|\Imm k|<\ln g_f$. At $k=\ii\ln g_f$ the squared gap factor $1+g_f^2-2g_f\cos k$ has a simple zero and the off-diagonal entry of $H_k(g_f)$ is nonzero. The right side is unbounded on approaching that point and the left side extends across the same point. Hence $p_k>0$ on an open real interval. Continuity, the positive-mode spacing $2\pi/N$ and Proposition~\ref{prop:graded}(a) give
\begin{equation}
 \liminf_{N\to\infty}\frac{\cC^{\rm cov}}N
 \ge \lim_{N\to\infty}\frac{n_{\rm ex}}N
 =\frac{1}{2\pi}\int_0^\pi p_k\,\dd k>0 .
 \label{eq:gappedpositive}
\end{equation}
The first link of each mode is nonzero because its ground-state mixing angle has field derivative of modulus $\sin k/r_k^2$ and the field has nonzero slope at readout. The lower constant depends on both fields and the ramp time and can tend to zero in the adiabatic limit.
\par For the ramp to $g_f=0$ a domain of holomorphy must pass the critical field between the degeneracies $g_\pm=\ee^{\pm\ii\pi/N}$, and Eq.~\eqref{eq:analytictail} then gives the polynomial bounds~\eqref{eq:cubicbound} and~\eqref{eq:polyadiabatic}. Work in the field plane, $g=\delta/\tau_Q$, where the readout is $g=0$ and the preparation is $g=g_i$. Let $\mathbb D$ be the unit disk, $\mathbb D_i$ the disk centred at $g_i$ whose boundary passes through $g_+$ and $g_-$, and $\mathcal G_N=\mathbb D\cup\mathbb D_i$. The degeneracies $\ee^{\pm\ii k}$ lie on the boundary of $\mathbb D$, at distances from $g_i$ that increase with $k$, so none lies in $\mathcal G_N$, and $|g|\le2g_i$ and $|\Imm g|\le g_i$ on $\mathcal G_N$ for $N\ge4$. The M\"obius map $\varsigma=(g-g_+)/(g-g_-)$ sends $\mathbb D$ and $\mathbb D_i$ to half-planes bounded by lines through the origin, and $\mathcal G_N$ to the sector $\pi/N<\arg\varsigma<\pi/N+\varkappa$, where $\varkappa=2\pi-\pi/N-\upsilon$ and $\upsilon=\arctan[\sin(\pi/N)/(g_i-\cos(\pi/N))]$, and the power $Z=(\ee^{-\ii\pi/N}\varsigma)^{\pi/\varkappa}$ opens the sector to the upper half-plane. The real segment maps into the unit circle, a hyperbolic geodesic, with $g=0$ at the angle $\pi^2/(N\varkappa)$ and $g=g_i$ at the angle $\pi-\pi\upsilon/\varkappa$, so the hyperbolic distance between the two points is $\ln[\cot(\pi^2/(2N\varkappa))\cot(\pi\upsilon/(2\varkappa))]\le\ln[16N/(\pi\upsilon)]$. Since $\upsilon\ge\arctan[2/(Ng_i)]\ge11/(6Ng_i)$, the conformal map $\Phi$ of the unit disk onto $\mathcal G_N$ with $\Phi(0)=0$ has
\begin{equation}
 q=|\Phi^{-1}(g_i)|,\qquad 1-q\ge\frac1{2g_iN^2}.
 \label{eq:neck}
\end{equation}

The endpoint family is bounded on the image of $|w|\le r$, with $r=\tfrac12(1+q)$. Each mode propagator obeys $\|U_k(t,t-\delta)\|\le\exp[4\Lambda g_i(g_i+1)]$ on $\tau_Q\mathcal G_N$, by propagation along vertical segments with $\|H_k(g)\|\le2J(|g|+2)$. The real normalized ground vector continues with a complex mixing angle $\theta_k$, $\ee^{2\ii\theta_k}=(g-\ee^{-\ii k})/(g-\ee^{\ii k})$, and has the squared norm $\cosh\Imm\theta_k\le\exp|\Imm\theta_k|$, so the product of the squared norms over the modes is at most $\exp\bigl[\tfrac12\sum_\omega\bigl|\ln|g-\omega|\bigr|\bigr]$, with $\omega$ running over the $N$ roots of $g^N=-1$. If the nearest root lies at the distance $d_0\le1$ from $g$, the other roots lie at distances at least $2j/N$, each $j=1,\dots,N/2$ occurring at most twice, and the sum is at most $N[1+\ln(1+2g_i)]+\ln(1/d_0)$. The conformal radius of $\mathcal G_N$ at the origin is at least that of $\mathbb D$, so by the Koebe quarter and distortion theorems the image of $|w|\le r$ stays at the distance at least $(1-r)^2/16=(1-q)^2/64$ from the boundary of $\mathcal G_N$, which contains every root. Hence
\begin{equation}
 \ln\mathcal M(r)^2\le N\bigl[4\Lambda g_i(g_i+1)+\tfrac12+\tfrac12\ln(1+2g_i)\bigr]+\ln(16g_iN^2).
 \label{eq:neckmax}
\end{equation}
With $\rho_*=q/r$, so that $\ln(1/\rho_*)\ge1-\rho_*\ge\tfrac12(1-q)$, summing $\min\{1,\mathcal M(r)^2\rho_*^{2m+2}\}$ over $m\ge0$ as for Eq.~\eqref{eq:extensivebound} gives $\cC^{\rm cov}\le2g_iN^2[\ln\mathcal M(r)^2+2]+1$, which is Eq.~\eqref{eq:cubicbound}. The probability beyond every depth is also at most the infidelity $I_\psi=1-\prod_k(1-p_k)$, and summing $\min\{I_\psi,\mathcal M(r)^2\rho_*^{2m+2}\}$ gives
\begin{equation}
 \cC^{\rm cov}\le2g_iN^2\,I_\psi\Bigl[\ln\mathcal M(r)^2+\ln\frac1{I_\psi}+2\Bigr].
 \label{eq:polyadiabatic}
\end{equation}
For $\Lambda\ge N^2$ the error from the ends of the ramp and the few momenta that cross allow a sharper estimate. Write $p_{\rm LZ}=\exp[-2\pi\Lambda\sin^2(\pi/N)]$ for the Landau--Zener probability of the lowest pair. In Eq.~\eqref{eq:rareendpointnorms} of Appendix~\ref{app:rarevolume} the squared crossing amplitudes $h_j^2=\exp(-2\pi\Lambda\sin^2k_j)$ ($k_j\le\pi/3$) sum to at most a constant times $p_{\rm LZ}$. Indeed, at $k_j=(2j-1)\pi/N\le\pi/3$ their ratios to $p_{\rm LZ}$ for $j\ge2$ are bounded by $\exp\{-2\pi(\Lambda/N^2)[4(2j-1)^2-\pi^2]\}$. The probability of exciting at least one pair is at most $\sum_jp_j$, so
\begin{equation}
 I_\psi\le C_i'(p_{\rm LZ}+N/\Lambda^2),\qquad
 \cC^{\rm cov}\le B_i\bigl(N^3\Lambda p_{\rm LZ}+N^4/\Lambda\bigr),
 \qquad \Lambda\ge N^2 .
 \label{eq:jointadbound}
\end{equation}
Here $C_i'$ and $B_i$ depend on $g_i$ alone. For the second inequality insert the smaller of $1$ and the first upper bound into the increasing right-hand side of Eq.~\eqref{eq:polyadiabatic}. The logarithm of the reciprocal of this smaller quantity is $O_{g_i}(1+\ln\Lambda)$, while Eq.~\eqref{eq:neckmax} bounds the other logarithm by $O_{g_i}(N\Lambda)$. Both terms in Eq.~\eqref{eq:jointadbound} vanish if $\Lambda/N^4\to\infty$.

The field at the readout also enters through this conformal distance. Let $g_f=1+v/N$ with $|v|\le K$ and $g_i>1$ fixed. Let $\gamma_f$ and $\pi-\gamma_i$ be the arguments of $Z$ at $g_f$ and $g_i$, respectively. The sector map above gives $\gamma_i=\pi\upsilon/\varkappa$ and $\gamma_f=(\pi/\varkappa)[2\pi-2\arg(g_f-\cos(\pi/N)+\ii\sin(\pi/N))-\pi/N]$. The two points lie on the unit semicircle in the upper half-plane, so $\exp(-d_{\rm hyp})=\tan(\gamma_f/2)\tan(\gamma_i/2)$ for their hyperbolic distance and $q=\tanh(d_{\rm hyp}/2)$. Since $\gamma_f=\pi-\arg(v+\ii\pi)+O_K(N^{-1})$ and $\gamma_i=\pi/[2(g_i-1)N]+O(N^{-2})$, the preparation in disk coordinates centred on this readout obeys
\begin{equation}
 1-q=\frac{\sqrt{v^2+\pi^2}+v}{2(g_i-1)N}+O_{K,g_i}(N^{-2}),
 \qquad
 \cC^{\rm cov}\le B_K(1+\Lambda)N^2
 \quad (|g_f-1|\le K/N).
 \label{eq:criticalreadout}
\end{equation}
For the second estimate, $\mathcal G_N$ contains a disk about $g_f$ of radius $c_K/N$ with $c_K>0$. At heights $|\Imm g|\le\tfrac12\sin(\pi/N)$ the horizontal intervals cut out by the two disks overlap and cover a fixed real neighbourhood of $1$ for all sufficiently large $N$. The conformal radius at $g_f$ is thus at least $c_K/N$. The Koebe estimate at $r=(1+q)/2$ keeps the image of $|w|\le r$ at least a constant times $N^{-3}$ from its boundary. The mode-norm estimate leading to Eq.~\eqref{eq:neckmax} changes only by $O_K(\ln N)$, and summing the depth tail as before proves Eq.~\eqref{eq:criticalreadout}, with $B_K$ depending also on $g_i$. At fixed finite ramp time the pair-density lower bound remains extensive for these readouts. Indeed as $k\to0^+$ at $g_f=1$ the initial spinor and its propagated limit lie on the $z$ axis, since the $k=0$ Hamiltonian is diagonal throughout the ramp, while the critical ground-state axis tends to the $x$ axis. Thus $p_k\to1/2$. A compact interval of positive momenta has occupation bounded away from zero, which persists as $g_f\to1$ by continuity.

\par Can the cubic upper bound be improved by a better field domain? Keep $g_i>1$, $g_f=0$ and $\Lambda$ fixed. On any simply connected domain $D$ containing both the initial and the readout field, omitting the $N$ degeneracies and carrying the physical endpoint family $\ket{F}$, put $u=\ln\|\ket{F}\|$ and take any harmonic majorant $h$ of $u$. In the disk coordinate $w$ centred at zero, $G_D(g,0)=-\ln|w(g)|$ is the Green function. Multiply $\ket{F}$ by a holomorphic scalar of modulus $\ee^{-h}$. Dividing its component along each orthogonalized jet $j$ by $w^j$ preserves holomorphy, since that component vanishes to order at least $j$. The resulting vector has norm at most one by the maximum principle on concentric disks of radius approaching one. At $g_i$ its norm bounds the exponential moment of the site index. Jensen's inequality gives the first inequality for the mean depth. The second inequality quantifies the accuracy attainable by this argument,
\begin{equation}
 \cC^{\rm cov}\le R_D=\frac{h(g_i)-u(g_i)}{G_D(g_i,0)},
 \qquad \inf_{D,h}R_D\ge N^{3-o(1)} .
 \label{eq:planarlimit}
\end{equation}
To prove it, write $\ket{F}=\bigotimes_k\ket{F_k}$. Then $\Delta u=2\sum_k\|(1-P_{F_k})\ket{F'_k}\|^2/\|\ket{F_k}\|^2$, where $P_{F_k}$ projects onto the spinor. At $g_i$ each summand before the factor two equals $\sin^2 k/[4r_k(g_i)^4]$. A fixed band of bulk momenta therefore gives $\Delta u\ge cN$ on the component of $D\cap B$ containing $g_i$, for a disk $B=B(g_i,b)$ of sufficiently small fixed radius $b<(g_i-1)/4$, by continuity uniform in the band. Let $\tau$ be the time at which planar Brownian motion, started at $g_i$ with generator $\Delta/2$, leaves this component. If $p$ is the probability of exiting through $\partial B$ inside $D$, the identity $\mathbb E\bigl[|X_\tau-g_i|^2\bigr]=2\,\mathbb E[\tau]$ gives $\mathbb E[\tau]\ge b^2p/2$. Since $h-u\ge0$ has Laplacian at most $-cN$, stopping gives $h(g_i)-u(g_i)\ge cNb^2p/4$. The Green function is harmonic there and killed at $\partial D$, so $G_D(g_i,0)\le p\sup_{\partial B\cap D}G_D(\cdot,0)$. These comparisons also follow by exhaustion by smooth domains.

Write $\rho_D$ for the hyperbolic density of curvature $-1$, normalized to $2/(1-|w|^2)$ on the disk. Uniformly in $D$, $\liminf \rho_D(z)d\ge1$ if $d=||z|-1|\to0$ and $Nd\to\infty$. To see this, translate the nearest point on the unit circle to zero, rotate its tangent onto the real axis and dilate by $1/d$. The evaluation point is $\pm\ii$, and omitted roots approach every real point. The centred disk maps have bounded derivative at zero by the Koebe quarter theorem, hence a locally convergent subsequence by distortion. If the density bound failed, the limiting derivative would have modulus greater than two. Hurwitz's theorem applied to the maps minus roots approaching each real point puts their nonconstant limit in a half-plane. The Schwarz lemma there bounds the derivative by two. For each $\varepsilon>0$, the layers $N^{-1+\varepsilon}\le d\le d_\varepsilon$ on either side of the circle therefore cost at least $(1-\varepsilon)\ln(d_\varepsilon N^{1-\varepsilon})$ apiece in hyperbolic length for sufficiently small fixed $d_\varepsilon$. Every path from zero to $\partial B\cap D$ crosses both layers. The hyperbolic distance $s$ is at least $(2-o(1))\ln N$, so $G_D=-\ln\tanh(s/2)\le N^{-2+o(1)}$ there. This proves Eq.~\eqref{eq:planarlimit}.
\par The dimension entering Eq.~\eqref{eq:finiteNoverlapbound} is attained at finite size. At any real readout $g_f$, consider the analytic germ $\ket{F(g)}=U(g_f,g)\bigotimes_{k>0}\ket{0_k(g)}$, with $\ket{0_k(g)}$ the ground spinor of mode $k$. Suppose a bra annihilates every derivative at $g_f$. Its pairing with $\ket{F}$ vanishes under continuation along every loop avoiding the complex degeneracies. The propagator is entire and invertible in $g$, since its equation has polynomial coefficients. Around $g=\ee^{\ii k}$ the square root $r_k(g)=(1+g^2-2g\cos k)^{1/2}$ changes sign. Continuation exchanges the two eigenlines of that mode and preserves every other mode's eigenline. Nonzero scalar factors from the choice of local spinors do not affect annihilation. By composing these loops one reaches all $2^{N/2}$ orthogonal product eigenlines at $g_f$, where the propagator is the identity. The bra must vanish. The covariant flag therefore spans the entire pair space.
\subsection{Minority volume when the ring supports few excited pairs}\label{app:rarevolume}
At zero field, two kinks at bonds separated by $r$ enclose domains of $r$ and $N-r$ spins. Their contribution to the minority volume~\eqref{eq:minority} therefore depends on the relative wave function of the pair. This gives access to the finite-size window, in which the number of excited pairs stays of order one even as the ring grows. Throughout this subsection $N$ is even, $g_i>1$ is fixed, and the ramp stops at $g_f=0$.

Write $k_j=\ell_j\pi/N$ with $\ell_j=2j-1$, $1\le j\le N/2$, and $p_j=p_{k_j}$. Let $\mathsf p_s$ denote the probability of finding exactly $s$ excited momentum pairs, so that $\mathsf p_0=1-I_\psi$ with $I_\psi$ the infidelity. The evolution of the independent modes and the kink operators of Eq.~\eqref{eq:kinkcorrelations} give
\begin{equation}
 \mathsf p_0=\prod_j(1-p_j),\qquad z_j=\frac{\hat\Delta_{k_j}}{1-p_j},\qquad |z_j|^2=\frac{p_j}{1-p_j},\qquad \mathsf p_1=\mathsf p_0\sum_j|z_j|^2 .
 \label{eq:rarepairweights}
\end{equation}
Here $z_j$ is the occupied-to-empty amplitude ratio up to a common sign fixed by the ordering of the two fermions. The ratios apply whenever $p_j<1$, as holds eventually in the limits below. Conditional on one excited pair, its normalized momentum coefficients are $u_j=z_j/\|z\|_2$. Fourier transformation of the two-particle Slater determinant, followed by a uniform choice of which kink is the origin, gives the probability of the directed separation $r$,
\begin{equation}
 \Pr(r\mid 1)=\frac{2}{N}\left|\sum_j u_j\sin(k_jr)\right|^2,\quad 1\le r<N,\qquad v(r)=\min(r,N-r).
 \label{eq:rareseparation}
\end{equation}
The functions $\varphi_j(r)=\sqrt{2/N}\sin(k_jr)$ are orthonormal. Put $\Psi_1=\sqrt{\mathsf p_1}\sum_j u_j\varphi_j$. The minority volume commutes with kink number, so its one-pair contribution is a lower bound on its full mean. Weighted Cauchy--Schwarz applied to $\ip{\varphi_1}{\Psi_1}$ gives the finite-ring inequality
\begin{equation}
 \begin{gathered}
 \frac{\cC^{\rm cov}}N\ge\frac{\langle\cN\rangle}N\ge
 \sum_{r=1}^{N-1}\frac{v(r)}N|\Psi_1(r)|^2\ge
 \frac{p_1\prod_{j\ge2}(1-p_j)}{D_N},\\
 D_N=2\sum_{r=1}^{N-1}\frac{\sin^2(\pi r/N)}{v(r)}.
 \end{gathered}
 \label{eq:rareweighted}
\end{equation}
The sine wave vanishes at both ends, where the inverse volume is large. Thus $D_N$ tends to the finite number $D_\infty=4\int_0^{1/2}\sin^2(\pi x)\,\dd x/x$. The bound is uniform in every pair phase.

To control the ends of the ramp, compare $\sqrt{p_j}$ with $h_j=\exp(-\pi\Lambda\sin^2 k_j)$ on $k_j\le\pi/3$ and set $h_j=0$ on the rest of the grid. Equation~\eqref{eq:finiteLZmatch} on the first interval and Eq.~\eqref{eq:Dkbound} on the second give
\begin{equation}
 \sum_j|\sqrt{p_j}-h_j|^2=O(N/\Lambda^2),\qquad
 \sum_j|\sqrt{p_j}-h_j|=O(N/\Lambda).
 \label{eq:rareendpointnorms}
\end{equation}
If $\Lambda/N^2\to\alpha\in(0,\infty)$, then $h_j\to\sqrt{q_j}$ for each fixed $j$, where $q_j=\exp(-2\pi^3\alpha \ell_j^2)$. Since $\sin k\ge2k/\pi$ on the crossing interval, a summable Gaussian bounds $h_j$ uniformly. It follows that $\sqrt{p_j}\to\sqrt{q_j}$ in $\ell^1$ after padding with zeros, and that $\sup_j p_j$ stays below one. Thus $\mathsf p_0\to\prod_j(1-q_j)>0$ and $|z_j|\to d_j=\sqrt{q_j/(1-q_j)}$ in $\ell^1$. In particular,
\begin{equation}
 \liminf\frac{\cC^{\rm cov}}N\ \ge\ \liminf\frac{\langle\cN\rangle}N\ \ge\
 \frac{q_1}{D_\infty}\prod_{j\ge2}(1-q_j)>0 .
 \label{eq:rarefixedratio}
\end{equation}
A finite probability of one delocalized pair is enough to reach a finite fraction of the ring in mean covariant depth.

When $\alpha_N=\Lambda/N^2\to\infty$, let $p_{\rm LZ}=\exp[-2\pi\Lambda\sin^2(\pi/N)]$ be the Landau--Zener probability of the lowest pair, as in Appendix~\ref{app:modesums}. Suppose $N/\Lambda^2=o(p_{\rm LZ})$, so the total error from the ends of the ramp in Eq.~\eqref{eq:rareendpointnorms} is small compared with the first crossing probability. The other crossing amplitudes satisfy $\sum_{j\ge2}h_j^2=o(p_{\rm LZ})$. Indeed, for $j\ge2$ on the crossing interval, $\sin^2 k_j-\sin^2 k_1\ge(4\ell_j^2-\pi^2)/N^2$, and the Gaussian sum of the resulting ratios vanishes. Hence $p_1\sim p_{\rm LZ}$, $\sum_{j\ge2}p_j=o(p_{\rm LZ})$, and $I_\psi\sim\mathsf p_1\sim p_{\rm LZ}$. The conditional state converges up to a phase to the first pair mode in norm. All sectors with two or more pairs together have probability at most $(\sum_jp_j)^2/2$, and $0\le\cN/N\le1/2$. It therefore suffices to evaluate the first sine wave of Eq.~\eqref{eq:rareseparation}. More generally, writing $F_m=N^{-2}\sum_{r=0}^{N-1}v(r)\cos(2\pi mr/N)$, the periodic discrete second difference of $v$ is $2\delta_{r,0}-2\delta_{r,N/2}$, so its transform and the matrix elements between one-pair states $\ket j$ at momenta $\pm k_j$ are
\begin{equation}
 \begin{gathered}
 F_m =\begin{cases}1/4,&m\equiv0\pmod N,\\0,&m\text{ even},\ m\not\equiv0\pmod N,\\-[N^2\sin^2(\pi m/N)]^{-1},&m\text{ odd},\end{cases}\\
 \langle j|\cN/N|j'\rangle =F_{j-j'}-F_{j+j'-1}.
 \end{gathered}
 \label{eq:rarevolmatrix}
\end{equation}
In particular, the first diagonal element is $1/4+1/[N^2\sin^2(\pi/N)]$. For the unconditioned final state this gives
\begin{equation}
 I_\psi\sim p_{\rm LZ},\qquad \frac{\langle\cN\rangle}{Np_{\rm LZ}}\longrightarrow\frac14+\frac1{\pi^2}.
 \label{eq:rarecoefficient}
\end{equation}
For $2\pi^3\alpha_N-\ln N\to c\in\mathbb R$ the mean minority volume thus tends to $(1/4+1/\pi^2)\ee^{-c}$. When $\alpha_N\to\infty$ and $2\pi^3\alpha_N-\ln N\to-\infty$, it diverges even though the final state's fidelity $\mathsf p_0$ to the cat state tends to one. Both scalings satisfy $N/\Lambda^2=o(p_{\rm LZ})$. The crossover refers to the mean minority volume. The inequality~\eqref{eq:minoritybound} transfers its divergence to the covariant spread.

At fixed $\Lambda=\alpha N^2$ the phases retain further information. Expanding the dynamical phase in Eq.~\eqref{eq:pairamplitude} gives $\mathcal S(k)=1+k^2[\ln(2/k)-1/2]+O(k^4|\ln k|)$. Up to a common phase the conditional coefficients therefore obey
\begin{equation}
 \begin{gathered}
 u_j=\frac{d_j}{\|d\|_2}\,\exp[\ii\phi^{\rm off}_j-\ii T_j\theta_N]+o(1),\qquad T_j=\frac{j(j-1)}2,\\
 \theta_N=16\pi^2\alpha\ln N,\qquad
 \phi^{\rm off}_j=\arg\mathfrak s(\alpha\pi^2\ell_j^2)-2\alpha\pi^2 \ell_j^2\left[\ln\frac{2}{\pi \ell_j}-\frac12\right].
 \end{gathered}
 \label{eq:raresizephase}
\end{equation}
The error tends to zero for each $j$ and in $\ell^2$ by the tail bound above. The triangular numbers enter because $\ell_j^2=1+8T_j$. In Eq.~\eqref{eq:rarevolmatrix}, each fixed odd $m$ gives $F_m\to-1/(\pi m)^2$. Inserting Eq.~\eqref{eq:raresizephase} into that matrix defines a continuous $2\pi$-periodic function of $\theta_N$ whose value differs from the conditional mean $\langle v/N\rangle_1$ by $o(1)$. Its first Fourier harmonic comes from the unique pair $T_2-T_1=1$ and has coefficient of modulus $d_1d_2/(\pi^2\|d\|_2^2)>0$. Since $\theta_N$ diverges with vanishing increments along even $N$, every phase is reached along a subsequence. Thus the conditional mean oscillates with period $1/(8\pi\alpha)$ in $\ln N$, while its strictly positive lower bound from Eq.~\eqref{eq:rareweighted} holds for all phases. For sufficiently large fixed $\alpha$ this dependence persists without postselection. With $q=\ee^{-2\pi^3\alpha}$ the oscillating cross term between the first two modes in the unconditioned one-pair contribution has amplitude asymptotic to $2q^5/\pi^2$ as $q\to0$. All off-diagonal terms involving $j\ge3$ together are $O(q^{13})$, and the probability of two or more pairs is $O(q^{10})$, since $q_j=q^{\ell_j^2}$. The latter sectors cannot cancel the difference between the two opposite phases. This phase dependence belongs to the minority volume, the spin observable bounding the covariant spread.
\subsection{Resolving the excited momentum band}\label{app:orderedreadout}
\begin{proof}[Proof of Proposition~\ref{prop:ordereddepth}] The appreciably occupied momenta after the crossing lie in a band of width $O(\Lambda^{-1/2})$. To estimate the covariant depth needed to resolve this band, write $d=g_f-\cos k$, $\beta=\sin k$ and $r=(d^2+\beta^2)^{1/2}$. In the real eigenbasis at readout, the longitudinal and transverse components of the mode Hamiltonian at the field $g_f+s$, in units of $2J$, are $r+sd/r$ and $\pm s\beta/r$. Its ground line has coordinates $(1,y_k(s))$. If $U_k(s)$ propagates this spinor to the readout field, the resulting line has coordinates $(1,z_k(s))$, where
\begin{equation}
 y_k(s)=\frac{\pm s\beta/r^2}{1+sd/r^2+\sqrt{1+2sd/r^2+s^2/r^2}},
 \qquad z_k(s)=\frac{U_{10}+U_{11}y_k}{U_{00}+U_{01}y_k}.
 \label{eq:orderedjetcoord}
\end{equation}
The discarded scalar is nonzero at the readout and preserves every cumulative jet span. Thus on a block of modes the projection of the endpoint family to exactly one excited pair has components $z_k(s)$.

For $g_f\ne0$, eliminating $\cos k=(1+g_f^2-r^2)/(2g_f)$ makes $\beta^2$ a quartic polynomial in $r$. Give $r^j\beta^l$ weight $|j|+2l$. Multiplication adds at most the weights, even after reducing $\beta^2$. Expansion of Eq.~\eqref{eq:orderedjetcoord} gives weight $\le4j$ at order $s^j$ in $y_k$. The same bound holds for the propagator by its differential equation, since the constant and linear Hamiltonian terms have weights at most one and three. Its diagonal entries are even in $\beta$ and its off-diagonal entries odd. The degree estimates are uniform in the jet order, although their coefficients can depend on $\Lambda$. The denominator of $z_k$ has constant term one, so inversion preserves the weight bound. Thus its order-$j$ coefficient is $\beta$ times a Laurent polynomial in $r$ with powers between $-4j$ and $4j$. At $g_f=0$ the same expansion with $r=1$ gives $\beta$ times a polynomial in $\cos k$ of degree at most $4j$.

On a uniform mesh $I$ of $|I|$ points spanning $(0,\pi)$ to within one mesh spacing, every sampled vector $f$ in the projected span through order $m-1$ satisfies
\begin{equation}
 \|f\|_{\ell^\infty(I)}\le C_{g_f}\sqrt{(m+1)/|I|}\,\|f\|_{\ell^2(I)},
 \qquad m+1\le c_{g_f}|I| .
 \label{eq:orderedmesh}
\end{equation}
Indeed, setting $r=1-g_f\cos\theta$ gives $\sin k=h\sin\theta$ and $\dd k/\dd\theta=r/h$, where $h=\sqrt{(r+1-g_f)(r+1+g_f)}/2$ is smooth and positive. The function $f/h$ is rational in $w=\ee^{\ii\theta}$ with poles at $0,\infty$ and the roots of $w^2-2w/g_f+1$, each of order $O(m+1)$. The identity $f(-\theta)/h(-\theta)=-f(\theta)/h(\theta)$ preserves its supremum on extending to the full circle. Multiply by a Blaschke factor $(w-w_0)/(1-\bar w_0w)$ for each interior pole $w_0$, counting multiplicity. The maximum principle bounds the product by the circle supremum. At distance $t\le(1-\rho)/2$ inside the circle, where $\rho<1$ is the modulus of the interior root, the factors at the origin and at that root change the modulus by at most $\exp\{8mt[1+4/(1-\rho)]\}$, and the reflection $w\mapsto1/\bar w$ gives the same bound outside. Cauchy's derivative bound on disks of radius $\{8m[1+4/(1-\rho)]\}^{-1}$ centred on the circle therefore gives $\max|\partial_\theta(f/h)|\le8\ee\,m[1+4/(1-\rho)]\max|f/h|$, and hence $\|\partial_k f\|_\infty\le C_{g_f}(m+1)\|f\|_\infty$ using the bounded weights above. At $g_f=0$ the trigonometric polynomial has just the poles $0,\infty$. Each peak stays above half its height on an interval containing $\gtrsim |I|/(m+1)$ mesh points, proving Eq.~\eqref{eq:orderedmesh}.

Group the positive modes $k_j=(2j+1)\pi/N$, $0\le j<N/2$, by the residue of $j$ modulo $\lfloor N/(2\pi\sqrt\Lambda)\rfloor$. Each block samples the entire momentum interval, has $|I|\sim\pi\sqrt\Lambda$ modes and has spacing tending to one in $x=k\sqrt\Lambda$. Select the $B\sim N/(8\pi\sqrt\Lambda)$ blocks whose first $x$ lies in $[1/4,1/2]$. The tail comparison of Eq.~\eqref{eq:finiteLZmatch} applies near $k=0$ because $g_i-\cos k$ and $\cos k-g_f$ there exceed a fixed positive constant. Thus $p_k\to\ee^{-2\pi x^2}$ uniformly on compact scaled intervals. Equation~\eqref{eq:transportbound} bounds $\sqrt{p_k}$ by $C/(1+x)^2$ for $k\le\pi/2$ and by $C_{g_f}/\Lambda$ for $k\ge\pi/2$, where the ramp stays uniformly gapped. The first occupation on each selected block is bounded below, every occupation stays bounded away from one, and $\sum_{k\in I}\sqrt{p_k}\le C$. Consequently the block vacuum weight $\prod_{k\in I}(1-p_k)$ stays positive uniformly. Its physical one-pair amplitude $A$ obeys
\begin{equation}
 |A_k|^2=\frac{p_k}{1-p_k}\prod_{k'\in I}(1-p_{k'}),\qquad \|A\|_2^2\ge c_0>0,\qquad \|A\|_1\le C .
 \label{eq:orderedonepair}
\end{equation}
Equation~\eqref{eq:orderedmesh} bounds its overlap with any unit vector in the projected jet span by $C'C_{g_f}\sqrt{(m+1)/|I|}$ for arbitrary pair phases. For $m=\lfloor c_1\min_I |I|\rfloor$ with sufficiently small fixed $0<c_1<1$, its squared distance from that span is at least $c_0/2$. Let $Q_I$ project onto the orthogonal complement of the span of the first $m$ block jets. Projection to one pair contracts distances, so the probability of this subspace in the physical block state is at least $c_0/2$.

Measuring these projectors on the physical state, a product of block states, gives independent Bernoulli outcomes. In each term of a global derivative of order below $B'm$, at most $B'-1$ blocks receive at least $m$ derivatives, so its span lies in the spectral subspace $\{\sum_I Q_I<B'\}$. The global jets are independent through order $N/2$, because each $z'_k(0)=\pm\beta/(2r^2)$ is nonzero and the $j$th jet first reaches the $j$-pair sector. Taking $B'=\lfloor c_0B/4\rfloor$, the Bernoulli lower-tail bound puts probability at most $\exp(-cB)$ below depth $B'm\asymp N$. At fixed $\Lambda/N^2\to\alpha>0$ use the whole grid as one block. Its first $x$ tends to $\pi\sqrt\alpha$, its spacing to $2\pi\sqrt\alpha$, and Eq.~\eqref{eq:orderedonepair} holds with $\alpha$-dependent constants. A positive weight then lies at depths at least $c_\alpha N$.

In the rarer regime $\Lambda/N^2\to\infty$, let $p_{\rm LZ}=\exp[-2\pi\Lambda\sin^2(\pi/N)]$ be the Landau--Zener probability of the lowest pair and assume $N/\Lambda^2=o(p_{\rm LZ})$. Comparing the small-$k$ modes by Eq.~\eqref{eq:finiteLZmatch} and the remaining uniformly gapped modes by Eq.~\eqref{eq:transportbound} gives the squared-error estimate of Eq.~\eqref{eq:rareendpointnorms} at this readout, so the one-pair probability is asymptotic to $p_{\rm LZ}$ and its normalized amplitude approaches the first momentum vector up to phase, as in Appendix~\ref{app:rarevolume}. By Eq.~\eqref{eq:orderedmesh} its projection onto the one-pair part of the first $\lfloor c_1N\rfloor$ jets has norm at most $C_{g_f}\sqrt{c_1}+o(1)$, so a fixed small $c_1>0$ gives $\cC^{\rm cov}\ge c_{g_f}Np_{\rm LZ}$.
\end{proof}

The loss of resolution can also be quantified for a readout approaching the critical field from below. Set $\delta_f=1-g_f\downarrow0$. Assume again $N/\sqrt\Lambda\to\infty$. The two extra poles are at distance at least $c\sqrt\delta_f$ from the unit circle. Radial differentiation of their Blaschke factors bounds the rational derivative by $C(m+1)/\sqrt\delta_f$ times the circle supremum. Since $\min h\ge c\sqrt\delta_f$, $h^2/r=[r+2+(1-g_f^2)/r]/4\le C$, and $|\partial_k\ln h|\le C/\delta_f$, the bound in physical momentum becomes $\|\partial_k f\|_\infty\le C(m+1)\|f\|_\infty/\delta_f$. Thus Eq.~\eqref{eq:orderedmesh} holds after $|I|$ is replaced by $\delta_f|I|$. For $\delta_f\sqrt\Lambda\to\infty$ the tail estimate~\eqref{eq:transportbound} still gives compact convergence of the occupations to $\exp(-2\pi x^2)$. For bounded $x$, the two omitted tails cost at most $C[\sin k/(\Lambda\delta_f^3)+\sin^2 k/(\Lambda\delta_f^4)]$ in amplitude. The large-$x$ bounds stay uniform for $g_f\ge0$. Choosing $m=\lfloor c_1\delta_f\min_I |I|\rfloor$ in the block argument proves
\begin{equation}
 \Pr_\psi(n<c\delta_f N)\le\exp(-c'N/\sqrt\Lambda),\qquad
 \frac{\cC^{\rm cov}}{\cC^{\rm dia}}\ge c''\delta_f\sqrt\Lambda .
 \label{eq:orderedmovingreadout}
\end{equation}
The separation therefore persists up to any readout asymptotically farther into the ordered phase than the freeze-out width in field $\Lambda^{-1/2}$.
\subsection{Charge fluctuations for preparation near the critical field}
\label{app:criticalpreparation}
\begin{proof}[Endpoint chart, matching distance and the $g_i=1$ boundary bound]
Write $M=N/2$, $k=(j-\tfrac12)\pi/M$, $1\le j\le M$, and denote the zero-field kink annihilators (momentum modes of the bond fermions $f_j$ of Sec.~\ref{subsec:longparity}) of the $+k$ and $-k$ members of each pair by $c_k$ and $d_k$, respectively. Near $g=0$ the endpoint family is, up to a nonvanishing holomorphic scalar,
\begin{equation}
 \ket{F(g)}\ \propto\ \exp\!\left[\sum_{k>0}z_k(g)c_k^\dagger d_k^\dagger\right]\ket{0_{\rm f}},
 \qquad z_k(0)=0 ,
 \label{eq:criticalprepchart}
\end{equation}
where $\ket{0_{\rm f}}$ is the zero-field vacuum. The scalar preserves all jet spans. The coefficient of $g^n$ in $z_k$ is a sine polynomial of degree at most $n$ whose highest sine coefficient is $\pm2\mu_n$, with a common sign and $\mu_n=\mathrm{Cat}_n/4^n$, where $\mathrm{Cat}_n$ are the Catalan numbers of Sec.~\ref{subsec:isingcov}. Indeed the ground-state chart is $\pm\tan[(\theta_k(g)-\theta_k(0))/2]$, with $\ee^{\ii[\theta_k(g)-\theta_k(0)]}=[(1-g\ee^{\ii k})/(1-g\ee^{-\ii k})]^{1/2}$. Its highest positive harmonic comes from dropping the factor that contains $\ee^{-\ii k}$, giving, up to a constant phase, $(1-\sqrt{1-g\ee^{\ii k}})/(1+\sqrt{1-g\ee^{\ii k}})=\sum_{n\ge1}\mu_n g^n\ee^{\ii nk}$. The chart is odd in $k$. Transport in the readout frame has generator $H_0+gH_1(k)$ with constant diagonal $H_0$ and first-harmonic $H_1$ with odd off-diagonal entries. The propagator recursion bounds the harmonic degree at order $n$ by $\lfloor n/2\rfloor$. Its projective action on the chart preserves oddness, and every positive-order propagator coefficient has harmonic degree strictly below its order, hence leaves the highest coefficient unchanged.

Rotate the two species by the real orthogonal matrices $\mathsf C_{ak}=\sqrt{(2-\delta_{a0})/M}\cos(ak)$, $0\le a<M$, and $\mathsf S_{bk}=\sqrt{(2-\delta_{bM})/M}\sin(bk)$, $1\le b\le M$. The resulting modes are $c_a=\sum_{k>0}\mathsf C_{ak}c_k$ and $d_b=\sum_{k>0}\mathsf S_{bk}d_k$. The transformed pairing matrix is $A=\mathsf C\operatorname{diag}(z_k)\mathsf S^{\mathsf T}$. The sine harmonics of $\cos(ak)\sin(bk)$ have indices $b-a$ and $b+a$, the latter reflecting to $2M-b-a$ above $M$. Thus $A_{ab}=O(g^{|a-b|})$. For $1\le a<b<M$ both alternatives to $b-a$ have strictly larger absolute index, so $[g^{b-a}]A_{ab}=\pm\mu_{b-a}$ with the same sign throughout. Define the occupation imbalance across the cut at $x$ and its total absolute value by
\begin{equation}
 Q_x=\sum_{a\le x}c_a^\dagger c_a-\sum_{b\le x}d_b^\dagger d_b,\qquad
 L=\sum_{x=0}^{M-1}|Q_x|\le M^2 .
 \label{eq:criticalprepcost}
\end{equation}
Pairing the occupied $a$ and $b$ sites in increasing order realizes $L$ as their minimum total matching distance. The amplitude of a configuration is the corresponding minor of $A$, so each determinant term starts at order at least $L$.

Consecutive independence of the jets matters here. Take $\mathsf a_i=i$, $1\le i\le p$, and $p<\mathsf b_1<\cdots<\mathsf b_p<M$. Their costs fill the integers from $p^2$ to $p(M-1-p)$ by distributing the displacements of the $\mathsf b_i$ from $p+i$ in nondecreasing order. At cost $n=\sum_i(\mathsf b_i-\mathsf a_i)$ the leading determinant is proportional to $\det[\mu_{\mathsf b_j-\mathsf a_i}]$. The $\mu_n$ are the moments of the density $(2/\pi)\sqrt{(1-y)/y}$ on $0<y<1$. After row reversal the continuous Cauchy--Binet identity writes this determinant, up to sign, as an integral of two positive alternants with increasing exponents $p-\mathsf a_i$ and $\mathsf b_j-p$ over ordered points in $(0,1)$. Positivity follows from the Vandermonde formula and its Schur-polynomial quotient. Hence the order-$n$ jet reaches a configuration absent from earlier jets. Taking $p=\lfloor\sqrt n\rfloor$ covers every $1\le n\le s=\lfloor M^2/25\rfloor$ for all sufficiently large $M$. The depth-tail identity then gives
\begin{equation}
 \cC^{\rm cov}\ge\sum_{n=0}^{s-1}\Pr(L>n)
 =\langle\min(L,s)\rangle\ge(s/M^2)\langle L\rangle .
 \label{eq:criticalprepclip}
\end{equation}

At $g_i=1$, the pair coherence $f(k)=\langle c_kd_k\rangle$, with $|f(k)|^2=p_k(1-p_k)$, is smooth up to both one-sided momentum endpoints at fixed $\Lambda$. Indeed $\theta_k(1)=\pi/2-k/2$, $\theta_k(0)=\pi-k$, and the propagator depends smoothly on $k$. The limiting evolution is diagonal at both endpoints, so $|f(0^+)|=1/2$ and $f(\pi)=0$. For a bulk cut $M/3\le x\le2M/3$, $a\le x<b$, and $m=b-a\le M^{1/4}$, the transformed correlation is
\begin{equation}
 \langle c_a d_b\rangle
 =\frac1M\sum_k f(k)[\sin(mk)+\sin((a+b)k)]
 =\frac{f(0^+)}{\pi m}+O_\Lambda(m^{-2}+m/M+M^{-1}).
 \label{eq:criticalprepcorr}
\end{equation}
Two integrations by parts give the direct integral, with midpoint error $O_\Lambda(m/M)$. Discrete summation by parts bounds the reflected coefficient by $O_\Lambda(M^{-1})$ since $(a+b)/(2M)$ stays away from zero and one.

For $g_i=1+\delta_i$ the change in $f(k)$ is bounded by $C_\Lambda[\min(1,|\delta_i|/k)+|\delta_i|]$. The derivative of the normalized ground axis is bounded by $C/k$ near zero, and the propagator changes by $O_\Lambda(|\delta_i|)$. Away from zero both bounds are uniform. Summing the decreasing envelope bounds the change in Eq.~\eqref{eq:criticalprepcorr} by $O_\Lambda(|\delta_i|[1+\ln(1/|\delta_i|)]+M^{-1})$, interpreted continuously at zero. Therefore $|\langle c_a d_b\rangle|\ge1/(4\pi m)$ for $m_0\le m\le D=\min(M^{1/4},|\delta_i|^{-1/2})$, with $m_0$ sufficiently large, $M$ large and $|\delta_i|$ sufficiently small at fixed $\Lambda$.

Logarithmic bipartite number fluctuations are familiar as a diagnostic of criticality~\cite{Rachel2012}. Here the cuts separate Fourier harmonics of the zero-field quasiparticles, and the accumulated imbalance bounds covariant depth. Particle--hole conjugation of the $d$ species turns the paired state into a Slater determinant with one-body projector $\Pi$. Then $Q_x$ equals the number of particles in the set $\mathcal A$ of orbitals at or before the cut in either species, the $c_a$ with $a\le x$ and the conjugated $d_b$ with $b\le x$, minus the deterministic offset $x$, the number of these $d$ orbitals. From $\Pi^2=\Pi$, its variance is $\Var[Q_x]=\sum_{i\in\mathcal A,j\notin\mathcal A}|\Pi_{ij}|^2$. This includes the $m$ crossing correlations of Eq.~\eqref{eq:criticalprepcorr} at each separation $m$, giving $\Var[Q_x]\ge c\ln D$ for $D$ large. The restricted Slater counting determinant $\det[I+(\ee^{\ii\lambda}-1)\Pi_{\mathcal A,\mathcal A}]$ identifies the count as a sum of independent Bernoulli variables. The centred fourth moment of their sum is at most $3(\Var[Q_x])^2+\Var[Q_x]$, so for $\Var[Q_x]\ge1$, $\langle Q_x^4\rangle\le32\langle Q_x^2\rangle^2$, including the offset. H\"older interpolation implies $\langle|Q_x|\rangle\ge\sqrt{\Var[Q_x]/32}$. For $\Var[Q_x]<1$ the same two moments give $\langle|Q_x|\rangle\ge\Var[Q_x]/\sqrt{19}$, so the mean absolute imbalance is at least a fixed multiple of $\min\{\Var[Q_x],(\Var[Q_x])^{1/2}\}$ at every size. Summing over the bulk cuts in Eq.~\eqref{eq:criticalprepclip} gives an $N\sqrt{\ln\ell_i}$ lower bound from the absolute imbalance, since $\ln D$ is comparable to $\ln\min(N,|\delta_i|^{-1})$.

At exactly critical preparation the coefficient of the cut variance can be computed. For a twice continuously differentiable mode function $v(k)$ on $[0,\pi]$, take an integer $1\le q<2M$ and set $q_*=\min(q,2M-q)$. The momenta are $k_j=(j-\tfrac12)\pi/M$, $1\le j\le M$. The midpoint Fourier coefficients obey
\begin{equation}
 \begin{aligned}
 \frac1M\sum_{j=1}^{M}v(k_j)\sin(qk_j)
 &=\frac{v(0)-(-1)^qv(\pi)}{2M\sin(\pi q/(2M))}+O(q_*^{-2}),\\
 \frac1M\sum_{j=1}^{M}v(k_j)\cos(qk_j)&=O(q_*^{-2}).
 \end{aligned}
 \label{eq:criticalmidpoint}
\end{equation}
Indeed, multiplying the exponential sum by $1-\ee^{\ii\pi q/M}$ leaves two endpoint terms and the sum of first differences of $v(k_j)$. Applying the same operation to the differences bounds their sum by $O(M^{-1}/|1-\ee^{\ii\pi q/M}|)$ before dividing by $M$. The endpoint values change by $O(M^{-1})$ when replaced by $v(0)$ and $v(\pi)$. Since $\ee^{\ii\pi q/(2M)}/(1-\ee^{\ii\pi q/M})=\ii/[2\sin(\pi q/(2M))]$, the endpoint terms add in the sine coefficient and cancel in the cosine coefficient.

Apply Eq.~\eqref{eq:criticalmidpoint} to the pair coherence $f$ and to the occupation $p_k$. The projector $\Pi$ consists of an anomalous block with the entries $\langle c_ad_b\rangle$, which pairs the two species, and of one normal block for each species. Across a bulk cut, the reflected frequencies $a+b$ are between $M/3$ and $5M/3$, so their contributions are $O_\Lambda(M^{-1})$ in the anomalous block and $O_\Lambda(M^{-2})$ in the normal blocks. The normal blocks use cosine coefficients at the sum and difference of indices. Their squared entries sum to $O_\Lambda(1)$ across the cut since at most a constant times $m$ entries have separation $m$ and the coefficients decay as $m^{-2}$. At separation $m=|a-b|\le M/3-1$, Eq.~\eqref{eq:criticalmidpoint} and $f(\pi)=0$ give the direct anomalous coefficient $\pm f(0^+)/(\pi m)+O_\Lambda(m^{-2}+m/M^2)$, with sign fixed by the orientation. Each orientation has $m$ cross-cut entries at that separation. The total error upon squaring and summing, including the reflected term, is $O_\Lambda(1)$. At larger separations all anomalous entries are $O_\Lambda(M^{-1})$, so their squared sum is also bounded. The exceptional normalizations at $a=0$ and $b=M$ affect only entries with separation of order $M$ across the bulk cut. As $|f(0^+)|^2=1/4$, the two orientations give
\begin{equation}
 \Var[Q_x]=\frac{2|f(0^+)|^2}{\pi^2}\sum_{m=1}^{\lfloor M/3\rfloor-1}\frac1m+O_\Lambda(1)
 =\frac{\ln N}{2\pi^2}+O_\Lambda(1).
 \label{eq:criticalvariance}
\end{equation}
The remainder is uniform in the bulk cut at fixed rate.

The fluctuating charge also controls the probability of a shallow outcome. For a bulk cut, the Bernoulli product gives $|\langle\ee^{\ii\lambda Q_x}\rangle|\le\exp[-2\Var[Q_x]\sin^2(\lambda/2)]$. Fourier inversion then bounds each point probability by $O((\Var[Q_x])^{-1/2})$, uniformly in the cut. If $L\le\kappa N$ for fixed $\kappa>0$, at least half the bulk cuts have $|Q_x|\le C\kappa$ for a size-independent $C$, because the number of bulk cuts is proportional to $N$. The expected fraction of such cuts is $O_\Lambda((1+\kappa)/\sqrt{\ln D})$. Markov's inequality bounds $\Pr(L\le\kappa N)$ by twice that fraction in expectation. Up to depth $\lfloor\kappa N\rfloor<s$ the cumulative jet space lies in $L\le\lfloor\kappa N\rfloor$. Thus the probability of measuring $n\le\kappa N$ in the covariant chain tends to zero for every fixed $\kappa$ as $\delta_i\to0$ and $N\to\infty$.

For the upper bound at exactly critical preparation, use the complex field $g$ of Fig.~\ref{fig:complexg} as the preparation variable. At fixed even $N$ the endpoint family $\ket{F(g)}=\bigotimes_{k>0}U_k(0,g)\ket{\eta_k(g)}$ is holomorphic in the unit disk and near $g=1$. Here $U_k(0,g)$ transports the mode from field $g$ to zero and $\ket{\eta_k}$ is its real normalized ground spinor for real $g$. Thus $\ket{F(1)}$ is the physical state. The projector onto site $j$ at readout is $P_j-P_{j-1}$, where $P_{-1}=0$ and the sites count independent jets. The vector $\ket{\widetilde F(g)}=\sum_j g^{-j}(P_j-P_{j-1})\ket{F(g)}$ extends through zero since $(P_j-P_{j-1})\ket{F(g)}$ vanishes to order at least $j$. On the unit circle its norm equals that of $\ket{F}$ wherever the latter is finite. Write $u(\varphi)=\ln\|\ket{F(\ee^{\ii \varphi})}\|$ and $u_{\rm e}(\varphi)=[u(\varphi)+u(-\varphi)]/2$. For real $0<r<1$, subharmonicity bounds $\ln\|\ket{\widetilde F(r)}\|$ by the Poisson average of $u_{\rm e}$ against $(1-r^2)/[2\pi(1-2r\cos\varphi+r^2)]$ on $[-\pi,\pi]$. Indeed, apply the inequality on circles of radius $\rho\uparrow1$. At fixed $N$ the propagators are bounded and the spinors have at worst fourth-root poles at $\ee^{\pm\ii k}$. Their logarithmic norm singularities have an integrable upper bound proportional to $1+\sum_{k,\pm}|\ln|\ee^{\ii \varphi}-\ee^{\pm\ii k}||$, uniform for $\rho$ near one. The logarithmic bound here may depend on the ring size. The finitely many factors $\rho^{-j}$ stay bounded in this limit. With $\|\ket{F(r)}\|=1$, Jensen's inequality for the site probabilities gives $(-\ln r)\sum_j j\,\|(P_j-P_{j-1})\ket{F(r)}\|^2\le\ln\|\ket{\widetilde F(r)}\|$. Since $u_{\rm e}(\varphi)=O_N(\varphi^2)$ at zero, the explicit Poisson kernel divided by $-\ln r$ has an integrable majorant after multiplication by $u_{\rm e}$. Sending $r\uparrow1$ gives
\begin{equation}
 \left.\cC^{\rm cov}\right|_{g_i=1}\le \frac1{2\pi}\int_{-\pi}^{\pi}\frac{u_{\rm e}(\varphi)}{1-\cos \varphi}\,\dd \varphi .
 \label{eq:criticalboundarymean}
\end{equation}
For each ground spinor set $v=\tan(\varphi/2)/\tan(k/2)$. The mixing angle obeys $|\ee^{\ii\theta_k}|^2=|(1+v)/(1-v)|$ and $\|\ket{\eta_k}\|^2=\cosh(\Imm\theta_k)$. Thus
\begin{equation}
 \ln\|\ket{\eta_k(\ee^{\ii \varphi})}\|=-\tfrac14\ln[1-\min(v^2,v^{-2})],\qquad
 \frac{\dd \varphi}{1-\cos \varphi}=\cot(k/2)\frac{\dd v}{v^2}.
 \label{eq:criticalboundarymode}
\end{equation}
The logarithm is understood by continuity at $v=0$. Inverting $v$ on $(1,\infty)$ reduces the mode integral in Eq.~\eqref{eq:criticalboundarymean} to $\cot(k/2)/(2\pi)$, since $-\int_0^1(1+v^{-2})\ln(1-v^2)\,\dd v=2$ by parts with primitive $v-v^{-1}$.

Finite-rate transport changes the sum by at most $O_\Lambda(N)$. To see the uniformity, write $g=\ee^{\ii \varphi}$, $\ket{\widehat\eta_k(\varphi)}=\ket{\eta_k(g)}/\|\ket{\eta_k(g)}\|$, and $\mathsf G_k(\varphi)=U_k(0,g)^\dagger U_k(0,g)$. The field evolution equation has uniformly bounded coefficients and first derivatives on the closed disk at fixed $\Lambda$. Hence $\mathsf G_k(0)=I$, and $\mathsf G_k$, its first two derivatives along the circle, and $\mathsf G_k^{-1}$ are bounded independently of $k$. The degeneracies are at distance $2\sin(k/2)\ge2k/\pi$ from $1$. For $|\varphi|\le k/8$ the mixing-angle derivative $|\theta'_k(g)|=\sin k/|(g-\ee^{\ii k})(g-\ee^{-\ii k})|$ is $O(1/k)$ along the segment from $1$ to $g$, so $\ket{\widehat\eta_k(\varphi)}=\ket{\widehat\eta_k(0)}+O(|\varphi|/k)$. The transport term $\tfrac12\ln\ip{\widehat\eta_k(\varphi)}{\mathsf G_k(\varphi)\widehat\eta_k(\varphi)}$ therefore equals $\varphi\ip{\widehat\eta_k(0)}{\mathsf G_k'(0)\widehat\eta_k(0)}/2+O_\Lambda(\varphi^2/k)$. Its linear part cancels in $u_{\rm e}$. For larger $|\varphi|$ the term is $O_\Lambda(|\varphi|)$ by the uniform bounds on $\mathsf G_k$, $\mathsf G_k'$ and $\mathsf G_k^{-1}$. With $1-\cos \varphi\ge 2\varphi^2/\pi^2$, the error in the mode integral is $O_\Lambda(1+\max(0,-\ln k))$. These errors sum to $O_\Lambda(N)$ because $\max(0,-\ln k)$ is decreasing, convex and integrable and the positive momenta are interval midpoints. Finally $\cot(k/2)=2/k+O(1)$ uniformly on $0<k<\pi$. The odd harmonic sum on the antiperiodic grid gives
\begin{equation}
 \left.\cC^{\rm cov}\right|_{g_i=1}\le \mathcal B_N+O_\Lambda(N)
 =\frac{N\ln N}{2\pi^2}+O_\Lambda(N),\qquad
 \mathcal B_N=\frac{1}{2\pi}\sum_{k>0}\cot(k/2).
 \label{eq:criticalboundaryupper}
\end{equation}
This proves the upper bound of Proposition~\ref{prop:criticalpreparation} at $g_i=1$; Appendix~\ref{app:criticalexchange} removes the truncation at $s$ in Eq.~\eqref{eq:criticalprepclip}, upgrades the lower scale to $N\ln\ell_i/(4\pi^2)$ and extends the upper bound and probability concentration to $1/2<g_i\le1$.
\end{proof}
\subsection{Coherent pair exchange, scale collectivity and exchange optimality}\label{app:criticalexchange}
Across each cut, the matching distance in Appendix~\ref{app:criticalpreparation} counts the minimum number of pairs needed to balance the two sides. Squaring the imbalance retains cross terms between transfers, and compressing $\sum_xQ_x^2$ to the momentum-paired subspace produces a positive exchange operator whose eigenvalues are bounded by the harmonic degree. This subsection completes the proof of Proposition~\ref{prop:criticalpreparation} without depth clipping, derives the ordered-side concentration in probability, proves the momentum-scale collectivity statement~\eqref{eq:momentumsplit}, and shows that $1/(4\pi^2)$ is the largest lower coefficient available from the family $H_w$ defined below, with the same even nonnegative coupling for direct and reflected exchange and with its associated diagonal term.
\begin{proof}[Proof of Proposition~\ref{prop:criticalpreparation}]
On the momentum-paired subspace write $k_i=(2i-1)\pi/N$, $1\le i\le M=N/2$, and define the harmonic filtration $\mathcal F_0=\CC\ket{0_{\rm f}}$,
\begin{equation}
 \begin{gathered}
 \mathcal F_m=\spanop\Bigl\{B_{r_1}^\dagger\cdots B_{r_p}^\dagger\ket{0_{\rm f}}:\ p\ge0,\ 1\le r_j\le M,\ \sum_{j=1}^p r_j\le m\Bigr\},\\
 B_r^\dagger=\sum_{i=1}^M\sin(rk_i)\,c_{k_i}^\dagger d_{k_i}^\dagger .
 \end{gathered}
 \label{eq:harmonicfiltration}
\end{equation}
Let $\widehat D_{\mathcal F}$ be the self-adjoint harmonic-degree operator with eigenvalue $m$ on $\mathcal F_m\ominus\mathcal F_{m-1}$, the orthogonal complement of $\mathcal F_{m-1}$ in $\mathcal F_m$. Denote the occupied-pair projector by $\nu_i$ and put $h_{ij}^{\pm}=(\ket{10}_{ij}\pm\ket{01}_{ij})(\bra{10}_{ij}\pm\bra{01}_{ij})$ on the two pair modes $(i,j)$. Consider the positive exchange observable
\begin{equation}
 H_{\rm ex}=\frac1N\sum_i\frac{\nu_i}{\sin^2 k_i}
 +\frac1{2N}\sum_{i<j}\left[
 \frac{h^-_{ij}}{\sin^2[(k_i-k_j)/2]}+
 \frac{h^+_{ij}}{\sin^2[(k_i+k_j)/2]}\right].
 \label{eq:criticalexchange}
\end{equation}
The second denominator compares a momentum to the reflection of another at zero. On the pair occupations this auxiliary observable is the open $BC_M$ Haldane--Shastry operator $h^{+,+}/(8M)$ of Ref.~\cite{EncisoBC}, with sites $k_i/2$, both boundary parameters equal to $\tfrac12$ and the spin-reversal axis rotated to the occupation axis. Its kernels follow from the cosine and sine transforms in Eq.~\eqref{eq:criticalprepcost}. On applying $Q_x$ once, the two amplitudes for splitting a momentum pair have kernels $\sum_{a\le x}\mathsf C_{ai}\mathsf C_{aj}$ and $\sum_{b\le x}\mathsf S_{bi}\mathsf S_{bj}$. Their sum and difference are $\sin[(x+\tfrac12)(k_i\mp k_j)]/[M\sin((k_i\mp k_j)/2)]$. Away from the coincident diagonal these two sines are orthogonal when summed over cuts for $i\ne j$. Their squared norms give the denominators in Eq.~\eqref{eq:criticalexchange}, while the reflected coincidence $k_i+k_j=\pi$ and the paired diagonal add nonnegative terms in the compression of $\sum_xQ_x^2$.

Every order-$m$ derivative of Eq.~\eqref{eq:criticalprepchart} lies in $\mathcal F_m$. We show that $H_{\rm ex}$ preserves every $\mathcal F_m$ and obeys $0\le H_{\rm ex}\le\widehat D_{\mathcal F}$ on the pair space. In the sector of $p$ occupied pairs the amplitudes of products of $B_{r_j}^\dagger$ are symmetric products of sines evaluated on $p$ distinct momenta. First let each coordinate hop independently on the full reflected grid $\{z=\ee^{\pm\ii k_i}\}$. The kernel $[2N\sin^2((k-k')/2)]^{-1}$ acting on the difference of the two amplitudes has eigenvalue $r-r^2/N$ on $\sin(rk)$, $1\le r\le M$, because the sum of $|\sum_{a=0}^{r-1}\ee^{2\pi\ii a j/N}|^2$ over the $N$ grid differences is $Nr$ by orthogonality and the omitted $j=0$ contributes $r^2$. Odd reflection gives the diagonal term in Eq.~\eqref{eq:criticalexchange}.

The forbidden hops onto another occupied momentum and its reflection must now be subtracted. For sine orders $r,t$ on these two coordinates, their part at total order $d=r+t$ is $(2/N)K^{(d)}$ on symmetric coefficient arrays. To see the sign and multiplicity, write $s_r(z)=(z^r-z^{-r})/(2\ii)$ and $f(z,w)=s_r(z)s_t(w)+s_t(z)s_r(w)$. Then $2f(z,w)-f(z,z)-f(w,w)=-2[s_r(z)-s_r(w)][s_t(z)-s_t(w)]$. Dividing by $(z-w)^2$ cancels both differences, and multiplying by $-zw$ and subtracting the term reflected at $w^{-1}$ restore the two sines. The two positive-power sums have multiplicity $\#\{(i,j):0\le i<r,\ 0\le j<t,\ i+j=a-1\}$ on outgoing orders $(a,d-a)$, while mixed powers have total order at most $d-2$. This gives
\begin{equation}
 K^{(d)}_{r a}=\min(r,d-r,a,d-a)
 =\sum_{v=1}^{\lfloor d/2\rfloor}
 {\bf1}_{[v,d-v]}(r){\bf1}_{[v,d-v]}(a)\, ,
 \label{eq:criticalexchangegram}
\end{equation}
which is positive semidefinite. On the grid any outgoing sine order above $M$ reflects to a lower order, so passing to the fixed-degree quotient restricts to a principal submatrix. Because the excluded pairs subtract positive semidefinite matrices, the diagonal block on formal symmetric tensors is bounded above by $\sum_j(r_j-r_j^2/N)\le m$. Evaluation at distinct momenta maps that block onto the physical quotient $\mathcal F_m/\mathcal F_{m-1}$ and intertwines the two actions, so its eigenvalues obey the same bound even when some evaluated products are dependent. Self-adjointness of $H_{\rm ex}$ converts invariance of the nested subspaces $\mathcal F_m$ into invariance of each orthogonal layer $\mathcal F_m\ominus\mathcal F_{m-1}$, giving $[H_{\rm ex},\widehat D_{\mathcal F}]=0$ and $0\le H_{\rm ex}\le\widehat D_{\mathcal F}$.

The harmonic degree is bounded above by $s_N=\lfloor(M+1)^2/4\rfloor$, and the physical jets are consecutively independent through the same order for every even $N\ge4$, eliminating any clipping loss. For the upper ceiling, factor $\prod_{i\in S}\sin k_i$ out of every $p$-pair amplitude on $S\subset\{1,\dots,M\}$ and write $x_i=\cos k_i$. Since $\sin(rk)/\sin k$ is a polynomial of degree $r-1$ in $\cos k$, the remaining symmetric functions are polynomials in $x_S$. The minors of the invertible $M$-node Vandermonde matrix $(x_i^a)_{0\le a<M}$ span all antisymmetric functions on $p$-subsets; dividing each minor by the nonzero Vandermonde determinant on $S$ produces a Schur polynomial of degree at most $p(M-p)$. Restoring the $p$ sine factors puts every $p$-pair state in $\mathcal F_{p(M+1-p)}$, and maximizing over $0\le p\le M$ gives $\widehat D_{\mathcal F}\le s_N$. Conversely, in the pairing matrix $A=\mathsf C\operatorname{diag}(z_k)\mathsf S^{\mathsf T}$ of Appendix~\ref{app:criticalpreparation}, take the cosine rows $\mathsf a_i=i-1$ ($1\le i\le p$) and distinct sine columns $p\le\mathsf b_1<\cdots<\mathsf b_p\le M$. For every $0\le a<b\le M$ the lowest nonzero Taylor order of $A_{ab}$ is $b-a$, with coefficient $\pm2^{(\mathbf1_{a=0}+\mathbf1_{b=M})/2}\mu_{b-a}$ at every fixed $\Lambda\ge0$, since the doubled endpoint harmonics combine with the endpoint normalizations of $\mathsf C$ and $\mathsf S$ while positive-order propagator terms stay at lower harmonic order. After reversing its rows, the Catalan minor $\det[\mu_{\mathsf b_j-\mathsf a_i}]$ is strictly positive by the moment argument in Appendix~\ref{app:criticalpreparation}. The row and column multipliers thus leave the determinant nonzero. For each $1\le p\le\lfloor(M+1)/2\rfloor$, the attainable orders $\sum_i(\mathsf b_i-\mathsf a_i)$ fill the integer interval $[p^2,p(M+1-p)]$, and consecutive intervals touch or overlap because $(p+1)^2\le p(M+1-p)+1$ for $2p\le M-1$. Thus the physical jets are consecutively independent through order $s_N$. Since the span of the first $m+1$ jets lies in $\mathcal F_m$ for every $0\le m\le s_N$ and $\widehat D_{\mathcal F}\le s_N$ everywhere,
\begin{equation}
 \Pr(n>m)\ge\Pr(\widehat D_{\mathcal F}>m)\ge\Pr(H_{\rm ex}>m)\qquad(m\ge0),
 \qquad \cC^{\rm cov}\ge\langle\widehat D_{\mathcal F}\rangle\ge\langle H_{\rm ex}\rangle
 \label{eq:unclippedex}
\end{equation}
for every even $N\ge4$, where the second inequality sums the first over integers $m\ge0$ using $\sum_{m\ge0}\mathbf1_{x>m}\ge x$ for all $x\ge0$.

For a product of pair spinors $(u_j,v_j)$ the expectation of $h_{ij}^\pm$ is $|u_iv_j\pm u_jv_i|^2$. At critical preparation the $k\downarrow0$ spinors share a common relative phase with $|u|=|v|=1/\sqrt2$, because the limiting propagator is diagonal. The plus numerator is $1+O_\Lambda(k_i+k_j+|\delta_i|/k_i+|\delta_i|/k_j)$ for momenta between $\max(\pi/N,|\delta_i|)$ and a small fixed cutoff. Grouping the pairs by $i+j-1$, the sum of $(i+j-1)^{-2}$ over this triangle is $\tfrac12\ln\ell_i+O(1)$. The linear momentum errors remove one inverse power, and summing the detuning error in $j$ first leaves a bounded remainder since $\sum_{j\ge1}(i+j-1)^{-2}=O(1/i)$. Positivity of the remaining terms gives $\langle H_{\rm ex}\rangle\ge N\ln\ell_i/(4\pi^2)-O_\Lambda(N)$, proving the lower mean bound in Eq.~\eqref{eq:criticalprepspread}.

Fluctuations of $H_{\rm ex}$ are small enough to transfer this lower bound, up to any fixed $\epsilon>0$, to single depth measurements with probability tending to one. Write $H_{\rm ex}=\sum_X h_X$ in one- and two-mode terms. Disjoint centred terms have zero covariance in the product state, so Cauchy--Schwarz bounds $\Var[H_{\rm ex}]$ by $\sum_i(\sum_{X\ni i}\|h_X\ket{\psi}\|)^2$. The reflected and diagonal row sums are at most $CN[i^{-1}+(M+1-i)^{-1}]$. For the difference term write $\mathbf b_i$ for the mode Bloch vector; since $h_{ij}^-$ annihilates identical spinors with $\|h_{ij}^-\ket{\psi}\|=|\mathbf b_i-\mathbf b_j|/\sqrt2$, its row sum is at most $CN\sum_{j\ne i}|\mathbf b_i-\mathbf b_j|/(i-j)^2$. The ground-state mixing angle has momentum derivative bounded by $C[1+|\delta_i|/(|\delta_i|+k)^2]$ and finite-time transport has bounded momentum derivative, so the total variation $\sum_r|\mathbf b_{r+1}-\mathbf b_r|$ is $O_\Lambda(1)$ uniformly in small detuning. Telescoping the differences bounds the row by a convolution of the successive variations with $CN/(1+|i-j|)$, up to a one-site shift, and Young's convolution inequality against that square-summable kernel gives $\Var[H_{\rm ex}]=O_\Lambda(N^2)$. By Eq.~\eqref{eq:unclippedex} and Chebyshev's inequality, for every fixed $\epsilon>0$ along growing even rings with $\delta_i\to0$, $\Pr\bigl(n<(1/(4\pi^2)-\epsilon)N\ln\ell_i\bigr)\le\Pr\bigl(H_{\rm ex}<(1/(4\pi^2)-\epsilon)N\ln\ell_i\bigr)=O_{\Lambda,\epsilon}((\ln\ell_i)^{-2})\to0$.

On the ordered side $1/2<r=g_i\le1$, the holomorphic endpoint family $\ket{F(g)}$ on the unit disk from Appendix~\ref{app:criticalpreparation} gives the matching upper bound for both the mean and the upper tail. For $1/2<r<1$, subharmonicity of $\ln\|\ket{\widetilde F}\|$ with $\|\ket{F(r)}\|=1$ gives
\begin{equation}
 \mathbb E_r[r^{-2n}]\le\ee^{2\mathcal P_r[u_{\rm e}]},\qquad
 \left.\cC^{\rm cov}\right|_{g_i=r}\le\frac{\mathcal P_r[u_{\rm e}]}{-\ln r},
 \label{eq:orderedpoisson}
\end{equation}
where $\mathcal P_r[u_{\rm e}]$ is the normalized Poisson average of $u_{\rm e}(\varphi)$ at angle zero. Putting $h=-\ln r$, the scaled kernel $\sinh h/[h(\cosh h-\cos\varphi)]$ is at most $[1+O((1-r)^2)]/(1-\cos\varphi)$. For modes with $k\ge1-r$ this gives the static sum $(2\pi)^{-1}\sum_{k\ge1-r}\cot(k/2)+O(N)=N\ln\ell_i/(2\pi^2)+O(N)$. For modes with $k<1-r$ the kernel is bounded by $C/(1-r)^2$, while the substitution $v=\tan(\varphi/2)/\tan(k/2)$ of Eq.~\eqref{eq:criticalboundarymode} bounds the unweighted integral of the static mode log-norm $u_k(\varphi)=\ln\|\ket{\eta_k(\ee^{\ii\varphi})}\|$ by $\int_{-\pi}^\pi u_k(\varphi)\,\dd\varphi\le4\tan(k/2)\int_0^\infty-\tfrac14\ln[1-\min(v^2,v^{-2})]\,\dd v=2\tan(k/2)=O(k)$, whose sum over $k<1-r$ contributes $O(N)$. In absolute value, the transport correction to the even part $u_{\rm e}$ of the log-norm, bounded in Appendix~\ref{app:criticalpreparation} after its linear term cancels between $\varphi$ and $-\varphi$, sums to $O_\Lambda(N)$ against $(1-\cos\varphi)^{-1}$ and therefore contributes $O_\Lambda(N)$ here as well. Thus $\mathcal P_r[u_{\rm e}]/(-\ln r)\le N\ln\ell_i/(2\pi^2)+O_\Lambda(N)$, extending to $r=1$ by Eq.~\eqref{eq:criticalboundaryupper} and proving the upper bound in Eq.~\eqref{eq:criticalprepspread}.

To concentrate the upper tail on the ordered side ($1/2<r\le1$ with $\ell_i\to\infty$), evaluate Eq.~\eqref{eq:orderedpoisson} first at $r'=r-(N\sqrt{\ln\ell_i})^{-1}$. Because $\ell_i(r')\le\ell_i(r)$, Markov's inequality, $\Pr(X\ge a)\le\mathbb E[X]/a$ for $X\ge0$, applied to the exponential $(r')^{-2n}$ with $-\ln r'\ge(N\sqrt{\ln\ell_i})^{-1}$ gives
\begin{equation}
 \Pr_{r'}\!\left(n>\Bigl(\frac1{2\pi^2}+\epsilon\Bigr)N\ln\ell_i\right)
 \le\exp\bigl[-2\epsilon\sqrt{\ln\ell_i}+O_\Lambda\bigl((\ln\ell_i)^{-1/2}\bigr)\bigr]\longrightarrow0
 \label{eq:orderedupperprob}
\end{equation}
for every fixed $\epsilon>0$. Differentiating $\ket{F(s)}=U(0,s)\ket{\eta(s)}$ along the real preparation segment $[r',r]$ shows that the propagator derivative $-\ii\tau_Q H(s)\ket{\eta(s)}$ is parallel to the instantaneous eigenstate $\ket{\eta(s)}$, so the Fubini--Study speed of the endpoint ray is independent of $\Lambda$ and equals the square root of the ground-state fidelity susceptibility $\sum_{k>0}\sin^2k/\{4[(s-\cos k)^2+\sin^2k]^2\}\le\sum_{k>0}(4\sin^2k)^{-1}=N^2/16$ (cf.\ the critical value $N(N-1)/32$ in Sec.~\ref{subsec:isingcov}). The Fubini--Study angle between the rays $\ket{F(r')}$ and $\ket{F(r)}$, and hence the total variation distance between their depth distributions in the fixed readout basis, is at most $(N/4)(r-r')=(4\sqrt{\ln\ell_i})^{-1}\to0$. Transferring Eq.~\eqref{eq:orderedupperprob} back to $r$ proves the upper estimate on the ordered side.
\end{proof}

\paragraph{The paramagnetic side of the critical window.}
For $g_i=1+\delta_i>1$ near one, put $k_1=\pi/N$, the smallest positive momentum, and $d_i=\delta_i+k_1$, and use $\mathcal G_N$ of Appendix~\ref{app:modesums}, the union of the unit disk and the disk centred at $g_i$ through $\ee^{\pm\ii k_1}$. The endpoint family is holomorphic there. Let $q=|\Phi^{-1}(g_i)|$ for the map $\Phi$ from the disk onto $\mathcal G_N$ with $\Phi(0)=0$, as in Eq.~\eqref{eq:neck}, and let $\mathcal P_{g_i}[u]$ be the harmonic-measure average of $u=\ln\|\ket{F}\|$ with pole at $g_i$. In the disk coordinate each site amplitude vanishes to at least its site index at the origin. Dividing out those powers and applying subharmonicity to the log norm, as in Eq.~\eqref{eq:orderedpoisson}, gives
\begin{equation}
 \ln\mathbb E_{g_i}[q^{-2n}]\le 2\mathcal P_{g_i}[u],\qquad
 \cC^{\rm cov}\le \mathcal P_{g_i}[u]/\ln(1/q) .
 \label{eq:criticalneckmoment}
\end{equation}
These Poisson averages can be taken by radial limits. The degeneracies give integrable logarithmic singularities in the log norm, including at the joins where the change of coordinates is a power map.

For the sector map of Appendix~\ref{app:modesums}, whose exponent is $\pi/\varkappa$, put $Z_i=\exp[\ii(\pi-\pi\upsilon/\varkappa)]$. The readout maps to $\ee^{\ii\pi k_1/\varkappa}$, and the upper half-plane Green function gives
\begin{equation}
 \ln\frac1q=\ln\frac{\cos[\pi(\upsilon-k_1)/(2\varkappa)]}{\cos[\pi(\upsilon+k_1)/(2\varkappa)]}
 \asymp k_1\upsilon\asymp\frac{k_1^2}{d_i}.
 \label{eq:criticalneckgreen}
\end{equation}
The estimate is uniform as the angle of $Z_i$ tends to $\pi$. On the unit-circle part of the boundary with $|\varphi|\ge2k_1$ the image and the harmonic measure obey
\begin{equation}
 s(\varphi)=\left(\frac{\sin[(\varphi-k_1)/2]}{\sin[(\varphi+k_1)/2]}\right)^{\pi/\varkappa},\qquad
 \frac{\dd\omega_{g_i}(\ee^{\ii\varphi})}{\ln(1/q)}
 =\frac{1+O(k_1/|\varphi|)}{2\pi(1-\cos\varphi)}\,\dd\varphi .
 \label{eq:criticalneckpoisson}
\end{equation}
The second relation follows by differentiating $s$ and using the Poisson density $(\Imm Z_i)/(\pi|s-Z_i|^2)$ on the real line. The factor $\Imm Z_i$ cancels against the same factor in $\ln(1/q)$, and $Z_i$ stays a fixed distance from the positive real axis. In fact $s=1+O(k_1/|\varphi|)$ and $s'=(\pi k_1/\varkappa)[1+O(k_1/|\varphi|)]/(1-\cos\varphi)$. Real-axis symmetry makes the harmonic-measure density even in $\varphi$ on this arc.

The leading density in Eq.~\eqref{eq:criticalneckpoisson} is the critical density of Eq.~\eqref{eq:criticalboundarymean}. For a mode $k$, the relative error costs at most $Ck_1k^{-2}[1+\ln(k/k_1)]$. For $2k_1\le|\varphi|\le k/2$ this follows from the static log norm $O(\varphi^2/k^2)$ in Eq.~\eqref{eq:criticalboundarymode} and the integral of $1/|\varphi|$. For larger $|\varphi|$ the relative error is bounded by $Ck_1/k$ and the complete weighted mode integral is $O(1/k)$. Summing over $k_j=(2j-1)k_1$ gives $O(N)$. The finite-rate contribution is $O_\Lambda(N)$ by the even part of the transport estimate in Appendix~\ref{app:criticalpreparation}.

The added arc and the parts of the unit circle with $k_1\le|\varphi|\le2k_1$ have $|g-1|=O(d_i)$. Modes with $k$ larger than a fixed multiple of $d_i$ contribute a total static log norm $O(Nd_i)$ there by summing $O(d_i^2/k^2)$. For the $O(Nd_i)$ remaining modes, the angle formula bounds the static log norm by a constant per mode plus logarithms of $d_i$ divided by the distances to their roots whenever those distances are smaller than $d_i$. Apart from the nearest root, spacing gives distances at least $cj/N$ in increasing order, so their logarithms sum to $O(Nd_i)$. For the nearest root on the added arc, every root other than the joins has distance at least $ck_1^2/d_i$. Subtracting the two squared distances from the cap centre gives $2g_i(\cos k_1-\cos k)$, while the sum of the distances is at most $C(d_i+k)$. Their difference is therefore bounded below by $ck^2/(d_i+k)\ge c'k_1^2/d_i$ for $k\ge3k_1$. On the short parts of the unit circle the other roots have distance at least $ck_1$. The nearest-root logarithm thus costs at most $O(1+\ln(d_i/k_1))$ away from the joins. Near a join, at distance $d_{\rm j}\ll k_1$, the sector map, or its reciprocal coordinate, bounds the harmonic density by $Ck_1^{-1}(d_{\rm j}/k_1)^{\pi/\varkappa-1}$ in arclength. The extra logarithm $\ln(k_1/d_{\rm j})$ has bounded integral there. The transport log norm on these short pieces is $O_\Lambda(N|\Imm g|)=O_\Lambda(Nd_i)$ by vertical continuation from the real axis. Consequently the total cost of the short pieces after division by $\ln(1/q)$ is $O_\Lambda(Nd_i^2/k_1^2)$.

The two boundary parts give $\mathcal P_{g_i}[u]/\ln(1/q)\le\mathcal B_N+O_\Lambda(N+N^3\delta_i^2)$, with $\mathcal B_N$ the static critical sum in Eq.~\eqref{eq:criticalboundaryupper}. Replacing $\ln N$ by $\ln\ell_i$ costs at most $N\max(0,\ln(N\delta_i))=O(N+N^3\delta_i^2)$. If $\delta_i=o(\sqrt{\ln N}/N)$, this error is $o(N\ln\ell_i)$ and $N\ln(1/q)\ln\ell_i\to\infty$. Applying Markov's inequality to the exponential moment in Eq.~\eqref{eq:criticalneckmoment} proves the upper-tail statement of Proposition~\ref{prop:criticalpreparation}. For $\delta_i=O(\sqrt{\ln N}/N)$ the same bounds still place the mean, and single depth measurements with probability tending to one, on the scale $N\ln N$.

\paragraph{Collective origin across momentum scales.}
To prove Eq.~\eqref{eq:momentumsplit} at $g_i=1$, $g_f=0$ and fixed $\Lambda\ge0$, write $q_k=\tan(k/2)$ and split the positive modes at $q_N=1/\ln N$. On the hard block ($q_k>q_N$), the boundary estimate of Appendix~\ref{app:criticalpreparation} gives $\cC_{>q_N}\le(2\pi)^{-1}\sum_{q_k>q_N}q_k^{-1}+O_\Lambda(N)=O_\Lambda(N(1+\ln\ln N))$, because the transport errors sum absolutely over all modes to $O_\Lambda(N)$. On the soft block ($q_k\le q_N$), set $x=(1-g)/(1+g)$ so that every mode degeneracy lies on the slit $\ii[-q_N,q_N]$, and map $\CC\cup\{\infty\}\setminus\ii[-q_N,q_N]$ conformally onto the unit disk by
\begin{equation}
 w=\frac{\sqrt{x^2+q_N^2}-x}{q_N},\qquad
 x=\frac{q_N(1-w^2)}{2w},\qquad
 w_0=\frac{q_N}{1+\sqrt{1+q_N^2}},
 \label{eq:softslitmap}
\end{equation}
where $w=1$ is the preparation $g=1$, $w=w_0$ is the readout $g=0$ (preserving all derivative subspaces), $w=-w_0$ is $g=\infty$, and $w=\ee^{\ii\theta}$ on the unit circle corresponds to $g=\ee^{\ii\varphi(\theta)}$ with $\tan(\varphi(\theta)/2)=q_N\sin\theta$. For each static soft mode, folding $\theta$ with $\pi-\theta$ and substituting $v=(q_N/q_k)\sin\theta$ turns the boundary normal derivative at $w=1$ into
\begin{equation}
 \frac{1}{2\pi}\int_{-\pi}^{\pi}\frac{u_k(\varphi(\theta))}{1-\cos\theta}\,\dd\theta
 =\frac{2q_N}{\pi q_k}\int_0^{q_N/q_k}\frac{-\tfrac14\ln[1-\min(v^2,v^{-2})]}{v^2\sqrt{1-(q_kv/q_N)^2}}\,\dd v
 =\frac{q_N}{\pi q_k}+O(1)
 \label{eq:softmodeintegral}
\end{equation}
uniformly for $0<q_k\le q_N$, since $\int_0^\infty-\tfrac14\ln[1-\min(v^2,v^{-2})]v^{-2}\,\dd v=\tfrac12$ and the square-root endpoint stays uniformly integrable near $v=1$. Because $|\varphi(\theta)|\le2q_N|\sin\theta|$, substituting $\varphi(\theta)$ into the bound of Appendix~\ref{app:criticalpreparation} on the transport correction to the even part of the log-norm on the unit circle (split at $|\varphi|=k/8$) contributes $O_\Lambda(q_N[1+\ln(q_N/q_k)])$ per soft mode, summing over the $O(Nq_N)$ soft modes to $O_\Lambda(Nq_N^2)$.

At finite $\Lambda>0$, excise the small disk $|w+w_0|\le w_0^{3/2}$ around the essential singularity $g=\infty$ at $w=-w_0$. On its boundary $|x+1|\asymp\sqrt{w_0}$ and $|g|=O(w_0^{-1/2})$, so $\ln\|U_k(0,g)\|\le C_\Lambda(|g|+|g|^2)=O_\Lambda(q_N^{-1})$ per mode and the $O(Nq_N)$ soft modes have total log-norm at most $C_\Lambda N$ on the excised circle, while the outer-circle boundary log-norm is bounded below by $-c_\Lambda Nq_N$. Let $G_{\mathbb D}(w,v)=\ln|(1-\bar v w)/(w-v)|$ be the unit-disk Green function and $\omega(w)$ the harmonic measure of the excised circle. Then $\omega(w)\le G_{\mathbb D}(w,-w_0)/m_{\rm hole}$ with $m_{\rm hole}=\min_{|v+w_0|=w_0^{3/2}}G_{\mathbb D}(v,-w_0)$, whose inward derivative at $w=1$ is $O(1/\ln(1/w_0))$, and the punctured-domain Green function satisfies $G_{\rm punc}(w,w_0)\ge G_{\mathbb D}(w,w_0)-\omega(w)M_{\rm hole}$, where $M_{\rm hole}=\max_{|v+w_0|=w_0^{3/2}}G_{\mathbb D}(v,w_0)$. Since $M_{\rm hole}/m_{\rm hole}=[\ln(1/(2w_0))+O(1)]/[\tfrac32\ln(1/w_0)+O(1)]\to2/3$, the inward normal derivative of $G_{\rm punc}(\cdot,w_0)$ at $w=1$ stays bounded below by $1/3-o(1)$. Applying subharmonicity to $\tfrac12\ln\sum_j\ee^{2jG_{\rm punc}(w,w_0)}\|(P_j-P_{j-1})\ket{F_{\le q_N}(w)}\|^2$, majorizing it by the outer-circle Poisson extension plus $C'_\Lambda N\omega(w)$, dividing by $G_{\rm punc}(r,w_0)$ along $r\uparrow1$, and summing Eq.~\eqref{eq:softmodeintegral} over $q_k\le q_N=1/\ln N$ gives $\cC_{\le q_N}\le C''_\Lambda(Nq_N\ln N+N)=O_\Lambda(N)$. Together with $\cC^{\rm cov}\ge N\ln N/(4\pi^2)-O_\Lambda(N)$ from Proposition~\ref{prop:criticalpreparation}, this proves Eq.~\eqref{eq:momentumsplit}.

\paragraph{Optimality of two-mode exchange and sudden finite-size offsets.}
Keep the direct and reflected exchanges of Eq.~\eqref{eq:criticalexchange} with any even nonnegative coupling $w_d=w(2\pi d/N)$ on the full antiperiodic momentum differences, defining $H_w=2\sum_j w(2k_j)\nu_j+\sum_{i<j}[w(k_i-k_j)h^-_{ij}+w(k_i+k_j)h^+_{ij}]$. On the one-pair sector, $H_w$ has eigenvalues $\lambda_m=\sum_{d=1}^{N-1}w_d[1-\cos(2\pi m d/N)]$. Suppose $H_w\le\widehat D_{\mathcal F}+c_wN I$ for a fixed constant $c_w\ge0$. Testing on the normalized product state with pair amplitude $\zeta\sin(mk_j)$ ($1\le m\le M$, $\zeta>0$), whose $p$-pair component lies in $\mathcal F_{mp}$ and whose norm sum obeys $S_m=\sum_{j=1}^M\sin^2(mk_j)\ge N/4$, bounds $\langle\widehat D_{\mathcal F}\rangle\le m\zeta^2S_m$ while positivity of $w_d$ bounds $\langle H_w\rangle\ge\zeta^2(1+\zeta^2)^{-2}S_m\lambda_m$. Setting $\zeta^2=m^{-1/2}$ forces $\lambda_m\le m_*+O_{c_w}(\sqrt{m_*}+1)$, where $m_*=\min(m,N-m)$. Extending the mode Bloch vectors $\mathbf b_k$ to negative momenta by $\mathbf b_{-k}=(-b_{k,x},-b_{k,y},b_{k,z})$ gives the exact identity
\begin{equation}
 \langle H_w\rangle=\frac18\sum_{m=0}^{N-1}\lambda_m|\widehat{\mathbf b}_m|^2
 +2\sum_{k>0}w(2k)\,p_k^2
 \le\frac{N}{4\pi^2}\ln N+O_{\Lambda,c_w}(N)
 \label{eq:exchangeoptimal}
\end{equation}
at $g_i=1$, where $\widehat{\mathbf b}_m$ is the unitary discrete Fourier transform on all $N$ momenta. The second term is at most $2\sum_{k>0}w(2k)=\lambda_M=O_{c_w}(N)$ because $2k$ visits each odd difference once. Because conjugation of Eq.~\eqref{eq:TFIMmode} by $\sigma^z$ maps $k$ to $2\pi-k$, the extended profile $\mathbf b(k)$ is smooth across $k=\pi$ at every fixed $\Lambda\ge0$ and has a single equatorial jump $\mathbf J=\mathbf b(0^+)-\mathbf b(0^-)$ of length $|\mathbf J|=2$ at $k=0$. Double summation by parts therefore gives $|\widehat{\mathbf b}_m|^2=|\mathbf J|^2/[4N\sin^2(\pi m/N)]+O_\Lambda(N/m_*^3)$ for $1\le m<N$, and summing against $\lambda_m/8$ proves the inequality in Eq.~\eqref{eq:exchangeoptimal}.

Finally, in the sudden limit $\Lambda=0$ at $g_i=1$, subtracting $x^{-1}$ from $\cot x$ in $\mathcal B_N=(2\pi)^{-1}\sum_{k>0}\cot(k/2)$ and evaluating the exact finite sum of Eq.~\eqref{eq:criticalexchange} with $u_k=\cos[(\pi-k)/4]$, $v_k=\sin[(\pi-k)/4]$ (where the difference and reflected ratios simplify to $\tfrac14\sec^2[(k_i-k_j)/4]$ and $\tfrac14\csc^2[(k_i+k_j)/4]$) give the exact asymptotics
\begin{equation}
 \begin{aligned}
 \frac{\mathcal B_N}{N}&=\frac{1}{2\pi^2}\Bigl[\ln N+\gamma_{\rm E}+\ln\frac4\pi\Bigr]+O(N^{-2}),\\
 \frac{\langle H_{\rm ex}\rangle}{N}&=\frac{1}{4\pi^2}\Bigl[\ln N+\gamma_{\rm E}+1+\ln\frac2\pi+\frac{\pi^2}{8}\Bigr]+O\!\left(\frac{\ln N}{N}\right),
 \end{aligned}
 \label{eq:suddenoffsets}
\end{equation}
with $\gamma_{\rm E}$ Euler's constant. The two extensive offsets account for the vertical separation of the comparison curves on the ring sizes of Fig.~\ref{fig:depthdata}a.
\subsection{Extensive harmonic degree and depth beyond the minority volume}\label{app:gappeddepth}
This subsection proves Proposition~\ref{prop:gappedexcess}, showing first why the harmonic degree $\widehat D_{\mathcal F}$ of Appendix~\ref{app:criticalexchange} stays of order $N$ for every fixed paramagnetic preparation $g_i>1$, and then how the five-spin cancellation~\eqref{eq:fivespinstate} proves an extensive excess above $N/2$ on the full ring.

\begin{proof}[Proof of Proposition~\ref{prop:gappedexcess}]
\emph{Part (a).} We first prove that in the infinite-field sudden limit ($g_i\to\infty$, $\Lambda=0$), $\widehat D_{\mathcal F}$ has the minority-volume distribution. Use the bond kink fermions $f_j$ of Sec.~\ref{subsec:longparity}, ordered around the ring so that an even set of kinks $x_1<\cdots<x_{2p}$ labels an even spin-flip cat state with positive sign. For $1\le a<b\le N$ define the skew pairing kernel
\begin{equation}
 A_{ab}(z)=\frac{z^{b-a}+z^{N-b+a}}{1+z^N},
 \label{eq:pfaffianvolume}
\end{equation}
and consider the generating state $\ket{\Psi(z)}=(1+z^N)\exp\bigl(\sum_{a<b}A_{ab}(z)f_a^\dagger f_b^\dagger\bigr)\ket{0_{\rm f}}$. The coefficient of the kink set $x_1<\cdots<x_{2p}$ in $\ket{\Psi(z)}$ is $z^\ell+z^{N-\ell}$, where $\ell=\sum_{r=1}^p(x_{2r}-x_{2r-1})$ is the spin volume of one of its two complementary orientations. Indeed, setting $y_j=z^{x_j}$ and $\zeta=z^N$, the unnormalized upper-triangular Pfaffian matrix has entries $y_j/y_i+\zeta y_i/y_j$. Eliminating the first two rows and columns with $s=y_2/y_1$ leaves on the remaining $2p-2$ indices the same kernel with $\zeta$ replaced by $\zeta/s^2$ and an overall factor $(1+\zeta)/(1+\zeta/s^2)$, so induction on $p$ gives $(1+\zeta)^{p-1}(z^\ell+\zeta z^{-\ell})$ for the unnormalized Pfaffian, confirming the coefficient $z^\ell+z^{N-\ell}$ (and $1+z^N$ at $p=0$). For each $1\le r\le M$, the coefficient of $z^r$ in $\sum_{a<b}A_{ab}(z)f_a^\dagger f_b^\dagger$ is the translation-invariant sum of antiperiodic pairs of kinks at separation $r$, whose Fourier transform is proportional to the sine-mode pair creator $B_r^\dagger$ of Eq.~\eqref{eq:harmonicfiltration} in the common pair phase (with a factor of two at $r=M$ from double counting). Consequently, for every $0\le\ell\le M$, $[z^\ell]\ket{\Psi(z)}$ lies in $\mathcal F_\ell$ and equals a nonzero scalar multiple of the projection of the uniform infinite-field state onto minority volume $\ell$. Conversely, any product of $B_{r_j}^\dagger$ with $\sum r_j<\ell$ creates only kink configurations obtained by combining reversed arcs of total length strictly below $\ell$, which all have minority volume strictly below $\ell$. Therefore $[z^\ell]\ket{\Psi(z)}\in\mathcal F_\ell\ominus\mathcal F_{\ell-1}$, proving exact distributional equality of $\widehat D_{\mathcal F}$ and $\cN$ on the physical state of the infinite-field sudden limit, including after resolving by the pair-number operator $\hat p=\sum_{k>0}c_k^\dagger c_k$ at $p\ge1$,
\begin{equation}
 \begin{aligned}
 \Pr_{\infty,0}(\widehat D_{\mathcal F}=\ell,\ \hat p=p)
 =\Pr_{\infty,0}(\cN=\ell,\ \hat p=p)
 =\frac{2^{1-N}}{1+\mathbf1_{\ell=M}}\frac{N}{p}\binom{\ell-1}{p-1}\binom{N-\ell-1}{p-1},
 \end{aligned}
 \label{eq:pfaffianweight}
\end{equation}
for $1\le\ell\le M$, where the binomial factors count alternating positive run lengths and $N/p$ places the runs on the ring.

For any fixed finite $g_i>1$ and $\Lambda\ge0$, write the evolved state $\ket{\psi}$ by rotating the infinite-field state $\ket{\psi_\infty}$ to the initial ground state $\ket{\eta(g_i)}$ and then applying the ramp propagator $U(t_f,t_i)$ in the zero-field basis. By Eq.~\eqref{eq:pfaffianweight}, $\widehat D_{\mathcal F}\le M$ on $\ket{\psi_\infty}$, so $\|\ee^{\mu\widehat D_{\mathcal F}}\ket{\psi_\infty}\|\le\ee^{\mu N/2}$ for every $\mu>0$. In the zero-field pair basis, the relative mixing angle between $g=\infty$ and $g_i>1$ has the convergent sine expansion $\arg(1-\ee^{-\ii k}/g_i)=\sum_{r=1}^\infty r^{-1}g_i^{-r}\sin(rk)$, giving $\ket{\eta(g_i)}=\exp(K)\ket{\psi_\infty}$ with skew-Hermitian generator $K=\tfrac12\sum_{r=1}^\infty r^{-1}g_i^{-r}(B_r^\dagger-B_r)$. The cosine number operator $N_r=\sum_{k>0}\cos(rk)\,c_k^\dagger c_k$ obeys $[N_r,B_s^\dagger]=\tfrac12(B_{s+r}^\dagger+B_{s-r}^\dagger)$ (with harmonics above $M$ aliasing to lower order), so $N_r\mathcal F_d\subseteq\mathcal F_{d+r}$. Commuting $B_r$ past $B_{s_1}^\dagger$ drops the remaining product degree by $s_1$ and inserts scalars plus $N_{|r-s_1|}$ and $N_{r+s_1}$, raising degree by at most $r$, so by induction $B_r\mathcal F_d\subseteq\mathcal F_{d+r}$ alongside $B_r^\dagger\mathcal F_d\subseteq\mathcal F_{d+r}$. Every single-harmonic operator $A_r$ built from $B_r^\dagger,B_r,N_r$ therefore connects orthogonal harmonic layers only at separation $|d'-d|\le r$. Decomposing $A_r=\sum_{|j|\le r}A_r^{(j)}$ into grade diagonals (with $\|A_r^{(j)}\|\le\|A_r\|$) gives $\|\ee^{\mu\widehat D_{\mathcal F}}A_r\ee^{-\mu\widehat D_{\mathcal F}}-A_r\|\le2r(\ee^{\mu r}-1)\|A_r\|$. Since $\|B_r^\dagger-B_r\|\le M$, choosing $0<\mu<\ln g_i$ makes $\|\ee^{\mu\widehat D_{\mathcal F}}K\ee^{-\mu\widehat D_{\mathcal F}}-K\|\le C_1(g_i,\mu)N$. Differentiating $\|\ee^{\mu\widehat D_{\mathcal F}}\ee^{sK}\ket{\psi_\infty}\|^2$ in $s\in[0,1]$ removes the skew-Hermitian part $K$ and gives $\|\ee^{\mu\widehat D_{\mathcal F}}\ket{\eta(g_i)}\|\le\ee^{(C_1+\mu/2)N}$ by Gr\"onwall's inequality. In the zero-field basis, the ramp Hamiltonian contains only harmonics $r=0$ and $r=1$ of norm $O(g_i N)$ over duration $\Lambda g_i/J$, so the same Gr\"onwall argument gives
\begin{equation}
 \|\ee^{\mu\widehat D_{\mathcal F}}\ket{\psi}\|\le\exp(C_{g_i,\Lambda,\mu}N),
 \qquad \Pr(\widehat D_{\mathcal F}\ge m)\le\exp(2C_{g_i,\Lambda,\mu}N-2\mu m),
 \label{eq:harmonicexptail}
\end{equation}
and hence $\langle\widehat D_{\mathcal F}\rangle\le(C_{g_i,\Lambda,\mu}/\mu)N=O_{g_i,\Lambda}(N)$. Conversely, every pair creator in Eq.~\eqref{eq:harmonicfiltration} contributes at least one unit of harmonic degree, so $\langle\widehat D_{\mathcal F}\rangle\ge n_{\rm ex}$. At $k=0$ the mode Hamiltonian is diagonal throughout the ramp and its ground state changes occupation between $g_i>1$ and zero. Hence $p_k\to1$ as $k\downarrow0$ at any fixed finite $\Lambda$, giving a positive pair density and the matching extensive lower bound.

\emph{Part (b).} Partition the ring into $\lfloor N/5\rfloor$ disjoint segments of five consecutive sites, leaving at most four unused spins. Complete the pair $\ket{v_+},\ket{v_-}$ of Eq.~\eqref{eq:fivespinstate} to an orthonormal segment basis of definite $\sigma^z$ magnetization, and measure these commuting segment bases together with $\sigma^z$ on the unused sites. In a measurement outcome, let $d_+$ and $d_-$ count spins opposite the all-up and all-down vacua, respectively (sharp in this basis), and let $b_\pm$ count segments measured along $\ket{v_\pm}$. Define the enhanced observable
\begin{equation}
 \cN_5=\min\bigl(d_++(1+\mathbf1_{\Lambda=0})b_+,\ d_-+(1+\mathbf1_{\Lambda=0})b_-\bigr),
 \qquad \Pr(n\ge m)\ge\Pr(\cN_5\ge m)
 \label{eq:fivespinbound}
\end{equation}
for all integers $m\ge0$ and all sufficiently large even $N$.

To prove the comparison of tail probabilities in Eq.~\eqref{eq:fivespinbound}, attach a real marker $x_a$ to the transverse fields on the two exterior spins of each segment $a$ measured along $\ket{v_+}$ in a fixed outcome (so there are $b_+$ markers), replacing the transverse field by $g\sum_{j\notin\text{ext}}(-\sigma^x_j)+g\sum_{a=1}^{b_+}x_a(-\sigma^x_{e_{a,1}}-\sigma^x_{e_{a,2}})$. Let $P(g;\{x_a\})$ be the Riesz projector onto the two-dimensional eigenspace issuing analytically from the zero-field ground doublet $\spanop\{\ket{{\Uparrow}},\ket{{\Downarrow}}\}$, and evolve $P(g;\{x_a\})\ket{\eta_{(0)}}$ linearly from $g$ to $0$ over duration $\tau_Q g$ with the same marked fields, where $\ket{\eta_{(0)}}=(\ket{{\Uparrow}}+\ket{{\Downarrow}})/\sqrt2$ is the zero-field cat state. At $x_a=1$ this agrees with the endpoint family up to a nonvanishing analytic scalar, preserving all jet spans. By linearity, consider the $\ket{{\Uparrow}}$ branch first and expand its overlap with the fixed outcome as a power series in $g$ and $\{x_a\}$. In any monomial $g^r\prod_a x_a^{k_a}$, every exterior site of a $v_+$-segment begins up ($0$) and is measured up ($0$), so each exponent $k_a$ is even ($k_a=0$ or $k_a\ge2$). Every segment with $k_a\ge2$ contributes at least $2\ge1+\mathbf1_{\Lambda=0}$ factors of $g$ from flips on its exterior sites, which are disjoint from the $d_+$ reversed spins of the outcome. For the segments with $k_a=0$, set $x_a=0$ before extracting the remaining powers. Their exterior spins experience zero transverse field and stay frozen in orientation $0$, isolating each three-site interior on the invariant pinned sector where $\ket{{\Uparrow}}$ is the unique, gapped zero-field ground state. Consequently both the Riesz projector and the marked time evolution factorize over each isolated three-site interior and the rest of the ring. On an isolated three-site segment with pinned $0$ exterior spins, the $2:1:2$ second-order ground amplitudes cancel $\ket{v_+}$, and during transport over duration $\tau_Q g$ every Dyson insertion of $V_{\rm seg}$ brings a factor $\int_0^g(g-u)\,\dd u=O(g^2)$ while the zero-field phase $\ee^{-\ii\tau_Q g H_0}$ shifts two-flip amplitudes only from order $g^3$ (and at $\Lambda=0$ reversed-spin-number parity excludes order $g^3$).\par For the segment at $\Lambda=0$ normalize the all-up amplitude to one. The second-order energy shift is $-3J/4$ in units of $g^2$. At third order the two outer one-flip coefficients vanish, the middle one is $1/64$ and the three-flip coefficient is $5/64$. The next perturbative recursion gives the two adjacent-pair coefficients zero and the separated-pair coefficient $(5/64-3/64)/8=1/256$, so the coefficient along $\ket{v_+}$ at fourth order is $1/(64\sqrt{18})$. Each isolated segment therefore contributes $3+\mathbf1_{\Lambda=0}$ powers of $g$. Summing over all segments shows that the $\ket{{\Uparrow}}$ branch vanishes below order $d_++(1+\mathbf1_{\Lambda=0})b_+$, and spin-flip symmetry makes the $\ket{{\Downarrow}}$ branch vanish below order $d_-+(1+\mathbf1_{\Lambda=0})b_-$. Thus every physical jet of order below $m$ is supported in $\cN_5<m$. Because $\cN_5\le 9N/10\le s_N=\lfloor(M+1)^2/4\rfloor$ for $N\ge16$ and the first $s_N+1$ jets are consecutively independent (Appendix~\ref{app:criticalexchange}), projector inclusion gives Eq.~\eqref{eq:fivespinbound}.

By exponential clustering of the gapped initial ground state and the finite-time Lieb--Robinson bound (Appendix~\ref{app:correlations}), connected correlations of the single-site $\sigma^z_j$ and the five-site projectors onto $\ket{v_\pm}$ decay exponentially in segment separation, so their variances are $O_{g_i,\Lambda}(N)$. Hence $d_\pm/N\to1/2$ and $b_\pm/N\to w_5(g_i,\Lambda)/5$ in mean square (using spin-flip symmetry $w_5=\langle\ket{v_+}\bra{v_+}\rangle=\langle\ket{v_-}\bra{v_-}\rangle$), so $\cN_5/N$ converges in probability to $\tfrac12+(1+\mathbf1_{\Lambda=0})w_5(g_i,\Lambda)/5$; the five-site probabilities on the ring tend to their infinite-chain values because the ring correlations are Riemann sums of the infinite-chain symbol, which is analytic on the unit circle at fixed $g_i>1$ and $\Lambda$. Together with Eq.~\eqref{eq:fivespinbound} this proves Proposition~\ref{prop:gappedexcess}(b). At $g_i\to\infty$, $\Lambda=0$, the evolved state is $\ket{+\cdots+}$ (where $\ket{+}=(\ket0+\ket1)/\sqrt2$), giving $\ip{+++++}{v_+}=(-1+4-1)/\sqrt{32\cdot18}=1/12$ and $w_5(\infty,0)=1/144$.

It remains to prove $w_5(g_i,\Lambda)>0$ for every finite $1<g_i<\infty$ and $\Lambda\ge0$. Write the infinite-chain pure Gaussian state in the site Majorana basis $A_j=c_j^\dagger+c_j$ and $-\ii B_j=-\ii(c_j^\dagger-c_j)$ of Sec.~\ref{subsec:longparity} (with site Jordan--Wigner fermions $c_j$, distinct from the kink momentum operators $c_k$ of part~(a)), with real skew-symmetric covariance $\Gamma$, a complex structure for the pure state ($\Gamma^2=-I$), so that $\ii\Gamma$ is Hermitian and unitary, $(\ii\Gamma)^2=I$. On a single contiguous interval $I=\{1,\dots,5\}$, placing the Jordan--Wigner string origin at site $1$ identifies every spin-flip-even local spin operator on $I$ with its local even fermion representative, while odd local spin operators have zero expectation by global spin-flip parity; the spin reduced density matrix on $I$ therefore coincides with the five-site Gaussian fermion reduced density matrix $\rho_I$. If $\rho_I$ failed to be strictly positive definite, its restricted covariance $P_I\Gamma P_I$ would have a singular value equal to $1$, so $P_I\ii\Gamma P_I$ would possess a unit-norm eigenvector $u\in\operatorname{ran}P_I$ with eigenvalue $\pm1$. Since $\|\ii\Gamma u\|=\|u\|$, this forces $(I-P_I)\ii\Gamma u=0$ and hence $\ii\Gamma u=\pm u$. In Fourier space ($z=\ee^{\ii k}$), $\hat u(z)$ is a nonzero two-component Laurent polynomial satisfying $\ii\hat\Gamma(z)\hat u(z)=\pm\hat u(z)$. At preparation $g_i>1$, the initial symbol $\ii\hat\Gamma_0(z)$ carries the factor $[(g_i-z)(g_i-z^{-1})]^{-1/2}$, which reverses sign upon analytic continuation around the simple branch point $z=g_i$. The finite-time mode propagator $\hat U(z)$ solves a linear differential equation whose generator is a Laurent polynomial in $z$, so $\hat U(z)$ and $\hat U(z)^{-1}$ are single-valued and holomorphic on $\CC\setminus\{0\}$. Conjugating $\ii\hat\Gamma(z)=\hat U(z)\ii\hat\Gamma_0(z)\hat U(z)^{-1}$ around a loop enclosing $z=g_i$ therefore sends $\ii\hat\Gamma(z)$ to $-\ii\hat\Gamma(z)$ while leaving the Laurent polynomial $\hat u(z)$ single-valued, forcing $\hat u(z)=-\hat u(z)$ and hence $\hat u\equiv0$, a contradiction. Every singular value of $P_I\Gamma P_I$ is therefore strictly below $1$, $\rho_I$ is strictly positive definite, and $w_5(g_i,\Lambda)=\bra{v_+}\rho_I\ket{v_+}>0$.
\end{proof}
\subsection{Zero-field refinements, binomial link bound and flat arrival}\label{app:zerofieldrefinements}
Keeping every configuration of $n$ reversed spins strengthens Eq.~\eqref{eq:Catalanbound}. Call the coefficient of a normalized even configuration, in units of $4^{-n}$, its weight. The $N$ single blocks have weight $\mathrm{Cat}_n$, and every remaining configuration has weight at least one. Hence
\begin{equation}
 b_1\cdots b_n\ge\frac{n!}{(4\tau_Q)^n}
     \Bigl[N\,\mathrm{Cat}_n^2+\binom Nn-N\Bigr]^{1/2},
 \qquad 2\le n<N/2 .
 \label{eq:Catalancombined}
\end{equation}
For $n=2$ the residual after the first two jets is entirely of grade two. To see this, $\prod_j\sigma^z_j$ sends $g$ to $-g$ and fixes the zero-field cat state. Choose the phase of the reference real analytic with positive overlap on the cat state. Then $\ket{\eta(-g)}=\prod_j\sigma^z_j\,\ket{\eta(g)}$, so the second derivative of the reference contains only even numbers of reversed spins, which leaves grades zero and two. The Hamiltonian terms of $\cD^2\ket{\eta}$ at the readout lie in the span of the cat state and the first reference derivative, since all one-flip states cost the same energy. The grade-two weights are exactly two for the $N$ adjacent pairs and one for the rest. This gives equality in Eq.~\eqref{eq:Catalancombined} at $n=2$ and $b_2=\tau_Q^{-1}[(N+5)/8]^{1/2}$ for $N\ge6$.

At depths $n\ll\sqrt N$, the binomial term gives a lower estimate on the scale of $N$ identical independent factors in Proposition~\ref{prop:graded}(a), $\sqrt{n!}\,b_1^n[1+o(1)]$, with $b_1=\sqrt N/(4\tau_Q)$. At larger fixed fractions of $N$ the single-block Catalan term can dominate. The bound of Proposition~\ref{prop:graded}(a) gives a weaker count. At $g_f=0$ the single-mode first links are $b_{1,k}=\sin k/(2\tau_Q)$, so it reads $b_1\cdots b_n\ge n!\,(4\tau_Q)^{-n}\bigl[4^ne_n(\sin^2k)\bigr]^{1/2}$, and for $n<N/2$ the number $4^ne_n(\sin^2k)$ counts the configurations of $n$ isolated reversed spins. For this count, use the antiperiodic translation $\mathsf T$ around the ring. The matrix $\ii(\mathsf T-\mathsf T^\dagger)$ has paired eigenvalues $\pm2\sin k$, so the coefficient of degree $N-2n$ in its characteristic polynomial is $(-1)^n 4^n e_n(\sin^2k)$. For $n<N/2$ this coefficient counts disjoint adjacent transpositions with sign $(-1)^n$ in the determinant expansion. The transpositions correspond to $n$ nonadjacent selected sites, giving $N\binom{N-n}{n}/(N-n)$ by counting the positive gaps around the ring. This is a subset of the configurations in Eq.~\eqref{eq:Catalancombined}.

The light cone survives a field that vanishes to a finite order $p$ at the readout, $g(t)=\pm\tau_p^{-p}(t_f-t)^p+O\bigl((t-t_f)^{p+1}\bigr)$ with $\tau_p>0$, although the first jets are then dependent. Let $\ket{\eta_{(q)}}$ be the coefficient of $\gamma^q$ in an analytic eigenvector of $H_0+\gamma V$ through $\ket{\eta(t_f)}$, which lies in $\cR_q$. With $\mathcal W_n$ the vector-valued functions whose Taylor coefficient of order $m$ lies in $\cR_{\lfloor(n+m)/p\rfloor}$, multiplication by analytic functions, $H_0$ and $gV$ preserve $\mathcal W_n$, $-\ii\partial_t$ maps it into $\mathcal W_{n+1}$, and the reference lies in $\mathcal W_0$, so $\cD^n\ket{\eta(t_f)}\in\cR_{\lfloor n/p\rfloor}$, and as in Eq.~\eqref{eq:topgrade}, $Q_q\cD^{pq}\ket{\eta(t_f)}=(\pm1)^q\,\ii^{pq}(pq)!\,\tau_p^{-pq}\,Q_q\ket{\eta_{(q)}}$. When these top-grade components are nonzero for $q<n_{\max}$, the jets of the orders $0,p,\dots,pn$ have distinct top grades, the $n$th new direction of the flag with dependent jets skipped appears by the order $pn$, and $\ket{K_n}\in\cR_n$, so Eq.~\eqref{eq:graded} holds.
\section{Correlations after the ramp}\label{app:correlations}
This appendix derives the bound~\eqref{eq:LRcorrelations}, with the constants that enter $B_0$ and $B_1$ in Eq.~\eqref{eq:susceptibility}, combining exponential clustering of the initial ground state with a time-dependent Lieb--Robinson bound to preserve exponential decay outside a linearly growing light cone \cite{BravyiHastingsVerstraete2006}. Write
\begin{equation}
 H(t)=\sum_jh_j(t),\qquad h_j(t)=-J\bigl[\sigma^z_j\sigma^z_{j+1}+g(t)\,\sigma^x_j\bigr],
 \label{eq:localIsingterms}
\end{equation}
so that $\|h_j(t)\|\le J(1+g_i)$ during the ramp, let $A(T)=U(t_f,t_i)^\dagger AU(t_f,t_i)$ be the Heisenberg evolution over the ramp to $g_f=0$, of duration $T=g_i\tau_Q$, and let $\langle\cdot\rangle_i$ be the expectation in the initial ground state. Two locality inputs hold with constants $\bar C,\bar\mu,\bar v>0$ that depend on $J$ and $g_i$ alone. The Lieb--Robinson bound \cite{LiebRobinson1972}, which extends to time-dependent nearest-neighbour Hamiltonians with uniformly bounded terms \cite{NachtergaeleSimsYoung2019}, gives $\|[A(T),B]\|\le\bar C\|A\|\|B\|\ee^{-\bar\mu(r-\bar vT)}$ for $A$ supported at site $0$ and $B$ supported at distance at least $r$.

At ${g_i>1}$ the exact solution gives the ring a unique paramagnetic ground state with a gap above it bounded below uniformly in $N$, including excitations of either parity \cite{Pfeuty1970}, so its connected correlations decay exponentially \cite{HastingsKoma2006,NachtergaeleSims2006}. For $X$ and $Y$ on the intervals used below, whose lengths are of order their separation $d$, $|\langle XY\rangle_i-\langle X\rangle_i\langle Y\rangle_i|\le\bar C\|X\|\|Y\|\ee^{-\bar\mu d}$. The clustering theorem of Ref.~\cite{HastingsKoma2006} carries a prefactor proportional to the product of the interval lengths, which a smaller $\bar\mu$ absorbs.

Averaging $A(T)$ over the unitary operators supported outside the ball of radius $\ell$ around site $0$ gives an operator $A_\ell$ supported in that ball with $\|A_\ell\|\le\|A\|$ and $\|A(T)-A_\ell\|\le\bar C\|A\|\ee^{-\bar\mu(\ell+1-\bar vT)}$. Let $d=\dist(0,j)$ and $\ell=\lfloor d/3\rfloor$. The balls of radius $\ell$ around $0$ and $j$ are then at distance at least $d-2\ell\ge d/3$. Writing $\sigma^z_0(T)=A_\ell+\Delta_A$ and $\sigma^z_j(T)=B_\ell+\Delta_B$, with $\|\Delta_A\|,\|\Delta_B\|\le\bar C\ee^{-\bar\mu(\ell+1-\bar vT)}$, and expanding the connected correlation of the final state gives
\begin{equation}
 |\langle\sigma^z_0\sigma^z_j\rangle_c|\le\bar C\,\ee^{-\bar\mu d/3}+4\bar C\,\ee^{-\bar\mu(\ell+1-\bar vT)}+2\bar C^2\ee^{-2\bar\mu(\ell+1-\bar vT)} .
 \label{eq:LRsplit}
\end{equation}
Since $\ell+1\ge d/3$, every term is bounded by a constant multiple of $\ee^{-\mu_{\rm LR}(d-v_{\rm LR}T)}$ with $\mu_{\rm LR}=\bar\mu/3$ and $v_{\rm LR}=3\bar v$ whenever $d\ge v_{\rm LR}T$. Otherwise $|\langle\sigma^z_0\sigma^z_j\rangle_c|\le1$, because $\langle\sigma^z_j\rangle=0$ by the global spin flip, and a constant $A_{\rm LR}\ge1$ covers both cases. This gives Eq.~\eqref{eq:LRcorrelations}, and the truncation at a third of the distance triples the velocity.

\section{Computational checks}\label{app:checks}
The computations below test the analytical results and measure the distribution of depths in the fixed-rate ramp of Table~\ref{tab:depthquantile}. These computations also motivate the conjecture that the nine-tenths depth $n_{9/10}$ grows at least quadratically in $N$ for the ramp from $g_i=5$ to $g_f=0$ at $\Lambda=2$ in Sec.~\ref{subsec:depthsummary} (Fig.~\ref{fig:depthdata}b). The fourth-order coefficients~\eqref{eq:fourcoefficients} were compared with spreads computed for a random five-level Hamiltonian with complex quadratic time dependence, propagated by a fifty-digit series. The construction of Proposition~\ref{prop:emulation}(b) was tested on a random seven-level pair $(L,\ket{O})$, reproducing the first Lanczos coefficients at several times with a drive of rank two and norm $b_1$, and the four spreads of Sec.~\ref{subsec:linearchain}, with the frame matrix~\eqref{eq:HRframe} and the instantaneous chain~\eqref{eq:HRinst}, were checked on a truncation of $H_R$. The transport bound~\eqref{eq:transportbound} was tested on random intervals, and the graded light cone with the top grades~\eqref{eq:regularflag} was checked in exact rational arithmetic for rings of six, eight and ten spins.

For the Ising ramp, two independent codes computed the covariant chain in the full pair space, of dimension $2^{N/2}$. The first orthonormalizes the Taylor coefficients of the product endpoint family at sixty digits, for rings of four to fourteen spins. The second, written without access to the first, computes the jets both by applying $\cD$ to the series of the reference and from the endpoint family with its own frame recursion, repeats the chain with Cauchy integrals, and checks the reduction to pair modes against exact diagonalization of the full ring. The two codes agree to all printed digits for rings of four to ten spins at $\Lambda=1$. At $N=8,10,12$ and $\Lambda=1/2,1,2$, spin-basis evolution verified the cumulative probability inequality behind Eq.~\eqref{eq:minoritybound} at each tested depth to within $10^{-11}$. Diabatic-generator chains computed at $320$ digits from the moments of the mode measures, for rings of $200$, $400$ and $800$ spins with $g_i=5$ and $\Lambda=2,4,8,16,32$, satisfy Eq.~\eqref{eq:diaKZ}, with $\cC^{\rm dia}/n_{\rm ex}$ between $1.09$ and $1.15$, rising slowly with $N$ and falling slowly with $\Lambda$. The bound~\eqref{eq:Catalanbound}, the coefficients $\mathrm{Cat}_n/4^n$ and the graded light cone for a field that arrives at zero to second order were checked at forty digits for rings of six, eight and ten spins. The angle sum at nonzero readout fields and the asymptotics from the ends of the ramp in Appendix~\ref{app:finitetransport} were verified by direct integration of single modes. Equation~\eqref{eq:fifthorder}, the sixth-order difference for Hamiltonians that keep $H(t)\ket{\chi}$ in a fixed plane through second order, and the eigenvector case of Sec.~\ref{subsec:fourconstructions} were checked by sixty-digit Taylor series.

For the linear ramp from $g_i=5$ to $g_f=0$ at $\Lambda=2$, we computed the site probabilities $|\phi_n(t_f)|^2=|\ip{K_n(t_f)}{\psi(t_f)}|^2$ successively from the endpoint Gram matrix. Define the nine-tenths depth $n_{9/10}$ as the first index for which the cumulative probability reaches $9/10$. Nine tenths is a convention with a margin. Every computed chain retains between $0.984$ and $0.999$ of the weight, so $n_{9/10}$ lies inside the computed part of the chain, and since $\Pr(n\ge n_{9/10})>1/10$ the mean is at least $n_{9/10}/10$. Once that crossing occurs within the computed part, its location is independent of how the remaining weight is distributed. For a computed part ending at site $m$, the retained probability is $\|P_m(t_f)\ket{\psi(t_f)}\|^2$. Placing all remaining probability at the first omitted site gives
\begin{equation}
 \cC^{\rm cov}\ge\sum_{n=0}^m n|\phi_n(t_f)|^2+
 (m+1)\bigl[1-\|P_m(t_f)\ket{\psi(t_f)}\|^2\bigr].
 \label{eq:resolvedprefixmean}
\end{equation}
Table~\ref{tab:depthquantile} compares this lower-bound expression with $n_{9/10}$. For the smaller rings $N=16,24,32,48,64$, the corresponding nine-tenths depths are $16,31,49,92,169$, and the lower bounds~\eqref{eq:resolvedprefixmean} on the mean at $32$, $48$ and $64$ spins are $28.4$, $58.8$ and $98.4$. Between $N=96$ and $192$ the expected number of excited pairs doubles, while the depth required to capture the same fraction of state weight increases nearly fourfold. Between consecutive sizes the local exponents of $n_{9/10}$ are $1.63$, $1.59$, $1.55$, $2.11$, $1.69$, $1.96$ and $2.00$, so the evidence for a quadratic dependence rests on the three largest rings, at one ramp time and one initial field.
\begin{table}[htbp]
\centering
\begin{tabular}{rrrrrrr}
\toprule
$N$ & $n_{\rm ex}$ & $n_{9/10}$ & $n_{9/10}/N^2$ & $m$ & Retained weight & Mean lower bound \\
\midrule
 96 & 3.877 & 336 & 0.03646 & 800 & 0.998978 & 207.04 \\
128 & 5.170 & 590 & 0.03601 & 1100 & 0.996384 & 356.35 \\
192 & 7.755 & 1328 & 0.03602 & 2000 & 0.984596 & 797.99 \\
\bottomrule
\end{tabular}
\caption{Covariant depth of the physical Ising state after the ramp $5\to0$ at $\Lambda=2$. The expected number $n_{\rm ex}$ counts excited momentum pairs. For $N$ spins the computation resolves sites zero through $m$ with the total probability given in the sixth column. The first $n_{9/10}+1$ sites contain at least nine tenths of the state weight. The last column evaluates the lower bound on the mean in Eq.~\eqref{eq:resolvedprefixmean} using numerical probabilities.}
\label{tab:depthquantile}
\end{table}

The mode evolution used 256-bit floating-point arithmetic. We assembled the Gram matrices in ball arithmetic at 1280, 1536 and 2560 bits for the three rings in the table, then used a diagonally scaled midpoint Cholesky factorization. At $N=96$ a dense Gram construction at 1024 bits and a Toeplitz implementation at 1280 bits agree to the stored double precision for all 501 probabilities computed by both. The common factorization uses midpoints, so the computed probabilities and the last column are numerical estimates. Probability at sites beyond $m+1$ raises the mean above the expression in the last column.

Two interval-arithmetic computations in FLINT 3.6.0~\cite{FLINT}, with its Arb ball arithmetic~\cite{JohanssonArb}, quantify the extensive excess beyond minority volume for the ramp from $g_i=5$ to $g_f=0$ at $\Lambda=2$. First, the five-spin local probability $w_5(5,2)$ of Proposition~\ref{prop:gappedexcess}(b) was enclosed in 224-bit Arb ball arithmetic by evolving the two-by-two Majorana covariance symbol over 80 steps of degree 64 (with Cauchy step remainder added explicitly), summing on 640 antiperiodic midpoint nodes with an analytic strip quadrature error below $2^{-190}$, and expanding the spin projector $\ket{v_+}\bra{v_+}$ in even ten-Majorana Pfaffians. This gives $w_5(5,2)=0.00027441957806471927180235653\pm5\times10^{-30}$, while on an eight-spin ring the same routine returns $0.0005344986663143758\ldots$, agreeing to $6\times10^{-16}$ with direct 256-component spin-basis evolution.

A larger quantitative constant comes from partitioning the positive momenta into interlaced groups of twelve and measuring the covariant depth of each group. The product argument in Appendix~\ref{subsec:starkproof} applies to the whole distribution, because the first $m+1$ full-chain sites lie in the span of product sites whose local depths add to at most $m$. The upper tail of the full depth is therefore at least that of the sum of local depths, and these local measurements are independent in the physical state, a product over the groups. Clipping each at 27 leaves a lower bound whose mean can be computed from groups of fixed size as the ring grows. Write $k_j=(\theta+j\pi)/12$, $0\le j<12$. At each offset $\theta$ let $M_{\le m}(\theta)$ and $d_{\le m}(\theta)$ be the Gram matrix of the first $m+1$ jets of the twelve-mode endpoint family and their overlaps with the physical state of the group, using the convention of Eq.~\eqref{eq:kernelspread}. The mean depth clipped at 27 is the sum of the first 27 tails. An interval lower bound for its angular average gives
\begin{equation}
 \frac{1}{24\pi}\int_0^\pi\sum_{m=0}^{26}
 \bigl[1-d_{\le m}^{\dagger}M_{\le m}^{-1}d_{\le m}\bigr]\,\dd\theta
 >\frac{77}{125}.
 \label{eq:interlacedlower}
\end{equation}
In the integral use zero for any term on a cell where its leading Gram matrix has no verified positive lower bound. The factor $1/24$ counts the groups per spin. With $B=\lfloor N/24\rfloor$ take momenta with indices $b+jB$ in group $b$, $1\le b\le B$. The actual grids differ from the stated equally spaced ones by $O(1/N)$ even when there are leftover modes, and the mode endpoints remain analytic at $k=0,\pi$. Positive Gram eigenvalue margins on the finitely many closed integration cells ensure uniform continuity on the verified leading blocks, so the limiting Riemann sums give the same lower constant for $\liminf\cC^{\rm cov}/N$. Each clipped measurement is bounded by 27, so its sum has variance $O(N)$, and independence and Chebyshev's inequality give the same lower bound for single depth measurements with probability tending to one.

The jet coefficients follow by tensor convolution of the single-mode field series, rephased at readout by $\ee^{-4\ii g}$ per mode, which preserves every jet span. For the physical state the entire propagator was expanded to degree 800 on $|g|=8$, with remainder at $g=5$ below $\ee^{160}(5/8)^{801}/(1-5/8)<2^{-305}$. Using 512-bit Arb ball arithmetic, the Gram matrices and overlaps were interpolated on 321 Chebyshev extrema in $2\theta/\pi-1$. On the Bernstein ellipse of parameter four, $|\Imm k|<1/4$, Cauchy's estimate at $|g|=1/2$ bounds the single-mode jets through order 26, and the real-field evolution to the physical state amplifies the norm by at most $\ee^{50\sinh(1/4)}$ per mode, so every raw entry has modulus at most $2^{400}$. A constant lower triangular change of jet coordinates of maximum absolute row sum below $2^{64}$ preserves every leading block and keeps the per-entry interpolation error below $2^{-100}$. The entries and their remainders were enclosed on 512 equal cells in $\arccos(2\theta/\pi-1)$. Through Chebyshev degree 55 each term was expanded to fourth order about the cell centre, bounding the Taylor remainder and all higher Chebyshev terms in absolute value. A lower triangular transformation then conditioned each cell, transforming $M_{\le m}$ and $d_{\le m}$ together into a conditioned leading Gram matrix and transformed overlap vector $\tilde d_{\le m}$. A positive Gershgorin lower bound $\gamma$ for each transformed leading Gram matrix bounds its tail below by $\max(0,1-\|\tilde d_{\le m}\|^2/\gamma)$. Integrating these cell minima with the exact cell weights in $\theta$ gives a lower sum strictly above $0.616070898462357>77/125$. The block mean also includes the tails beyond depth 27.
\par
The omitted probability can be converted into a bound on the omitted first moment at critical preparation. Use the domain $\mathcal G_N=\mathbb D\cup\mathbb D_i$ of Appendix~\ref{app:modesums} with $g_i=1$. The angle $\upsilon$ is now $\pi/2-\pi/(2N)$ and the sector angle is $\varkappa=3\pi/2-\pi/(2N)$. The expression for the distance in that appendix gives
\begin{equation}
 \exp(-d_{\rm hyp})=\tan\!\left(\frac{\pi^2}{2N\varkappa}\right)
                      \tan\!\left(\frac{\pi\upsilon}{2\varkappa}\right)
 \ge \frac{\pi(\sqrt2-1)}{3N}>\frac{2}{5N}.
 \label{eq:criticalprefixneck}
\end{equation}
Indeed $\upsilon\ge3\pi/8$ for $N\ge4$, and $\varkappa\le3\pi/2$. Since $q=\tanh(d_{\rm hyp}/2)$, this implies $1-q\ge2/(3N)$. With $r=(1+q)/2$ this gives $2\ln(r/q)\ge 2(1-q/r)\ge1-q$. The geometric depth tail~\eqref{eq:analytictail}, using Eq.~\eqref{eq:neckmax} at $g_i=1$, therefore gives
\begin{equation}
 \Pr(n>j)\le\exp\!\left[B_{\rm tail}-\frac{2(j+1)}{3N}\right],\qquad
 B_{\rm tail}=N\left[8\Lambda+\frac{1+\ln3}{2}\right]+\ln(16N^2).
 \label{eq:criticalprefixtail}
\end{equation}
For the sites through $m$ let $\varepsilon=\Pr(n>m)$. The omitted first moment is $\sum_{j\ge0}\Pr(n>m,\,n>j)$. Each term is bounded by $\varepsilon$ and by the exponential in Eq.~\eqref{eq:criticalprefixtail}. The sum of their minimum is bounded by the integral of $\min\{\varepsilon,\exp[B_{\rm tail}-2x/(3N)]\}$ over $x\ge0$, since this function decreases and the sum samples it at $x=j+1$. Splitting the integral where the two terms agree gives
\begin{equation}
 \sum_{n>m} n\,\Pr(n)
 \le \frac{3N\varepsilon}{2}\left(B_{\rm tail}+\ln\frac1\varepsilon+1\right).
 \label{eq:criticalprefixmean}
\end{equation}
The right-hand side increases with $\varepsilon$. For $16\le N\le256$ and $0\le\Lambda\le2$, a tail probability at most $10^{-10}$ would contribute less than $7\times10^{-7}$ to the mean per spin. For $N=8$ the pair space has dimension $16$, so a tail probability at most $2\times10^{-8}$ contributes less than $4\times10^{-8}$ per spin. These bounds control only the error from truncating the chain. The tail probabilities in them are computed with the same midpoint factorization, so they too are numerical estimates.

At critical preparation, $g_i=1$ and $g_f=0$, Table~\ref{tab:criticaldepth} lists the mean depth per spin, summed over the computed sites. The probability outside these sites is below $10^{-10}$ for $N\ge16$ and below $2\times10^{-8}$ at $N=8$, so by Eq.~\eqref{eq:criticalprefixmean} the truncation changes the entries by less than $10^{-6}$. At $\Lambda=0$ the endpoint family is the family of ground states $g\mapsto\ket{\eta(g)}$ in the zero-field frame. Over the five doublings from $8$ to $256$ spins the increments of the mean depth per spin per unit of $\ln N$ are $0.045$, $0.044$, $0.044$, $0.045$ and $0.046$. The ratio of the mean depth to the exact upper bound $\mathcal B_N$ decreases from $0.93$ to $0.90$. The mean matching distance $\langle L\rangle$ of Eq.~\eqref{eq:criticalprepcost} enters the lower bound~\eqref{eq:criticalprepclip}. The increments of $\langle L\rangle/N$ per unit of $\ln N$ fall from $0.027$ to $0.022$ between $16$ and $256$ spins. Over those sizes $\langle L\rangle/N$ takes the values $0.124$, $0.143$, $0.161$, $0.177$ and $0.192$, while the ratio of the mean depth to $\langle L\rangle$ rises from $1.35$ to $1.52$. For comparison the exchange values in Fig.~\ref{fig:depthdata}a follow from Eq.~\eqref{eq:criticalexchange} with $u_k=\cos[(\pi-k)/4]$, $v_k=\sin[(\pi-k)/4]$ in a common choice of phase, and Eq.~\eqref{eq:suddenoffsets} gives the exact finite-size offsets of both $\mathcal B_N/N$ and $\langle H_{\rm ex}\rangle/N$.

At $\Lambda=0$ the flag carries a symmetry that every ramp of finite duration lacks. The rotation $P=\prod_j\sigma^z_j$ reverses the transverse field, so $\ket{\eta(-g)}=P\ket{\eta(g)}$ for real ground states, and the field derivative of order $m$ lies in the eigenspace of $P$ with eigenvalue $(-1)^m$. The sites of the exactly sudden flag therefore alternate between the two sectors. On the pair space $P$ maps the momentum pair $k$ to the pair $\pi-k$, and on the four states of two such pairs it has the eigenvalue $+1$ three times and $-1$ once, while on the pair $k=\pi/2$, present when $N\equiv2\pmod4$, it has each eigenvalue once. The sector of the reference thus has dimension $(2^{N/2}+2^{N/4})/2$ and the other $(2^{N/2}-2^{N/4})/2$ when $N$ is divisible by four, whereas both have dimension $2^{N/2-1}$ when $N\equiv2\pmod4$. Once the smaller sector is spanned, its derivatives add nothing, and the exactly sudden flag continues with every second order. A ramp of duration $\tau_Qg$ adds, at first order in $\tau_Q$ and up to a scalar factor, the term $(\ii\tau_Qg^2/2)V\ket{\eta(g)}$, and the endpoint family then obeys $\ket{F(-g)}=P\mathsf K\ket{F(g)}$ with $\mathsf K$ the complex conjugation. Each derivative thus acquires an imaginary part of the opposite parity, and where a static derivative is dependent that part supplies the next site of the flags at small $\Lambda>0$. Both flags share their sites up to that order, which lies above $\lfloor(N+2)^2/16\rfloor$ since the static derivatives are consecutively independent that far (Appendix~\ref{app:criticalexchange}), and beyond it they span the same space, so the weight of the state there is the same and only its distribution over the depths changes.

On eight spins the static derivatives of orders $13$, $15$ and $17$ are dependent, and the flags first differ at depth $13$, where the two sites have overlap $0.967$. The critical state carries the weight $1.35\times10^{-8}$ beyond depth $12$, and the two mean depths per spin differ by $1.03\times10^{-10}$. On twelve spins the flags first differ at depth $57$. On four spins the derivative of order $3$ is dependent, but the single site left is forced, and on six and ten spins no derivative is dependent, so in these cases the flags coincide. Table~\ref{tab:criticaldepth} lists the values at $\Lambda=0$.

At finite $\Lambda$ the corresponding finite-size slopes are larger than at $\Lambda=0$. From the same doublings between $16$ and $256$ spins they run from $0.058$ to $0.051$ at $\Lambda=1/2$, and from $0.18$ to $0.14$ at $\Lambda=2$. The finite-rate boundary estimate~\eqref{eq:criticalboundarymean}, evaluated numerically mode by mode at $\Lambda=2$, differs from $N\ln N/(2\pi^2)+0.95N$ by at most two per cent over $16\le N\le256$. The computed $\cC^{\rm cov}/N=0.669$ at $256$ spins lies far below this estimate, $1.23$, so the larger finite-size slopes at $\Lambda=2$ are compatible with the upper coefficient, which forbids their persistence at large $N$, and extrapolating the slope at $256$ spins against this estimate would place the bend near $N\sim10^5$. The extensive term of this estimate is appreciable at the sizes studied, and the transport correction to the integral for a mode decreases from $0.69$ at $k=0.2$ to $0.015$ at $k=0.002$.
\begin{table}[htbp]
\centering
\begin{tabular}{rrrrr}
\toprule
 & \multicolumn{2}{c}{$\Lambda=0$} & $\Lambda=1/2$ & $\Lambda=2$ \\
$N$ & $\cC^{\rm cov}/N$ & $\cC^{\rm cov}/\mathcal B_N$ & $\cC^{\rm cov}/N$ & $\cC^{\rm cov}/N$ \\
\midrule
  8 & 0.1369 & 0.931 & 0.1327 & 0.0816 \\
 16 & 0.1679 & 0.922 & 0.1748 & 0.1973 \\
 32 & 0.1981 & 0.913 & 0.2151 & 0.3250 \\
 64 & 0.2283 & 0.905 & 0.2534 & 0.4534 \\
 96 & 0.2463 & 0.903 & 0.2751 & 0.5236 \\
128 & 0.2592 & 0.902 & 0.2901 & 0.5699 \\
192 & 0.2778 & 0.902 & 0.3111 & 0.6300 \\
256 & 0.2912 & 0.903 & 0.3258 & 0.6693 \\
\bottomrule
\end{tabular}
\caption{Computed mean covariant depth per spin of the Ising ramp prepared at the critical field, $g_i=1$, and read out at zero field. At $\Lambda=0$, the exactly sudden ramp, the state at readout is the critical ground state, and $\mathcal B_N=(2\pi)^{-1}\sum_{k>0}\cot(k/2)$ is the right-hand side of Eq.~\eqref{eq:criticalboundarymean} at $\Lambda=0$. Each chain resolves the state to within $10^{-10}$ in probability, and to within $2\times10^{-8}$ at eight spins.}
\label{tab:criticaldepth}
\end{table}

The bound~\eqref{eq:kinkparity} and the resulting bounds on $\langle\hat M_z^2\rangle$ and on the mean minority volume were checked against exact final states of rings of twelve to eighteen spins, evolved in the spin basis, with the occupations $p_k$ from single-mode integrations. For rings of up to $16384$ spins and $\Lambda$ up to $1600$ the correlations of the kink fermions were computed from integrated modes. The two expressions for $\mathcal J_d$ in Eq.~\eqref{eq:kinkparity} agree, the form~\eqref{eq:pairamplitude} of the pair amplitude holds with $|\hat\Delta_k^{\rm rem}|\le\sin k/(4\Lambda)$ at $g_i=2$, and $\widetilde\Upsilon_d$ follows $d\sum_m|\Delta_m|^2$ to within three per cent up to $d=3\sqrt\Lambda$ at $\Lambda=1600$ and saturates beyond the dephasing length. For the Landau--Zener occupation profile with other pair phases the half-ring parity was computed on rings of up to $1024$ sites at $\Lambda=16$. With constant phases the impurity stays at $0.53$ and one singular value of the segment covariance falls exponentially in $d/\sqrt\Lambda$. With random phases the impurity grows with the segment. Phases chosen to maximize the parity keep every singular value away from zero while the impurity grows logarithmically, and the parity then falls as a power of $d/\sqrt\Lambda$ with exponent near $0.4$, in this local optimization. These tests show the two cases of Proposition~\ref{prop:windowparity} separately, a singular value that tends to zero at bounded impurity and an impurity that grows with the segment. The conformal map of the domain $\mathcal G_N$ and Eq.~\eqref{eq:neck} were checked numerically for $N$ up to $1024$, and the coefficients and the growth rate of the Meixner--Pollaczek chains of Sec.~\ref{subsec:analyticcontrol} by a Stieltjes procedure at forty digits.

The principal derivations were also repeated independently, with exact and high-precision checks of the fourth- to sixth-order coefficients, the realization, the frame matrix of $H_R$, the transport bound, the Catalan coefficients and the graded light cone, including a field that vanishes to second order at the readout. The identities of Appendix~\ref{app:geometry} were checked on random time-dependent Hamiltonians. The computations used Python 3.13 with mpmath 1.3.0, NumPy 2.2.2, SciPy 1.18.1 and SymPy 1.13.1, exact rational arithmetic with Python's fractions module, and Julia 1.12.6 with Arb ball arithmetic through Oscar 1.8.0.

\end{document}